\documentclass[journal]{IEEEtran}
\usepackage{amsmath,amssymb}
\usepackage{bm,hyperref,graphicx}
\hypersetup{hidelinks}
\usepackage{float}
\usepackage{xcolor}
\usepackage{mathtools, nccmath}

\usepackage{enumitem}
\usepackage{makecell}
\usepackage{cellspace}
\usepackage{cite}
\usepackage[font=small,skip=10pt]{caption}
\usepackage{listings}
\usepackage{tikz}
\usetikzlibrary{trees,arrows.meta,positioning,calc,patterns,shadings}
\definecolor{kcblue}{rgb}{0.29,0.50,0.76}
\definecolor{kcred}{rgb}{0.84,0.36,0.36}
\definecolor{kcorange}{rgb}{0.93,0.58,0.20}
\definecolor{kcgrey}{rgb}{0.38,0.40,0.44}
\definecolor{kcfillblue}{rgb}{0.84,0.90,0.97}
\definecolor{kcfillorange}{rgb}{0.99,0.91,0.80}
\definecolor{kcfillgreen}{rgb}{0.85,0.93,0.86}
\definecolor{kcfillgrey}{rgb}{0.93,0.93,0.94}
\usepackage{pgfplots}
\pgfplotsset{compat=1.16}
\usepgfplotslibrary{groupplots}
\pgfplotsset{lqrplot/.style={
  scale only axis, width=0.74\columnwidth, height=1.6cm, xmin=0, ymin=0,
  enlarge x limits=false, scaled y ticks=false, scaled x ticks=false,
  yticklabel style={/pgf/number format/fixed, /pgf/number format/precision=3},
  tick label style={font=\scriptsize}, label style={font=\footnotesize},
  max space between ticks=25,
  ylabel style={at={(axis description cs:-0.14,0.5)}, anchor=south},
  legend style={font=\scriptsize, draw=none, fill=white, fill opacity=0.85,
    text opacity=1, at={(0.99,0.97)}, anchor=north east, row sep=-2pt,
    inner sep=1pt},
  legend cell align=left,
  axis line style={black!55}, every tick/.style={black!55}}}
\usepackage{booktabs}
\usepackage{needspace}
\usepackage{placeins}
\usepackage{multirow}

\definecolor{codebg}{gray}{0.96}
\lstdefinestyle{python}{
  language=Python,
  basicstyle=\footnotesize\ttfamily,
  backgroundcolor=\color{codebg},
  keywordstyle=\color{blue!70!black},
  stringstyle=\color{green!50!black},
  commentstyle=\color{gray},
  showstringspaces=false,
  frame=single,
  framerule=0.4pt,
  breaklines=true,
  columns=flexible,
  aboveskip=4pt,
  belowskip=4pt,
}

\usepackage{amsthm}

\theoremstyle{remark}
\newtheorem{rem}{Remark}

\newcommand{\half}{\ensuremath{\frac{1}{2}}}

\newcommand{\figref}[1]{Fig.~\ref{#1}}
\newcommand{\secref}[1]{Section~\ref{#1}}
\newcommand{\eqnref}[1]{(\ref{#1})}

\newcommand{\RealR}{\mathbb{R}}
\newcommand{\Sph}{S^2}
\newcommand{\Sone}{S^1}
\newcommand{\SOthree}{\mathrm{SO}(3)}
\newcommand{\sothree}{\mathfrak{so}(3)}
\newcommand{\SEthree}{\mathrm{SE}(3)}
\newcommand{\TqSph}{\mathrm{T}_q\Sph}

\newcommand{\hatmap}[1]{\hat{#1}}
\newcommand{\veemap}[1]{#1^{\vee}}
\newcommand{\Proj}[1]{P_{#1}} 
\newcommand{\var}{\delta}

\newcommand{\geomech}{\texttt{geomech}}
\newcommand{\code}[1]{\texttt{#1}}

\input{sim/control/macros.tex}
\newcommand{\cgNSystems}{38}

\newcommand{\cgNSamples}{20}
\newcommand{\cgMaxBlocks}{$1.9 \times 10^{-15}$}
\newcommand{\cgMaxLin}{$3.6 \times 10^{-16}$}
\newcommand{\cgMaxAcc}{$1.6 \times 10^{-14}$}
\newcommand{\cgTSphPendNumpy}{21.2\,\textmu s}
\newcommand{\cgTSphPendCasadiMX}{15.1\,\textmu s}

\newcommand{\cgTHumanoidNumpy}{864\,\textmu s}
\newcommand{\cgTHumanoidCasadiMX}{115\,\textmu s}

\newcommand{\vfdNSystems}{34}
\newcommand{\vfdStep}{$1 \times 10^{-6}$}
\newcommand{\vfdMaxA}{$1.1 \times 10^{-9}$}
\newcommand{\vfdMaxB}{$6.8 \times 10^{-10}$}
\newcommand{\vfdOffMaxReduced}{$2.6 \times 10^{-9}$}

\newcommand{\vfdOffMaxResidual}{$3.0 \times 10^{-10}$}
\newcommand{\vfdMedianSymEval}{147\,\textmu s}
\newcommand{\vfdMedianFdEval}{3.79\,ms}
\newcommand{\vfdMedianOnce}{11.1\,ms}

\newcommand{\sbSphTSympy}{65.3\,ms}
\newcommand{\sbSphTGeomech}{1.26\,ms}

\newcommand{\sbDblSphTSympy}{380\,ms}
\newcommand{\sbDblSphTGeomech}{19.2\,ms}

\newcommand{\sbTopTSympy}{150\,ms}
\newcommand{\sbTopTGeomech}{2.57\,ms}

\newcommand{\sbFreeTSympy}{152\,ms}
\newcommand{\sbFreeTGeomech}{1.35\,ms}

\newcommand{\rbHumanoidCoarseAngMom}{$1.1 \times 10^{-14}$}

\newcommand{\rbHandCoarseEnergy}{$1.3 \times 10^{-11}$}

\newcommand{\rbArmCoarseEnergy}{$5.2 \times 10^{-4}$}

\newcommand{\rbArmFineEnergy}{$5.4 \times 10^{-7}$}

\newcommand{\instSphericalChainTenInst}{81.8\,ms}
\newcommand{\instSphericalChainTenCode}{443\,ms}

\newcommand{\instSphericalChainThirtyInst}{2.90\,s}
\newcommand{\instSphericalChainThirtyCode}{22.16\,s}

\newcommand{\instRigidChainThirtyInst}{21.29\,s}
\newcommand{\instRigidChainThirtyCode}{97.08\,s}

\newcommand{\instQuadrotorFlexibleCableThirtyInst}{15.94\,s}
\newcommand{\instQuadrotorFlexibleCableThirtyCode}{63.98\,s}

\newcommand{\instMultiQuadrotorRigidLoadThirtyInst}{34.6\,ms}

\expandafter\def\csname ss@point_mass_hold\endcsname{$\geq 64.0$}
\expandafter\def\csname ss@spring_mass_rest\endcsname{$\geq 64.0$}
\expandafter\def\csname ss@planar_pendulum_inverted\endcsname{$\geq 6.0$}
\expandafter\def\csname ss@double_planar_pendulum_inverted\endcsname{$\geq 12.0$}
\expandafter\def\csname ss@particle_on_rotating_sphere_hold\endcsname{$\geq 4.5$}
\expandafter\def\csname ss@heavy_top_inverted\endcsname{$\geq 7.2$}
\expandafter\def\csname ss@spherical_pendulum_inverted\endcsname{$\geq 6.0$}
\expandafter\def\csname ss@double_spherical_pendulum_inverted\endcsname{$\geq 12.0$}
\expandafter\def\csname ss@n_link_spherical_chain_inverted\endcsname{$\geq 15.0$}
\expandafter\def\csname ss@elastic_spherical_pendulum_inverted\endcsname{$8.9$}
\expandafter\def\csname ss@cart_planar_pendulum_inverted\endcsname{$5.1$}
\expandafter\def\csname ss@rigid_pendulum_inverted\endcsname{$\geq 7.2$}
\expandafter\def\csname ss@double_rigid_pendulum_inverted\endcsname{$\geq 12.0$}
\expandafter\def\csname ss@n_link_rigid_chain_inverted\endcsname{$2.7$}
\expandafter\def\csname ss@free_rigid_body_attitude\endcsname{$\geq 1.6$}
\expandafter\def\csname ss@spacecraft_reaction_wheels_slew\endcsname{$\geq 3.0$}
\expandafter\def\csname ss@spacecraft_reaction_wheels_s1_slew\endcsname{$\geq 3.0$}
\expandafter\def\csname ss@spacecraft_solar_arrays_slew\endcsname{$\geq 3.0$}
\expandafter\def\csname ss@biped_3d_balance\endcsname{$6.9$}
\expandafter\def\csname ss@three_link_walker_balance\endcsname{$2.0$}
\expandafter\def\csname ss@rigid_body_pose\endcsname{$\geq 2.0$}
\expandafter\def\csname ss@quadrotor_hover\endcsname{$\geq 3.0$}
\expandafter\def\csname ss@quadrotor_offset_com_hover\endcsname{$\geq 4.0$}
\expandafter\def\csname ss@quadrotor_suspended_load_hover\endcsname{$3.0$}
\expandafter\def\csname ss@quadrotor_elastic_load_hover\endcsname{$\geq 9.0$}
\expandafter\def\csname ss@quadrotor_offset_load_hover\endcsname{$2.3$}
\expandafter\def\csname ss@quadrotor_pulley_load_hover\endcsname{$2.0$}
\expandafter\def\csname ss@quadrotor_flexible_cable_hover\endcsname{$\geq 22.5$}
\expandafter\def\csname ss@multi_quadrotor_point_mass_hover\endcsname{$16.7$}
\expandafter\def\csname ss@multi_quadrotor_rigid_load_hover\endcsname{$\geq 12.0$}
\expandafter\def\csname ss@multi_quadrotor_hose_hover\endcsname{$11.2$}
\expandafter\def\csname ss@three_quadrotor_hose_hover\endcsname{$12.8$}
\expandafter\def\csname ss@two_rigid_bodies_spherical_joint_hold\endcsname{$\geq 7.2$}
\newcommand{\startscale}[1]{\csname ss@#1\endcsname}
\newcommand{\ssNCapped}{22}
\newcommand{\ssNFailed}{11}

\title{\LARGE \texttt{geomech}: Symbolic Dynamics and Control on Configuration Manifolds}

\author{Prasanth Kotaru$^{\ast}$, Avinash Siravuru$^{\ast}$, Ayush Agrawal$^{\ast}$ and Koushil Sreenath$^{\dagger}$%
\thanks{$^{\ast}$P.~Kotaru, A.~Siravuru and A.~Agrawal did this work during their
stay at the University of California, Berkeley.
$^{\dagger}$K.~Sreenath is with the Department of Mechanical Engineering, University of
California, Berkeley.}}

\hypersetup{hidelinks}
\begin{document}
\setlength{\abovedisplayskip}{3pt}
\setlength{\belowdisplayskip}{3pt}%
\setlength{\textfloatsep}{4pt}
\setlength{\abovecaptionskip}{4pt}

\maketitle

\begin{abstract}
Geometric controllers for pendulums, spacecraft and aerial vehicles use
models on the two-sphere and the rotation group, whose derivation by hand is
lengthy and prone to errors.
However, existing symbolic tools either describe the configuration in local
coordinates or stop at the equations of motion.
We present \geomech, an open-source Python
library that turns a Lagrangian and its virtual work into equations of
motion, simulation code and a linear controller.
The configuration space is any product of $\RealR$, $\RealR^3$, the circle
$\Sone$, $\Sph$ and $\SOthree$.
We apply the Lagrange--d'Alembert principle symbolically, with the variations
taken on the manifold, and obtain one coordinate-free equation per
configuration variable.
On $\Sph$, we vary the angular velocity with its full variation, including
the part normal to the sphere, which the equations need whenever the
derivative of the Lagrangian with respect to the angular velocity has a
component normal to the sphere.
The derivation extends to a symbolic number of bodies, such as chains of $n$
links and teams of $n$ quadrotors.
We compute the variation-based linearization of the derived equations and
generate NumPy and CasADi code.
We verify the equations with a finite-difference Euler--Lagrange check,
the models with an independent model of each system, and both against
published equations where they exist.
Finally, we present a catalog of the 38 library systems, from the planar
pendulum to a floating humanoid, a hand and a six-joint arm; five of its
models are also derived with a symbolic number of bodies.
For the humanoid and the arm, the contact and the joint constraints are
added outside the library.
We design a linear-quadratic regulator (LQR) from the variation-based
linearization of 34 systems, all but the three robots and a walker in
flight: 30 linearizations are stabilizable and their closed loops converge
on the nonlinear model, three spacecraft are stabilized on their
controllable subspace and converge, and a three-dimensional cart-pole (a
cart with a spherical pendulum) has an unstable uncontrollable mode.
\end{abstract}


\section{Introduction}
\label{sec:intro}

\begin{figure*}[t]
  \centering
  \input{figures/timelapse/gallery.tex}
  \caption{Eight systems of the \geomech{} library, simulated with the code
    that \geomech{} generates (the Runge--Kutta--Munthe-Kaas integrator RKMK4
    of \secref{sec:codegen}).
    Earlier poses are paler, the last pose is in full color, red curves are
    traces and colored arrows are body axes.
    (a)~Humanoid of ten bodies, $\RealR^3 \times (\SOthree)^{10}$ (33 DOF),
    walking four steps, with the foot contact and the impacts added outside
    \geomech{};
    (b)~six-joint arm with geared motors, $(\SOthree)^6 \times \RealR^6$, with
    the hinges and gears added as constraints outside \geomech{} (6 DOF), in a
    pick-and-place motion;
    (c)~hand with a palm and five digits, $\RealR^3 \times (\Sone)^{14}$
    (17 DOF), closing into a grasp;
    (d)~quadrotor with a suspended load, $\RealR^3 \times \SOthree \times \Sph$,
    under LQR; (e)~three quadrotors carrying a rigid body,
    $\RealR^3 \times \SOthree \times (\SOthree \times \Sph)^3$, under LQR;
    (f)~quadrotor with a five-link flexible cable,
    $\RealR^3 \times \SOthree \times (\Sph)^5$, under LQR;
    (g)~spacecraft slewed by its reaction wheels, $\SOthree$ and three wheel
    angles; (h)~four-link rigid chain, $(\SOthree)^4$.
    These runs use their own starts and weights, listed in
    Appendix~\ref{sec:app_gallery}, not those of the examples of
    Table~\ref{tab:control}.}
  \label{fig:gallery}
\end{figure*}

\IEEEPARstart{R}{obotic} systems such as aerial vehicles with suspended loads, spacecraft and
multi-link manipulators have configuration spaces that are not Euclidean.
The attitude of a rigid body evolves on the rotation group $\SOthree$, and
the direction of a cable or a pendulum link evolves on the two-sphere $\Sph$.
Equations of motion written in local coordinates, such as Euler angles or
spherical angles, have singularities, and the equations become long and
hard to interpret for systems with several bodies.

Geometric mechanics~\cite{abraham1978foundations, marsden1999mechanics,
bullo2005geometric, murray1994mathematical, holm2009geometric} offers an alternative.
Lee et~al.~\cite{lee2018global} develop Lagrangian and Hamiltonian dynamics
globally on $\Sph$, $\SOthree$ and their products by taking variations
directly on the manifold, which results in singularity-free and compact
equations of motion.
Such coordinate-free models have been used to design geometric controllers
for mechanical systems on Lie groups~\cite{bullo1999tracking, maithripala2006almost}, rigid-body
attitude~\cite{chaturvedi2011rigid, markley2014fundamentals,
bhat2000topological},
quadrotors~\cite{lee2010geometric, mahony2012multirotor, hamel2002dynamic}, quadrotors with
cable-suspended loads~\cite{sreenath2013geometric, sreenath2013trajectory,
zeng2020differential}, loads hung from an offset point or a
pulley~\cite{zeng2019geometric, zeng2019pulley}, teams of quadrotors
carrying a point mass or a rigid body~\cite{lee2013geometric,
sreenath2013dynamics, wu2014geometric, lee2018geometric,
goodarzi2016stabilization}, and quadrotors with flexible or elastic cables
and hoses~\cite{kotaru2017dynamics, goodarzi2015geometric,
kotaru2018differential, kotaru2020multiple, goodman2022geometric,
goodman2023geometric}.
Cable-suspended transport has also been studied with a single
quadrotor~\cite{palunko2012trajectory} and with teams of aerial
robots~\cite{michael2011cooperative}.
They also underlie variational integrators~\cite{marsden2001discrete,
lee2007lie, lee2009lagrangian, lew2004variational, johnson2009scalable},
discrete optimal control~\cite{oberbloebaum2011discrete}, also on Lie
groups~\cite{kobilarov2011discrete}, Lie-group
integrators~\cite{crouch1993numerical, iserles2000lie,
celledoni2014introduction, celledoni2003lie, bourabee2009hamilton}, the variation-based linearization of systems on $\SOthree$ and
$\Sph$~\cite{wu2015variation}, estimators on
$\Sph$~\cite{kotaru2019variation}, and error-state estimation and model
predictive control on Lie groups~\cite{sola2018micro, barfoot2017state, teng2022error,
kalabic2017mpc}.

However, deriving these equations by hand is lengthy and prone to errors.
One has to vary the Lagrangian with the constrained variations of $\Sph$ and
$\SOthree$, integrate by parts, simplify with vector identities, and collect
the coefficient of each independent variation.
For a system with several cables or rigid bodies the derivation spans several
pages, and a missing term is easy to make and hard to find.
The $(q, \omega)$ formulation on $\Sph$ has a hazard of this kind: the
variation of the angular velocity has a part normal to the sphere, which is
easy to drop (\secref{sec:s2}).

Symbolic multibody tools automate the derivation in generalized
coordinates~\cite{schiehlen1997multibody, shabana2020dynamics}.
Kane's method~\cite{kane1985dynamics} has been implemented symbolically,
as have recursive Newton--Euler formulations in
SYMORO+~\cite{khalil1997symoro}, ROBOTRAN~\cite{samin2003symbolic,
docquier2013robotran} and Neweul-M$^2$~\cite{kurz2010neweul}, and
the mechanics module of SymPy~\cite{meurer2017sympy, gede2013constrained}
derives equations of motion with Kane's or Lagrange's method in Python.
Lie-group formulations of robot dynamics~\cite{park1995lie,
muller2017screw} write the recursive algorithms without a chart.
Numerical libraries such as Drake~\cite{drake},
Pinocchio~\cite{carpentier2019pinocchio, carpentier2018analytical},
MuJoCo~\cite{todorov2012mujoco}, RBDL~\cite{felis2017rbdl},
Simbody~\cite{sherman2011simbody} and DART~\cite{lee2018dart} evaluate the
dynamics of rigid-body trees with recursive
algorithms~\cite{featherstone2008rigid}.
Brax~\cite{freeman2021brax} runs such simulations in parallel on
accelerators, Exudyn~\cite{gerstmayr2023exudyn} adds flexible bodies behind a
Python interface, and Modelica tools~\cite{fritzson2020openmodelica} assemble
equation-based models from components.
CasADi~\cite{andersson2019casadi} provides symbolic expression graphs with
automatic differentiation~\cite{griewank2008evaluating} for optimal
control, and acados~\cite{verschueren2022acados} builds embedded optimal-control
solvers on it.
Lie-group libraries such as manif~\cite{deray2020manif},
jaxlie~\cite{yi2021differentiable} and liecasadi~\cite{liecasadi} provide the
group operations and their Jacobians for estimation and optimization.
The symbolic tools parameterize the attitude.
Pinocchio~\cite{carpentier2018analytical} and the optimal-control framework
Crocoddyl~\cite{mastalli2020crocoddyl} built on it describe the state with
differential geometry and compute analytical derivatives without a chart, but
numerically, at a given state.
None of these tools derives symbolic equations on the manifold.
Bittner and Sreenath~\cite{bittner2020symbolic} automate the
coordinate-free derivation of~\cite{lee2018global}, for eight systems
with a fixed number of bodies on products of $\RealR^n$, $\Sph$ and
$\SOthree$ (\secref{sec:comparison}).
However, their tool stops at the symbolic equations, which on $\Sph$ are
written in $\ddot{q}$.
A model that is to be simulated or controlled still has to be linearized,
coded and checked by hand.

In this paper, we present \geomech, a Python library that derives
coordinate-free equations of motion on products of $\RealR$, $\RealR^3$,
the circle $\Sone$, $\Sph$ and $\SOthree$, and carries them through
linearization, code generation, simulation and control design.
The user writes the energies of a robot and the forces on it in terms of
the configuration variables, so that a constraint between bodies, such as a
taut cable from a quadrotor to its load, is already built into the positions
(assumption~A2 of \secref{sec:pipeline}).
The library returns numerically checked equations of motion, simulation code
and a linear-quadratic regulator (LQR), with no variational derivation by
hand.
\figref{fig:gallery} shows eight of the systems it derives, simulated with
the code it generates.
In particular, the contributions of this paper with respect to prior
work~\cite{lee2018global, wu2015variation, bittner2020symbolic} are,
\begin{enumerate}[label=\arabic*),leftmargin=*,itemsep=1pt]
  \item We automate the derivation on $\Sph$ in the angular velocity
    $\omega$ with the full variation of $\omega$ of Lee
    et~al.~\cite[(5.13)]{lee2018global}, including its normal part, so that
    it holds for any Lagrangian written in $\omega$, including one where
    $\partial L / \partial \omega$ has a component along $q$, as for a
    particle on a rotating sphere.
  \item We include the circle $\Sone$ in the automated derivation,
    represented as in~\cite[Ch.~4]{lee2018global} by a unit vector, here in
    $\RealR^3$ with a fixed axis $e$, so that planar joints and wheels need
    no angles.
  \item We derive the equations of systems with a symbolic number of bodies.
    The user writes the Lagrangian with sums over families of variables
    $q_1, \ldots, q_n$, and the library returns the equation of the $i$-th
    body with $i$ and $n$ symbolic.
    The inertia coupling of a chain, $\sum_{k \geq \max(i,j)} m_k\, l_i l_j$,
    then follows without expanding the system for a given $n$.
  \item We compute the variation-based linearization~\cite{wu2015variation},
    which perturbs $q$ and $R$ along their variations $\xi$ and $\eta$
    instead of along coordinates, of the derived equations along a trajectory, in a symbolic state-space
    form, and generate NumPy and CasADi code for the equations and their
    linearization.
  \item We implement the derivation as a sequence of named rewrite rules on
    immutable typed expression trees, each with its stated hypothesis, and
    verify it with a finite-difference Euler--Lagrange check that does not
    use the rewrite rules and with a fuzzer of the rewrite rules.
    We verify the models with an independent model of each system's
    Lagrangian and virtual work and, where they exist, with the closed forms
    of Lee et~al.~\cite{lee2018global}.
  \item Finally, we present a catalog of the 38 library systems, 29 distinct
    models in all, five of which are also derived with a symbolic number of
    bodies, from the planar pendulum to spacecraft with solar arrays, a
    three-link walker, quadrotors with loads on cables and pulleys and
    teams carrying rigid bodies and hoses, a floating humanoid of ten
    bodies, a hand and a six-joint arm.
    We compare each with the closed forms of Lee et~al. or with the
    equations printed in the papers that introduced it, where they exist.
  \item We design an LQR controller from the variation-based linearization
    of each of the 34 library systems other than the three robots and the
    walker in flight, which has no equilibrium (35 examples, with a second
    start of the cart with a spherical pendulum), and two
    time-varying tracking controllers, and simulate them on the manifold
    with a Lie-group integrator, a
    Runge--Kutta method whose steps are rotations, so that $q$ and $R$ stay
    on $\Sph$ and $\SOthree$ (\secref{sec:codegen}).
\end{enumerate}
To the best of our knowledge, no previous symbolic tool computes the
variation-based linearization symbolically on the manifold.

The rest of the paper is structured as follows.
\secref{sec:background} reviews the variational derivation of equations of
motion on $\Sone$, $\Sph$ and $\SOthree$.
\secref{sec:toolbox} describes the library, including the derivation for a
symbolic number of bodies and the linearization.
\secref{sec:applications} presents examples and the catalog, and
\secref{sec:control} the control examples.
\secref{sec:comparison} compares \geomech{} with existing tools, and
\secref{sec:limitations} discusses its limitations.
Finally, \secref{sec:conclusion} provides the concluding remarks.
Appendix~\ref{sec:app_gyro} derives the effect of the normal part of the
variation on $\Sph$.
Appendix~\ref{sec:appendix} gives the Lagrangian, virtual work, equations
of motion and LQR result of each of the 38 systems,
Appendix~\ref{sec:app_indexed} the five models with a symbolic number of
bodies, and Appendix~\ref{sec:app_gallery} the simulations of
\figref{fig:gallery}.

\section{Dynamics on Manifolds}
\label{sec:background}

In this section, we review the variational derivation of equations of motion
on $\Sone$, $\Sph$ and $\SOthree$ following Lee et~al.~\cite{lee2018global}, and we fix
the conventions that \geomech{} implements.

\begin{table}[t]
\centering
\caption{Symbols used in this paper, and the corresponding symbols of
  Lee et~al.~\cite{lee2018global} where they differ.}
\label{tab:notation}
\footnotesize
\setlength{\tabcolsep}{2pt}
\begin{tabular}{@{}lll@{}}
\toprule
Symbol & Meaning & Lee et~al. \\
\midrule
$e_1, e_2, e_3$ & inertial basis; $e_3$ up, gravity $-g e_3$ & \\
$\hatmap{x}$, $\veemap{(\cdot)}$ & hat map, $\hatmap{x}y = x \times y$; vee map & $S(x)$ \\
$q$, $\omega$ & \makecell[l]{point of $\Sone$ with axis $e$; its scalar\\angular velocity, $\dot{q} = \omega\, e \times q$} & \makecell[l]{$q \in \RealR^2$;\\$Sq$ for $e \times q$} \\
$\gamma$ & variation of $q \in \Sone$, $\var q = \gamma\, e \times q$ & \\
$q$, $\omega$ & point of $\Sph$; its angular velocity, $\omega \in \TqSph$ & \\
$\xi$ & variation of $q$, $\var q = \xi \times q$, $\xi \in \TqSph$ & $\gamma$ \\
$\Proj{q}$ & projection $I - qq^T$ onto $\TqSph$ & \\
$R$, $\Omega$ & \makecell[l]{attitude (body to inertial frame);\\body-frame angular velocity} & $R$, $\omega$ (Ch.~6) \\
$\eta$ & variation of $R$, $\var R = R\hatmap{\eta}$ & \\
$J$ & \makecell[l]{body-frame inertia about the center\\of mass (about the pivot for the\\rigid pendulum and the top)} & \\
$f$, $M$ & thrust along $Re_3$ and body-frame moment & \\
$\tau$ & moment on a point of $\Sph$, or a joint torque & \\
$E$ & coefficient of a variation; $E = 0$ is the equation & \\
$\nu$, $n_\nu$ & stacked velocities; their number & \\
$M_a$, $h$, $G$ & standard form $E = M_a \dot{\nu} + h + G u$ & \\
$B_q$ & basis $[b_1\ b_2]$ of $\TqSph$ & \\
$\zeta$; $\mathbb{M}, \mathbb{A}, \mathbb{B}$ & perturbation state; linearization blocks & \\
$z$; $S$; $\varepsilon$ & \makecell[l]{reduced state of an LQR design; Riccati\\solution; normalized error} & \\
$\Delta t$ & integrator step & \\
\bottomrule
\end{tabular}
\end{table}

\textit{Notation:}
Table~\ref{tab:notation} lists the symbols.
The hat map $\hatmap{\cdot}: \RealR^3 \to \sothree$ maps a vector to a
skew-symmetric matrix, $\sothree$ being the space of $3 \times 3$
skew-symmetric matrices, and the vee map $\veemap{(\cdot)}$ is its inverse.
The circle normal to a constant unit axis $e$, the two-sphere and the
rotation group are
$\Sone := \{q \in \RealR^3 \mid q \cdot q = 1,\ q \cdot e = 0\}$,
$\Sph := \{q \in \RealR^3 \mid q \cdot q = 1\}$ and
$\SOthree := \{R \in \RealR^{3\times 3} \mid R^T R = I,\ \det(R) = +1\}$,
and the tangent plane of $\Sph$ at $q$ is
$\TqSph := \{\omega \in \RealR^3 \mid \omega \cdot q = 0\}$.
A dot denotes the time derivative and $\var$ the variation.

\textit{Coordinate-free:}
By coordinate-free we mean that the configuration variables are the points
$q \in \Sone, \Sph \subset \RealR^3$ and $R \in \SOthree \subset \RealR^{3 \times 3}$
themselves, written in the ambient components of these embeddings, so that
the equations hold globally without a local chart.
The constraints $q \cdot q = 1$, $q \cdot \omega = 0$, $q \cdot e = 0$ on
$\Sone$ and $R^TR = I$ enter
the engine as rewrite rules that apply to these symbols
(\secref{sec:baccab}).
The library does not eliminate the constraints with coordinates.
It returns one equation per configuration variable, and on $\Sph$ this equation
is defined up to a component along $q$.

\subsection{Configuration Manifolds}
\label{sec:manifolds}

We consider systems whose configuration space is a product,
\begin{equation}
  Q := \RealR^{n_s} \times (\RealR^3)^{n_x} \times (\Sone)^{n_c}
       \times (\Sph)^{n_q} \times (\SOthree)^{n_R},
  \label{eq:Q}
\end{equation}
with $n_s + 3n_x + n_c + 2n_q + 3n_R$ degrees of freedom.
We treat the configuration manifold $\SEthree$ of a rigid body moving in
space as $\RealR^3 \times \SOthree$, with the position $x$ and the attitude
$R$ as two configuration variables, the inertial velocity $\dot{x}$ and the
body angular velocity $\Omega$, as for the rigid body
of~\cite[(7.39)--(7.40)]{lee2018global} and the quadrotor
of~\cite{lee2010geometric}; the library does not use the group structure of
$\SEthree$ or its body-frame twist (the combined linear and angular body
velocity).

\subsubsection{Euclidean spaces}
A scalar $s \in \RealR$ or a vector $x \in \RealR^3$ has the velocity
$\dot{s}$ or $\dot{x}$ and the variation $\var s$ or $\var x$, with no
constraint.

\subsubsection{Circle}
\label{sec:s1}
A point $q \in \Sone$ is a unit vector in the plane normal to its axis $e$,
so that a planar joint angle is represented without trigonometric functions.
Differentiating $q \cdot q = 1$ and $q \cdot e = 0$ shows that $\dot{q}$ is
parallel to $e \times q$.
Thus, the kinematics and the
variation~\cite[(4.10)]{lee2018global} are,
\begin{equation}
  \dot{q} = \omega\, e \times q, \qquad
  \var q = \gamma\, e \times q, \qquad \omega, \gamma \in \RealR,
  \label{eq:s1_kin}
\end{equation}
with $\ddot{q} = \dot{\omega}\, e \times q - \omega^2 q$.
Since $\omega = e \cdot (q \times \dot{q})$, varying it with
$\var\dot{q} = \dot{\gamma}\, e \times q + \gamma\, e \times \dot{q}$ gives
$\var\omega = \dot{\gamma}$~\cite[(4.11)]{lee2018global}.
Rotations about one fixed axis commute, so no term like the
$-2\,\omega \times \xi$ of~\eqnref{eq:s2_var_omega} appears.
Each $\Sone$ variable has one scalar equation, the coefficient of $\gamma$.

\subsubsection{Two-sphere}
\label{sec:s2}
For $q \in \Sph$, differentiating $q \cdot q = 1$ gives $q \cdot \dot{q} = 0$.
The vector $\omega := q \times \dot{q}$ is orthogonal to $q$, so
$\omega \in \TqSph$, and $\omega \times q = (q \times \dot{q}) \times q
= \dot{q}$, i.e., the kinematics are,
\begin{equation}
  \dot{q} = \omega \times q, \qquad \omega \in \TqSph.
  \label{eq:s2_kin}
\end{equation}
Differentiating $q \cdot \omega = 0$ gives $q \cdot \dot{\omega} = 0$, and
differentiating~\eqnref{eq:s2_kin} gives,
\begin{equation}
  \ddot{q} = \dot{\omega} \times q - \|\omega\|^2 q.
  \label{eq:qddot}
\end{equation}
The variation of $q$ is,
\begin{equation}
  \var q = \xi \times q, \qquad \xi \in \TqSph.
  \label{eq:s2_var_q}
\end{equation}
Varying $\omega = q \times \dot{q}$ with
$\var\dot{q} = \dot{\xi} \times q + \xi \times \dot{q}$ gives
$\var\omega = (\xi \times q) \times \dot{q} + q \times (\dot{\xi} \times q)
+ q \times (\xi \times \dot{q})$.
The middle term is $\Proj{q}\dot{\xi}$, and by the Jacobi identity the
other two add up to $\xi \times (q \times \dot{q}) = -\omega \times \xi$, so
that~\cite[(5.13)]{lee2018global},
\begin{equation}
  \var \omega = -\hatmap{\omega}\xi + \Proj{q}\dot{\xi}
    = \dot{\xi} - 2\,\omega \times \xi.
  \label{eq:s2_var_omega}
\end{equation}
The second form holds on the constraint set, i.e., where
$q \cdot q = 1$ and $\omega, \xi \in \TqSph$.
Differentiating $\xi \cdot q = 0$ gives
$q \cdot \dot{\xi} = -\xi \cdot \dot{q} = q \cdot (\omega \times \xi)$, and
since $\omega$ and $\xi$ both lie in $\TqSph$, $\omega \times \xi$ is
parallel to $q$.
Thus, $qq^T\dot{\xi} = \omega \times \xi$.

Note that $\var\omega$ is not tangent to the sphere: its normal part is
$qq^T\var\omega = -\omega \times \xi$, and
$q \cdot \var\omega = -\var q \cdot \omega$ keeps
$\var(q \cdot \omega) = 0$.
This matters because $L$ is given only for $q \in \Sph$ and
$\omega \in \TqSph$, so it defines
$\partial L / \partial \omega$ only up to a multiple of $q$: adding
$\phi\, (q \cdot \omega)$ to $L$ does not change it on the constraint set,
and its variation $\var\phi\, (q \cdot \omega) + \phi\, \var(q \cdot \omega)$
vanishes there only with the full $\var\omega$.
Replacing $\var\omega$ by its tangential part
$\Proj{q}\var\omega = \dot{\xi} - \omega \times \xi$, i.e., dropping the normal
part $-\omega \times \xi$, makes the equations depend on how $L$ is written
whenever $\partial L / \partial \omega$ has a component along $q$.
\begin{rem}\label{rem:gyro}
The normal part does not matter when $L$ depends on $\omega$ only through
$\dot{q} = \omega \times q$, as for the pendulums of this paper, since
$\partial L / \partial \omega$ is then tangent.
It does matter for a term $c \cdot \omega$ in $L$ with a constant vector
$c$, such as the Coriolis term of a particle on a rotating sphere
(Appendix~\ref{sec:app_rot_sphere}).
On the sphere, $c \cdot \omega = (c \times q) \cdot \dot{q}$, so the two
are the same $L$ written two ways.
Written as $c \cdot \omega$, it has $\partial L / \partial \omega = c$, with a
component along $q$, and dropping the normal part halves the coefficient of
the velocity-product term.
Appendix~\ref{sec:app_gyro} gives the derivation and an independent check
of the factor~2.
\end{rem}
The library uses the second form of~\eqnref{eq:s2_var_omega}.

\subsubsection{Rotation group}
For $R \in \SOthree$ the kinematics are,
\begin{equation}
  \dot{R} = R\hatmap{\Omega},
  \label{eq:so3_kin}
\end{equation}
with $\Omega \in \RealR^3$ the body-frame angular velocity, and a vector
$r$ fixed in the body has,
\begin{equation}
  \textstyle\frac{d^2}{dt^2}(Rr) = R\big(\dot{\Omega} \times r
    + \Omega \times (\Omega \times r)\big).
  \label{eq:body_acc}
\end{equation}
The variations are~\cite[(6.2)--(6.3)]{lee2018global},
\begin{equation}
  \var R = R\hatmap{\eta}, \qquad
  \var \Omega = \dot{\eta} + \Omega \times \eta, \qquad \eta \in \RealR^3,
  \label{eq:so3_var}
\end{equation}
which follow from equating the mixed derivatives
$\frac{d}{dt}(\var R) = \var(\dot{R})$.

\subsection{Lagrange--d'Alembert Principle}
\label{sec:lda}

Given a Lagrangian $L$ and the virtual work $\var W$ of the external
forces, the Lagrange--d'Alembert principle states that,
\begin{equation}
  \var \int_{t_0}^{t_f} L \, dt + \int_{t_0}^{t_f} \var W \, dt = 0
  \label{eq:lda}
\end{equation}
for all variations that vanish at $t_0$ and $t_f$.
Without forces it is Hamilton's principle, whose stationarity conditions in
$\RealR^n$ are the Euler--Lagrange equations.
The forces enter through
$\var W$.
We substitute~\eqnref{eq:s1_kin} and~\eqnref{eq:s2_var_q}--\eqnref{eq:so3_var}, integrate by parts
to remove $\var\dot{s}$, $\var\dot{x}$, $\dot{\gamma}$, $\dot{\xi}$ and
$\dot{\eta}$, and
drop the boundary terms.
The integrand then takes the form,
\begin{equation}
  \begin{aligned}
  &\textstyle\sum_{i=1}^{n_s} \var s_i\, E_{s_i}
  + \sum_{j=1}^{n_x} \var x_j \cdot E_{x_j}
  + \sum_{i=1}^{n_c} \gamma_i\, E_{c_i} \\
  &\quad + \textstyle\sum_{k=1}^{n_q} \xi_k \cdot E_{q_k}
  + \sum_{i=1}^{n_R} \eta_i \cdot E_{R_i},
  \end{aligned}
  \label{eq:integrand}
\end{equation}
with one coefficient per configuration variable.
Since the variations are independent, the equations of motion are
$E_s = 0$, $E_x = 0$, $E_c = 0$, $E_R = 0$ and $\Proj{q} E_q = 0$, where
$E_c$ is the scalar coefficient of the variation $\gamma$ of a point of $\Sone$.
The projection is needed because $\xi$ is restricted to $\TqSph$, so the
coefficient $E_q$ is defined only up to a multiple of $q$.
For a point mass with $L = \half m\, \dot{x} \cdot \dot{x}$ and
$\var W = \var x \cdot F$, for example, $E_x = -m\ddot{x} + F$.
Thus, $E$ is the negative of the usual Euler--Lagrange expression (the
inputs minus the inertial and potential terms).

The library returns the coefficients $E$.
In the rest of the paper we write $E = 0$ in the conventional form, with the
inertial terms on the left and the inputs on the right.
Every equation of an $\Sph$ variable is read after applying $\Proj{q}$ to
both sides, with $q \cdot \dot{\omega} = 0$.
We call a state admissible if $q \in \Sph$, $\omega, \dot{\omega} \in \TqSph$,
$R \in \SOthree$ and, for a point of $\Sone$ with axis $e$, $q \cdot q = 1$
and $q \cdot e = 0$.

\subsection{Identities on the Two-Sphere}
\label{sec:baccab}

For $q \in \Sph$ and $a \in \TqSph$, the rule
$a \times (b \times c) = b(a \cdot c) - c(a \cdot b)$ with
$q \cdot q = 1$ and $a \cdot q = 0$ gives,
\begin{equation}
  q \times (a \times q) = a, \quad
  q \times (q \times a) = -a, \quad
  a \times (a \times q) = -\|a\|^2 q.
  \label{eq:baccab}
\end{equation}
The library applies~\eqnref{eq:baccab}, $q \cdot q = 1$,
$\omega \cdot q = 0$ and $R^TR = RR^T = I$ during simplification.
For a point $q$ of $\Sone$ with axis $e$, it also applies $e \cdot q = 0$,
$e \times (e \times q) = -q$, $q \times (e \times q) = e$ and
$(e \times a) \cdot (e \times b) = a \cdot b$ for points $a$, $b$ of
circles with the same axis.
It also writes the triple product $e \cdot (a \times b)$ of two points of
one circle in one canonical order, so that like terms merge.
It assumes $a \in \TqSph$ only for the tangent and variation vectors of the
same point $q$ and for vectors of the form $b \times q$, i.e., for symbols
that are tangent by construction.
It does not assume it for $\dot{\omega}$, $\dot{\xi}$ or $\var\omega$: the
last two are not tangent, and $q \cdot \dot{\omega} = 0$ holds only along a
motion, as a consequence of the kinematics.
Since every $\Sph$ equation is read after $\Proj{q}$, a term such as
$q \times (\dot{\omega} \times q)$ in the output equals $\dot{\omega}$ there.

\section{The \geomech{} Library}
\label{sec:toolbox}

In this section, we describe how \geomech{} represents expressions, how it
derives the equations of motion, and what it does with them afterwards.
The library and its documentation are available
online.\footnote{\url{https://github.com/vkotaru/geomech} and
\url{https://geomech.readthedocs.io}.
The scripts that compute the numbers of this paper are in the directory
\code{paper/} of the repository; they were run with \geomech{} 1.1.0.}
The library is written in Python ($\geq 3.10$) and released under the BSD
3-Clause license.
Its only required dependency is NumPy~\cite{harris2020numpy}.
SciPy (for LQR and an alternative integrator) and CasADi are optional
extras.

\subsection{Expression Trees}
\label{sec:trees}

Every symbolic quantity is a node of a typed expression tree, whose value is
a scalar, a vector in $\RealR^3$ or a $3 \times 3$ matrix.
For example, the velocity $v = l\,(\omega \times q)$ of the spherical
pendulum is a product node with two operands, the leaf $l$ and a
\code{Cross} node whose operands are the leaves $\omega$ and $q$.
Sums are $n$-ary nodes, products are binary nodes typed by their operands
(scalar--vector, matrix--vector, and so on), and \code{Dot}, \code{Cross},
\code{Hat}, \code{Vee}, \code{Transpose}, \code{TimeDerivative} and
\code{Variation} are unary or binary nodes.
Python operators build the tree and select the node class from the operand
types, and an ill-typed operation raises an error that names both operands.
Nodes are immutable, so every rewrite builds new nodes and subtrees can be
shared.

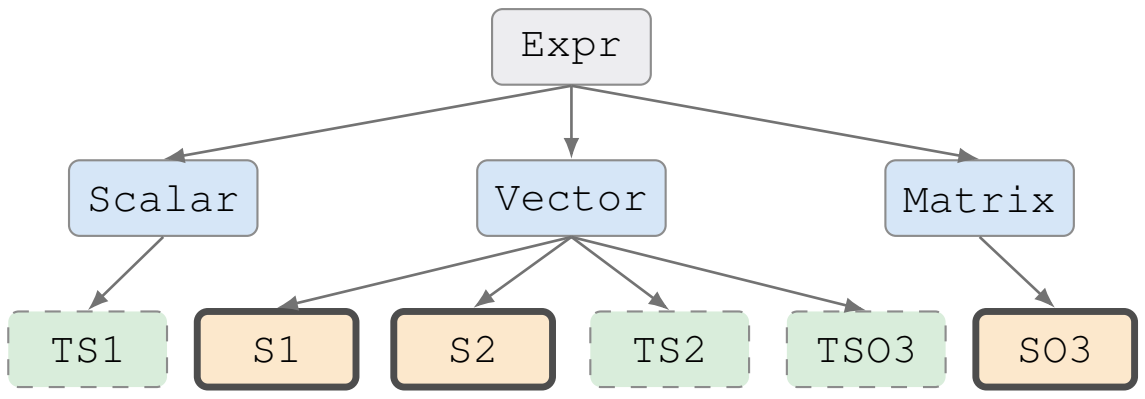
\begin{figure}[t]
\centering
\begin{tikzpicture}[
  box/.style={draw=black!45, fill=kcfillblue, rounded corners=2pt, line width=0.4pt,
    minimum width=1.05cm, minimum height=0.5cm, font=\footnotesize\ttfamily},
  pt/.style={box, fill=kcfillorange, line width=1.3pt, draw=black!70}, tan/.style={box, fill=kcfillgreen, dashed},
  root/.style={box, fill=kcfillgrey},
  arr/.style={-{Latex[length=4pt]}, draw=black!55, line width=0.5pt},
]
\node[root] (E) at (0,0) {Expr};
\node[box] (S) at (-2.7,-1.0) {Scalar};
\node[box] (V) at (0,-1.0) {Vector};
\node[box] (M) at (2.7,-1.0) {Matrix};
\node[tan] (T1) at (-3.2,-2.0) {TS1};
\node[pt] (S1) at (-1.95,-2.0) {S1};
\node[pt] (S2) at (-0.65,-2.0) {S2};
\node[tan] (T2) at (0.65,-2.0) {TS2};
\node[tan] (T3) at (1.95,-2.0) {TSO3};
\node[pt] (R) at (3.2,-2.0) {SO3};
\foreach \a/\b in {E/S, E/V, E/M, S/T1, V/S1, V/S2, V/T2, V/T3, M/R}
  \draw[arr] (\a.south) -- (\b.north);
\end{tikzpicture}
\caption{Class hierarchy of the leaf nodes of the expression tree. An
  arrow points from a class to a subclass.
  \code{S1}, \code{S2} and \code{SO3} (orange, thick border) are manifold points.
  \code{TS1} ($\omega$, $\gamma$, scalars), \code{TS2} ($\omega$, $\xi$) and
  \code{TSO3} ($\Omega$, $\eta$) (green, dashed border) are the tangent and variation vectors of a
  named point, which the simplifier uses to decide tangency.}
\label{fig:type_hierarchy}
\end{figure}

The leaves are named symbols (\code{Scalar}, \code{Vector}, \code{Matrix})
with optional flags such as \code{Constant}, \code{SymmetricMatrix} or
\code{UnitNorm}, and the manifold points \code{S1}, \code{S2} and \code{SO3}
(\figref{fig:type_hierarchy}).
A point of $\Sone$ is declared with its constant unit axis,
\code{S1("q", axis=e)}.
Each manifold point creates its tangent vector (the scalar $\omega$ on
$\Sone$, $\omega$ on $\Sph$, $\Omega$ on $\SOthree$) and its variation
vector ($\gamma$, $\xi$ or $\eta$), which carry the name of the point, so a
rule can check that a vector is tangent to a given $q$.
The kinematics are applied when a node is built: \code{q.t\_diff()} returns
$\omega \times q$ on $\Sph$ and $\omega\, e \times q$ on $\Sone$,
\code{R.t\_diff()} returns $R\hatmap{\Omega}$, and \code{q.delta()} returns
$\xi \times q$ or $\gamma\, e \times q$.
Thus, $\dot{q}$, $\dot{R}$, $\var q$ and $\var R$ never appear in a tree,
and the later stages work only with $q$, $R$, $\omega$, $\Omega$, $\xi$,
$\eta$, $\gamma$ and their derivatives.
The trees of Bittner and Sreenath~\cite{bittner2020symbolic} have scalars,
vectors and matrices with traits as leaves (\secref{sec:comparison}).
Here the manifold points and their tangent and variation vectors are types
of their own, and the circle $\Sone$, which~\cite{bittner2020symbolic} does
not have, is one of them.

\subsection{Derivation Pipeline}
\label{sec:pipeline}

\begin{figure}[t]
\centering
\begin{tikzpicture}[
  box/.style={draw=black!45, fill=kcfillblue, rounded corners=2pt, line width=0.4pt,
    minimum width=2.2cm, minimum height=0.55cm, font=\footnotesize, align=center},
  arr/.style={-{Latex[length=4pt]}, draw=black!55, line width=0.6pt},
  node distance=0.3cm,
]
\node[box] (v) {1. Variation\\$\var L + \var W$};
\node[box, right=of v] (mr) {2. Manifold\\rules};
\node[box, right=of mr] (s) {3. Simplify};
\node[box, below=0.5cm of s] (ibp) {4. Integrate\\by parts};
\node[box, left=of ibp] (ex) {5. Expand};
\node[box, left=of ex] (ext) {6. Extract\\coefficients};
\draw[arr] (v) -- (mr);
\draw[arr] (mr) -- (s);
\draw[arr] (s) -- (ibp);
\draw[arr] (ibp) -- (ex);
\draw[arr] (ex) -- (ext);
\end{tikzpicture}
\caption{Stages of \code{compute\_eom}.
  Each stage is a recursive rewrite of the expression tree, and an optional
  trace object keeps the tree after every stage.}
\label{fig:pipeline}
\end{figure}
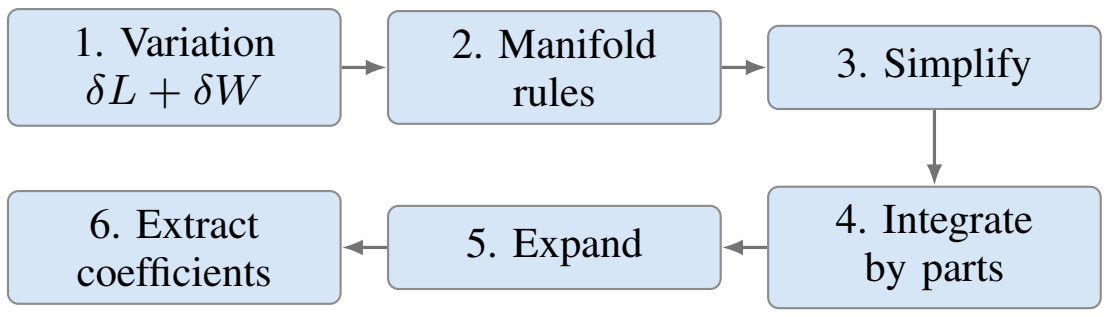

We consider the following assumptions,
\begin{enumerate}[label=A\arabic*),leftmargin=*,itemsep=1pt]
  \item the configuration space is a product of $\RealR$, $\RealR^3$,
    $\Sone$, $\Sph$ and $\SOthree$, as in~\eqref{eq:Q};
  \item every other constraint is eliminated by the user, who writes the
    positions in terms of the configuration, such as $x_Q = x_L - lq$
    for the quadrotor with a suspended load (\secref{sec:quad_load});
  \item the Lagrangian is built from sums, products, dot and cross products,
    the hat and vee maps and transposes, without trigonometric functions or
    division by a configuration variable;
  \item the virtual work is linear in the variations;
  \item every parameter is a constant or a prescribed function of time.
\end{enumerate}
The function \code{compute\_eom(L, dW, variables)} takes the Lagrangian, the
virtual work and the configuration variables, and runs the stages of
\figref{fig:pipeline}.
\begin{enumerate}[leftmargin=*,itemsep=1pt]
  \item \textit{Variation.} The product rule gives the integrand
    $\var L + \var W$ of~\eqnref{eq:lda}, with $\var q$ and $\var R$ already
    in the form~\eqnref{eq:s2_var_q} and~\eqnref{eq:so3_var}, and with
    $\var\omega$ and $\var\Omega$ left as symbols.
    The user writes $\var W$, but the variation of a point expression, such
    as \code{xQ.delta()} for $x_Q = x_L - lq$, is computed by the engine.
  \item \textit{Manifold rules.} $\var\omega$ and $\var\Omega$ are replaced
    by~\eqnref{eq:s2_var_omega} and~\eqnref{eq:so3_var}, and $\var\omega$ of
    a point of $\Sone$ by $\dot{\gamma}$.
  \item \textit{Simplification.} Scalar factors are pulled out of products,
    the identities of \secref{sec:baccab}, $R^TR = I$ and
    $\hatmap{a}b = a \times b$ are applied, and like terms are merged.
    For instance, $q \cdot q$ becomes 1 and $q \times (\omega \times q)$
    becomes $\omega$.
    The passes repeat until the tree no longer changes, with a cap of ten
    passes that issues a warning.
    The cap is never reached on the catalog (Appendix~\ref{sec:appendix}).
  \item \textit{Integration by parts.} For each variation vector, terms are
    collected so that $\dot{\gamma}$, $\dot{\xi}$, $\dot{\eta}$,
    $\var\dot{x}$ or $\var\dot{s}$ is the left operand of a dot product (or
    the left factor of a scalar product).
    Collection rotates cyclic triple products and moves a matrix to the other
    operand, $(X v) \cdot w = v \cdot (X^T w)$.
    Then $\dot{\xi} \cdot v$ is replaced by $-\xi \cdot \dot{v}$.
  \item \textit{Expansion.} Products are distributed over sums, so that every
    term contains exactly one variation vector.
  \item \textit{Extraction.} The coefficient of each variation vector is
    extracted by walking the tree and keeping the factor that multiplies the
    vector, and is simplified.
    This truncation is sound because the vector appears linearly and, after
    collection, as the left operand of its product.
\end{enumerate}
The result is one equation $E = 0$ per configuration variable
(\secref{sec:lda}).
A term that is not linear in its variation vector, a term that collection
cannot bring into this form, or a variation of a symbol that was not declared
as a configuration variable raises a typed error instead of being dropped.
Besides constants, a parameter may change in time in a known way, such
as the length $l(t)$ of a cable reeled in at a prescribed rate.
(The pulley load of the library, whose length is driven by a torque, has
$l$ as a configuration variable instead~\cite{zeng2019pulley}.)
It is declared with \code{compute\_eom(..., params=[l])}: it is not a
configuration variable, so it has no variation, but its rates $\dot{l}$,
$\ddot{l}$ remain in the equations.
A non-constant symbol that is neither a configuration variable nor declared
raises an error.
The linearization does not support such parameters yet.

Each rewrite is a function dispatched on the node class, as in a term
rewriting system~\cite{baader1998term}.
Every simplification, manifold, collection and integration-by-parts rewrite
that applies is logged under a name, such as
\code{manifold.s2\_variation\_omega} or \code{vector.s2\_tangent\_recovery}.
The hypothesis of each rule (for instance, that $a$ is a tangent vector of
$q$) is stated in the documentation of its module.
A test runs the simplification and collection passes on random trees and
checks that every call that changes a tree logs at least one named rule.
Coefficient extraction is a truncation and logs no rule.
When a derived equation looks wrong, the trace of the stages and the log of
the rules show where each term was produced.

\subsection{Systems with a Symbolic Number of Bodies}
\label{sec:indexed}

A chain of $n$ links, a cable of $n$ lumped masses or a team of $n$
quadrotors has one equation per body, and the equations of the bodies share
one form.
Deriving the system for $n = 2, 3, \ldots$ in turn gives longer and longer
equations (Table~\ref{tab:scaling}) without showing that form.
The module \code{geomech.indexed} derives it once.
A \code{Family} is a set of symbols $q_1, \ldots, q_n$ of one kind (scalars,
vectors, matrices, or points of $\Sone$, $\Sph$, $\SOthree$), and
\code{Sum(j, lower, upper, body)} is $\sum_{j=\mathrm{lower}}^{\mathrm{upper}}$
body, where a bound is an integer, the size $n$, an index, or an index
$\pm 1$ (a bound may be $i \pm 1$, but a family member cannot be
$q_{i-1}$).
For the $n$-link spherical chain, with the position
$x_i = \sum_{j=1}^{i} l_j q_j$ of mass $i$ and a moment $\tau_i$ on link $i$,
the input is
\begin{lstlisting}[style=python]
from geomech import *
from geomech.indexed import (Family, Sum, n,
  IndexedVariables, compute_indexed_eom, indices)
i, j = indices("i j")
g = Scalar("g", attr=["Constant"])
e3 = Vector("e3", attr=["Constant"])
q = Family(S2, "q")      # q_1, ..., q_n on S^2
m = Family(Scalar, "m", attr=["Constant"])
l = Family(Scalar, "l", attr=["Constant"])
tau = Family(Vector, "tau")
x = lambda k: Sum(j, 1, k, q[j] * l[j])
v = x(i).t_diff()
L = Sum(i, 1, n, 0.5 * m[i] * v.dot(v)) \
  - Sum(i, 1, n, m[i] * g * x(i).dot(e3))
dW = Sum(i, 1, n, Dot(q[i].get_variation_vector(),
                      tau[i]))
eom = compute_indexed_eom(L, dW,
        IndexedVariables(families=[q]))
\end{lstlisting}
A sum is not a node of the expression tree.
It is kept as a list of terms, each an ordinary summand whose leaves carry
the index in their names ($q_j$), together with its bound indices and the
order constraints between them, such as $1 \leq j \leq i \leq n$.
The product of two sums is a double sum over two indices.
Since the variation and the time derivative commute with a sum of fixed
length, \code{compute\_indexed\_eom} takes each summand through the stages
of \figref{fig:pipeline} on its own.
The coefficient of $\xi_j$ under a bound index $j$ then contributes to the
equation of body $i$ by the substitution $j := i$, and the constraints on
$j$ become constraints on the remaining indices.
Such a constraint appears as an indicator factor $[P]$, which is 1 when the
condition $P$ holds and 0 otherwise, and is turned into a bound of the sum.
For a chain, the mass $m_k$ enters the equation of link $i$ only if it hangs
below that link, which gives
\begin{equation}
  \textstyle\sum_{k} [\, i \leq k \,]\, f_k = \sum_{k=i}^{n} f_k.
  \label{eq:kronecker}
\end{equation}
For example, with $x_k = \sum_{j \leq k} l_j q_j$, the potential
$\sum_k m_k g\, e_3 \cdot x_k$ is the double sum
$\sum_k \sum_j [\, j \leq k \,]\, m_k g l_j\, e_3 \cdot q_j$.
With $j := i$, it gives the term
$-\sum_k [\, i \leq k \,]\, m_k g l_i\, q_i \times e_3$ of the equation of
link $i$, which~\eqnref{eq:kronecker} turns into a sum from $k = i$ to $n$.
Terms that differ only in the names of their bound indices are merged, and
each summand is simplified.
The rule~\eqnref{eq:kronecker} and the renaming of bound indices are exact
identities of finite sums for every $n$, and the tests check the output by
instantiation for $n = 1, \ldots, 6$.
The result is the equation of the $i$-th member of each family, with $i$ and
$n$ symbolic and with sums whose bounds depend on $i$, and, for an ordinary
configuration variable such as the position of a quadrotor, its equation
with the sums over the bodies kept.
The equation for the chain is given in \secref{sec:indexed_example}.
An equation is expanded for a given $n$ by \code{instantiate}, which returns
what \code{compute\_eom} returns for the unrolled system, so the numerical
check, the standard form, the linearization and the code generator apply to
it unchanged.
The library has five such models, the spherical and rigid chains, the
quadrotor with a flexible cable, and $n$ quadrotors carrying a point mass or
a rigid body.
Each indexed derivation, done once for all $n$, takes less than $0.05$\,s
(Table~\ref{tab:verification}).
All families of a model share one size $n$, and a member is indexed by an
index or an integer.
Thus, joint torques shared by two neighboring links are written as moments
on each link.
The indexed rigid chain uses link moments, while the library
entry in Appendix~\ref{sec:appendix} uses the joint torques
$\tau_k - \tau_{k+1}$.

\subsection{Standard Form and Linearization}
\label{sec:vbl}

\code{to\_standard\_form} splits each equation into,
\begin{equation}
  E = M_a\, \dot{\nu} + h + G\, u,
  \label{eq:standard_form}
\end{equation}
where $\nu$ stacks the velocities ($\dot{s}$, $\dot{x}$, the scalar $\omega$
of each point of $\Sone$, and $\omega$, $\Omega$), so that $\dot{\nu}$
stacks the accelerations, and $u$ stacks the inputs.
For $n_s$ scalars, $n_c$ points of $\Sone$ and $n_x$, $n_q$, $n_R$ vectors,
points of $\Sph$ and rotations, $n_\nu = n_s + n_c + 3(n_x + n_q + n_R)$ and
$M_a$ is $n_\nu \times n_\nu$.
Since $E$ is the negative of the Euler--Lagrange expression
(\secref{sec:lda}), $-M_a$ is the usual inertia matrix.
An inertia matrix is symmetric, and the extracted $M_a$ is, to
$2 \times 10^{-16}$ relative to $\max(1, \max|M_a|)$, at evenly spaced
states of a one-second unforced simulation of each library system, which
checks the extraction of the coefficients.
It can be singular, because the equation of a point $q$ of $\Sph$ fixes only
the two components of $\dot{\omega}$ tangent to the sphere.
For the quadrotor with a suspended load, the block of $\dot{\omega}$ is
$m_Q l^2 \hatmap{q}\hatmap{q} = -m_Q l^2 \Proj{q}$, and $M_a$ has rank 8 of 9.
To solve for the accelerations, the simulator (\code{geomech.simulation})
projects each $\Sph$ row block with $\Proj{q}$ and supplies the missing
equation $q \cdot \dot{\omega} = 0$ by adding $\sigma qq^T$ to the block of
$\dot{\omega}$, with $D$ the $3 \times 3$ block of $\dot{\omega}$ in that row
block and $\sigma = \|\Proj{q} D\|_F / \sqrt{2}$ its root-mean-square
singular value on the two tangent directions.
It then divides each row by its largest entry and reports a condition
number above $10^{12}$ at the initial state as an error.
During the integration, a failed or non-finite solve is an error.

\code{linearize} computes the variation-based linearization of the equations
along an arbitrary trajectory~\cite{wu2015variation},
\begin{equation}
  \mathbb{M}\, \dot{\zeta} = \mathbb{A}\, \zeta + \mathbb{B}\, \var u,
  \label{eq:vbl}
\end{equation}
where the perturbation state $\zeta$ stacks the configuration
perturbations $\var s$, $\gamma$, $\var x$, $\xi$, $\eta$ and the velocity
perturbations $\var\dot{s}$, $\var\omega$ ($\Sone$), $\var\dot{x}$,
$\var\omega$ ($\Sph$), $\var\Omega$, so
that $\zeta$ has $2 n_\nu$ components, and $\var u$ stacks the input
variations.
$\mathbb{M}$ and $\mathbb{A}$ are $2n_\nu \times 2n_\nu$ and $\mathbb{B}$ is
$2n_\nu \times n_u$, with $n_u$ the number of inputs.
Their entries are symbolic functions of the configuration, $\nu$,
$\dot{\nu}$ and $u$ along the trajectory.
The first $n_\nu$ rows are kinematic, obtained by commuting $\var$ and
$d/dt$ in the kinematics.
They are $\dot{\gamma} = \var\omega$ on $\Sone$ (\secref{sec:s1}),
$\dot{\xi} = qq^T\hatmap{\omega}\xi + \Proj{q}\var\omega$ on $\Sph$ and
$\dot{\eta} = -\hatmap{\Omega}\eta + \var\Omega$ on $\SOthree$.
On the constraint set, $qq^T\hatmap{\omega}\xi = \omega \times \xi$, the
normal part of $\dot{\xi}$ (\secref{sec:s2}), and
$\Proj{q}\dot{\xi} = \Proj{q}\var\omega$ by~\eqnref{eq:s2_var_omega}, since
$\omega \times \xi$ is along $q$.
The kinematic rows have identity blocks in $\mathbb{M}$.
The other rows are the variations
$\var E$, and their block of $\mathbb{M}$ is the inertia matrix $-M_a$.
On $\Sph$ the perturbations are constrained by $q \cdot \xi = 0$ and
$q \cdot \var\omega = -\var q \cdot \omega$, so they span a four-dimensional
subspace per $\Sph$ factor, and the blocks are unique as linear maps on that
subspace.
Along a trajectory, \eqnref{eq:vbl} is a time-varying linear system in the
sense of~\cite{wu2015variation}.
$\mathbb{M}$ is singular along $q$ for each $\Sph$ factor, as $M_a$ is.
In the two tangent coordinates per $\Sph$ factor of
\secref{sec:control_design}, the reduced inertia is invertible, so the
reduced system is an ordinary differential equation.
At an equilibrium, \code{geomech.simulation.lqr} (\secref{sec:control_design}) reduces each $\Sph$
perturbation to two coordinates in an orthonormal basis $\{b_1, b_2\}$ of
$\TqSph$, as in the linearization about an equilibrium
of~\cite[App.~B]{lee2018global}, and designs an LQR gain.
The basis vector $b_1$ is the coordinate axis least aligned with $q$ (the
first such axis on a tie), projected onto $\TqSph$ and normalized, and
$b_2 = q \times b_1$.
With $B_q = [b_1\ b_2]$, the controller measures the error of a point of
$\Sph$ as $B_q^T(q_\mathrm{eq} \times q)$, which is $B_q^T\xi$ to first
order for $q = \exp(\hatmap{\xi})\, q_\mathrm{eq}$, and
$B_q^T(\omega - \omega_\mathrm{eq})$.
The error of a point of $\Sone$ is the angle
$\operatorname{atan2}(e \cdot (q_\mathrm{eq} \times q),\, q_\mathrm{eq} \cdot q)$,
and the error of a rotation is $\veemap{\log(R_\mathrm{eq}^T R)}$.
Before designing the gain, it checks with the generated model that the
chosen point is an equilibrium: the velocities are zero, and the residual
$h + G u$, with the $\Sph$ rows projected onto $\TqSph$, is below $10^{-8}$
relative to the size of the terms that cancel in it.
That size is the largest of $\|h\|_\infty$, $\|G u\|_\infty$ and the
largest force per unit perturbation, which is the relevant scale when both
$h$ and $u$ vanish, as at the bottom of a pendulum.
The perturbations are taken on the manifold, so the linearization needs no
local chart.

For a model with a symbolic number of bodies, the linearization is computed
from its equations instantiated for the chosen $n$.

\subsection{Code Generation and Simulation}
\label{sec:codegen}

\code{geomech.codegen} translates the blocks of~\eqnref{eq:standard_form}
and~\eqnref{eq:vbl}, the equations and the total energy into a Python module
that depends only on NumPy, or on CasADi~\cite{andersson2019casadi} for
optimal control.
Evaluating the accelerations takes \cgTSphPendNumpy{} with NumPy and
\cgTSphPendCasadiMX{} with a compiled CasADi function for the spherical
pendulum, and \cgTHumanoidNumpy{} and \cgTHumanoidCasadiMX{} for the
humanoid.
For all \cgNSystems{} library systems, the two targets agree at
\cgNSamples{} random states on the manifold to \cgMaxBlocks{} in the blocks
of~\eqnref{eq:standard_form}, \cgMaxLin{} in those of~\eqnref{eq:vbl} and
\cgMaxAcc{} in the accelerations, relative.
The state of a generated module stacks the configurations, scalars first,
then vectors ($x$ and the points of $\Sone$ and $\Sph$, three numbers each),
then rotations ($R$ as nine numbers, row-major), in the order of the
declared variables.
The velocities follow in the same order.
The $\omega$ of a point of $\Sone$ is one number, and its axis $e$ is a
parameter.
\code{geomech.simulation} integrates a generated model with the
Runge--Kutta--Munthe-Kaas method of order four
(RKMK4)~\cite{munthekaas1998runge, munthekaas1999high},
\cite[Sec.~IV.8]{hairer2006geometric}, which keeps $q$ and $R$ on their
manifolds by moving them only by rotations.
A step does not add an increment to $q$ or $R$.
It computes a rotation vector $\vartheta$, with $\exp(\hatmap{\vartheta})$
the rotation by the angle $\|\vartheta\|$ about $\vartheta$, and sets
$q \leftarrow \exp(\hatmap{\vartheta})\, q$ and
$R \leftarrow R \exp(\hatmap{\vartheta})$.
The vector $\vartheta$ comes from the classical Runge--Kutta method of order
four applied to $\vartheta$ instead of to the state.
For a point $q$ with angular velocity $w$, evaluated at the stage state,
and a step $\Delta t$,
\begin{equation}
\begin{aligned}
  \kappa_i &= \Delta t\, w\big(\exp(\hatmap{\vartheta}_i)\, q_0\big), \quad
  \tilde{\kappa}_i = \mathrm{dexp}^{-1}_{\vartheta_i}(\kappa_i), \\
  \vartheta_1 &= 0, \ \
  \vartheta_2 = \tfrac{1}{2}\tilde{\kappa}_1, \ \
  \vartheta_3 = \tfrac{1}{2}\tilde{\kappa}_2, \ \
  \vartheta_4 = \tilde{\kappa}_3, \\
  \vartheta &= \tfrac{1}{6}(\tilde{\kappa}_1 + 2\tilde{\kappa}_2
    + 2\tilde{\kappa}_3 + \tilde{\kappa}_4), \quad
  q_1 = \exp(\hatmap{\vartheta})\, q_0.
\end{aligned}
\label{eq:rkmk4}
\end{equation}
The map $\mathrm{dexp}^{-1}_\vartheta$ converts an angular velocity into the
rate of change of the rotation vector, which differ when $\vartheta \neq 0$.
Order four needs it up to the double cross product,
$\mathrm{dexp}^{-1}_\vartheta(\kappa) \approx \kappa - \frac{1}{2}\,\vartheta
\times \kappa + \frac{1}{12}\,\vartheta \times (\vartheta \times \kappa)$,
and for $R$, on which the rotation acts from the right, the sign of the
$\frac{1}{2}$ term is reversed.
A point of $\Sone$ rotates about its fixed axis $e$; these rotations commute
and need no $\mathrm{dexp}^{-1}$, but each step re-projects $q$ onto its
circle, $q \leftarrow (q - (q \cdot e)e)/\|q - (q \cdot e)e\|$.
The other slots, including the velocities, are updated by ordinary
Runge--Kutta sums.
The angular velocity $\omega$ of a point of $\Sph$ can then gain a small
component along $q$, so each step ends with
$\omega \leftarrow \omega - (q \cdot \omega)\, q$, a projection that keeps
the order of the integrator~\cite[Sec.~IV.4]{hairer2006geometric}.
Thus, $q$ and $R$ stay on their manifolds and $\omega$ stays tangent to
rounding error.
As an alternative, \code{method="solve\_ivp"} integrates the state as a
plain vector with SciPy's DOP853, an explicit Runge--Kutta method of order
eight, and projects the output onto the manifold.

\subsection{Verification}
\label{sec:verification}

A symbolic engine that rewrites thousands of terms needs evidence that it does
not change their value, and a model needs evidence that its Lagrangian
describes the intended bodies.
We rely on checks that are independent of the code they test rather than
on review alone.
Two checks test the engine: one tests whole equations, the other each
rewrite rule on its own.
\begin{itemize}[leftmargin=*,itemsep=1pt]
  \item \textit{Equations.} The numerical check (\code{check\_eom}) recomputes each equation
    numerically from the Lagrangian, without any rewrite rule, and compares
    it with the derived one.
    It forms the Euler--Lagrange residual $E_\mathrm{true}$ by central
    differences, approximating each derivative of $L$ by
    $(L(y + h) - L(y - h))/2h$ with $h = 10^{-4}$.
    On $\RealR^n$ it differentiates $L$ directly.
    On $\Sph$ it treats $q$ as a vector of $\RealR^3$, with
    $\tilde{L}(q, \dot{q}) = L(q, q \times \dot{q})$.
    The constraint $|q| = 1$ then contributes a force $F$ along $q$, which
    drops out of the coefficient of $\xi$, since
    $\var q \cdot F = \xi \cdot (q \times F)$ and $q \times F = 0$, so the
    result does not depend on how $L$ is extended off the sphere.
    On $\SOthree$ it uses the Euler--Lagrange equations in the body frame,
    $\frac{d}{dt}\frac{\partial L}{\partial\Omega} - \frac{\partial L}{\partial\Omega}
    \times \Omega - \veemap{(\Gamma - \Gamma^T)}$ with
    $\Gamma = R^T \partial L / \partial R$, where $\partial L / \partial R$ is
    differenced in the nine entries of $R$ and only the skew part of
    $\Gamma$, which involves directions tangent to $\SOthree$,
    enters~\cite[Ch.~6]{lee2018global}.
    On $\Sone$ it uses $\omega = (e \times q) \cdot \dot{q}$ and the
    coefficient of $\gamma$, with $\frac{d}{dt}\gamma = \var\omega$.
    The forcing is $\var W$ evaluated on unit variations.
    At five random admissible states with random accelerations, it reports
    the largest difference between the two equations relative to their size,
    $\max |\Pi(E - E_\mathrm{true})| / \max(1, |\Pi E_\mathrm{true}|)$, with
    $\Pi = \Proj{q}$ for an equation on $\Sph$ and $\Pi = I$ otherwise.
    This tests the inertia, the velocity terms and the forces at once, and,
    like a metamorphic test~\cite{chen2018metamorphic}, it needs no expected
    output: the Lagrangian itself is the reference.
    For parameters of order one, a correct equation scores about $10^{-7}$,
    while in the mutation tests of the library entries a dropped term or a
    wrong sign scored $0.02$ or more.
  \item \textit{Rewrite rules.} A fuzzer builds random expressions, applies
    a rule, and evaluates the expression before and after at random numbers;
    a correct rule never changes the value.
    This is property-based testing~\cite{claessen2000quickcheck,
    maciver2019hypothesis}, as in the random differential testing of
    compilers~\cite{yang2011finding}.
    So that $d/dt$ and $\var$ can be evaluated exactly, each leaf is a
    polynomial in time and in the variation parameter, and $q$ and $R$ are
    curves that stay on $\Sph$ and $\SOthree$.
    The rules are tested in eight families,
    among them simplification, the manifold rules, the product rules of
    $\var$ and $d/dt$ and coefficient extraction, with 200 expressions per
    family in a quick run and 3000 by default.
    One family deliberately sets flags that contradict the leaves, such as a
    unit-norm flag on a vector that is not unit, so that rules fire outside
    their hypotheses and a change of value is expected.
    In a default run on release 1.1.0, no rule changes a value when its
    hypotheses hold.
    The run flags only the expected cases: the deliberate violations, and
    linear terms that collection or extraction does not support, such as a
    variation inside a matrix factor, which it rejects with a typed error.
\end{itemize}
The model checks are the following.
\begin{itemize}[leftmargin=*,itemsep=1pt]
  \item The Lagrangian and the virtual work of every system in the library
    are compared, to $10^{-8}$, with an independent NumPy model written from
    the physical description of the system (positions of the masses,
    inertias, heights, springs and points of application of the forces),
    separately from the library entries, which uses no expression of the
    library.
    Mutated models (a missing term, a dropped hip mass, a flipped wheel
    torque, a missing joint reaction) are detected by the tests.
    The numerical check cannot do this, since it only shows that the equations follow
    from the stated Lagrangian.
  \item The equations of the systems that Lee et~al. give in closed form,
    \cite[(4.33), (4.62), (5.17), (5.38), (5.43), (5.71), (6.16), (6.20),
    (7.39)--(7.40), (9.61)--(9.62)]{lee2018global},
    are pinned as strings and compared numerically with the textbook
    equations at random admissible states.
  \item Stored reference outputs keep the equations and standard-form blocks
    of every library system, as strings and as values at fixed states, so any
    change of value fails a test.
\end{itemize}
The generated code is checked against the evaluation of the expression
trees, and the linearization against central differences.
For the linearization, we compare the reduced $A$ and $B$ of
\secref{sec:control_design} ($\dot{z} = Az + B\,\var u$ in tangent
coordinates) of the \vfdNSystems{} systems with an LQR example in
\secref{sec:control} with central differences of the generated nonlinear
dynamics in the same coordinates, with the steps $10^{-4}$, $10^{-5}$ and
\vfdStep{}.
Over these steps, for most systems the difference falls a hundredfold for
each tenfold smaller step, the truncation error of central differences.
The largest, \vfdMaxA{} for $A$ and \vfdMaxB{} for $B$ at the step \vfdStep{},
no longer fall with the step and are set by rounding.
Thus, at an equilibrium the linearization agrees with a numerical Jacobian
to rounding.
Along moving references of the heavy top, the free rigid body, the double
rigid pendulum and the quadrotor, the difference is at most
\vfdOffMaxReduced{}, and along swinging motions of the spherical pendulum, the double
spherical pendulum and the quadrotor with a suspended load the blocks agree with the first variation of the equations to
\vfdOffMaxResidual{}.
The symbolic blocks also cost less to use than a numerical Jacobian once
they are needed at more than a few points.
Once generated, they evaluate in \vfdMedianSymEval{} against
\vfdMedianFdEval{} for a finite-difference Jacobian, and linearizing and
generating the code takes \vfdMedianOnce{} (medians over the systems).
At these medians, the symbolic blocks are cheaper from four evaluation
points on, as along a trajectory.
The test suite runs on Python 3.10--3.12.

\subsection{Systems Library and Reports}
\label{sec:systems}

The module \code{geomech.systems} holds the 38 entries of
Table~\ref{tab:systems}.
Each entry provides its Lagrangian, virtual work, configuration variables,
inputs, default parameters, an initial state on the manifold and the source of
the model.
Every entry passes the numerical check to $10^{-5}$
(Table~\ref{tab:verification} gives the error of each), the comparison with
its independent model, its stored reference outputs and, where one exists,
the comparison with the closed form.
Its generated model also passes a consistency test of the generated energy.
Over a one-second unforced simulation from its stored initial state, the
energy changes by less than
$10^{-8}$ relative to $\max(1, |\mathcal{E}_0|)$, with $\mathcal{E}_0$
its initial value.
\code{geomech.viz} writes a single HTML file that reports a system with a 3-D
animation of a simulated trajectory, the equations of motion, the standard
form and the verification numbers.

\section{Examples}
\label{sec:applications}

Having described the library, we now present four systems in detail, the
last with a symbolic number of bodies, and the catalog of the library.
For each system we state the equations returned by \geomech{}.
Where we rearranged them for readability, we state the equivalent form and
check numerically that it agrees with the derived equations
at random admissible states (\secref{sec:lda}), after $\Proj{q}$ for $\Sph$
equations, to $9.5 \times 10^{-15}$ relative error at worst
(Appendix~\ref{sec:appendix}, which lists the Lagrangian, the virtual
work and the equations of every library system).
This compares two exact expressions, so it reaches rounding, unlike the
finite-difference check of \secref{sec:verification}, which scores about
$10^{-7}$.

\subsection{Spherical Pendulum}
\label{sec:spherical_pendulum}

A point mass $m$ on a massless rod of length $l$ hinged at the origin has the
configuration space $\Sph$, with 2 degrees of freedom.
In spherical angles $(\theta, \phi)$ its kinetic energy is
$\half m l^2(\dot{\theta}^2 + \sin^2\theta\, \dot{\phi}^2)$, and the equations
are singular at the poles $\sin\theta = 0$.
Written with $q \in \Sph$, they are not.
With the position $x = lq$ of the mass and a moment $\tau$ about the pivot,
the input to \geomech{} is
\begin{lstlisting}[style=python]
from geomech import *
m, g, l = getScalars('m g l', attr=['Constant'])
e3 = Vector('e3', attr=['Constant'])
q, tau = S2('q'), Vector('tau')  # q on S^2
w = q.get_tangent_vector()       # omega
xi = q.get_variation_vector()    # dq = xi x q

x = l * q
v = x.t_diff()                   # l (omega x q)
L = 0.5 * m * Dot(v, v) - m * g * Dot(x, e3)
dW = Dot(xi, tau)
X = SystemVariables(vectors=[q])  # an S2 point
eom = compute_eom(L, dW, X)
print(eom["\\xi_{q}"][1])
\end{lstlisting}
\code{compute\_eom} returns a dictionary
\code{\{name: (variation vector, $E$)\}}, keyed by the \LaTeX{} name of the
variation vector, here \code{\textbackslash xi\_\{q\}}, and the last line prints
\begin{lstlisting}[style=python]
(Cross(q,Cross(\frac{d}{dt}(\omega_{q}),q))*m*l*l*(-1)
 +Cross(q,e3)*l*m*g*(-1)+tau)
\end{lstlisting}
i.e., $E = -ml^2\, q \times (\dot{\omega} \times q) - mgl\, q \times e_3
+ \tau$, and the equation of motion is $\Proj{q} E = 0$.
Since $q \cdot \dot{\omega} = 0$, $q \times (\dot{\omega} \times q) = \dot{\omega}$,
and the equation reads,
\begin{equation}
  ml^2 \dot{\omega} + mgl\, q \times e_3 = \Proj{q}\tau.
  \label{eq:sp_result}
\end{equation}
The simplifier keeps $q \times (\dot{\omega} \times q)$ because it does not
assume that $\dot{\omega}$ is tangent (\secref{sec:baccab}).

\begin{rem}
For $\tau = 0$, \eqnref{eq:sp_result} is the equation of the spherical
pendulum of Lee et~al.~\cite[(5.38)]{lee2018global}.
\end{rem}

\subsection{Rigid Pendulum}
\label{sec:rigid_pendulum}

\begin{figure}[!htb]\centering\scalebox{0.75}{\input{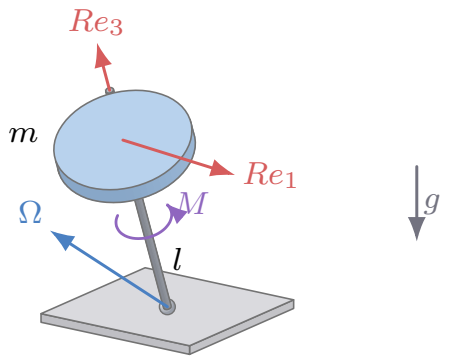}}
\caption{Heavy top with its center of mass at $\rho = l e_3$ in the body
  frame. The configuration space is $\SOthree$, with 3
  degrees of freedom.}\label{fig:app_heavy_top}\end{figure}

A rigid body hinged at a fixed pivot, with inertia $J$ about the pivot, mass
$m$ and center of mass at $R\rho$ from the pivot, has the configuration space
$\SOthree$, with 3 degrees of freedom (its special case, the heavy top, is
sketched in \figref{fig:app_heavy_top}).
With $L = \half \Omega \cdot J\Omega - mg\, e_3 \cdot R\rho$ and a body-frame
moment $M$, $\var W = \eta \cdot M$, \geomech{} derives,
\begin{equation}
  J\dot{\Omega} + \Omega \times J\Omega + mg\, \rho \times R^T e_3 = M.
  \label{eq:rp_result}
\end{equation}

\begin{rem}
When $\rho = l e_3$, \eqnref{eq:rp_result} is the equation of the heavy top.
Lee et~al.~\cite{lee2018global} write the three-dimensional pendulum with $\rho_0$, the vector from
the center of mass to the pivot, so $\rho_0 = -\rho$, and with this
substitution \eqnref{eq:rp_result} agrees
with~\cite[(6.20)]{lee2018global}.
When $\rho = 0$, \eqnref{eq:rp_result} reduces to Euler's equation of the
free rigid body~\cite[(6.16)]{lee2018global}.
\end{rem}

\subsection{Quadrotor with a Suspended Load}
\label{sec:quad_load}

\begin{figure}[t]
  \centering
  \input{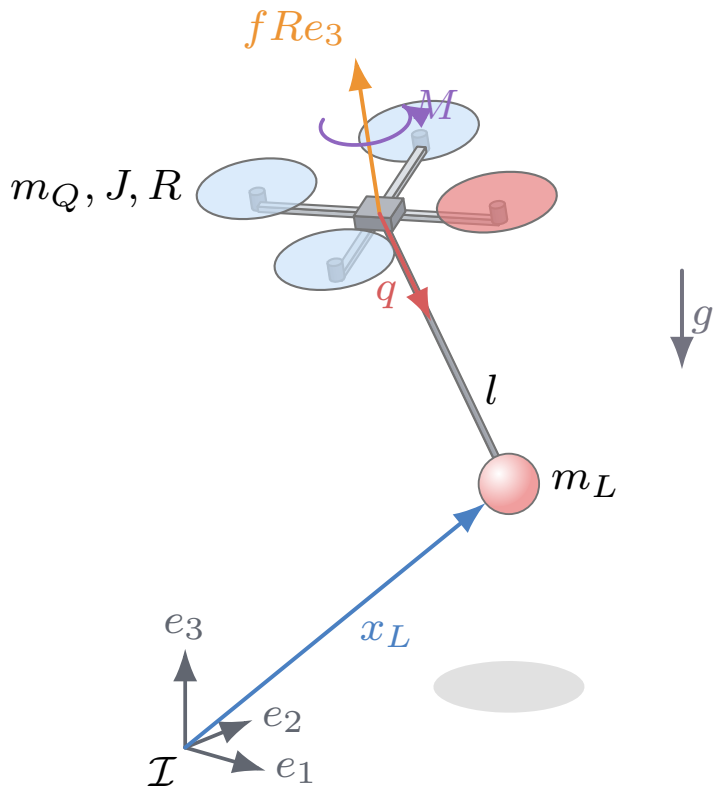}
  \caption{Quadrotor with a point-mass load suspended through a massless
    cable of length $l$.
    The configuration space of the system is
    $\RealR^3 \times \SOthree \times \Sph$, with 8 degrees of freedom and
    4 inputs (thrust $f$ along $Re_3$ and body moment $M$), resulting in
    $8 - 4 = 4$ degrees of underactuation.
    $\mathcal{I}$ is the inertial frame.
    \geomech{} derives the equations of motion \eqnref{eq:ql_xL}--\eqnref{eq:ql_R}
    of this system from its Lagrangian without local coordinates.}
  \label{fig:quad_load}
\end{figure}

We now consider the quadrotor of \figref{fig:quad_load}, with mass $m_Q$ and
inertia $J$, carrying a point mass $m_L$ through a massless cable of length
$l$~\cite{sreenath2013geometric}.
The configuration is $(x_L, R, q)$, with $x_L$ the position of the load and
$q \in \Sph$ the direction of the cable from the quadrotor to the load, so that
the quadrotor is at $x_Q = x_L - lq$.
The Lagrangian and the virtual work are,
\begin{align}
  L &= \half m_Q \|\dot{x}_Q\|^2 + \half m_L \|\dot{x}_L\|^2
       + \half \Omega \cdot J\Omega \nonumber \\
    &\quad - m_Q g\, e_3 \cdot x_Q - m_L g\, e_3 \cdot x_L, \nonumber \\
  \var W &= f Re_3 \cdot \var x_Q + \eta \cdot M,
  \label{eq:ql_L}
\end{align}
with $\var x_Q = \var x_L - l\, \xi \times q$.
The model is in the systems library, and the following listing derives,
checks, splits, linearizes and generates code for it.
\begin{lstlisting}[style=python]
from geomech import *
from geomech.codegen import (load_module,
                             module_source)
from geomech.systems import get

s = get("quadrotor_suspended_load")
X, U = s.variables, s.inputs
eom = s.derive()        # compute_eom(s.L, s.dW, X)
err = check_eom(s.L, s.dW, X, eom, inputs=U)
sf  = to_standard_form(eom, X, U)
lin = linearize(eom, X, U)
src = module_source(sf, s.layout(), lagrangian=s.L)
plant = load_module(src, "plant")
src_lin = module_source(lin, s.layout())
plant_lin = load_module(src_lin, "plant_lin")
\end{lstlisting}
The derived equations are equivalent to,
\begin{align}
  (m_Q + m_L)(\ddot{x}_L + g e_3)
    - m_Q l\, (\dot{\omega} \times q - \|\omega\|^2 q) &= f Re_3,
    \label{eq:ql_xL} \\
  m_Q l\, \dot{\omega} - q \times \big(m_Q(\ddot{x}_L + g e_3) - f Re_3\big)
    &= 0, \label{eq:ql_q} \\
  J\dot{\Omega} + \Omega \times J\Omega &= M.
    \label{eq:ql_R}
\end{align}
The equations~\eqnref{eq:ql_xL} and~\eqnref{eq:ql_R} are the output of
the library with like terms grouped and the sign convention of
\secref{sec:lda}.
The coefficient of $\xi$ returned by \geomech{} also contains three velocity
terms, $m_Q l \big((\omega \times q) \times \dot{x}_L
- 2\,\omega \times (q \times \dot{x}_L) + q \times (\omega \times \dot{x}_L)\big)$.
By the BAC--CAB rule $a \times (b \times c) = b(a \cdot c) - c(a \cdot b)$
and $q \cdot \omega = 0$ their sum is
$-m_Q l\, q\, (\omega \cdot \dot{x}_L)$, which is parallel to $q$ and has no
effect after $\Proj{q}$.
The remaining terms, divided by $-l$, give~\eqnref{eq:ql_q}.
With the net force on the quadrotor $F_Q := m_Q(\ddot{x}_Q + g e_3) - fRe_3$,
\eqnref{eq:ql_xL}--\eqnref{eq:ql_q} read $m_L(\ddot{x}_L + g e_3) + F_Q = 0$
and $q \times F_Q = 0$: the cable transmits a force along $q$ only
(Remark~\ref{rem:quad_load_FQ}).
The system is the flexible cable with $n = 1$, whose equations
we compare with the model of~\cite{kotaru2018differential} (\secref{sec:library_table}).

\subsection{Spherical Chain with a Symbolic Number of Links}
\label{sec:indexed_example}

\begin{figure}[!htb]\centering\scalebox{0.75}{\input{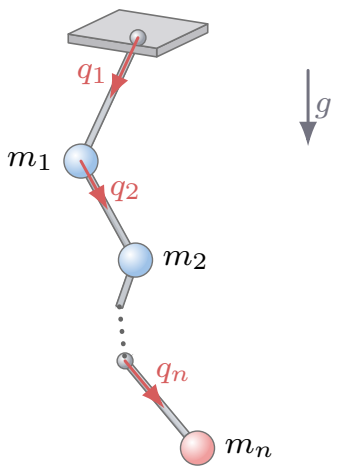}}
\caption{Chain of $n$ spherical pendulums: the configuration space is
  $(\Sph)^n$, with $2n$ degrees of freedom.}
\label{fig:app_nlink}\end{figure}

We now return to the $n$-link spherical chain of \secref{sec:indexed}
(sketched in \figref{fig:app_nlink}), with
masses $m_k$ on massless links of lengths $l_k$, the configuration space
$(\Sph)^n$ and $2n$ degrees of freedom.
The indexed derivation returns, for link $i$,
\begin{align}
  0 &= \tau_i - \textstyle\sum_{j=i}^{n} m_j g l_i\, q_i \times e_3
    - \textstyle\sum_{j=1}^{n} \sum_{k=\max(i,j)}^{n} m_k l_i l_j
      \nonumber \\
  &\quad \times \big( (\omega_i \times q_i) \times (\omega_j \times q_j)
    + q_i \times (\dot{\omega}_j \times q_j) \nonumber \\
  &\qquad - \|\omega_j\|^2\, q_i \times q_j
    - 2\,\omega_i \times (q_i \times (\omega_j \times q_j)) \nonumber \\
  &\qquad + q_i \times (\omega_i \times (\omega_j \times q_j)) \big),
  \label{eq:chain_i}
\end{align}
with $\omega_i$ the angular velocity of $q_i$.
It is printed in the raw form $E = 0$ that the library returns.
By~\eqnref{eq:qddot}, the bracket is $q_i \times \ddot{q}_j$ plus velocity
terms that sum to $-q_i\, \big(\omega_i \cdot (\omega_j \times q_j)\big)$ by
the Jacobi identity, which is parallel to $q_i$.
Thus, after $\Proj{q_i}$, \eqnref{eq:chain_i} is the conventional
form~\eqnref{eq:app_nlink} of Appendix~\ref{sec:app_nlink}.
The bounds of the sums are produced by the rule~\eqnref{eq:kronecker}: the
mass $m_j$ enters the gravity term of link $i$ when it hangs below it,
$j \geq i$, and the inertia coupling of links $i$ and $j$ is the mass of
every link below both, $\sum_{k \geq \max(i,j)} m_k\, l_i l_j$.
The derivation takes $0.010$\,s for every $n$, while the same chain unrolled
for $n = 10$ takes $3.84$\,s and prints 1770 terms (Table~\ref{tab:scaling}).
To simulate or linearize the chain, the equations are instantiated for a
given $n$ and code is generated from them, which costs far less than
deriving the unrolled chain.
For $n = 10$, instantiating takes \instSphericalChainTenInst{} and
generating the code \instSphericalChainTenCode{}, and for $n = 30$, where the
unrolled derivation did not finish in 300\,s, they take
\instSphericalChainThirtyInst{} and \instSphericalChainThirtyCode{}.
The rigid chain and the flexible cable behave alike (at $n = 30$,
\instRigidChainThirtyInst{} and \instRigidChainThirtyCode{}, and
\instQuadrotorFlexibleCableThirtyInst{} and
\instQuadrotorFlexibleCableThirtyCode{}), while the two teams, whose
bodies couple only through the load, instantiate in at most
\instMultiQuadrotorRigidLoadThirtyInst{} at $n = 30$.
The instantiated equations of all five models pass the numerical check for
$n = 1, \ldots, 6$ (Table~\ref{tab:verification}).

\begin{rem}
The projection of~\eqnref{eq:chain_i} onto $\TqSph$ at $q_i$ is the
equation of link $i$ of the $n$-link spherical chain of Lee
et~al.~\cite[(5.17)]{lee2018global}, with the scalar inertia terms
$\mu_{ij} = l_i l_j \sum_{k \geq \max(i,j)} m_k$ in the form of their Sec.~5.3,
and the tests compare the two for every $n$ they instantiate.
For $n = 1$ and $n = 2$ it gives the spherical and double spherical
pendulums~\cite[(5.38), (5.71)]{lee2018global}.
\end{rem}

The other four models with a symbolic number of bodies are derived in the
same way (Appendix~\ref{sec:app_indexed}).
For the quadrotor with a flexible cable, whose cable hangs from the
quadrotor at $x_Q$, the equation of link $i$ is~\eqnref{eq:chain_i} with
the additional terms of the moving pivot, among them
$-\sum_{j=i}^{n} m_j l_i\, q_i \times \ddot{x}_Q$, and the equation of
$x_Q$ keeps the sums over the cable masses, such as
$-\sum_{j=1}^{n} m_j (\ddot{x}_Q + g e_3)$.

\subsection{Systems Library}
\label{sec:library_table}

Table~\ref{tab:systems} lists the 38 library entries (the 34 systems
with an LQR example in \secref{sec:control}, the walker in flight and the
three robots), with their
configuration space, degrees of freedom and the closed form that each is
compared with.
Counting a size or parameter special case of another entry once, they are
29 distinct models.
They cover point masses, springs, and planar pendulums and a planar
cart-pole on $\Sone$.
They also cover spherical, elastic and rigid pendulums and their chains, up
to a chain of $n$ rigid links on spherical joints driven by joint torques,
and free and coupled rigid bodies.
The spacecraft with three reaction wheels has its wheel angles in $\RealR$
or on $\Sone$, and its equations agree
with~\cite[(9.61)--(9.62)]{lee2018global}.
The same spacecraft also appears with two solar-array panels.
The biped is the single-support phase of a three-dimensional compass-gait
walker with hip and ankle torques, without impacts or ground contact, and
the three-link walker of~\cite{bittner2020symbolic} is the stance phase of
a walker with a torso.
The quadrotors fly alone, with loads on a rigid, elastic or flexible
cable, hung from an offset point or from a pulley that changes the cable
length, in teams carrying a point mass or a rigid body, and in teams of two
or three carrying a hose.
Three larger robots close the library (Appendix~\ref{sec:appendix}): a
floating humanoid of ten rigid bodies on ball joints (33 DOF), a hand whose
fourteen links turn on circles (17 DOF), and a six-joint arm with geared
motors.
\geomech{} derives only their equations of motion.
The walk of the humanoid in \figref{fig:gallery}(a) adds the foot contact
and the impacts outside the library, and the arm, derived with each link as
a free rotation on 24 coordinates, has its hinges and gears added afterwards
as constraints.
Five of the parametric models also exist with the number of bodies $n$ left
symbolic (Appendix~\ref{sec:app_indexed}).
Appendix~\ref{sec:appendix} is a catalog of the entries, under the same names: for each,
the Lagrangian, the virtual work, the equations of motion and the result of
an LQR design on its variation-based linearization
(\secref{sec:control}).
Table~\ref{tab:verification} gives the derivation
time and the numerical check of every system and of the five models with a
symbolic number of bodies.
The aerial systems are not in~\cite{lee2018global}, so we compare them
with the equations printed in the papers that introduced them, coded from
the papers and evaluated at random admissible states of the library models.
Where a paper keeps the cable tensions, they are eliminated first.
The papers are the quadrotor~\cite{lee2010geometric} (after reversing its
$e_3$, which points down), the suspended load~\cite{sreenath2013geometric},
the elastic cable~\cite{kotaru2017dynamics}, the flexible
cable~\cite{kotaru2018differential} for $n = 1, 3, 5$, the point-mass
team~\cite{lee2013geometric} for $n = 1, \ldots, 6$, the rigid-body
team~\cite{wu2014geometric, lee2018geometric} for $n = 1, \ldots, 4$, and
the hose~\cite{kotaru2020multiple}; the library tests add the loads hung
from an offset~\cite{zeng2019geometric} and from a
pulley~\cite{zeng2019pulley}, the three-link
walker~\cite{bittner2020symbolic} and the hose carried by three quadrotors.
Every one agrees to rounding, with a relative difference of at most
$5.5 \times 10^{-14}$, except the $\ddot{x}$ terms of the walker in flight,
whose link equations are compared at $\ddot{x} = 0$
(\secref{sec:comparison}).

Every entry derives in under 1.2\,s at its default size
(Table~\ref{tab:verification}), so deriving a model is not the bottleneck
of using it.
Table~\ref{tab:scaling} shows how the derivation time and the size of the
output grow with $n$ for three parametric entries.
The spherical and rigid chains couple every link to every other: their
number of printed terms grows roughly as $n^3$, and their derivation time
faster.
The quadrotor teams couple only through the load, and their number of terms
grows linearly.

\begin{table}[t]
\centering
\caption{Derivation time (median of three runs, Python 3.12 on one core of
  an Intel i9-12900K) and number of additive terms in the printed equations,
  for three parametric entries.
  The last row is the derivation with $n$ symbolic, done once for every
  $n$, from Table~\ref{tab:verification}.
  The times are from a separate run from those of
  Table~\ref{tab:verification}.}
\label{tab:scaling}
\scriptsize
\setlength{\tabcolsep}{2.4pt}
\begin{tabular}{@{}rrrrrrr@{}}
\toprule
 & \multicolumn{2}{c}{sph.\ chain} & \multicolumn{2}{c}{rigid chain}
 & \multicolumn{2}{c}{quads, p.\ mass} \\
$n$ & time [s] & terms & time [s] & terms & time [s] & terms \\
\midrule
1  & 0.005 & 3    & 0.006 & 6    & 0.014 & 17  \\
2  & 0.018 & 18   & 0.022 & 26   & 0.033 & 32  \\
3  & 0.060 & 55   & 0.066 & 69   & 0.059 & 47  \\
4  & 0.149 & 124  & 0.164 & 145  & 0.095 & 62  \\
5  & 0.317 & 235  & 0.334 & 264  & 0.147 & 77  \\
10 & 3.84  & 1770 & 3.77  & 1854 & 0.393 & 152 \\
\midrule
sym.\ $n$ & 0.010 & -- & 0.035 & -- & 0.014 & -- \\
\bottomrule
\end{tabular}
\end{table}

\begin{table*}[t]
\centering
\caption{Entries of \code{geomech.systems}.
  The column ``Source'' names the equations of Lee
  et~al.~\cite{lee2018global} that the tests compare with, or the papers
  whose printed equations the tests or the scripts of
  \secref{sec:library_table} compare with.
  All entries are verified by the numerical check, an independent model
  and stored reference outputs, and each except the three robots and the
  walker in flight, which has no equilibrium, has an LQR example
  (Table~\ref{tab:control}).
  $^\ast$The arm has 24 coordinates, and 6 degrees of freedom once its 18
  hinge and gear constraints are added.
  The six entries with $n$ are parametric, and five of them also exist with
  $n$ symbolic (the hose does not).
  The equations (4.62) are compared with the velocity terms corrected
  (Appendix~\ref{sec:appendix}).
  The 38 entries are 29 distinct models, since nine are special cases of
  others: the spherical and double spherical
  pendulums are the $n$-link spherical chain with $n = 1, 2$; the free rigid
  body and the heavy top are rigid pendulums with $\rho = 0$ and
  $\rho = l e_3$; the double rigid pendulum has the Lagrangian of the rigid
  chain with $n = 2$; the quadrotor is the rigid body with the force $fRe_3$;
  the quadrotor with a suspended load is the flexible cable and the
  point-mass team with $n = 1$, and the offset load with $r = 0$; the hose
  carried by three quadrotors is the hose model with three attachment
  points; and the spacecraft with wheels on $\Sone$ has
  the equations of the spacecraft with wheel angles in $\RealR$.
  $^\ddagger$Link equations only, at $\ddot{x} = 0$; the $\ddot{x}$ terms
  of~\cite{bittner2020symbolic} differ (\secref{sec:comparison}).}
\label{tab:systems}
\footnotesize
\setlength{\tabcolsep}{2pt}
\begin{tabular}{@{}llcl@{\hspace{0.4em}}llcl@{}}
\toprule
System & Configuration space & DOF & Source & System & Configuration space & DOF & Source \\
\midrule
Point mass & $\RealR^3$ & 3 & -- & Two bodies, ball joint & $\RealR^3 \times \SOthree \times \SOthree$ & 9 & -- \\
Mass on a spring & $\RealR$ & 1 & -- & Rigid body & $\RealR^3 \times \SOthree$ & 6 & (7.39)--(7.40) \\
Planar pendulum & $\Sone$ & 1 & (4.33) & Spacecraft, reaction wheels & $\SOthree \times \RealR^3$ & 6 & (9.61)--(9.62) \\
Double planar pendulum & $\Sone \times \Sone$ & 2 & (4.62) & Spacecraft, wheels on $\Sone$ & $\SOthree \times (\Sone)^3$ & 6 & (9.61)--(9.62) \\
Cart, planar pendulum & $\RealR \times \Sone$ & 2 & -- & Spacecraft, solar arrays & $\SOthree \times (\Sone)^5$ & 8 & -- \\
Spherical pendulum & $\Sph$ & 2 & (5.38) & Biped, single support & $\SOthree \times \SOthree$ & 6 & -- \\
Particle, rotating sphere & $\Sph$ & 2 & (5.43) & Three-link walker & $(\Sph)^3$ & 6 & \cite{bittner2020symbolic} \\
Double spherical pendulum & $\Sph \times \Sph$ & 4 & (5.71) & Three-link walker, flight & $\RealR^3 \times (\Sph)^3$ & 9 & \cite{bittner2020symbolic}$^\ddagger$ \\
Elastic spherical pendulum & $\RealR \times \Sph$ & 3 & -- & Quadrotor & $\RealR^3 \times \SOthree$ & 6 & \cite{lee2010geometric} \\
Cart, spherical pendulum & $\RealR \times \Sph$ & 3 & -- & Quadrotor, offset c.o.m. & $\RealR^3 \times \SOthree$ & 6 & -- \\
$n$-link spherical chain & $(\Sph)^n$ & $2n$ & (5.17) & Quadrotor, suspended load & $\RealR^3 \times \SOthree \times \Sph$ & 8 & \cite{sreenath2013geometric} \\
Free rigid body & $\SOthree$ & 3 & (6.16) & Quadrotor, elastic cable & $\RealR^3 \times \SOthree \times \RealR \times \Sph$ & 9 & \cite{kotaru2017dynamics} \\
Heavy top & $\SOthree$ & 3 & (6.20) & Quadrotor, offset load & $\RealR^3 \times \SOthree \times \Sph$ & 8 & \cite{zeng2019geometric} \\
$n$-link rigid chain & $(\SOthree)^n$ & $3n$ & -- & Quadrotor, pulley & $\RealR^3 \times \SOthree \times \RealR \times \Sph$ & 9 & \cite{zeng2019pulley} \\
Rigid pendulum & $\SOthree$ & 3 & (6.20) & Quadrotor, flexible cable & $\RealR^3 \times \SOthree \times (\Sph)^n$ & $6 + 2n$ & \cite{kotaru2018differential} \\
Double rigid pendulum & $\SOthree \times \SOthree$ & 6 & -- & $n$ quadrotors, point mass & $\RealR^3 \times (\SOthree \times \Sph)^n$ & $3 + 5n$ & \cite{lee2013geometric} \\
Floating humanoid & $\RealR^3 \times (\SOthree)^{10}$ & 33 & -- & $n$ quadrotors, rigid body & $\RealR^3 \times \SOthree \times (\SOthree \times \Sph)^n$ & $6 + 5n$ & \cite{wu2014geometric, lee2018geometric} \\
Hand & $\RealR^3 \times (\Sone)^{14}$ & 17 & -- & Two quadrotors, hose & $\RealR^3 \times (\Sph)^n \times \SOthree \times \SOthree$ & $9 + 2n$ & \cite{kotaru2020multiple} \\
Six-joint arm & $(\SOthree)^6 \times \RealR^6$ & 6$^\ast$ & -- & Three quadrotors, hose & $\RealR^3 \times (\Sph)^4 \times (\SOthree)^3$ & 20 & \cite{kotaru2020multiple} \\
\bottomrule
\end{tabular}
\end{table*}

\section{Control Examples}
\label{sec:control}

Having derived and verified the equations, we now use them for control.
The repository contains 35 LQR examples: one for each of the 34 library
systems other than the three robots and the walker in flight, which has
no equilibrium, and a
second start of the cart with a spherical pendulum.
Each is designed from the variation-based linearization~\eqnref{eq:vbl} and
simulated with the generated nonlinear model on the manifold.
Two time-varying tracking examples follow in \secref{sec:tracking}.
The examples are scripts in the repository.
Each LQR gain minimizes $\int (z^T W_x z + \var u^T W_u \var u)\, dt$, with
the reduced state $z$ of \secref{sec:control_design}; Table~\ref{tab:control}
gives the weights, and the entries marked $\dagger$ list their non-uniform
weights in Appendix~\ref{sec:appendix}.
Each entry of Appendix~\ref{sec:appendix} plots the norms of the position
and attitude errors of its example and the largest deviation of its inputs
from $u_\mathrm{eq}$ over the run.
The systems are used as they are in the library, and every number below is
taken from the stored results of these examples.

\subsection{Design Procedure}
\label{sec:control_design}

Every example follows the same procedure.
\begin{enumerate}[leftmargin=*,itemsep=1pt]
  \item \textit{Equilibrium.} We choose a configuration at rest, such as
    hover, and the constant input $u_\mathrm{eq}$ that holds the system
    there, i.e., for which the accelerations vanish.
    With zero velocities and accelerations, the standard
    form~\eqnref{eq:standard_form} reduces to $h + G u_\mathrm{eq} = 0$,
    which we solve in the least-squares sense, with the $\Sph$ rows
    projected onto $\TqSph$, since it may have more equations than inputs.
    The residual, relative to the largest of 1 and the largest force term,
    is below $1.1 \times 10^{-15}$ in every example.
  \item \textit{Reduced linearization.} The blocks of~\eqnref{eq:vbl} are
    evaluated at the equilibrium and reduced by the library to $\dot{z} = A z + B\, \var u$ in tangent
    coordinates: each $\Sone$ perturbation as the angle $\gamma$ from the
    equilibrium, each $\Sph$ perturbation in the basis $\{b_1, b_2\}$ of
    $\TqSph$ of \secref{sec:vbl}, and each attitude error as
    $\veemap{\log(R_\mathrm{eq}^T R)}$.
    Other attitude errors, such as
    $e_R = \frac{1}{2}\veemap{(R_\mathrm{eq}^T R - R^T R_\mathrm{eq})}$
    of~\cite{lee2010geometric}, agree with it to first order and give the
    same $A$ and $B$.
  \item \textit{Controllability.} An orthonormal basis of the controllable
    subspace~\cite{kalman1960general}, the span of
    $[B,\ AB,\ A^2B,\ \ldots]$, is computed one column block at a time (a
    block Krylov iteration).
    The Popov--Belevitch--Hautus (PBH) test~\cite{hautus1970stabilization},
    $\operatorname{rank}\,[\lambda I - A,\ B] < \dim z$ for some eigenvalue
    $\lambda$, confirms that an uncontrollable
    eigenvalue exists whenever this subspace is deficient.
    A fully controllable system is designed with the LQR routine of the library.
    Otherwise, LQR is designed on the controllable subspace.
  \item \textit{Simulation.} The control $u = u_\mathrm{eq} - K z$ is applied
    to the generated nonlinear model, integrated with RKMK4 at a 1\,ms step,
    with $|\lambda|_\mathrm{max}\, \Delta t \leq 0.91$ for the closed-loop
    eigenvalues in every example, well inside the stability region of the
    classical fourth-order Runge--Kutta method on which RKMK4 is built
    (about 2.8 along the real and imaginary axes).
    No input saturation is modeled.
    Thus, the peak inputs below are what the linear gains ask for.
\end{enumerate}

The equilibria are the natural ones.
The pendulums, chains and the heavy top are upright, the elastic pendulum
at the compressed length $l = l_0 - mg/k$, and the particle on the rotating
sphere at the pole, where the centrifugal term vanishes.
The quadrotors hover level; with an offset center of mass or an offset load
the moment in $u_\mathrm{eq}$ balances the offset weight, and the pulley
torque balances the load.
The teams hover with the cables at 0.5\,rad (point mass) and 0.3\,rad
(rigid body) from the vertical, spread evenly in azimuth so that their
horizontal pulls cancel, and the hoses hang in a symmetric V (two
quadrotors) or W (three), their links $30^\circ$ from the horizontal.
With \code{s}, \code{plant} and \code{plant\_lin} from the listing of
\secref{sec:quad_load}, the following listing designs an LQR gain about hover
and simulates the closed loop (\code{lqr} needs SciPy, an optional extra;
the example of Table~\ref{tab:control} starts elsewhere, see its script).
\begin{lstlisting}[style=python]
import numpy as np
from geomech.simulation import lqr, simulate
p, lay = s.params, s.layout()
g, mQ, mL = p["g"], p["m_Q"], p["m_L"]
x_eq = lay.pack(x_L=[0, 0, 0], q=[0, 0, -1],
                R=np.eye(3))
u_eq = np.r_[(mQ + mL) * g, 0, 0, 0]  # f, M
Wx, Wu = np.eye(16), np.eye(4)
ctrl = lqr(plant_lin, x_eq, u_eq, p,
           Q=Wx, R=Wu, module=plant)
x0 = lay.pack(x_L=[0.5, 0, 0], q=[0, 0, -1],
              R=np.eye(3))
traj = simulate(plant, x0, 10.0, p, u=ctrl)
\end{lstlisting}
The layout \code{lay} packs the named configuration and velocity slots into
the state vector.
The reduced state $z$ has 16 components, ordered as $\var x_L$, the two
coordinates of $\xi$, $\eta$, and their rates.
At $q = -e_3$, the rule of \secref{sec:vbl} gives the basis
$\{e_1, -e_2\}$ of $\TqSph$.

We measure convergence with the normalized error,
\begin{equation}
  \varepsilon(t) = \sqrt{z(t)^T S z(t) / z(0)^T S z(0)},
  \label{eq:nu}
\end{equation}
where $S$ is the Riccati solution on the controllable subspace.
Thus, $z^T S z$ is the LQR cost-to-go, a weighted norm of the whole reduced
error that the linear closed loop decreases monotonically.
The error $z(t)$ in~\eqnref{eq:nu} is that of the nonlinear simulation, so
$\varepsilon$ need not decrease, and its decay shows that the nonlinear
closed loop converges from that start.
The settling time $t_s$ is the last time $\varepsilon$ leaves the 2\,\% band,
and an example has converged if $\varepsilon \leq 2\,\%$ over the last
10\,\% of its horizon.
Both are computed from the states stored at 100\,Hz.

\begin{table*}[t]
\centering
\caption{LQR examples. $\dim z$: reduced state dimension; rank: dimension
  of the controllable subspace; $\max \mathrm{Re}\,\lambda$: slowest
  controlled closed-loop eigenvalue; $d_\mathrm{min}$: smallest damping ratio
  of the controlled modes; $\mathrm{err}_0$: Euclidean norm of the initial position
  errors (m) and of the initial angle coordinates of the $\Sone$, $\Sph$ and
  $\SOthree$ errors (rad); $t_s$: settling time (s);
  $s^*$: largest factor by which the start can be scaled and still converge
  (\secref{sec:control_results}; $\geq$: no failure up to $180^\circ$ or 64);
  peak: largest $|u_i - u_{\mathrm{eq},i}|$ over the run, over the force inputs (N)
  and over the moment inputs (N\,m);
  weights: the weight of $W_x$ on the configuration errors and on the
  velocity errors, and $r_u$ in $W_u = r_u I$.
  $^{a}$Linearization not stabilizable: an unstable uncontrollable mode
  (\secref{sec:control_limits}).
  $^{b}$Three uncontrollable modes at 0 (conserved angular momentum), so the
  linearization is not stabilizable in the strict sense.
  LQR is designed on the controllable subspace.
  $^\dagger$Some coordinates are weighted differently, as the catalog entry
  lists.}
\label{tab:control}
\footnotesize
\setlength{\tabcolsep}{3pt}
\begin{tabular}{@{}lrrrrrrrrll@{}}
\toprule
Example & $\dim z$ & rank & $\max \mathrm{Re}\,\lambda$ & $d_\mathrm{min}$ & $\mathrm{err}_0$ pos. & $\mathrm{err}_0$ att. & $t_s$ & $s^*$ & peak $\|u - u_\mathrm{eq}\|_\infty$ & weights \\
\midrule
Point mass, hold & 6 & 6 & $-1.08$ & 0.74 & 1.22 & -- & 3.68 & \startscale{point_mass_hold} & 3.16\,N & $10, 1; 1$ \\
Mass on a spring, rest & 2 & 2 & $-0.691$ & 0.37 & 0.5 & -- & 5.70 & \startscale{spring_mass_rest} & 1.04\,N & $10, 1; 1$ \\
Planar pendulum, inverted & 2 & 2 & $-3.17$ & 1.00 & -- & 0.524 & 1.31 & \startscale{planar_pendulum_inverted} & 10.5\,N\,m & $10, 1; 1$ \\
Double planar pendulum, inverted & 4 & 4 & $-2.69$ & 1.00 & -- & 0.315 & 1.60 & \startscale{double_planar_pendulum_inverted} & 6.61\,N\,m & $10, 1; 1$ \\
Cart, planar pendulum, inverted & 4 & 4 & $-1.51$ & 0.79 & 0.3 & 0.175 & 3.01 & \startscale{cart_planar_pendulum_inverted} & 21.4\,N & $10, 1; 0.1$ \\
Spherical pendulum, inverted & 4 & 4 & $-3.17$ & 1.00 & -- & 0.5 & 1.39 & \startscale{spherical_pendulum_inverted} & 9.68\,N\,m & $10, 1; 1$ \\
Particle, rotating sphere, hold & 4 & 4 & $-1.18$ & 0.46 & -- & 0.643 & 3.26 & \startscale{particle_on_rotating_sphere_hold} & 3.61\,N\,m & $10, 1; 1$ \\
Double spherical pendulum, inverted & 8 & 8 & $-2.55$ & 1.00 & -- & 0.312 & 1.60 & \startscale{double_spherical_pendulum_inverted} & 6.33\,N\,m & $10, 1; 1$ \\
Spherical chain ($n = 3$), inverted & 12 & 12 & $-2.17$ & 1.00 & -- & 0.305 & 1.88 & \startscale{n_link_spherical_chain_inverted} & 7.72\,N\,m & $10, 1; 1$ \\
Elastic spherical pendulum, inverted & 6 & 6 & $-0.559$ & 0.088 & 0.1 & 0.342 & 4.38 & \startscale{elastic_spherical_pendulum_inverted} & 0.527\,N, 5.29\,N\,m & $10, 1; 1$ \\
Cart, sph.\ pendulum, in-plane start$^{a}$ & 6 & 4 & $-1.51$ & 0.79 & 0.3 & 0.174 & 3.01 & -- & 21.3\,N & $10, 1; 0.1$ \\
Cart, sph.\ pendulum, $1^\circ$ out of plane$^{a}$ & 6 & 4 & $-1.51$ & 0.79 & 0.3 & 0.174 & -- & -- & diverges & $10, 1; 0.1$ \\
Free rigid body, attitude & 6 & 6 & $-1.66$ & 0.78 & -- & 1.92 & 2.27 & \startscale{free_rigid_body_attitude} & 4.96\,N\,m & $10, 1; 1$ \\
Heavy top, inverted & 6 & 6 & $-3.2$ & 1.00 & -- & 0.436 & 1.13 & \startscale{heavy_top_inverted} & 2.67\,N\,m & $10, 1; 1$ \\
Rigid pendulum, inverted & 6 & 6 & $-3.16$ & 1.00 & -- & 0.436 & 1.22 & \startscale{rigid_pendulum_inverted} & 3.8\,N\,m & $10, 1; 1$ \\
Double rigid pendulum, inverted & 12 & 12 & $-2.97$ & 1.00 & -- & 0.315 & 1.50 & \startscale{double_rigid_pendulum_inverted} & 4.32\,N\,m & $10, 1; 1$ \\
Rigid chain ($n = 3$), inverted & 18 & 18 & $-2.42$ & 1.00 & -- & 0.306 & 1.57 & \startscale{n_link_rigid_chain_inverted} & 5.87\,N\,m & $10, 1; 100$ \\
Two bodies, ball joint, hold & 18 & 18 & $-1.03$ & 0.74 & 0.412 & 0.554 & 3.64 & \startscale{two_rigid_bodies_spherical_joint_hold} & 0.967\,N, 1.11\,N\,m & $10, 1; 1$ \\
Rigid body, pose & 12 & 12 & $-0.924$ & 0.73 & 1.22 & 1.57 & 3.93 & \startscale{rigid_body_pose} & 3.16\,N, 4.97\,N\,m & $10, 1; 1$ \\
Spacecraft, wheels in $\RealR$, slew$^{b}$ & 9 & 6 & $-0.371$ & 0.72 & -- & 1.05 & 10.15 & \startscale{spacecraft_reaction_wheels_slew} & 0.191\,N\,m & $10^{3}, 0.1; 10^{4}{}^\dagger$ \\
Spacecraft, wheels on $S^1$, slew$^{b}$ & 9 & 6 & $-0.371$ & 0.72 & -- & 1.05 & 10.15 & \startscale{spacecraft_reaction_wheels_s1_slew} & 0.191\,N\,m & $10^{3}, 0.1; 10^{4}{}^\dagger$ \\
Spacecraft, solar arrays, slew$^{b}$ & 13 & 10 & $-0.281$ & 0.73 & -- & 1.44 & 13.52 & \startscale{spacecraft_solar_arrays_slew} & 0.191\,N\,m & $10, 0.1; 10^{4}{}^\dagger$ \\
Biped, balance of a posture & 12 & 12 & $-0.882$ & 0.21 & -- & 0.145 & 1.87 & \startscale{biped_3d_balance} & 20.4\,N\,m & $100, 1; 1$ \\
Three-link walker, balance & 12 & 12 & $-1.13$ & 0.24 & -- & 0.158 & 2.66 & \startscale{three_link_walker_balance} & 27.7\,N\,m & $100, 1; 1$ \\
Quadrotor, hover & 12 & 12 & $-0.924$ & 0.71 & 1.87 & 1.05 & 3.78 & \startscale{quadrotor_hover} & 1.58\,N, 4.76\,N\,m & $10, 1; 1$ \\
Quadrotor, offset c.o.m., hover & 12 & 12 & $-0.923$ & 0.68 & 1.22 & 0.785 & 3.64 & \startscale{quadrotor_offset_com_hover} & 1.53\,N, 3.23\,N\,m & $10, 1; 1$ \\
Quadrotor, suspended load, hover & 16 & 16 & $-0.596$ & 0.36 & 0.781 & 0.92 & 4.49 & \startscale{quadrotor_suspended_load_hover} & 0.761\,N, 2.33\,N\,m & $1, 1; 1$ \\
Quadrotor, elastic cable, hover & 18 & 18 & $-0.596$ & 0.039 & 0.473 & 0.406 & 4.23 & \startscale{quadrotor_elastic_load_hover} & 2.51\,N, 0.752\,N\,m & $1, 1; 1{}^\dagger$ \\
Quadrotor, offset load, hover & 16 & 16 & $-1$ & 0.38 & 0.781 & 0.92 & 4.24 & \startscale{quadrotor_offset_load_hover} & 0.525\,N, 2.04\,N\,m & $1, 1; 1$ \\
Quadrotor, pulley load, hover & 18 & 18 & $-1$ & 0.36 & 0.806 & 0.92 & 4.30 & \startscale{quadrotor_pulley_load_hover} & 0.562\,N, 2.01\,N\,m & $1, 1; 1$ \\
Quadrotor, flexible cable ($n = 3$), hover & 24 & 24 & $-0.166$ & 0.0067 & 0.374 & 0.203 & 21.70 & \startscale{quadrotor_flexible_cable_hover} & 0.12\,N, 0.808\,N\,m & $1, 1; 1{}^\dagger$ \\
3 quadrotors, point mass, hover & 36 & 36 & $-0.45$ & 0.48 & 0.412 & 0.139 & 6.79 & \startscale{multi_quadrotor_point_mass_hover} & 0.221\,N, 0.276\,N\,m & $1, 1; 1$ \\
3 quadrotors, rigid body, hover & 42 & 42 & $-0.438$ & 0.17 & 0.412 & 0.281 & 6.81 & \startscale{multi_quadrotor_rigid_load_hover} & 0.143\,N, 0.321\,N\,m & $1, 1; 1$ \\
2 quadrotors, hose ($n = 3$), hover & 30 & 30 & $-0.5$ & 0.06 & 0.412 & 0.174 & 7.17 & \startscale{multi_quadrotor_hose_hover} & 0.143\,N, 0.855\,N\,m & $1, 1; 1$ \\
3 quadrotors, hose ($n = 4$), hover & 40 & 40 & $-0.435$ & 0.17 & 0.412 & 0.151 & 7.07 & \startscale{three_quadrotor_hose_hover} & 0.143\,N, 0.486\,N\,m & $1, 1; 1$ \\
\bottomrule
\end{tabular}
\end{table*}

\begin{figure*}[t]
  \centering
  \begin{tikzpicture}
    \begin{groupplot}[
      group style={group size=4 by 1, horizontal sep=0.9cm},
      width=0.27\textwidth, height=5.2cm,
      ymode=log, ymin=1e-6, ymax=2,
      xlabel={$t$ [s]},
      tick label style={font=\footnotesize},
      label style={font=\footnotesize},
      title style={font=\footnotesize},
      legend style={font=\tiny, draw=none, fill=white, fill opacity=0.8,
        text opacity=1, legend columns=1, at={(1,1)}, anchor=north east,
        nodes={inner sep=0.8pt}},
      cycle list={
        {kcblue, thick}, {kcred, thick}, {kcgrey, thick}, {kcorange, thick},
        {kcblue, thick, dashed}, {kcred, thick, dashed}, {kcgrey, thick, dashed},
        {orange, thick, dashed},
        {kcblue, thick, dotted}, {kcred, thick, dotted}, {kcgrey, thick, dotted}},
    ]
      \nextgroupplot[title={$\RealR$, $S^1$ and one $\Sph$}, xmin=0, xmax=8,
        ylabel={$\varepsilon$}]
      \addplot table[x=t, y=nu] {sim/control/nu_point_mass_hold.dat};
      \addlegendentry{point mass}
      \addplot table[x=t, y=nu] {sim/control/nu_spring_mass_rest.dat};
      \addlegendentry{mass on a spring}
      \addplot table[x=t, y=nu] {sim/control/nu_planar_pendulum_inverted.dat};
      \addlegendentry{planar}
      \addplot table[x=t, y=nu] {sim/control/nu_double_planar_pendulum_inverted.dat};
      \addlegendentry{double planar}
      \addplot table[x=t, y=nu] {sim/control/nu_cart_planar_pendulum_inverted.dat};
      \addlegendentry{cart, planar}
      \addplot table[x=t, y=nu] {sim/control/nu_particle_on_rotating_sphere_hold.dat};
      \addlegendentry{rotating sphere}
      \nextgroupplot[title={Pendulums and chains}, xmin=0, xmax=8]
      \addplot table[x=t, y=nu] {sim/control/nu_spherical_pendulum_inverted.dat};
      \addlegendentry{spherical}
      \addplot table[x=t, y=nu] {sim/control/nu_double_spherical_pendulum_inverted.dat};
      \addlegendentry{double spherical}
      \addplot table[x=t, y=nu] {sim/control/nu_n_link_spherical_chain_inverted.dat};
      \addlegendentry{sph.\ chain}
      \addplot table[x=t, y=nu] {sim/control/nu_elastic_spherical_pendulum_inverted.dat};
      \addlegendentry{elastic}
      \addplot table[x=t, y=nu] {sim/control/nu_rigid_pendulum_inverted.dat};
      \addlegendentry{rigid}
      \addplot table[x=t, y=nu] {sim/control/nu_double_rigid_pendulum_inverted.dat};
      \addlegendentry{double rigid}
      \addplot table[x=t, y=nu] {sim/control/nu_n_link_rigid_chain_inverted.dat};
      \addlegendentry{rigid chain}
      \nextgroupplot[title={Rigid bodies and walkers}, xmin=0, xmax=30]
      \addplot table[x=t, y=nu] {sim/control/nu_free_rigid_body_attitude.dat};
      \addlegendentry{free body}
      \addplot table[x=t, y=nu] {sim/control/nu_heavy_top_inverted.dat};
      \addlegendentry{heavy top}
      \addplot table[x=t, y=nu] {sim/control/nu_spacecraft_reaction_wheels_slew.dat};
      \addlegendentry{spacecraft}
      \addplot+[densely dotted] table[x=t, y=nu] {sim/control/nu_spacecraft_reaction_wheels_s1_slew.dat};
      \addlegendentry{spacecraft, $S^1$}
      \addplot table[x=t, y=nu] {sim/control/nu_spacecraft_solar_arrays_slew.dat};
      \addlegendentry{solar arrays}
      \addplot table[x=t, y=nu] {sim/control/nu_biped_3d_balance.dat};
      \addlegendentry{biped}
      \addplot table[x=t, y=nu] {sim/control/nu_three_link_walker_balance.dat};
      \addlegendentry{walker}
      \addplot table[x=t, y=nu] {sim/control/nu_rigid_body_pose.dat};
      \addlegendentry{rigid body}
      \addplot table[x=t, y=nu] {sim/control/nu_two_rigid_bodies_spherical_joint_hold.dat};
      \addlegendentry{two bodies}
      \nextgroupplot[title={Aerial}, xmin=0, xmax=40]
      \addplot table[x=t, y=nu] {sim/control/nu_quadrotor_hover.dat};
      \addlegendentry{quadrotor}
      \addplot table[x=t, y=nu] {sim/control/nu_quadrotor_offset_com_hover.dat};
      \addlegendentry{offset c.o.m.}
      \addplot table[x=t, y=nu] {sim/control/nu_quadrotor_suspended_load_hover.dat};
      \addlegendentry{suspended load}
      \addplot table[x=t, y=nu] {sim/control/nu_quadrotor_elastic_load_hover.dat};
      \addlegendentry{elastic cable}
      \addplot table[x=t, y=nu] {sim/control/nu_quadrotor_offset_load_hover.dat};
      \addlegendentry{offset load}
      \addplot table[x=t, y=nu] {sim/control/nu_quadrotor_pulley_load_hover.dat};
      \addlegendentry{pulley}
      \addplot table[x=t, y=nu] {sim/control/nu_quadrotor_flexible_cable_hover.dat};
      \addlegendentry{flexible cable}
      \addplot table[x=t, y=nu] {sim/control/nu_multi_quadrotor_point_mass_hover.dat};
      \addlegendentry{3 quads, mass}
      \addplot table[x=t, y=nu] {sim/control/nu_multi_quadrotor_rigid_load_hover.dat};
      \addlegendentry{3 quads, body}
      \addplot table[x=t, y=nu] {sim/control/nu_multi_quadrotor_hose_hover.dat};
      \addlegendentry{2 quads, hose}
      \addplot table[x=t, y=nu] {sim/control/nu_three_quadrotor_hose_hover.dat};
      \addlegendentry{3 quads, hose}
    \end{groupplot}
  \end{tikzpicture}
  \caption{LQR convergence: normalized error $\varepsilon$ of~\eqnref{eq:nu} of the 30
    stabilizable LQR examples and the three spacecraft of
    Table~\ref{tab:control}, grouped by family, on a logarithmic scale.
    Each curve is a simulation of the generated nonlinear model under the
    LQR gain designed from the variation-based linearization, so
    $\varepsilon$ is not decreasing by construction.
    The curves that ring and decay slowly in the right panel are the lightly
    damped cable modes of the elastic and flexible cables.}
  \label{fig:nu}
\end{figure*}
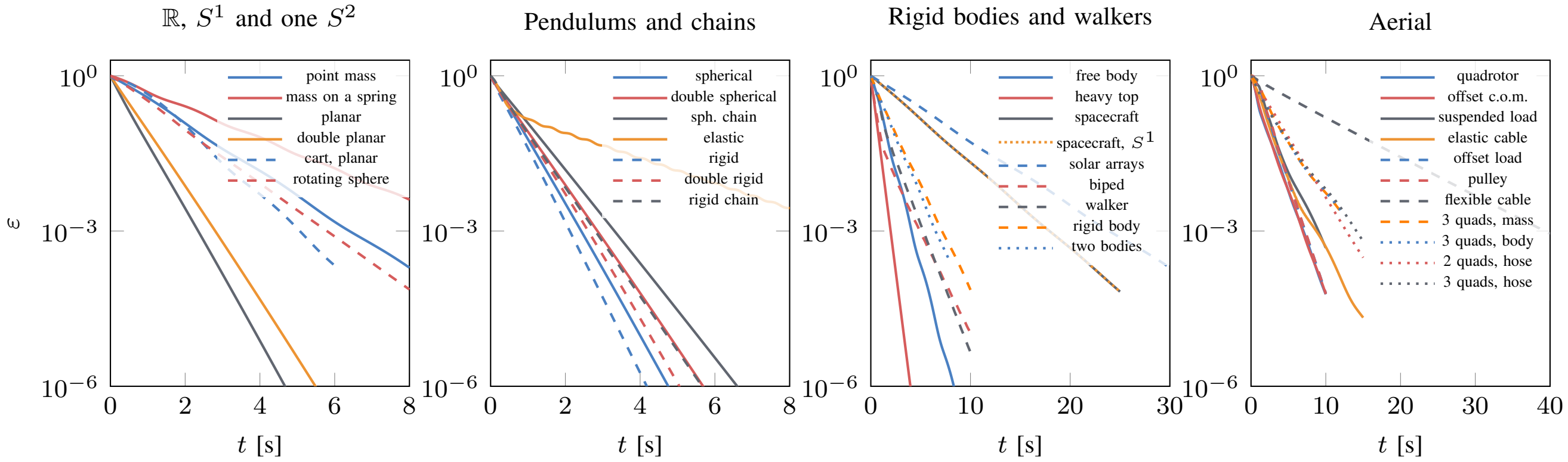

\subsection{Results}
\label{sec:control_results}

Table~\ref{tab:control} lists the 35 examples.
Of the 34 systems, 30 have a stabilizable linearization at their
equilibrium.
The three spacecraft are stabilized on their controllable subspace, since
their angular momentum is conserved, and the three-dimensional cart-pole
(the cart with a spherical pendulum) has an unstable uncontrollable mode and is run from two starts
(\secref{sec:control_limits}).
\figref{fig:nu} shows the normalized error of the other 33 examples.
All 33 converge on the nonlinear model, with the same design procedure and
no code specific to a system, from a reduced state of 2 components (the
mass on a spring) to one of 42 (the rigid-body team).
Over every run, the manifold constraints hold to $1.8 \times 10^{-13}$, so
the integrator keeps the state on the manifold.

The settling times follow from the linear design.
A first-order mode with eigenvalue $\lambda$ enters the 2\,\% band after
$4/|\lambda|$, and $t_s$ is within 15\,\% of $4/|\max \mathrm{Re}\,\lambda|$
in 24 of the 33 examples; the other nine settle sooner, in 0.41 to 0.84 of
that time.
Thus, the fully actuated pendulums and chains, with
$|\max \mathrm{Re}\,\lambda| > 2$, settle in under 2\,s, and the flexible
cable, whose lightly damped modes (\secref{sec:control_limits}) give
$|\max \mathrm{Re}\,\lambda| = 0.17$, takes 21.7\,s.

The starts and the weights are chosen by hand and are not optimized,
since the examples test whether the design works on each system, not how
well.
Each start is a visible departure from the equilibrium, with initial errors
of 0.1 to 1.9\,m in position and 0.14 to 1.9\,rad in angle.
No input saturation is modeled, so the peak column records what the gains
ask for.

To check that convergence does not depend on a small start, we scale each
start.
Each position and velocity error is multiplied by a factor $s$, and each
$\Sone$, $\Sph$ and $\SOthree$ error is rotated by $s$ times its angle
about the same axis.
The closed loop is run for twice the horizon of the example with the
convergence test above.
The factor is doubled from 1 until a start fails, then bisected six times.
We stop at $s = 64$, or where an angle reaches $180^\circ$.
The column $s^*$ of Table~\ref{tab:control} lists the largest converging
factor.
Of the 33 examples, \ssNCapped{} converge up to that limit.
The other \ssNFailed{} fail.
At their $s^*$, the largest single $\Sone$, $\Sph$ or $\SOthree$ angle of
the start (not the norm $\mathrm{err}_0$ of Table~\ref{tab:control}) ranges
from $16^\circ$ (the three-link walker) to $179.7^\circ$ (the elastic
pendulum, which fails only at the $180^\circ$ limit), and from $90^\circ$
(the pulley load) to $135^\circ$ (the suspended load) for the systems with
a cable or hose.
These factors are along one direction of the start each, so they bound
the region of attraction only along that ray.

\subsection{Limitations of the Examples}
\label{sec:control_limits}

\textit{The linearization of the three-dimensional cart-pole has an unstable uncontrollable mode.}
The cart force on the rail exerts no torque about the rail axis.
Thus, at the upright equilibrium, the swing of the pendulum out of the
vertical plane of the rail is uncontrollable to first order, with eigenvalues
$\pm\sqrt{g/l} = \pm 3.5$\,s$^{-1}$, and the controllable subspace has rank
4 of 6.
Every $C^1$ state feedback therefore leaves the eigenvalue $+3.5$ in the
closed-loop linearization, and the upright equilibrium is unstable under it.
The force still reaches the sideways swing through nonlinear coupling.
Thus, this does not exclude nonsmooth or time-varying controllers, which we
do not attempt.
Designed on the controllable subspace, the in-plane start converges only
because its out-of-plane component starts at zero and stays zero by symmetry.
With a $1^\circ$ out-of-plane tilt, the same controller diverges.

\textit{The spacecraft perform rest-to-rest slews only.}
The wheel angles are cyclic and are left out of the design.
The wheel torques are internal, so the total angular momentum is conserved,
and three modes at 0 are uncontrollable.
LQR is designed on the controllable subspace.
For the spacecraft with reaction wheels, the reduced state has 9 components
(bus attitude, bus rates and wheel rates) and the controllable subspace 6.
The two solar arrays add their panel angles and rates, 13 components in all,
of which 10 are controllable.
The bus can come to rest with the wheels storing the momentum, as in
\figref{fig:gallery}(g), but the bus and the wheel rates cannot all be
regulated to zero unless the momentum is zero.
The examples therefore start from rest and slew by $60^\circ$.
The model with the wheel angles on $S^1$ gives the same design and the same
closed loop, which checks the $\Sone$ representation against the angles in
$\RealR$, and the panels of the spacecraft with two solar arrays reach the
commanded $40^\circ$ under their drive torques.

\textit{Some modes stay lightly damped.}
The elastic cable has a closed-loop spring mode near 28\,rad/s with damping
ratio 0.015 under uniform weights.
The example weights the stretch rate by 10, which raises the damping ratio
to 0.039 and keeps the peak thrust deviation at 2.5\,N against a hover
thrust of 17.7\,N.
The flexible cable ($n = 3$) keeps two modes near 25\,rad/s with damping ratio 0.007
when the moments are weighted by 10, which keeps the peak moment at
0.81\,N\,m.
Its error rings, and its 40\,s horizon is long enough for the convergence
criterion to be met.
Six more examples have $d_\mathrm{min} < 0.3$ (Table~\ref{tab:control}).
We did not tune their weights for damping, and all six converge.

\textit{The biped balances a posture and does not walk.}
The equilibrium has the stance leg vertical and the swing leg held
$20^\circ$ forward by a constant hip torque, whose reaction on the
stance leg the ankle torque cancels.
The stance foot is a spherical joint that can apply any ankle torque, and the
swing foot may pass through the ground, since contact is not modeled.

\textit{The inputs of the three-link walker have no reaction on the stance leg.}
As in~\cite{bittner2020symbolic}, $\tau_2$ and $\tau_3$ act on the swing
leg and the torso with no reaction on the stance leg, so they are not hip
torques between the bodies.
The swing leg is held $20^\circ$ forward by $\tau_2$ alone, and the balance
example uses this input model.

\subsection{Time-Varying Tracking}
\label{sec:tracking}

Along a reference trajectory, the reduced linearization changes with time,
and the Riccati differential equation is integrated backward along the
reference, with the linearization evaluated at each reference point.
For a moving reference on $\Sph$, with reference rate $\omega_r$, we use the
basis $b_1 = \Proj{q} e_1 / \|\Proj{q} e_1\|$, $b_2 = q \times b_1$, which
varies smoothly while $q$ stays away from $\pm e_1$.
The rule of \secref{sec:vbl} switches axes and would make the basis
discontinuous.
With $B_q = [b_1\ b_2]$, the reduced state $z$ stacks, for each point of
$\Sph$, the coordinates $z_\xi = B_q^T\xi$ and $z_\omega = B_q^T\var\omega$,
and the other perturbations as in \secref{sec:control_design}.
At an equilibrium, the reduced state $z$ and the perturbation state $\zeta$
of~\eqnref{eq:vbl} are related by a constant matrix, $\zeta = \Phi z$.
$\Phi$ is $2n_\nu \times \dim z$; it maps the two coordinates of each $\Sph$
perturbation to the vector, $\xi = B_q z_\xi$ and $\var\omega = B_q z_\omega$,
and is the identity on the other components.
Its columns are orthonormal, so $\Phi^T \Phi = I$, and $\Phi^T$ maps back.
Along a moving reference, using this $\Phi$ misses three terms, which we add
one at a time.
First, the velocity perturbation is not tangent: from
$q \cdot \var\omega = -\var q \cdot \omega$ (\secref{sec:s2}) and
$\var q = \xi \times q$,
$q \cdot \var\omega = -(q \times \omega_r) \cdot \xi$, so that
$\var\omega = B_q z_\omega - q\, (q \times \omega_r)^T B_q z_\xi$.
We write $\zeta = \Phi_c(t)\, z$ for this map, the correction of $\Phi$ along the
reference.
Second, the basis turns, so that $\dot{\zeta} = \Phi_c \dot{z} + \dot{\Phi}_c z$.
Third, the reference satisfies the $\Sph$ equation only after projection:
the $\Sph$ equation $E_r$ evaluated on the reference is along $q$,
$E_r = q\, (q \cdot E_r)$.
Varying the projected row $\Proj{q} E$ with $\var q = \xi \times q$ gives
$\Proj{q}\var E - (q \cdot E_r)\, \xi \times q
= \Proj{q}\var E + (q \cdot E_r)\, \hatmap{q}\xi$, so the projected row gains
the curvature term $C_r z = (q \cdot E_r)\, B_q^T \hatmap{q} B_q z_\xi$.
Substituting $\zeta = \Phi_c z$ into~\eqnref{eq:vbl} and projecting the rows
with $\Phi^T$, as at an equilibrium (only the state map changes along the
reference), the reduced dynamics are,
\begin{equation}
  \Phi^T \mathbb{M} \Phi_c\, \dot{z}
  = (\Phi^T \mathbb{A} \Phi_c - \Phi^T \mathbb{M} \dot{\Phi}_c + C_r)\, z
  + \Phi^T \mathbb{B}\, \var u.
  \label{eq:tv_reduced}
\end{equation}
Thus, $A(t) = (\Phi^T \mathbb{M} \Phi_c)^{-1}(\Phi^T \mathbb{A} \Phi_c - \Phi^T \mathbb{M}
\dot{\Phi}_c + C_r)$.
The reduction of the library accepts the reference acceleration and a
basis; the three correction terms are computed in the tracking example, not
in the library.

To check that the three terms suffice, and which of them matter, we compare $A(t)$
with a numerical Jacobian, the central differences of the nonlinear error
dynamics, at four points of the suspended-load reference, whose cable turns
at up to $\max|\omega_r| = 0.22$\,rad/s.
The error is the largest entry of the difference relative to the largest
entry of the Jacobian.
With the equilibrium reduction alone, $A(t)$ is off by $3.1 \times 10^{-2}$.
The basis rate does not change the largest difference at these four points;
adding the normal-velocity coupling brings it to $1.4 \times 10^{-2}$, and
adding the curvature term to $4.0 \times 10^{-7}$, the accuracy of the
differences.
The Riccati equation starts from $S(T) = W_x$ at the end $T$ of the run,
16\,s (figure-eight) and 12\,s (circle), with $W_u = I$.

\begin{figure}[t]
  \centering
  \begin{tikzpicture}
    \begin{axis}[
      width=\columnwidth, height=4.2cm,
      ymode=log, ymin=1e-9, ymax=2, xmin=0, xmax=16,
      xlabel={$t$ [s]}, ylabel={error},
      tick label style={font=\footnotesize},
      label style={font=\footnotesize},
      legend style={font=\tiny, draw=none, fill=white, fill opacity=0.8,
        text opacity=1, at={(0.02,0.03)}, anchor=south west},
    ]
      \addplot[kcblue, thick] table[x=t, y=pos] {sim/control/track_quadrotor_figure_eight.dat};
      \addlegendentry{figure-eight, position [m]}
      \addplot[kcblue, thick, dashed] table[x=t, y=att] {sim/control/track_quadrotor_figure_eight.dat};
      \addlegendentry{figure-eight, attitude [rad]}
      \addplot[kcred, thick] table[x=t, y=pos] {sim/control/track_suspended_load_circle.dat};
      \addlegendentry{load circle, position [m]}
      \addplot[kcred, thick, dashed] table[x=t, y=att] {sim/control/track_suspended_load_circle.dat};
      \addlegendentry{load circle, attitude [rad]}
    \end{axis}
  \end{tikzpicture}
  \caption{Tracking errors of the time-varying LQR examples: the quadrotor on
    a figure-eight (16\,s) and the quadrotor with a suspended load on a circle
    (12\,s). The position error is that of the quadrotor (figure-eight) and
    of the load (circle); the attitude error is $\|\log(R_d^T R)\|$ of the
    quadrotor.}
  \label{fig:tracking}
\end{figure}
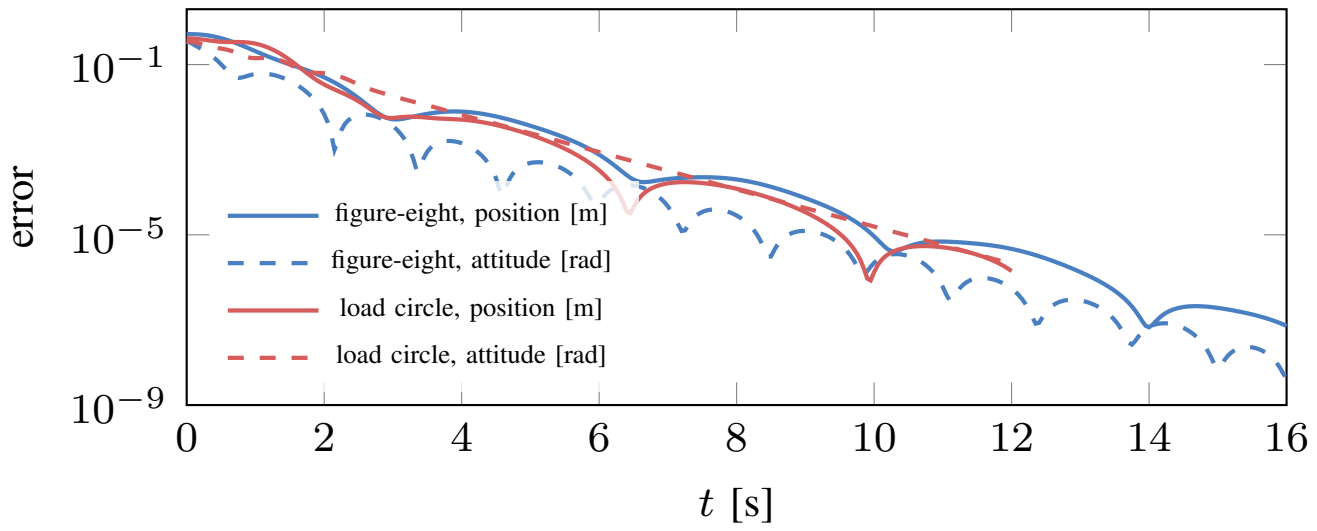

We use two references.
The quadrotor flies a three-dimensional figure-eight,
$x_d = (1.5 \sin \varpi t,\ 0.75 \sin 2\varpi t,\ 0.5 \sin^2 \varpi t)$\,m
with $\varpi = 2\pi/8$\,rad/s, 3\,m long and 1.5\,m wide, with a period of
8\,s and a top speed of 1.67\,m/s.
Its weights are 10 on the position and attitude errors and 1 on the
velocity errors.
Its reference comes from differential flatness, with $\Omega_d$ and
$\dot{\Omega}_d$ in closed form; differentiating $R_d$ and $\Omega_d$
numerically reproduces them to $8.3 \times 10^{-13}$ and
$1.3 \times 10^{-9}$, so the reference is consistent.
The quadrotor with its suspended load follows a circle with a period of
5\,s.
Its reference is a recorded run of the nonlinear model itself, under the
hover LQR with a set point moving on a 1\,m circle, so it is feasible by
construction (it is not the flatness construction
of~\cite{sreenath2013geometric}); the load lags the set point and traces a
circle of 0.82\,m radius at up to 0.95\,m/s.
Its weights are 10 on the errors of the load position and of the cable
direction and 1 on the others.
The two start 0.52\,m and 0.41\,m off the reference, with $20^\circ$ of
attitude error.
\figref{fig:tracking} and Table~\ref{tab:tracking} show the errors: the
position errors stay below $10^{-4}$\,m after 8.8\,s (figure-eight) and
8.2\,s (circle) and keep decreasing.

\begin{table}[t]
\centering
\caption{Tracking examples: initial position and attitude errors, RMS
  position error over the second half of the run, and final position error.
  The position is that of the quadrotor (figure-eight) and of the load
  (circle); the attitude is that of the quadrotor.}
\label{tab:tracking}
\footnotesize
\setlength{\tabcolsep}{2.5pt}
\begin{tabular}{@{}lrrrr@{}}
\toprule
 & \multicolumn{2}{c}{initial} & RMS & final \\
Reference & [m] & [rad] & [m] & [m] \\
\midrule
Figure-eight & 0.52 & 0.35 & $5.2 \times 10^{-5}$ & $7.2 \times 10^{-8}$ \\
Load circle & 0.41 & 0.35 & $9.3 \times 10^{-5}$ & $1.4 \times 10^{-6}$ \\
\bottomrule
\end{tabular}
\end{table}

\section{Comparison with Existing Tools}
\label{sec:comparison}

In this section, we compare \geomech{} with the tools discussed in
\secref{sec:intro}.
Table~\ref{tab:comparison} summarizes how each represents the configuration
and what it returns.

\begin{table*}[t]
\centering
\caption{Configuration, output and features of dynamics tools, as described
  in the cited works and documentation.}
\label{tab:comparison}
\footnotesize
\setlength{\tabcolsep}{3pt}
\begin{tabular}{@{}lllllll@{}}
\toprule
Tool & Attitude, directions & Output & Symbolic $n$ & Linearization & Code generation & Contact, constraints \\
\midrule
\geomech{} & \makecell[l]{$R \in \SOthree$,\\$q \in \Sone, \Sph$} & \makecell[l]{symbolic, coordinate-free,\\in $\omega$, $\Omega$} & yes & \makecell[l]{symbolic, on the manifold,\\along a trajectory} & NumPy, CasADi & none \\
\makecell[l]{Bittner, Sreenath\\\cite{bittner2020symbolic}} & $R \in \SOthree$, $q \in \Sph$ & \makecell[l]{symbolic, coordinate-free,\\in $\ddot{q}$ on $\Sph$} & no & none described & none described & none described \\
\makecell[l]{SymPy mechanics\\\cite{gede2013constrained}} & generalized coordinates & symbolic & no & symbolic, in coordinates & yes & kinematic constraints \\
\makecell[l]{Drake, Pinocchio,\\MuJoCo} & parameterized$^{a}$ & numerical$^{b}$ & -- & \makecell[l]{derivatives in Drake\\and Pinocchio$^{b}$} & -- & contact \\
\bottomrule
\end{tabular}

\smallskip
\parbox{\textwidth}{\footnotesize
$^{a}$ Free joints use unit quaternions by default, and ball joints use
quaternions in Pinocchio and MuJoCo and roll-pitch-yaw angles in Drake.
$^{b}$ Drake and Pinocchio can also be instantiated with symbolic or
automatic-differentiation scalar types, and Pinocchio computes analytical
derivatives in the tangent space~\cite{carpentier2018analytical}, but the
configuration stays parameterized.}
\end{table*}

\textit{Symbolic computation on manifolds.}
Bittner and Sreenath~\cite{bittner2020symbolic} were the first to automate
the variational derivation of~\cite{lee2018global}.
\geomech{} automates the same derivation.
Their toolbox, written in Scala, stores expressions as abstract syntax
trees whose leaves are scalars, vectors and matrices with traits (constant,
unit vector, symmetric, skew).
It applies the variation, the substitution
of the constrained variations, the collection, the integration by parts and
the extraction by pattern matching, in seven steps with a stated linear cost
in the size of the tree.
They report the equations of eight systems with 2 to 11 degrees of freedom,
from the spherical pendulum to a quadrotor with a suspended load, a
three-link walker and a reaction mass pendulum, validated against published derivations and hand
calculations.
The toolbox does not perform numerical computation.
With respect to that work, this paper differs in the following.
\begin{enumerate}[leftmargin=*,itemsep=1pt]
  \item \textit{Form of the equations.} On $\Sph$, Bittner and Sreenath~\cite{bittner2020symbolic}
    substitute $\var\dot{q} = \dot{\xi} \times q + \xi \times \dot{q}$ and
    return $q \times (\cdots \ddot{q} \cdots) = q \times \tau$, an equation
    in $\ddot{q}$.
    \geomech{} varies the Lagrangian written in $(q, \omega)$, the state used
    by geometric controllers~\cite{lee2010geometric, sreenath2013geometric},
    estimators~\cite{kotaru2019variation} and Lie-group integrators.
    This needs the variation~\eqnref{eq:s2_var_omega} of $\omega$ with its
    normal part whenever $\partial L / \partial \omega$ has a component
    along $q$ (Remark~\ref{rem:gyro}).
    An equation in $\ddot{q}$ can be rewritten in $\dot{\omega}$
    with~\eqnref{eq:qddot}, so the difference lies in which Lagrangians the
    derivation handles, not in the form of the output.
  \item \textit{Manifolds.} \geomech{} also represents the circle $\Sone$, as a unit
    vector with its own variation (\secref{sec:s1}), so a planar joint, a
    reaction wheel or a solar-array hinge needs no angle.
  \item \textit{Number of bodies.} Every system of Bittner and
    Sreenath~\cite{bittner2020symbolic} has a fixed number of bodies.
    \geomech{} also derives the equation of the $i$-th body of a system with
    a symbolic number of bodies (\secref{sec:indexed}).
  \item \textit{After the derivation.} \geomech{} splits the equations into
    the standard form~\eqnref{eq:standard_form}, computes the
    variation-based linearization~\eqnref{eq:vbl}, generates NumPy and
    CasADi code and integrates it on the Lie group, so that the 35 LQR
    examples of \secref{sec:control} use only the output of the library.
  \item \textit{Verification.} Every library equation is checked numerically against
    the Euler--Lagrange equations of the same Lagrangian, every model
    against an independent model, and the rewrite passes by a fuzzer on random
    typed trees
    (\secref{sec:verification}).
  \item \textit{Systems.} The catalog (\secref{sec:library_table}) includes
    seven of the eight systems of~\cite{bittner2020symbolic}: the spherical,
    double spherical, rigid and double rigid pendulums, the quadrotor with a
    suspended load, and the three-link walker in its stance and flight
    phases.
    The printed equations of the walker are compared numerically: those of
    the stance phase agree, and those of the flight phase differ in the
    $\ddot{x}$ terms; ours pass the numerical check and the comparison with
    the independent model of the walker.
    The pendulums and the quadrotor are compared with Lee
    et~al.~\cite{lee2018global} and~\cite{sreenath2013geometric}.
    The catalog does not include the reaction mass pendulum.
    For that system~\cite{bittner2020symbolic} prints the equations but not
    the Lagrangian, and the printed equations do not follow from the bodies
    it names: two terms have the opposite sign and the terms of the varying
    inertia are missing, so we could not model it without guessing.
\end{enumerate}

\textit{Symbolic multibody tools.}
SymPy mechanics~\cite{gede2013constrained, meurer2017sympy} derives equations
of motion with Kane's or Lagrange's method in generalized coordinates and
supports features that our library lacks, including kinematic constraints
and a general computer algebra system.
An attitude in SymPy mechanics is described by angles, by the components of
a quaternion, or by a direction cosine matrix whose entries are functions of
the generalized coordinates (\code{orient\_explicit}), so the resulting
equations either have singularities or require the unit-norm or
orthogonality constraint to be imposed separately.
We derived four entries with SymPy's Lagrange method in angles, from the
same Lagrangian and parameters (Table~\ref{tab:sympy}).
Away from the singularities, the accelerations of the two models agree to
rounding error at 20 random states, and \geomech{} derives these entries
about 20 to 113 times faster, with 3 to 18 printed terms per model against
SymPy's 13 to 101.
The SymPy times and term counts are for its unsimplified output; its
\code{simplify()} takes a further 0.23 to 4.4\,s and shortens the output.
A term of \geomech{} is a vector term, and a term of SymPy a scalar one.
The SymPy mass matrices are singular where the angles are, at the poles of
the spherical angles and at the singular attitudes of the Euler angles,
which include the upright equilibrium of the heavy top.
Their condition number grows as the inverse square of the distance to the
singular angle and reaches $10^{10}$ to $4 \times 10^{10}$ at $10^{-5}$\,rad
(Table~\ref{tab:sympy}), so the SymPy accelerations there can lose up to
ten digits; for the free body they are off by $2.6 \times 10^{-2}$.
At the same physical states, the mass matrices of \geomech{}, with each
$\Sph$ row block projected and $\sigma qq^T$ added as in \secref{sec:vbl}
(the matrix that the simulator solves), keep condition numbers below 8.
\begin{table}[t]
\centering
\caption{SymPy mechanics against \geomech{} on four entries: SymPy
  coordinates, determinant of the SymPy mass matrix up to a positive factor,
  derivation times
  (medians of 3, same machine and run), and condition number of the SymPy
  mass matrix at $10^{-5}$\,rad from the singular angle.}
\label{tab:sympy}
\footnotesize
\setlength{\tabcolsep}{2.5pt}
\begin{tabular}{@{}llcccc@{}}
\toprule
Entry & Coord. & $\det$ & SymPy & \geomech{} & cond \\
\midrule
Sph.\ pend. & $(\theta,\varphi)$ & $\sin^2\theta$ & \sbSphTSympy & \sbSphTGeomech & $1.0 \times 10^{10}$ \\
Double sph. & $(\theta_i,\varphi_i)$ & $\sin^2\theta_1 \sin^2\theta_2$ & \sbDblSphTSympy & \sbDblSphTGeomech & $1.7 \times 10^{10}$ \\
Heavy top & ZXZ & $\sin^2\theta$ & \sbTopTSympy & \sbTopTGeomech & $2.0 \times 10^{10}$ \\
Free body & ZYX & $\cos^2\theta$ & \sbFreeTSympy & \sbFreeTGeomech & $4.2 \times 10^{10}$ \\
\bottomrule
\end{tabular}
\end{table}
SymPy remains the more general tool, with any coordinates, constraints and
Kane's method, and its output is a scalar system of equations that any
numerical backend can use.
The Robotics Toolbox for Python~\cite{corke2021not} and the
product-of-exponentials formulation~\cite{lynch2017modern} describe the
kinematics of serial chains on $\mathrm{SE}(3)$ and compute their dynamics
in joint coordinates.
Our library works with $R$ and $q$ directly and returns the equations in the
compact vector form used in geometric control~\cite{lee2010geometric,
sreenath2013geometric}.

\textit{Numerical dynamics libraries.}
Drake~\cite{drake}, Pinocchio~\cite{carpentier2019pinocchio},
MuJoCo~\cite{todorov2012mujoco} and RBDL~\cite{felis2017rbdl} evaluate the
dynamics of rigid-body trees with recursive algorithms, and they handle
large robots,
contact and constraints that \geomech{} does not.
Pinocchio computes derivatives in the tangent space without a
chart~\cite{carpentier2018analytical}, and Crocoddyl uses them for optimal
control on the state manifold~\cite{mastalli2020crocoddyl}.
They answer a different question.
They evaluate the dynamics and its derivatives at a given state, while
\geomech{} returns the closed-form symbolic equations and linearization blocks in
$(q, \omega, R, \Omega)$, which can be inspected, compared with the literature
and differentiated along a trajectory.
The two are complementary, and the code generated by \geomech{} for
CasADi~\cite{andersson2019casadi} can be used in the same optimal-control
pipelines as these libraries.

\section{Limitations and Future Work}
\label{sec:limitations}

\geomech{} derives systems on $\RealR$, $\RealR^3$, $\Sone$, $\Sph$,
$\SOthree$ and their products only.
A joint angle is a point of $\Sone$, a unit vector, and the expression trees
have no trigonometric functions, so a model written with angles, such as a
planar manipulator in joint coordinates, has to be rewritten with points of
$\Sone$ first.
This leaves out several classes of systems that the library cannot derive:
(i) systems with constraints beyond the manifold, such as a ball or a disk
rolling without slipping~\cite{bloch2003nonholonomic}, a cable wound on a
pulley of finite radius (the pulley load of the library assumes a small
radius~\cite{zeng2019pulley}), or closed kinematic chains;
(ii) contact and impacts, and flexible bodies other than chains of rigid
links.
In particular, the biped and the three-link walker of the library model
only the continuous single-support phase.
A walking model needs the foot impacts and the switch of the stance leg,
i.e., a hybrid model~\cite{westervelt2003hybrid, westervelt2007feedback},
which the library does not provide.
Holonomic constraints between configuration variables have to be eliminated
by hand before the Lagrangian is given to \geomech{}, or imposed on the
derived equations outside the library with multipliers, as for the hinges
and gears of the six-joint arm.
Parameters that vary in time in a prescribed way are supported by the
derivation but not yet by the linearization.
Dissipative forces enter through the virtual work, as for the damper of the
elastic cable, which is off by default so that its LQR example is that of
the undamped model.
The user writes the Lagrangian, including the forward kinematics of the
points that enter it, and the virtual work.
The engine varies point expressions such as $x_Q = x_L - lq$ itself, but
the choice of the point at which a force acts is the user's.
The numerical check uses the same $\var W$ as the derivation, so an error in
$\var W$ is caught only by the independent model of the library entries.
\geomech{} derives Lagrangian equations only, without reduced or Hamiltonian
forms, and the printed equations of an unrolled chain grow roughly as the
cube of the number of coupled links, and the derivation time faster
(Table~\ref{tab:scaling}).

The simplifier does not always reach the most compact form, which
equality saturation~\cite{tate2009equality, willsey2021egg} might address.
On $\Sph$ it leaves terms parallel to $q$ in the equations, and it does not
canonicalize terms that are equal only on the constraint set, such as the
triple cross products of \secref{sec:quad_load}, which the BAC--CAB rule
$a \times (b \times c) = b(a \cdot c) - c(a \cdot b)$ and
$q \cdot \omega = 0$ reduce to a single term.
The printed equations of the larger systems are therefore longer than their
hand-simplified forms in Appendix~\ref{sec:appendix}.
The numerical check has a finite resolution.
A term that is small compared with the rest of the equation can be wrong
without being detected, for instance when one parameter is several orders of
magnitude larger than the others.
The check is therefore run with parameters of order one.

The derivation for a symbolic number of bodies has its own limits: all
families of a model share one size $n$, a member cannot be indexed by
$i - 1$, and the standard form, the linearization and the code generator
work on a model instantiated for a given $n$.

As part of future work, we would like to address some of these limitations,
such as (i) configuration variables on general Lie groups, (ii) holonomic
and nonholonomic constraints through the Lagrange--d'Alembert principle,
(iii) a projection of the $\Sph$ equations onto $\TqSph$ during
simplification, (iv) the linearization of a model with a symbolic number of
bodies before it is instantiated, (v) hybrid models with impacts, so that
the walkers of the library can walk, and (vi) a comparison of derivation
time and output size with SymPy mechanics on more systems than those of
Table~\ref{tab:sympy}.
We also plan to generate variational
integrators~\cite{marsden2001discrete, lee2007lie} from the same
Lagrangians.

\section{Conclusion}
\label{sec:conclusion}

We have presented \geomech, a Python library that derives coordinate-free
equations of motion on products of $\RealR$, $\RealR^3$, $\Sone$, $\Sph$ and
$\SOthree$ by applying the Lagrange--d'Alembert principle symbolically.
We implemented the derivation as named rewrite rules on immutable typed
expression trees.
We automated the derivation with the full variation of the angular
velocity on $\Sph$ of Lee et~al., so that Lagrangians written in the angular
velocities, including gyroscopic ones, are varied correctly, and included
the circle $\Sone$ as a unit vector, so that planar joints need no angles.
We extended the derivation to systems with a symbolic number of bodies.
For these, we derived the equation of the $i$-th body once for every $n$.
We computed the variation-based linearization of the equations along a
trajectory, and generated NumPy and CasADi code for the equations and
their linearization.
We verified the derived equations with a finite-difference Euler--Lagrange
check, with the closed-form results of Lee et~al., and with the equations
of the papers that introduced the aerial systems and the walker.
We checked the Lagrangian and virtual work of each system against an
independent model, tested the rewrite passes with a fuzzer, and guarded the
equations against regressions with stored reference outputs.
We derived the equations of motion of 38 systems and of five models with a
symbolic number of bodies, from the planar pendulum to spacecraft with solar
arrays, a three-dimensional biped and a three-link walker, quadrotors with
loads on cables and pulleys and teams carrying rigid bodies and hoses, a
floating humanoid, a hand and a six-joint arm, and compared them with the
published equations where they exist.
We presented them as a catalog in Appendix~\ref{sec:appendix}.
We designed LQR controllers from the variation-based linearization for an
equilibrium of each of the 34 library systems other than the three robots
and the walker in flight, which has no equilibrium (35 examples, with a
second start of the cart with a spherical pendulum), and for two
tracking problems.
We simulated them with the generated nonlinear models on the manifold.
We reported the linearization with an unstable uncontrollable mode, the
spacecraft whose uncontrollable modes are at zero, and the modes that are
only lightly damped.
Finally, we compared \geomech{} with symbolic and numerical dynamics tools.

\flushbottom
\setlength{\parskip}{0pt plus 2pt}
\setlength{\textfloatsep}{10pt plus 6pt minus 2pt}
\setlength{\floatsep}{8pt plus 6pt minus 2pt}
\setlength{\intextsep}{8pt plus 6pt minus 2pt}
\setcounter{topnumber}{4}\setcounter{bottomnumber}{3}\setcounter{totalnumber}{6}
\renewcommand{\topfraction}{0.9}\renewcommand{\bottomfraction}{0.8}
\renewcommand{\textfraction}{0.07}\renewcommand{\floatpagefraction}{0.85}
\newcommand{\builder}[1]{\par\nopagebreak}
\newcommand{\compared}[1]{\ifcsname cw@#1\endcsname\par\textit{Compared with:}
  \csname cw@#1\endcsname.\par\fi}
\newcommand{\cw}[2]{\expandafter\def\csname cw@#1\endcsname{#2}}
\cw{point_mass}{\cite[(3.21)]{lee2018global}, by reading}
\cw{planar_pendulum}{\cite[(4.33)]{lee2018global}}
\cw{double_planar_pendulum}{\cite[(4.62)]{lee2018global} with the correction above}
\cw{spherical_pendulum}{\cite[(5.38)]{lee2018global}}
\cw{particle_on_rotating_sphere}{\cite[(5.43)]{lee2018global}}
\cw{double_spherical_pendulum}{\cite[(5.71)]{lee2018global}}
\cw{n_link_spherical_chain}{\cite[(5.17)]{lee2018global} for every $n$ instantiated, and (5.71) for $n = 2$}
\cw{free_rigid_body}{\cite[(6.16)]{lee2018global}}
\cw{heavy_top}{\cite[(6.20)]{lee2018global} with $\rho_0 = -l e_3$}
\cw{rigid_pendulum}{\cite[(6.20)]{lee2018global} with $\rho_0 = -\rho$}
\cw{rigid_body}{\cite[(7.39)--(7.40)]{lee2018global}}
\cw{spacecraft_reaction_wheels}{\cite[(9.61)--(9.62)]{lee2018global}}
\cw{spacecraft_reaction_wheels_s1}{\cite[(9.61)--(9.62)]{lee2018global}}
\cw{quadrotor}{\cite[(2)--(5)]{lee2010geometric} with $e_3$ reversed}
\cw{quadrotor_suspended_load}{\cite[(6), (8), (10), (11)]{sreenath2013geometric}}
\cw{quadrotor_elastic_load}{\cite[(9), (11), (13), (14)]{kotaru2017dynamics}}
\cw{quadrotor_flexible_cable}{\cite[(1)--(5)]{kotaru2018differential} for $n = 1, 3, 5$}
\cw{multi_quadrotor_point_mass}{\cite[(5)--(7)]{lee2013geometric} for $n = 1, \ldots, 6$}
\cw{multi_quadrotor_rigid_load}{\cite{wu2014geometric, lee2018geometric} for $n = 1, \ldots, 4$}
\cw{multi_quadrotor_hose}{\cite[(4)--(6), (14)]{kotaru2020multiple}}
\cw{quadrotor_offset_load}{\cite[(7)--(11)]{zeng2019geometric}}
\cw{quadrotor_pulley_load}{\cite[(8), (10)--(13)]{zeng2019pulley}}
\cw{three_link_walker}{\cite[Table~3]{bittner2020symbolic}}
\cw{three_link_walker_flight}{\cite[Table~3]{bittner2020symbolic}, the link equations as printed at $\ddot{x} = 0$}
\cw{three_quadrotor_hose}{\cite[(5), (6), (14)]{kotaru2020multiple}}
\newcommand{\ixbuilder}[1]{\par\nopagebreak}
\let\appsubsubsection\subsubsection
\renewcommand{\subsubsection}{\appsubsubsection}
\newcommand{\snap}[1]{\compared{#1}\input{sim/entry_figs/#1.tex}}
\newcommand{\lqr}[2]{\textit{LQR:} #2 (Table~\ref{tab:control}).
  \IfFileExists{sim/control/lqr_#1.tex}{\input{sim/control/lqr_#1.tex}}{\par}}
\appendices
\section{The Gyroscopic Term on $\Sph$}
\label{sec:app_gyro}

Remark~\ref{rem:gyro} of \secref{sec:s2} states that dropping the normal
part of $\var\omega$ gives wrong equations, i.e., equations that depend on
how $L$ is written, when $\partial L / \partial \omega$ has a component
along $q$, as for a gyroscopic term $c \cdot \omega$, and that \geomech{}
therefore uses the full variation.
This appendix derives that error and checks it independently of the
variation~\eqnref{eq:s2_var_omega}.
Write $p = \partial L / \partial \omega$.
The tangential rule replaces $\var\omega$ by $\Proj{q}\var\omega$, which
changes the integrand $p \cdot \var\omega$ by
$-(q \cdot p)(q \cdot \var\omega) = (q \cdot p)\,(q \times \omega) \cdot \xi$,
using $qq^T\var\omega = -\omega \times \xi$.
The error is zero exactly when $p$ has no component along $q$.

Consider a gyroscopic term $c \cdot \omega$ in $L$, with $c$ constant.
With~\eqnref{eq:s2_var_omega} and integration by parts,
\begin{equation*}
  \int c \cdot \var\omega\, dt
  = \int \xi \cdot (2\, \omega \times c)\, dt,
\end{equation*}
whereas the tangential rule gives $\xi \cdot (\omega \times c)$.
Thus, the coefficient of the velocity-product term is halved.
The two differ by $\Proj{q}(\omega \times c) = (q \cdot c)\,\omega \times q$,
the error above with $p = c$.

The factor 2 can be checked without~\eqnref{eq:s2_var_omega}.
On the constraint set, $c \cdot \omega = (c \times q) \cdot \dot{q}$.
This is the coupling of a charge to the vector potential $A(q) = c \times q$,
with $\nabla \times A = 2c$.
The Lorentz-type force $2\,\dot{q} \times c$ gives the coefficient
$2(q \cdot c)\,\dot{q}$ of $\xi$, which is $\Proj{q}(2\,\omega \times c)$.
Coriolis terms in a rotating frame have this form, as for the particle on a
rotating sphere (Appendix~\ref{sec:appendix}).

\section{Catalog of Equations of Motion}
\label{sec:appendix}

This appendix lists every system of the library (Table~\ref{tab:systems}).
An entry gives the configuration space, Lagrangian, virtual work and
equations of motion of the system, and its LQR example
(\secref{sec:control}).
Each entry with an LQR example shows the time series of that example; its
snapshots show the same closed-loop run, except where the caption says
otherwise (an unforced run, a slew under a PD law, or an LQR transfer
between other states).
The poses are drawn on top of each other, the earlier ones paler, and a red
curve traces the path of a point of the system; where the bodies are large
compared with their motion or only rotate, the poses are drawn apart instead,
as the caption says.
The walker in flight has no equilibrium and so no LQR example.
The three robots have none either, and their equations, 33, 17 and 24
scalar equations in coordinates before the joint constraints, are too long
to print.
Appendix~\ref{sec:app_indexed} gives the five models with a symbolic number
of bodies, and Table~\ref{tab:verification} the derivation time and the
numerical check of every entry.

The equations are equivalent forms of the derived equations,
rearranged by hand for readability.
A script compares every displayed equation
with the derived one at five random admissible states, at the default
parameters and at random ones, for the sizes stated.
It computes the relative error $\max|a - b| / \max(1, \max|b|)$, with $b$
the displayed form, and fails above $10^{-12}$.
These display checks use the sizes stated in the entries; the numerical
check of Table~\ref{tab:verification} and the comparisons with the source
papers use the sizes stated there.
The worst over all entries is $9.5 \times 10^{-15}$.
Every entry is checked against its Lagrangian by the numerical check and
against an independent model of its bodies (\secref{sec:verification}).
An entry that also has published equations names them under
\textit{Compared with}: the published equation is coded and compared
numerically with the derived one at random admissible states, except for
the point mass, compared by reading.
An entry without that line has no published closed form.
An equation displayed as a nonzero multiple of the derived coefficient, such
as the cable equation divided by its length, is compared after scaling by
that factor.
Every equation of an $\Sph$ variable is read after $\Proj{q}$
(\secref{sec:lda}), and $\ddot{q}$ and $\frac{d^2}{dt^2}(Rr)$ are the
shorthands~\eqnref{eq:qddot} and~\eqnref{eq:body_acc}.
Gravity acts along $-e_3$, a moment $M$ on $R$ is in the body frame and enters
as $\eta \cdot M$, a moment $\tau$ on $q \in \Sph$ enters as
$\xi \cdot \tau$, and a torque $\tau$ on
$q \in \Sone$ enters as $\gamma\, \tau$.

\begin{table*}[t]
\centering
\caption{Derivation and numerical check of every catalog entry.
  Time: median wall time of the derivation over three runs (Python 3.12,
  one core of an Intel i9-12900K); terms: additive terms of the derived
  equations; check: relative error of the numerical check
  (\secref{sec:verification}) at random states.
  Parametric entries are at their default size, $n = 3$.
  Below the line, the models with a symbolic number of bodies: the time of
  the indexed derivation, done once for every $n$, and the largest
  check error of the equations instantiated for $n = 1, \ldots, 6$.
  $^\ast$As in Table~\ref{tab:systems}: the arm has 24 coordinates, and 6
  degrees of freedom once its hinge and gear constraints are added.}
\label{tab:verification}
\footnotesize
\setlength{\tabcolsep}{4pt}
\begin{tabular}{@{}llrrrr@{}}
\toprule
Entry & Configuration space & DOF & time [s] & terms & check \\
\midrule
Point mass & $\RealR^3$ & 3 & 0.001 & 2 & $4.9 \times 10^{-9}$ \\
Mass on a spring & $\RealR$ & 1 & 0.001 & 3 & $4.3 \times 10^{-9}$ \\
Planar pendulum & $\Sone$ & 1 & 0.001 & 3 & $2.2 \times 10^{-9}$ \\
Double planar pendulum & $\Sone \times \Sone$ & 2 & 0.008 & 12 & $2.3 \times 10^{-8}$ \\
Cart with a planar pendulum & $\RealR \times \Sone$ & 2 & 0.007 & 10 & $3.9 \times 10^{-8}$ \\
Spherical pendulum & $\Sph$ & 2 & 0.001 & 3 & $2.3 \times 10^{-8}$ \\
Particle on a rotating sphere & $\Sph$ & 2 & 0.005 & 8 & $8.0 \times 10^{-9}$ \\
Double spherical pendulum & $\Sph \times \Sph$ & 4 & 0.018 & 18 & $3.3 \times 10^{-8}$ \\
$n$-link spherical chain & $(\Sph)^n$ & 6 & 0.057 & 55 & $1.0 \times 10^{-7}$ \\
Elastic spherical pendulum & $\RealR \times \Sph$ & 3 & 0.004 & 10 & $2.2 \times 10^{-8}$ \\
Cart with a spherical pendulum & $\RealR \times \Sph$ & 3 & 0.009 & 13 & $2.2 \times 10^{-8}$ \\
Free rigid body & $\SOthree$ & 3 & 0.001 & 3 & $4.8 \times 10^{-9}$ \\
Heavy top & $\SOthree$ & 3 & 0.002 & 4 & $9.2 \times 10^{-9}$ \\
Rigid pendulum & $\SOthree$ & 3 & 0.002 & 4 & $3.4 \times 10^{-9}$ \\
Double rigid pendulum & $\SOthree \times \SOthree$ & 6 & 0.020 & 25 & $5.9 \times 10^{-8}$ \\
$n$-link rigid chain & $(\SOthree)^n$ & 9 & 0.064 & 69 & $2.9 \times 10^{-8}$ \\
Two rigid bodies joined by a ball joint & $\RealR^3 \times \SOthree \times \SOthree$ & 9 & 0.031 & 39 & $3.9 \times 10^{-8}$ \\
Rigid body & $\RealR^3 \times \SOthree$ & 6 & 0.003 & 6 & $2.8 \times 10^{-8}$ \\
Spacecraft with reaction wheels & $\SOthree \times \RealR^3$ & 6 & 0.014 & 23 & $5.1 \times 10^{-8}$ \\
Spacecraft with wheel angles on $\Sone$ & $\SOthree \times (\Sone)^3$ & 6 & 0.014 & 23 & $6.4 \times 10^{-8}$ \\
Spacecraft with solar arrays & $\SOthree \times (\Sone)^{5}$ & 8 & 0.047 & 61 & $1.7 \times 10^{-8}$ \\
Biped in single support & $\SOthree \times \SOthree$ & 6 & 0.050 & 44 & $3.3 \times 10^{-8}$ \\
Three-link walker & $(\Sph)^3$ & 6 & 0.043 & 32 & $4.0 \times 10^{-8}$ \\
Three-link walker in flight & $\RealR^3 \times (\Sph)^3$ & 9 & 0.081 & 68 & $4.8 \times 10^{-8}$ \\
Quadrotor & $\RealR^3 \times \SOthree$ & 6 & 0.003 & 6 & $4.2 \times 10^{-8}$ \\
Quadrotor with an offset center of mass & $\RealR^3 \times \SOthree$ & 6 & 0.010 & 15 & $8.7 \times 10^{-9}$ \\
Quadrotor with a suspended load & $\RealR^3 \times \SOthree \times \Sph$ & 8 & 0.014 & 17 & $4.0 \times 10^{-8}$ \\
Quadrotor with a load on an elastic cable & $\RealR^3 \times \SOthree \times \RealR \times \Sph$ & 9 & 0.027 & 28 & $7.7 \times 10^{-8}$ \\
Quadrotor with a load hung from an offset & $\RealR^3 \times \SOthree \times \Sph$ & 8 & 0.033 & 37 & $5.4 \times 10^{-8}$ \\
Quadrotor with a load on a pulley & $\RealR^3 \times \SOthree \times \RealR \times \Sph$ & 9 & 0.027 & 28 & $1.3 \times 10^{-7}$ \\
Quadrotor with a flexible cable & $\RealR^3 \times \SOthree \times (\Sph)^n$ & 12 & 0.120 & 100 & $1.5 \times 10^{-7}$ \\
$n$ quadrotors carrying a point mass & $\RealR^3 \times (\SOthree \times \Sph)^n$ & 18 & 0.060 & 47 & $9.1 \times 10^{-8}$ \\
$n$ quadrotors carrying a rigid body & $\RealR^3 \times \SOthree \times (\SOthree \times \Sph)^n$ & 21 & 0.154 & 109 & $1.5 \times 10^{-7}$ \\
Two quadrotors carrying a hose & $\RealR^3 \times (\Sph)^n \times \SOthree \times \SOthree$ & 15 & 0.216 & 165 & $1.8 \times 10^{-7}$ \\
Three quadrotors carrying a hose & $\RealR^3 \times (\Sph)^{4} \times (\SOthree)^3$ & 20 & 0.532 & 332 & $1.3 \times 10^{-7}$ \\
Floating humanoid & $\RealR^3 \times (\SOthree)^{10}$ & 33 & 1.160 & 537 & $2.8 \times 10^{-7}$ \\
Hand with five digits & $\RealR^3 \times (\Sone)^{14}$ & 17 & 0.743 & 253 & $1.9 \times 10^{-7}$ \\
Six-joint arm & $(\SOthree)^{6} \times \RealR^{6}$ & 6$^\ast$ & 1.181 & 582 & $1.5 \times 10^{-7}$ \\
\midrule
Spherical chain & $(\Sph)^n$ & $2n$ & 0.010 & -- & $1.7 \times 10^{-7}$ \\
Rigid chain & $(\SOthree)^n$ & $3n$ & 0.035 & -- & $6.0 \times 10^{-8}$ \\
Quadrotor, flexible cable & $\RealR^3 \times \SOthree \times (\Sph)^n$ & $6 + 2n$ & 0.023 & -- & $1.9 \times 10^{-7}$ \\
$n$ quadrotors, point mass & $\RealR^3 \times (\SOthree \times \Sph)^n$ & $3 + 5n$ & 0.014 & -- & $1.9 \times 10^{-7}$ \\
$n$ quadrotors, rigid body & $\RealR^3 \times \SOthree \times (\SOthree \times \Sph)^n$ & $6 + 5n$ & 0.038 & -- & $3.3 \times 10^{-7}$ \\
\bottomrule
\end{tabular}
\end{table*}

\subsubsection{Point mass}
\builder{point_mass}
Configuration $x \in \RealR^3$ (3 DOF), $L = \half m\, \dot{x} \cdot \dot{x}$,
$\var W = \var x \cdot F$,
\begin{equation}
  m\ddot{x} = F.
\end{equation}
This is the forced Euler--Lagrange equation on $\RealR^3$~\cite[(3.21)]{lee2018global}.

\compared{point_mass}
\begin{figure}[!htb]
\captionsetup{justification=raggedright, singlelinecheck=false}
\centering
\includegraphics[width=0.9\columnwidth,height=2.2cm,keepaspectratio]{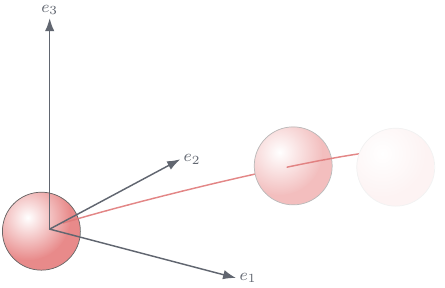}\\[2pt]
\pgfplotsset{lqrplot/.append style={width=0.74\columnwidth}}
\begin{tikzpicture}
\begin{groupplot}[group style={group size=1 by 2, vertical sep=0.2cm, xticklabels at=edge bottom, xlabels at=edge bottom}, lqrplot, xmax=8]
\nextgroupplot[ylabel={error}]
\addplot[no marks, kcblue, thick] table[x=t, y=pos] {sim/control/hist_point_mass_hold.dat}; \addlegendentry{position (m)}
\nextgroupplot[ylabel={$\|u - u_\mathrm{eq}\|_\infty$}, xlabel={$t$ [s]}]
\addplot[no marks, kcgrey, thick] table[x=t, y=uf] {sim/control/hist_point_mass_hold.dat}; \addlegendentry{force (N)}
\end{groupplot}
\end{tikzpicture}
\caption{Point mass, hold: LQR example of Table~\ref{tab:control}. Top: the closed-loop run, poses at $t = 0, 0.93, 4.05$\,s, earlier ones paler. Bottom: norms of the errors and of the input deviation $u - u_\mathrm{eq}$.}
\label{fig:entry_point_mass}
\end{figure}
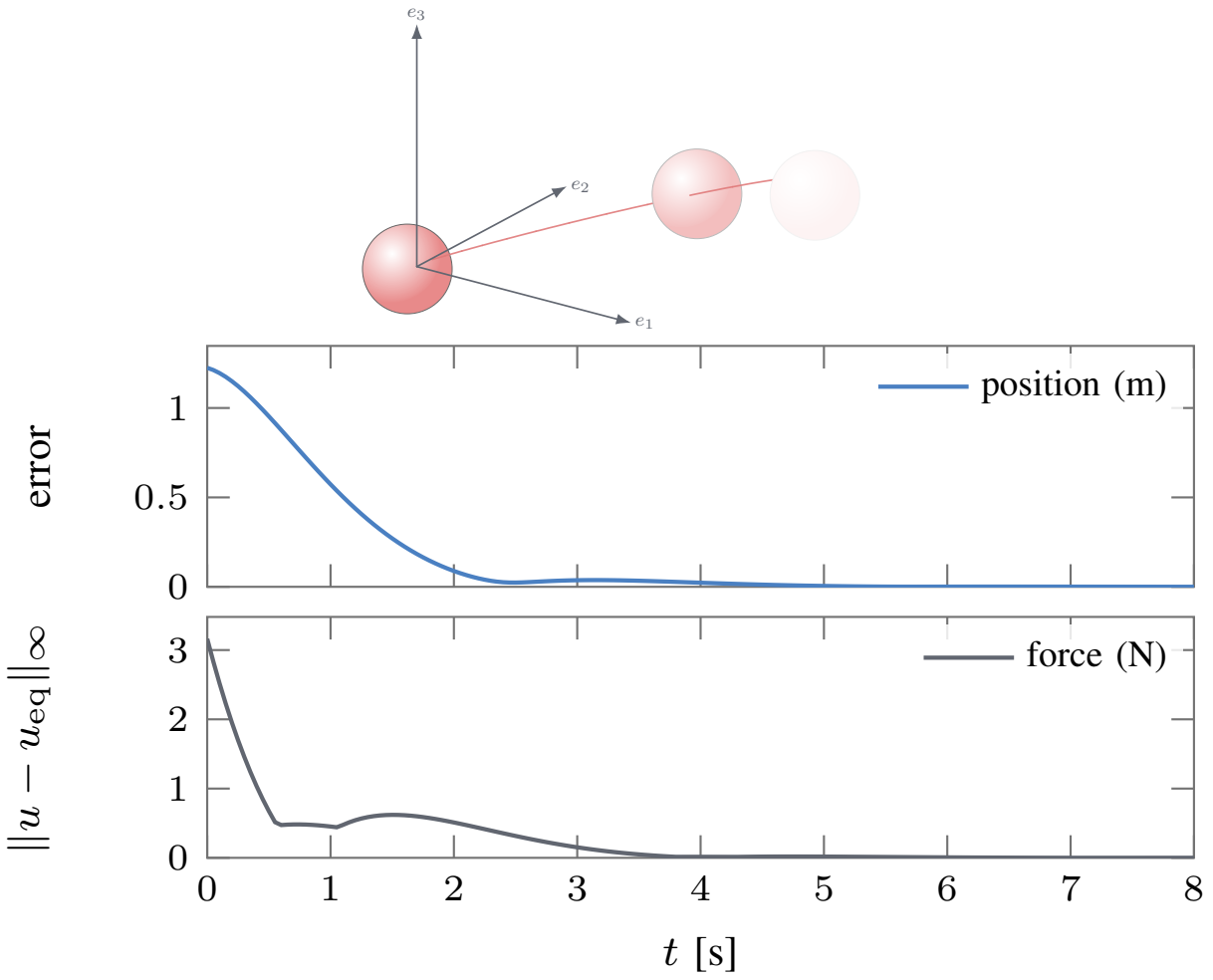

\lqr{point_mass_hold}{hold at the origin}

\subsubsection{Mass on a spring}
\builder{spring_mass}
Configuration $x \in \RealR$ (1 DOF),
$L = \half m \dot{x}^2 - \half k x^2$, $\var W = \var x\, f$,
\begin{equation}
  m\ddot{x} + kx = f.
\end{equation}

\compared{spring_mass}
\begin{figure}[!htb]
\captionsetup{justification=raggedright, singlelinecheck=false}
\centering\pgfplotsset{lqrplot/.append style={width=0.74\columnwidth}}
\begin{tikzpicture}
\begin{groupplot}[group style={group size=1 by 2, vertical sep=0.2cm, xticklabels at=edge bottom, xlabels at=edge bottom}, lqrplot, xmax=8]
\nextgroupplot[ylabel={error}]
\addplot[no marks, kcblue, thick] table[x=t, y=pos] {sim/control/hist_spring_mass_rest.dat}; \addlegendentry{position (m)}
\nextgroupplot[ylabel={$\|u - u_\mathrm{eq}\|_\infty$}, xlabel={$t$ [s]}]
\addplot[no marks, kcgrey, thick] table[x=t, y=uf] {sim/control/hist_spring_mass_rest.dat}; \addlegendentry{force (N)}
\end{groupplot}
\end{tikzpicture}
\caption{Mass on a spring, rest: LQR example of Table~\ref{tab:control}. The norms of the errors and of the input deviation $u - u_\mathrm{eq}$.}
\label{fig:entry_spring_mass}
\end{figure}
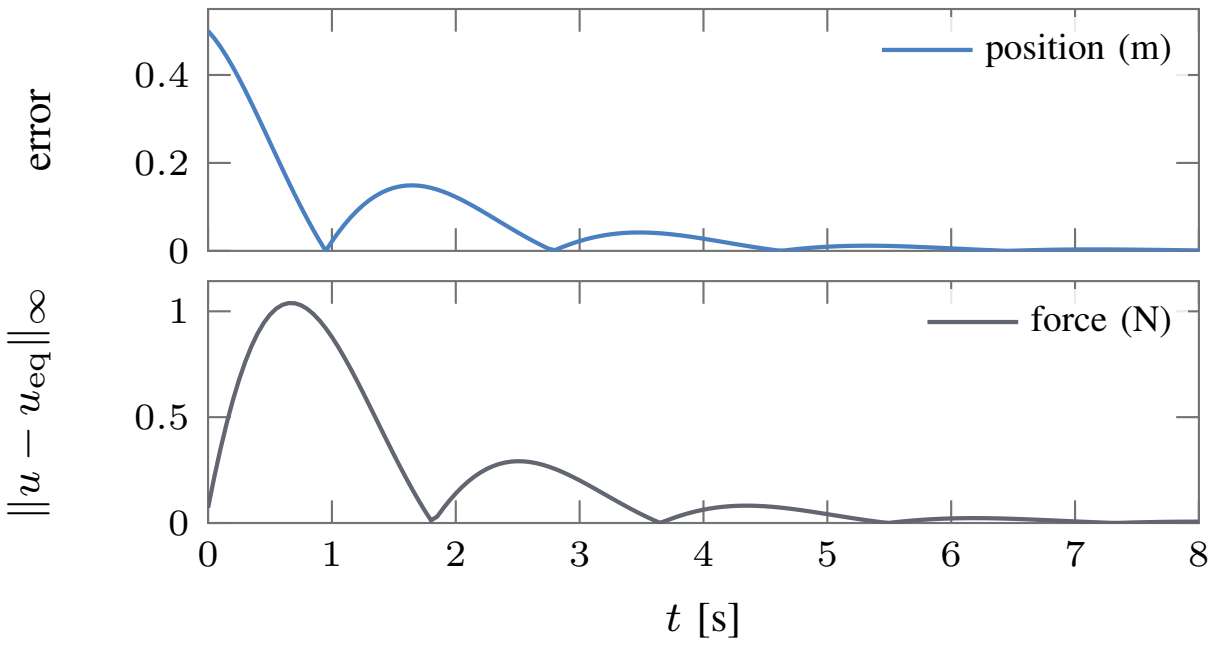

\lqr{spring_mass_rest}{rest at $x = 0$}

\subsubsection{Planar pendulum}
\builder{planar_pendulum}
A pendulum of mass $m$ and length $l$ swinging in the vertical plane normal
to $e_2$, with a torque $\tau$ about the pivot.
Configuration $q \in \Sone$ with axis $e_2$ (1 DOF),
$L = \half m l^2 \omega^2 - mgl\, q \cdot e_3$, $\var W = \gamma\, \tau$,
\begin{equation}
  m l^2 \dot{\omega} + mgl\, e_3 \cdot (e_2 \times q) = \tau.
\end{equation}
With $q = (\sin\theta, 0, \cos\theta)$, $\omega = \dot{\theta}$ and the
equation reads $ml^2\ddot{\theta} - mgl \sin\theta = \tau$, with $\theta$
measured from the upright.

\compared{planar_pendulum}
\begin{figure}[!htb]
\captionsetup{justification=raggedright, singlelinecheck=false}
\begin{minipage}[c]{0.3\columnwidth}\centering
\includegraphics[width=\linewidth,height=4.6cm,keepaspectratio]{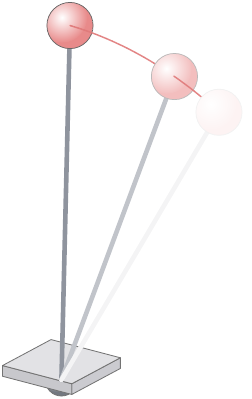}
\end{minipage}\hfill
\begin{minipage}[c]{0.68\columnwidth}\raggedleft
\pgfplotsset{lqrplot/.append style={width=0.74\linewidth}}
\begin{tikzpicture}
\begin{groupplot}[group style={group size=1 by 2, vertical sep=0.2cm, xticklabels at=edge bottom, xlabels at=edge bottom}, lqrplot, xmax=8]
\nextgroupplot[ylabel={error}]
\addplot[no marks, kcblue, thick] table[x=t, y=att] {sim/control/hist_planar_pendulum_inverted.dat}; \addlegendentry{attitude (rad)}
\nextgroupplot[ylabel={$\|u - u_\mathrm{eq}\|_\infty$}, xlabel={$t$ [s]}]
\addplot[no marks, kcgrey, thick] table[x=t, y=um] {sim/control/hist_planar_pendulum_inverted.dat}; \addlegendentry{moment (N\,m)}
\end{groupplot}
\end{tikzpicture}
\end{minipage}
\caption{Planar pendulum, inverted: LQR example of Table~\ref{tab:control}. Left: the closed-loop run, poses at $t = 0, 0.33, 1.44$\,s, earlier ones paler. Right: norms of the errors and of the input deviation $u - u_\mathrm{eq}$.}
\label{fig:entry_planar_pendulum}
\end{figure}
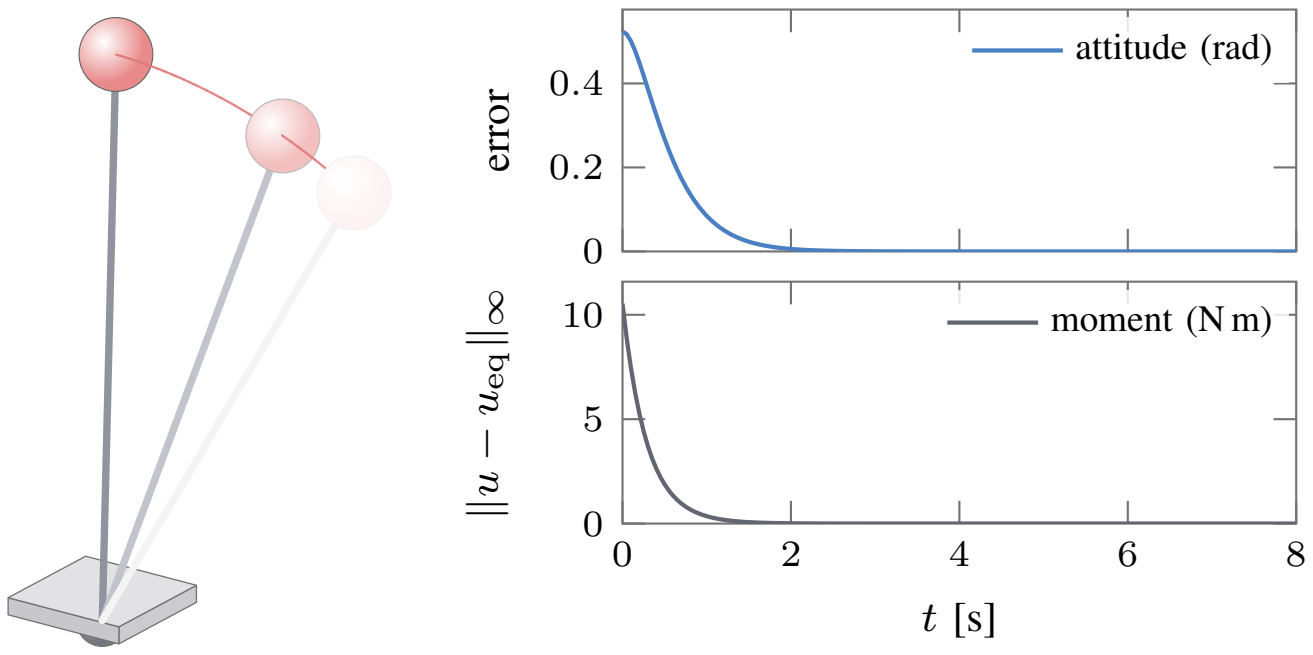

\lqr{planar_pendulum_inverted}{upright, $q = e_3$}

\subsubsection{Double planar pendulum}
\builder{double_planar_pendulum}
Two links of lengths $l_1, l_2$ with point masses $m_1, m_2$ at their ends,
in the plane normal to $e_2$, with joint torques $\tau_1, \tau_2$.
Configuration $(q_1, q_2) \in \Sone \times \Sone$ (2 DOF), the masses at
$x_1 = l_1 q_1$ and $x_2 = x_1 + l_2 q_2$,
$L = \sum_i (\half m_i \|\dot{x}_i\|^2 - m_i g\, e_3 \cdot x_i)$ and
$\var W = \gamma_1 \tau_1 + \gamma_2 \tau_2$.
With $c_{12} = q_1 \cdot q_2$ and $s_{12} = q_1 \cdot (e_2 \times q_2)$,
\begin{align}
  &(m_1 + m_2) l_1^2 \dot{\omega}_1 + m_2 l_1 l_2\, c_{12}\, \dot{\omega}_2
    + m_2 l_1 l_2\, s_{12}\, \omega_2^2 \nonumber \\
  &\quad + (m_1 + m_2) g l_1\, e_3 \cdot (e_2 \times q_1) = \tau_1, \\
  &m_2 l_1 l_2\, c_{12}\, \dot{\omega}_1 + m_2 l_2^2 \dot{\omega}_2
    - m_2 l_1 l_2\, s_{12}\, \omega_1^2 \nonumber \\
  &\quad + m_2 g l_2\, e_3 \cdot (e_2 \times q_2) = \tau_2.
\end{align}
These are~\cite[(4.62)]{lee2018global} with the velocity terms corrected.
As printed, (4.62) has $\omega_2(\omega_2 - \omega_1)$ and
$\omega_1(\omega_1 - \omega_2)$ in place of $\omega_2^2$ and $\omega_1^2$.
The term
$\half q_i^T S\, \partial/\partial q_i \big(\sum_{j,k} \omega_j q_j^T m_{jk}
q_k \omega_k\big)$ of $F_i$ in the general form~\cite[(4.14)]{lee2018global},
from which (4.62) follows, is set to zero there for constant $m_{jk}$, but it
does not vanish, since $q_j^T q_k$ depends on $q$; it cancels the
$-\omega_i \omega_j$ part.
The tests compare with the corrected form, that of the textbook double
pendulum.

\compared{double_planar_pendulum}
\begin{figure}[!htb]
\captionsetup{justification=raggedright, singlelinecheck=false}
\begin{minipage}[c]{0.3\columnwidth}\centering
\includegraphics[width=\linewidth,height=4.6cm,keepaspectratio]{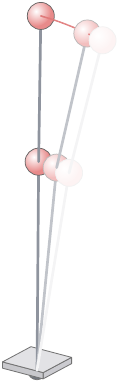}
\end{minipage}\hfill
\begin{minipage}[c]{0.68\columnwidth}\raggedleft
\pgfplotsset{lqrplot/.append style={width=0.74\linewidth}}
\begin{tikzpicture}
\begin{groupplot}[group style={group size=1 by 2, vertical sep=0.2cm, xticklabels at=edge bottom, xlabels at=edge bottom}, lqrplot, xmax=10]
\nextgroupplot[ylabel={error}]
\addplot[no marks, kcblue, thick] table[x=t, y=att] {sim/control/hist_double_planar_pendulum_inverted.dat}; \addlegendentry{attitude (rad)}
\nextgroupplot[ylabel={$\|u - u_\mathrm{eq}\|_\infty$}, xlabel={$t$ [s]}]
\addplot[no marks, kcgrey, thick] table[x=t, y=um] {sim/control/hist_double_planar_pendulum_inverted.dat}; \addlegendentry{moment (N\,m)}
\end{groupplot}
\end{tikzpicture}
\end{minipage}
\caption{Double planar pendulum, inverted: LQR example of Table~\ref{tab:control}. Left: the closed-loop run, poses at $t = 0, 0.41, 1.76$\,s, earlier ones paler. Right: norms of the errors and of the input deviation $u - u_\mathrm{eq}$.}
\label{fig:entry_double_planar_pendulum}
\end{figure}
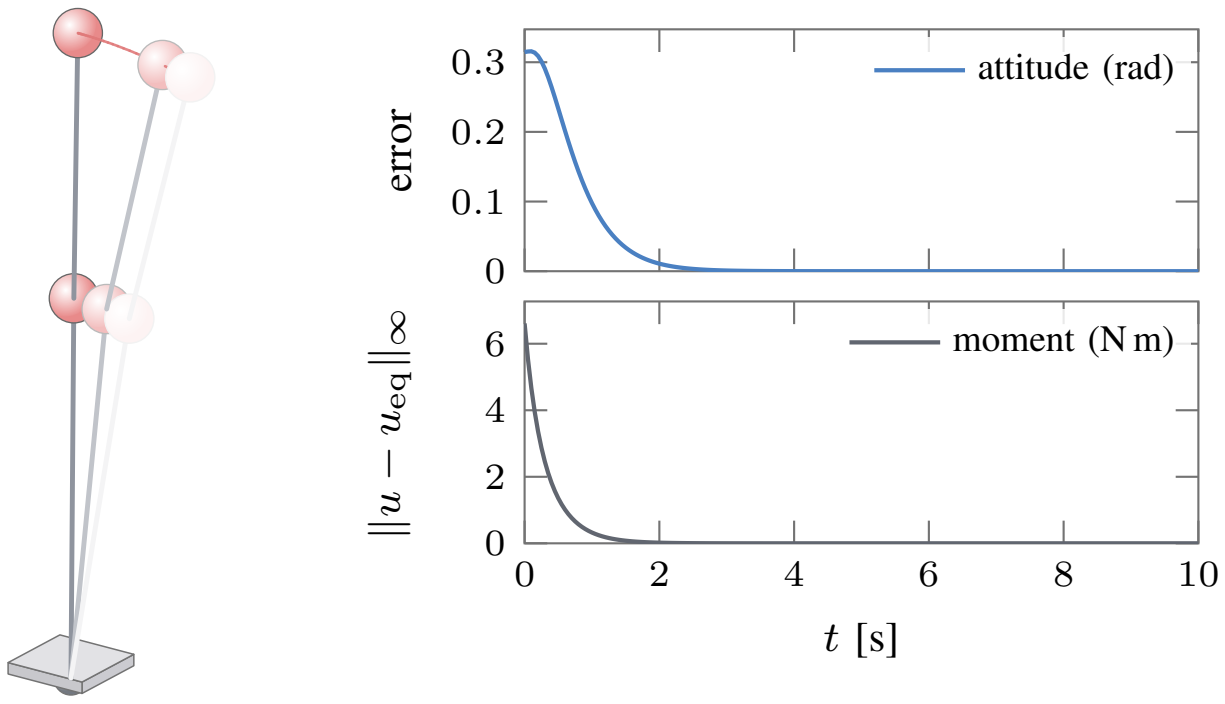

\lqr{double_planar_pendulum_inverted}{both links upright}

\subsubsection{Cart with a planar pendulum}
\builder{cart_planar_pendulum}
A cart of mass $m_c$ at $s e_c$ on a straight rail along the unit vector
$e_c$ ($e_1$ by default), which may be inclined as in the cart with a
spherical pendulum below, with a pendulum of mass
$m$ and length $l$ swinging in the plane normal to $e_2$, and a force $f$ on
the cart.
Configuration $(s, q) \in \RealR \times \Sone$ (2 DOF),
$L = \half m_c \dot{s}^2 + \half m \|\dot{s} e_c + l\omega\, e_2 \times q\|^2
  - (m_c + m) g s\, e_c \cdot e_3 - mgl\, q \cdot e_3$ and
$\var W = \var s\, f$.
With $c_\theta = e_c \cdot (e_2 \times q)$,
\begin{align}
  &(m_c + m)\ddot{s} + ml\, c_\theta\, \dot{\omega} - ml\, \omega^2 (e_c \cdot q)
    \nonumber \\
  &\qquad + (m_c + m) g\, e_c \cdot e_3 = f, \\
  &ml\, c_\theta\, \ddot{s} + m l^2 \dot{\omega} + mgl\, e_3 \cdot (e_2 \times q) = 0.
\end{align}
Unlike the cart with a spherical pendulum below, its linearization at the
upright equilibrium is controllable.

\compared{cart_planar_pendulum}
\begin{figure}[!htb]
\captionsetup{justification=raggedright, singlelinecheck=false}
\begin{minipage}[c]{0.3\columnwidth}\centering
\includegraphics[width=\linewidth,height=4.6cm,keepaspectratio]{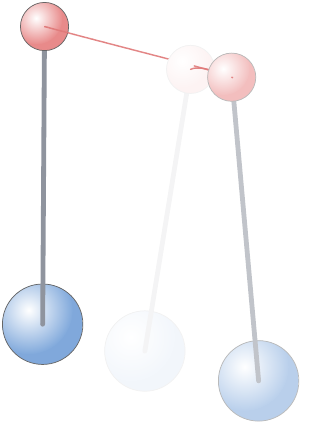}
\end{minipage}\hfill
\begin{minipage}[c]{0.68\columnwidth}\raggedleft
\pgfplotsset{lqrplot/.append style={width=0.74\linewidth}}
\begin{tikzpicture}
\begin{groupplot}[group style={group size=1 by 2, vertical sep=0.2cm, xticklabels at=edge bottom, xlabels at=edge bottom}, lqrplot, xmax=6]
\nextgroupplot[ylabel={error}]
\addplot[no marks, kcblue, thick] table[x=t, y=pos] {sim/control/hist_cart_planar_pendulum_inverted.dat}; \addlegendentry{position (m)}
\addplot[no marks, kcred, thick, dashed] table[x=t, y=att] {sim/control/hist_cart_planar_pendulum_inverted.dat}; \addlegendentry{attitude (rad)}
\nextgroupplot[ylabel={$\|u - u_\mathrm{eq}\|_\infty$}, xlabel={$t$ [s]}]
\addplot[no marks, kcgrey, thick] table[x=t, y=uf] {sim/control/hist_cart_planar_pendulum_inverted.dat}; \addlegendentry{force (N)}
\end{groupplot}
\end{tikzpicture}
\end{minipage}
\caption{Cart, planar pendulum, inverted: LQR example of Table~\ref{tab:control}. Left: the closed-loop run, poses at $t = 0, 0.76, 3.31$\,s, earlier ones paler. Right: norms of the errors and of the input deviation $u - u_\mathrm{eq}$.}
\label{fig:entry_cart_planar_pendulum}
\end{figure}

\lqr{cart_planar_pendulum_inverted}{upright, fully controllable}

\subsubsection{Spherical pendulum}
\builder{spherical_pendulum}
\begin{figure}[!htb]\centering\scalebox{0.75}{
\begin{tikzpicture}[line cap=round, every node/.style={font=\footnotesize}]
\draw[blue!30!gray, line width=0.3pt, opacity=0.55, dash pattern=on 1.5pt off 1.5pt] (1.000,0.477) -- (0.885,0.494) -- (0.765,0.509) -- (0.643,0.522) -- (0.518,0.532) -- (0.390,0.541) -- (0.261,0.547) -- (0.131,0.550) -- (0.000,0.551) -- (-0.131,0.550) -- (-0.261,0.547) -- (-0.390,0.541) -- (-0.518,0.532) -- (-0.643,0.522) -- (-0.765,0.509) -- (-0.885,0.494) -- (-1.000,0.477) -- (-1.111,0.458) -- (-1.218,0.437) -- (-1.319,0.414) -- (-1.414,0.390) -- (-1.504,0.363) -- (-1.587,0.336) -- (-1.663,0.306) -- (-1.732,0.276) -- (-1.794,0.244) -- (-1.848,0.211) -- (-1.894,0.177) -- (-1.932,0.143) -- (-1.962,0.108) -- (-1.983,0.072) -- (-1.996,0.036) -- (-2.000,0.000) -- (-1.996,-0.036);
\draw[blue!30!gray, line width=0.3pt, opacity=0.55, dash pattern=on 1.5pt off 1.5pt] (1.996,0.036) -- (1.983,0.072) -- (1.962,0.108) -- (1.932,0.143) -- (1.894,0.177) -- (1.848,0.211) -- (1.794,0.244) -- (1.732,0.276) -- (1.663,0.306) -- (1.587,0.336) -- (1.504,0.363) -- (1.414,0.390) -- (1.319,0.414) -- (1.218,0.437) -- (1.111,0.458) -- (1.000,0.477);
\draw[blue!30!gray, line width=0.3pt, opacity=0.35, dash pattern=on 1.5pt off 1.5pt] (0.000,-1.997) -- (0.000,-1.985) -- (0.000,-1.965) -- (0.000,-1.936) -- (-0.000,-1.899) -- (0.000,-1.854) -- (0.000,-1.801) -- (-0.000,-1.740) -- (0.000,-1.672) -- (0.000,-1.597) -- (-0.000,-1.515) -- (0.000,-1.426) -- (0.000,-1.331) -- (0.000,-1.231) -- (-0.000,-1.125) -- (-0.000,-1.014) -- (-0.000,-0.899) -- (-0.000,-0.781) -- (-0.000,-0.659) -- (0.000,-0.534) -- (-0.000,-0.406) -- (0.000,-0.278) -- (0.000,-0.147) -- (0.000,-0.017) -- (-0.000,0.114) -- (0.000,0.245) -- (0.000,0.374) -- (0.000,0.502) -- (0.000,0.627) -- (-0.000,0.750) -- (-0.000,0.870) -- (0.000,0.986) -- (-0.000,1.097) -- (-0.000,1.204) -- (-0.000,1.306) -- (0.000,1.402) -- (-0.000,1.493) -- (-0.000,1.577) -- (-0.000,1.654) -- (-0.000,1.724) -- (-0.000,1.786) -- (0.000,1.841) -- (0.000,1.888) -- (0.000,1.927) -- (0.000,1.958) -- (-0.000,1.981) -- (0.000,1.995) -- (-0.000,2.000) -- (0.000,1.997);
\shade[inner color=white, outer color=blue!14, opacity=0.6] (0.000,0.000) circle (2.000);
\filldraw[fill={rgb,1:red,0.750;green,0.750;blue,0.766}, draw=black!55, line width=0.4pt, line join=round] (0.165,-0.169) -- (0.615,0.045) -- (0.615,0.122) -- (0.165,-0.093) -- cycle;
\filldraw[fill={rgb,1:red,0.734;green,0.734;blue,0.750}, draw=black!55, line width=0.4pt, line join=round] (-0.615,-0.045) -- (0.165,-0.169) -- (0.165,-0.093) -- (-0.615,0.032) -- cycle;
\filldraw[fill={rgb,1:red,0.842;green,0.842;blue,0.856}, draw=black!55, line width=0.4pt, line join=round] (-0.615,0.032) -- (0.165,-0.093) -- (0.615,0.122) -- (-0.165,0.246) -- cycle;
\filldraw[fill={rgb,1:red,0.752;green,0.768;blue,0.792}, draw={rgb,1:red,0.752;green,0.768;blue,0.792}, line width=0.2pt] (-0.015,-0.001) -- (-0.020,-0.010) -- (1.206,-1.150) -- (1.211,-1.141) -- cycle;
\filldraw[fill={rgb,1:red,0.705;green,0.722;blue,0.748}, draw={rgb,1:red,0.705;green,0.722;blue,0.748}, line width=0.2pt] (-0.020,-0.010) -- (-0.022,-0.017) -- (1.204,-1.157) -- (1.206,-1.150) -- cycle;
\filldraw[fill={rgb,1:red,0.705;green,0.722;blue,0.748}, draw={rgb,1:red,0.705;green,0.722;blue,0.748}, line width=0.2pt] (-0.022,-0.017) -- (-0.021,-0.022) -- (1.205,-1.162) -- (1.204,-1.157) -- cycle;
\filldraw[fill={rgb,1:red,0.836;green,0.851;blue,0.873}, draw={rgb,1:red,0.836;green,0.851;blue,0.873}, line width=0.2pt] (0.021,0.022) -- (0.016,0.023) -- (1.242,-1.117) -- (1.246,-1.119) -- cycle;
\filldraw[fill={rgb,1:red,0.866;green,0.880;blue,0.902}, draw={rgb,1:red,0.866;green,0.880;blue,0.902}, line width=0.2pt] (0.016,0.023) -- (0.009,0.021) -- (1.235,-1.119) -- (1.242,-1.117) -- cycle;
\filldraw[fill={rgb,1:red,0.872;green,0.886;blue,0.907}, draw={rgb,1:red,0.872;green,0.886;blue,0.907}, line width=0.2pt] (0.009,0.021) -- (0.001,0.016) -- (1.227,-1.124) -- (1.235,-1.119) -- cycle;
\filldraw[fill={rgb,1:red,0.852;green,0.866;blue,0.888}, draw={rgb,1:red,0.852;green,0.866;blue,0.888}, line width=0.2pt] (0.001,0.016) -- (-0.007,0.008) -- (1.218,-1.132) -- (1.227,-1.124) -- cycle;
\filldraw[fill={rgb,1:red,0.810;green,0.825;blue,0.848}, draw={rgb,1:red,0.810;green,0.825;blue,0.848}, line width=0.2pt] (-0.007,0.008) -- (-0.015,-0.001) -- (1.211,-1.141) -- (1.218,-1.132) -- cycle;
\draw[black!55, line width=0.4pt] (-0.021,-0.022) -- (1.205,-1.162);
\draw[black!55, line width=0.4pt] (0.021,0.022) -- (1.246,-1.119);
\draw[black!55, line width=0.4pt] (-0.015,-0.001) -- (-0.020,-0.010) -- (-0.022,-0.017) -- (-0.021,-0.022);
\draw[black!55, line width=0.4pt] (0.021,0.022) -- (0.016,0.023) -- (0.009,0.021) -- (0.001,0.016) -- (-0.007,0.008) -- (-0.015,-0.001);
\filldraw[fill={rgb,1:red,0.705;green,0.722;blue,0.748}, draw=black!55, line width=0.4pt] (1.211,-1.141) -- (1.206,-1.150) -- (1.204,-1.157) -- (1.205,-1.162) -- (1.209,-1.163) -- (1.216,-1.161) -- (1.225,-1.156) -- (1.233,-1.148) -- (1.240,-1.140) -- (1.246,-1.131) -- (1.248,-1.123) -- (1.246,-1.119) -- (1.242,-1.117) -- (1.235,-1.119) -- (1.227,-1.124) -- (1.218,-1.132) -- cycle;
\filldraw[fill={rgb,1:red,0.987;green,0.946;blue,0.811}, draw={rgb,1:red,0.970;green,0.880;blue,0.580}, line width=0.35pt, line join=round, fill opacity=0.5] (1.160,-1.832) -- (1.949,-0.933) -- (1.564,-0.702) -- (0.774,-1.601) -- cycle;
\begin{scope}\clip (0.000,0.000) circle (0.070);\fill[fill={rgb,1:red,0.600;green,0.620;blue,0.660}] (0.000,0.000) circle (0.070);\shade[inner color=white, outer color={rgb,1:red,0.600;green,0.620;blue,0.660}] (-0.025,0.025) circle (0.077);\end{scope}
\draw[black!55, line width=0.35pt] (0.000,0.000) circle (0.070);
\begin{scope}\clip (1.362,-1.267) circle (0.210);\fill[fill={rgb,1:red,0.940;green,0.620;blue,0.620}] (1.362,-1.267) circle (0.210);\shade[inner color=white, outer color={rgb,1:red,0.940;green,0.620;blue,0.620}] (1.288,-1.193) circle (0.231);\end{scope}
\draw[black!55, line width=0.35pt] (1.362,-1.267) circle (0.210);
\draw[blue!30!gray, line width=0.4pt, opacity=0.6] (0.000,0.000) circle (2.000);
\draw[blue!30!gray, line width=0.3pt, opacity=0.55] (-1.996,-0.036) -- (-1.983,-0.072) -- (-1.962,-0.108) -- (-1.932,-0.143) -- (-1.894,-0.177) -- (-1.848,-0.211) -- (-1.794,-0.244) -- (-1.732,-0.276) -- (-1.663,-0.306) -- (-1.587,-0.336) -- (-1.504,-0.363) -- (-1.414,-0.390) -- (-1.319,-0.414) -- (-1.218,-0.437) -- (-1.111,-0.458) -- (-1.000,-0.477) -- (-0.885,-0.494) -- (-0.765,-0.509) -- (-0.643,-0.522) -- (-0.518,-0.532) -- (-0.390,-0.541) -- (-0.261,-0.547) -- (-0.131,-0.550) -- (-0.000,-0.551) -- (0.131,-0.550) -- (0.261,-0.547) -- (0.390,-0.541) -- (0.518,-0.532) -- (0.643,-0.522) -- (0.765,-0.509) -- (0.885,-0.494) -- (1.000,-0.477) -- (1.111,-0.458) -- (1.218,-0.437) -- (1.319,-0.414) -- (1.414,-0.390) -- (1.504,-0.363) -- (1.587,-0.336) -- (1.663,-0.306) -- (1.732,-0.276) -- (1.794,-0.244) -- (1.848,-0.211) -- (1.894,-0.177) -- (1.932,-0.143) -- (1.962,-0.108) -- (1.983,-0.072) -- (1.996,-0.036) -- (2.000,-0.000) -- (1.996,0.036);
\draw[blue!30!gray, line width=0.3pt, opacity=0.35] (0.000,-0.502) -- (0.000,-0.627) -- (0.000,-0.750) -- (0.000,-0.870) -- (0.000,-0.986) -- (0.000,-1.097) -- (0.000,-1.204) -- (0.000,-1.306) -- (0.000,-1.402) -- (0.000,-1.493) -- (0.000,-1.577) -- (0.000,-1.654) -- (0.000,-1.724) -- (0.000,-1.786) -- (0.000,-1.841) -- (0.000,-1.888) -- (0.000,-1.927) -- (0.000,-1.958) -- (0.000,-1.981) -- (0.000,-1.995) -- (0.000,-2.000) -- (0.000,-1.997);
\draw[blue!30!gray, line width=0.3pt, opacity=0.35] (0.000,1.997) -- (-0.000,1.985) -- (-0.000,1.965) -- (-0.000,1.936) -- (0.000,1.899) -- (0.000,1.854) -- (0.000,1.801) -- (0.000,1.740) -- (0.000,1.672) -- (0.000,1.597) -- (0.000,1.515) -- (0.000,1.426) -- (0.000,1.331) -- (0.000,1.231) -- (0.000,1.125) -- (0.000,1.014) -- (0.000,0.899) -- (0.000,0.781) -- (0.000,0.659) -- (0.000,0.534) -- (-0.000,0.406) -- (0.000,0.278) -- (0.000,0.147) -- (0.000,0.017) -- (0.000,-0.114) -- (0.000,-0.245) -- (0.000,-0.374) -- (0.000,-0.502);
\node[anchor=north east, text={rgb,1:red,0.550;green,0.420;blue,0.000}, inner sep=1.5pt] at (1.160,-1.832) {$T_q S^2$};
\draw[-{Latex[length=2.2mm, width=1.6mm]}, draw={rgb,1:red,0.840;green,0.360;blue,0.360}, line width=0.75pt] (0.000,0.000) -- (0.647,-0.602);
\node[anchor=north east, text={rgb,1:red,0.840;green,0.360;blue,0.360}, inner sep=1.5pt] at (0.356,-0.331) {$q$};
\draw[-{Latex[length=2.2mm, width=1.6mm]}, draw={rgb,1:red,0.290;green,0.500;blue,0.760}, line width=0.75pt] (1.362,-1.267) -- (1.921,-0.630);
\node[anchor=south west, text={rgb,1:red,0.290;green,0.500;blue,0.760}, inner sep=1.5pt] at (1.921,-0.630) {$l\dot q = l\,\omega\times q$};
\draw[-{Latex[length=2.2mm, width=1.6mm]}, draw={rgb,1:red,0.560;green,0.400;blue,0.750}, line width=0.75pt] (0.000,0.000) -- (-0.353,0.212);
\node[anchor=south east, text={rgb,1:red,0.560;green,0.400;blue,0.750}, inner sep=1.5pt] at (-0.353,0.212) {$\omega$};
\node[anchor=south west, inner sep=1.5pt] at (1.031,-0.862) {$l$};
\node[anchor=north west, inner sep=1.5pt] at (1.482,-1.387) {$m$};
\node[anchor=south east, text={rgb,1:red,0.290;green,0.500;blue,0.760}, inner sep=1.5pt] at (-1.414,1.414) {$lS^2$};
\draw[-{Latex[length=2.2mm, width=1.6mm]}, draw={rgb,1:red,0.450;green,0.450;blue,0.500}, line width=0.75pt] (-1.500,0.288) -- (-1.500,-0.385);
\node[anchor=west, text={rgb,1:red,0.450;green,0.450;blue,0.500}, inner sep=1.5pt] at (-1.500,-0.048) {$g$};
\end{tikzpicture}}
\caption{Spherical pendulum: the configuration space is $\Sph$, with 2
  degrees of freedom. $\omega$ is normal to $q$, and
  $\dot{q} = \omega \times q$ lies in the tangent plane $\mathrm{T}_q\Sph$ (shaded) of
  the sphere of radius $l$.}\label{fig:app_spherical_pend}\end{figure}
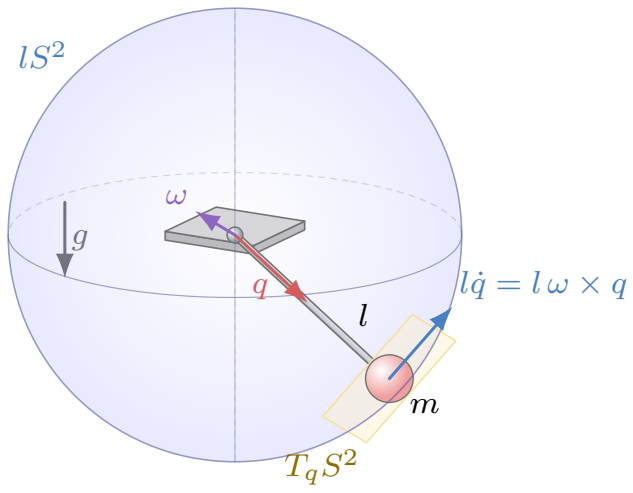
Configuration $q \in \Sph$ (2 DOF),
$L = \half m l^2\, \omega \cdot \omega - mgl\, q \cdot e_3$,
$\var W = \xi \cdot \tau$.
The equation of motion, \eqnref{eq:sp_result} of \secref{sec:spherical_pendulum}, is
\begin{equation*}
  ml^2 \dot{\omega} + mgl\, q \times e_3 = \Proj{q}\tau.
\end{equation*}

\compared{spherical_pendulum}
\begin{figure}[!htb]
\captionsetup{justification=raggedright, singlelinecheck=false}
\begin{minipage}[c]{0.3\columnwidth}\centering
\includegraphics[width=\linewidth,height=4.6cm,keepaspectratio]{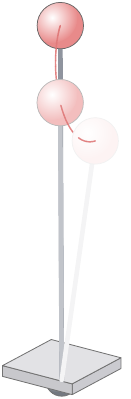}
\end{minipage}\hfill
\begin{minipage}[c]{0.68\columnwidth}\raggedleft
\pgfplotsset{lqrplot/.append style={width=0.74\linewidth}}
\begin{tikzpicture}
\begin{groupplot}[group style={group size=1 by 2, vertical sep=0.2cm, xticklabels at=edge bottom, xlabels at=edge bottom}, lqrplot, xmax=8]
\nextgroupplot[ylabel={error}]
\addplot[no marks, kcblue, thick] table[x=t, y=att] {sim/control/hist_spherical_pendulum_inverted.dat}; \addlegendentry{attitude (rad)}
\nextgroupplot[ylabel={$\|u - u_\mathrm{eq}\|_\infty$}, xlabel={$t$ [s]}]
\addplot[no marks, kcgrey, thick] table[x=t, y=um] {sim/control/hist_spherical_pendulum_inverted.dat}; \addlegendentry{moment (N\,m)}
\end{groupplot}
\end{tikzpicture}
\end{minipage}
\caption{Spherical pendulum, inverted: LQR example of Table~\ref{tab:control}. Left: the closed-loop run, poses at $t = 0, 0.35, 1.53$\,s, earlier ones paler. Right: norms of the errors and of the input deviation $u - u_\mathrm{eq}$.}
\label{fig:entry_spherical_pendulum}
\end{figure}

\lqr{spherical_pendulum_inverted}{upright, $q = e_3$}

\subsubsection{Particle on a rotating sphere}\label{sec:app_rot_sphere}
\builder{particle_on_rotating_sphere}
A particle of mass $m$ on a sphere of radius $r$ that rotates about $e_3$ at
the constant rate $\Omega_0$, described in the frame of the sphere.
Configuration $q \in \Sph$ (2 DOF), $\var W = \xi \cdot \tau$, and the
Lagrangian is,
\begin{equation}
  L = \half m r^2 \big( \omega \cdot \omega
    + 2\Omega_0\, q \cdot (e_3 \times (q \times \omega))
    + \Omega_0^2 q^T C q \big),
\end{equation}
with $C = \mathrm{diag}(1, 1, 0)$.
On the constraint set the Coriolis term equals $2\Omega_0\, e_3 \cdot \omega$.
Written that way, $\partial L / \partial \omega$ has a component along $q$,
and \geomech{} derives the same equation on $\TqSph$ from both forms
(\secref{sec:s2}).
The derived equation, read on $\TqSph$, is,
\begin{equation}
  m r^2 \dot{\omega} = 2 m r^2 \Omega_0\, (q \cdot e_3)\, \omega \times q
    + m r^2 \Omega_0^2\, q \times Cq + \Proj{q}\tau,
  \label{eq:app_rot_sphere}
\end{equation}
It matches~\cite[(5.43)]{lee2018global} through $\dot{q} = \omega \times q$.
The factor 2 of the Coriolis term is the one of
Appendix~\ref{sec:app_gyro}, with $c = m r^2 \Omega_0 e_3$, and the
tangential rule would halve it.

\compared{particle_on_rotating_sphere}
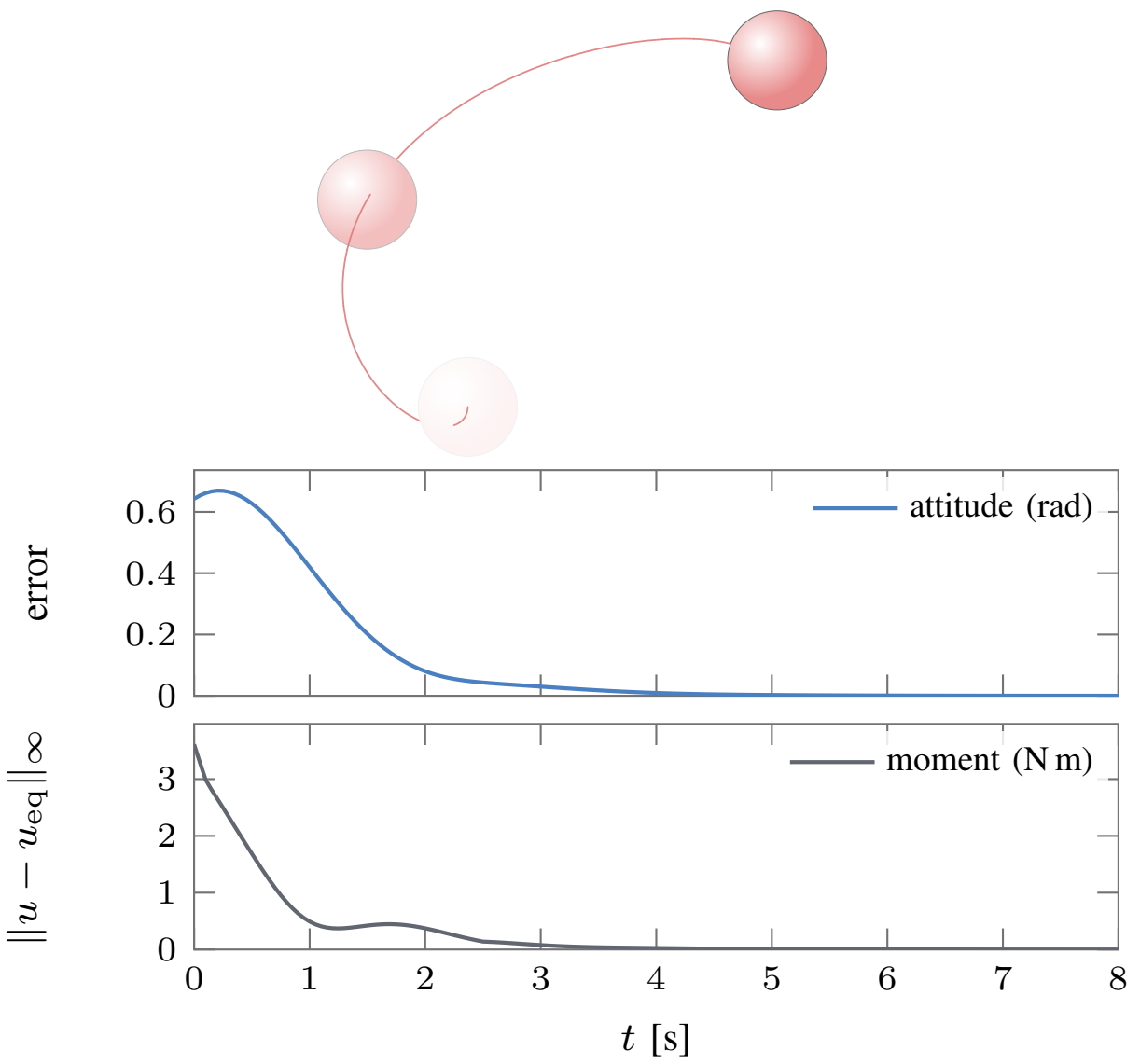
\begin{figure}[!htb]
\captionsetup{justification=raggedright, singlelinecheck=false}
\centering
\includegraphics[width=0.9\columnwidth,height=3.2cm,keepaspectratio]{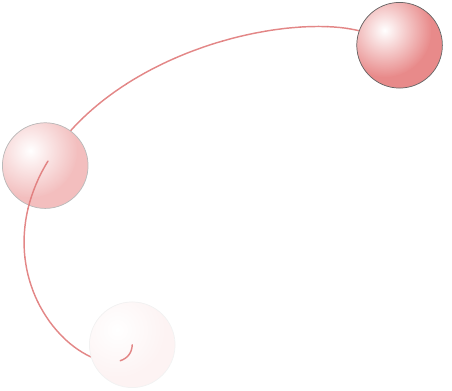}\\[2pt]
\pgfplotsset{lqrplot/.append style={width=0.74\columnwidth}}
\begin{tikzpicture}
\begin{groupplot}[group style={group size=1 by 2, vertical sep=0.2cm, xticklabels at=edge bottom, xlabels at=edge bottom}, lqrplot, xmax=8]
\nextgroupplot[ylabel={error}]
\addplot[no marks, kcblue, thick] table[x=t, y=att] {sim/control/hist_particle_on_rotating_sphere_hold.dat}; \addlegendentry{attitude (rad)}
\nextgroupplot[ylabel={$\|u - u_\mathrm{eq}\|_\infty$}, xlabel={$t$ [s]}]
\addplot[no marks, kcgrey, thick] table[x=t, y=um] {sim/control/hist_particle_on_rotating_sphere_hold.dat}; \addlegendentry{moment (N\,m)}
\end{groupplot}
\end{tikzpicture}
\caption{Particle, rotating sphere, hold: LQR example of Table~\ref{tab:control}. Top: the closed-loop run, poses at $t = 0, 0.83, 3.59$\,s, earlier ones paler. Bottom: norms of the errors and of the input deviation $u - u_\mathrm{eq}$.}
\label{fig:entry_particle_on_rotating_sphere}
\end{figure}

\lqr{particle_on_rotating_sphere_hold}{held at the pole $q = e_3$}

\subsubsection{Double spherical pendulum}
\builder{double_spherical_pendulum}
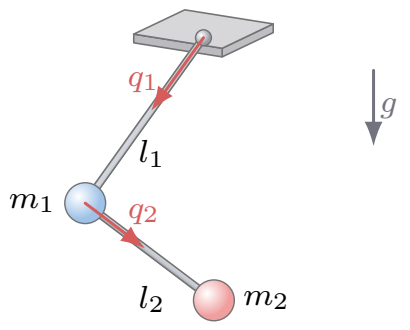
\begin{figure}[!htb]\centering\scalebox{0.75}{
\begin{tikzpicture}[line cap=round, every node/.style={font=\footnotesize}]
\filldraw[fill={rgb,1:red,0.740;green,0.756;blue,0.781}, draw={rgb,1:red,0.740;green,0.756;blue,0.781}, line width=0.2pt] (-0.914,-1.561) -- (-0.922,-1.569) -- (-0.028,-2.244) -- (-0.020,-2.236) -- cycle;
\filldraw[fill={rgb,1:red,0.705;green,0.722;blue,0.748}, draw={rgb,1:red,0.705;green,0.722;blue,0.748}, line width=0.2pt] (-0.922,-1.569) -- (-0.930,-1.574) -- (-0.036,-2.249) -- (-0.028,-2.244) -- cycle;
\filldraw[fill={rgb,1:red,0.705;green,0.722;blue,0.748}, draw={rgb,1:red,0.705;green,0.722;blue,0.748}, line width=0.2pt] (-0.930,-1.574) -- (-0.937,-1.575) -- (-0.043,-2.251) -- (-0.036,-2.249) -- cycle;
\filldraw[fill={rgb,1:red,0.705;green,0.722;blue,0.748}, draw={rgb,1:red,0.705;green,0.722;blue,0.748}, line width=0.2pt] (-0.937,-1.575) -- (-0.942,-1.573) -- (-0.048,-2.248) -- (-0.043,-2.251) -- cycle;
\filldraw[fill={rgb,1:red,0.840;green,0.854;blue,0.876}, draw={rgb,1:red,0.840;green,0.854;blue,0.876}, line width=0.2pt] (-0.904,-1.527) -- (-0.902,-1.533) -- (-0.008,-2.208) -- (-0.010,-2.202) -- cycle;
\filldraw[fill={rgb,1:red,0.843;green,0.857;blue,0.879}, draw={rgb,1:red,0.843;green,0.857;blue,0.879}, line width=0.2pt] (-0.902,-1.533) -- (-0.903,-1.541) -- (-0.009,-2.216) -- (-0.008,-2.208) -- cycle;
\filldraw[fill={rgb,1:red,0.825;green,0.840;blue,0.862}, draw={rgb,1:red,0.825;green,0.840;blue,0.862}, line width=0.2pt] (-0.903,-1.541) -- (-0.907,-1.551) -- (-0.013,-2.226) -- (-0.009,-2.216) -- cycle;
\filldraw[fill={rgb,1:red,0.789;green,0.804;blue,0.828}, draw={rgb,1:red,0.789;green,0.804;blue,0.828}, line width=0.2pt] (-0.907,-1.551) -- (-0.914,-1.561) -- (-0.020,-2.236) -- (-0.013,-2.226) -- cycle;
\draw[black!55, line width=0.4pt] (-0.942,-1.573) -- (-0.048,-2.248);
\draw[black!55, line width=0.4pt] (-0.904,-1.527) -- (-0.010,-2.202);
\filldraw[fill={rgb,1:red,0.801;green,0.817;blue,0.840}, draw=black!55, line width=0.4pt] (-0.914,-1.561) -- (-0.922,-1.569) -- (-0.930,-1.574) -- (-0.937,-1.575) -- (-0.942,-1.573) -- (-0.944,-1.567) -- (-0.943,-1.559) -- (-0.939,-1.549) -- (-0.932,-1.539) -- (-0.924,-1.531) -- (-0.916,-1.526) -- (-0.909,-1.525) -- (-0.904,-1.527) -- (-0.902,-1.533) -- (-0.903,-1.541) -- (-0.907,-1.551) -- cycle;
\draw[black!55, line width=0.4pt] (-0.020,-2.236) -- (-0.028,-2.244) -- (-0.036,-2.249) -- (-0.043,-2.251);
\draw[black!55, line width=0.4pt] (-0.010,-2.202) -- (-0.008,-2.208) -- (-0.009,-2.216) -- (-0.013,-2.226) -- (-0.020,-2.236);
\begin{scope}\clip (0.092,-2.316) circle (0.180);\fill[fill={rgb,1:red,0.940;green,0.620;blue,0.620}] (0.092,-2.316) circle (0.180);\shade[inner color=white, outer color={rgb,1:red,0.940;green,0.620;blue,0.620}] (0.029,-2.253) circle (0.198);\end{scope}
\draw[black!55, line width=0.35pt] (0.092,-2.316) circle (0.180);
\filldraw[fill={rgb,1:red,0.750;green,0.750;blue,0.766}, draw=black!55, line width=0.4pt, line join=round] (0.165,-0.169) -- (0.615,0.045) -- (0.615,0.122) -- (0.165,-0.093) -- cycle;
\filldraw[fill={rgb,1:red,0.734;green,0.734;blue,0.750}, draw=black!55, line width=0.4pt, line join=round] (-0.615,-0.045) -- (0.165,-0.169) -- (0.165,-0.093) -- (-0.615,0.032) -- cycle;
\filldraw[fill={rgb,1:red,0.842;green,0.842;blue,0.856}, draw=black!55, line width=0.4pt, line join=round] (-0.615,0.032) -- (0.165,-0.093) -- (0.615,0.122) -- (-0.165,0.246) -- cycle;
\filldraw[fill={rgb,1:red,0.705;green,0.722;blue,0.748}, draw={rgb,1:red,0.705;green,0.722;blue,0.748}, line width=0.2pt] (0.024,-0.018) -- (0.024,-0.017) -- (-0.921,-1.338) -- (-0.921,-1.339) -- cycle;
\filldraw[fill={rgb,1:red,0.709;green,0.726;blue,0.751}, draw={rgb,1:red,0.709;green,0.726;blue,0.751}, line width=0.2pt] (0.024,-0.017) -- (0.021,-0.013) -- (-0.924,-1.334) -- (-0.921,-1.338) -- cycle;
\filldraw[fill={rgb,1:red,0.757;green,0.773;blue,0.798}, draw={rgb,1:red,0.757;green,0.773;blue,0.798}, line width=0.2pt] (0.021,-0.013) -- (0.014,-0.008) -- (-0.931,-1.329) -- (-0.924,-1.334) -- cycle;
\filldraw[fill={rgb,1:red,0.798;green,0.813;blue,0.837}, draw={rgb,1:red,0.798;green,0.813;blue,0.837}, line width=0.2pt] (0.014,-0.008) -- (0.006,-0.001) -- (-0.939,-1.322) -- (-0.931,-1.329) -- cycle;
\filldraw[fill={rgb,1:red,0.825;green,0.839;blue,0.862}, draw={rgb,1:red,0.825;green,0.839;blue,0.862}, line width=0.2pt] (0.006,-0.001) -- (-0.004,0.006) -- (-0.949,-1.315) -- (-0.939,-1.322) -- cycle;
\filldraw[fill={rgb,1:red,0.833;green,0.848;blue,0.870}, draw={rgb,1:red,0.833;green,0.848;blue,0.870}, line width=0.2pt] (-0.004,0.006) -- (-0.013,0.012) -- (-0.958,-1.309) -- (-0.949,-1.315) -- cycle;
\filldraw[fill={rgb,1:red,0.822;green,0.837;blue,0.859}, draw={rgb,1:red,0.822;green,0.837;blue,0.859}, line width=0.2pt] (-0.013,0.012) -- (-0.020,0.016) -- (-0.965,-1.305) -- (-0.958,-1.309) -- cycle;
\filldraw[fill={rgb,1:red,0.793;green,0.809;blue,0.832}, draw={rgb,1:red,0.793;green,0.809;blue,0.832}, line width=0.2pt] (-0.020,0.016) -- (-0.024,0.018) -- (-0.969,-1.304) -- (-0.965,-1.305) -- cycle;
\draw[black!55, line width=0.4pt] (0.024,-0.018) -- (-0.921,-1.339);
\draw[black!55, line width=0.4pt] (-0.024,0.018) -- (-0.969,-1.304);
\draw[black!55, line width=0.4pt] (0.024,-0.017) -- (0.021,-0.013) -- (0.014,-0.008) -- (0.006,-0.001) -- (-0.004,0.006) -- (-0.013,0.012) -- (-0.020,0.016) -- (-0.024,0.018);
\filldraw[fill={rgb,1:red,0.705;green,0.722;blue,0.748}, draw=black!55, line width=0.4pt] (-0.966,-1.308) -- (-0.959,-1.314) -- (-0.950,-1.320) -- (-0.941,-1.327) -- (-0.932,-1.333) -- (-0.925,-1.337) -- (-0.921,-1.339) -- (-0.921,-1.338) -- (-0.924,-1.334) -- (-0.931,-1.329) -- (-0.939,-1.322) -- (-0.949,-1.315) -- (-0.958,-1.309) -- (-0.965,-1.305) -- (-0.969,-1.304) -- (-0.969,-1.305) -- cycle;
\begin{scope}\clip (-1.043,-1.459) circle (0.180);\fill[fill={rgb,1:red,0.620;green,0.760;blue,0.910}] (-1.043,-1.459) circle (0.180);\shade[inner color=white, outer color={rgb,1:red,0.620;green,0.760;blue,0.910}] (-1.106,-1.396) circle (0.198);\end{scope}
\draw[black!55, line width=0.35pt] (-1.043,-1.459) circle (0.180);
\begin{scope}\clip (0.000,0.000) circle (0.070);\fill[fill={rgb,1:red,0.600;green,0.620;blue,0.660}] (0.000,0.000) circle (0.070);\shade[inner color=white, outer color={rgb,1:red,0.600;green,0.620;blue,0.660}] (-0.025,0.025) circle (0.077);\end{scope}
\draw[black!55, line width=0.35pt] (0.000,0.000) circle (0.070);
\draw[-{Latex[length=2.2mm, width=1.6mm]}, draw={rgb,1:red,0.840;green,0.360;blue,0.360}, line width=0.75pt] (0.000,0.000) -- (-0.464,-0.648);
\node[anchor=east, text={rgb,1:red,0.840;green,0.360;blue,0.360}, inner sep=1.5pt] at (-0.328,-0.389) {$q_1$};
\draw[-{Latex[length=2.2mm, width=1.6mm]}, draw={rgb,1:red,0.840;green,0.360;blue,0.360}, line width=0.75pt] (-1.043,-1.459) -- (-0.511,-1.861);
\node[anchor=south west, text={rgb,1:red,0.840;green,0.360;blue,0.360}, inner sep=1.5pt] at (-0.724,-1.700) {$q_2$};
\node[anchor=west, inner sep=1.5pt] at (-0.630,-1.021) {$l_1$};
\node[anchor=north east, inner sep=1.5pt] at (-0.276,-2.126) {$l_2$};
\node[anchor=east, inner sep=1.5pt] at (-1.243,-1.459) {$m_1$};
\node[anchor=west, inner sep=1.5pt] at (0.292,-2.316) {$m_2$};
\draw[-{Latex[length=2.2mm, width=1.6mm]}, draw={rgb,1:red,0.450;green,0.450;blue,0.500}, line width=0.75pt] (1.500,-0.288) -- (1.500,-0.961);
\node[anchor=west, text={rgb,1:red,0.450;green,0.450;blue,0.500}, inner sep=1.5pt] at (1.500,-0.625) {$g$};
\end{tikzpicture}}
\caption{Double spherical pendulum: the configuration space is
  $\Sph \times \Sph$, with 4 degrees of freedom.}
\label{fig:app_double_sph}\end{figure}
Two point masses $m_1, m_2$ on massless links of lengths $l_1, l_2$, at
$x_1 = l_1 q_1$ and $x_2 = l_1 q_1 + l_2 q_2$.
Configuration $(q_1, q_2) \in \Sph \times \Sph$ (4 DOF),
\begin{equation}
  L = \textstyle\sum_{i=1}^{2} \big( \half m_i \|\dot{x}_i\|^2
    - m_i g\, e_3 \cdot x_i \big), \quad
  \var W = \xi_1 \cdot \tau_1 + \xi_2 \cdot \tau_2.
\end{equation}
The equations of motion are,
\begin{align}
  &(m_1 + m_2) l_1^2 \dot{\omega}_1
    - m_2 l_1 l_2\, q_1 \times (q_2 \times \dot{\omega}_2) \nonumber \\
  &\quad - m_2 l_1 l_2 \|\omega_2\|^2\, q_1 \times q_2
    + (m_1 + m_2) g l_1\, q_1 \times e_3 = \tau_1,
    \label{eq:app_dsp1} \\
  &m_2 l_2^2 \dot{\omega}_2
    - m_2 l_1 l_2\, q_2 \times (q_1 \times \dot{\omega}_1) \nonumber \\
  &\quad - m_2 l_1 l_2 \|\omega_1\|^2\, q_2 \times q_1
    + m_2 g l_2\, q_2 \times e_3 = \tau_2.
    \label{eq:app_dsp2}
\end{align}

\begin{rem}
For $\tau_1 = \tau_2 = 0$, \eqnref{eq:app_dsp1}--\eqnref{eq:app_dsp2} are the
equations of the double spherical pendulum
in~\cite[(5.71)]{lee2018global}.
\end{rem}

\compared{double_spherical_pendulum}
\begin{figure}[!htb]
\captionsetup{justification=raggedright, singlelinecheck=false}
\centering
\includegraphics[width=0.9\columnwidth,height=3.2cm,keepaspectratio]{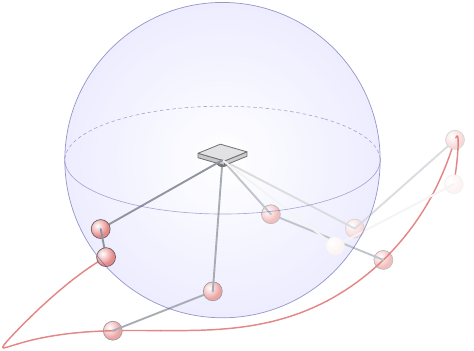}\\[2pt]
\pgfplotsset{lqrplot/.append style={width=0.74\columnwidth}}
\begin{tikzpicture}
\begin{groupplot}[group style={group size=1 by 2, vertical sep=0.2cm, xticklabels at=edge bottom, xlabels at=edge bottom}, lqrplot, xmax=10]
\nextgroupplot[ylabel={error}]
\addplot[no marks, kcblue, thick] table[x=t, y=att] {sim/control/hist_double_spherical_pendulum_inverted.dat}; \addlegendentry{attitude (rad)}
\nextgroupplot[ylabel={$\|u - u_\mathrm{eq}\|_\infty$}, xlabel={$t$ [s]}]
\addplot[no marks, kcgrey, thick] table[x=t, y=um] {sim/control/hist_double_spherical_pendulum_inverted.dat}; \addlegendentry{moment (N\,m)}
\end{groupplot}
\end{tikzpicture}
\caption{Double spherical pendulum, inverted. Bottom: the LQR example of Table~\ref{tab:control} (norms of the errors and of the input deviation $u - u_\mathrm{eq}$). Top (a different run): an unforced run, poses at $t = 0, 0.3, 0.6, 0.9, 1.5$\,s, earlier ones paler.}
\label{fig:entry_double_spherical_pendulum}
\end{figure}

\lqr{double_spherical_pendulum_inverted}{both links upright}

\subsubsection{$n$-link spherical chain}\label{sec:app_nlink}
\builder{n_link_spherical_chain}
Point masses $m_i$ at $x_i = \sum_{j \le i} l_j q_j$, $i = 1, \ldots, n$.
Configuration $(q_1, \ldots, q_n) \in (\Sph)^n$ ($2n$ DOF),
$L = \sum_i (\half m_i \|\dot{x}_i\|^2 - m_i g\, e_3 \cdot x_i)$,
$\var W = \sum_i \xi_i \cdot \tau_i$.
For $k = 1, \ldots, n$,
\begin{equation}
  \textstyle\sum_{j=1}^{n} \mu_{kj}\, q_k \times \ddot{q}_j
  + \big(\sum_{i \ge k} m_i\big) g l_k\, q_k \times e_3 = \tau_k,
  \label{eq:app_nlink}
\end{equation}
with $\mu_{kj} = l_k l_j \sum_{i \ge \max(k,j)} m_i$ and $\ddot{q}_j$
from~\eqnref{eq:qddot}.
We checked~\eqnref{eq:app_nlink} for $n = 1, \ldots, 5$.

\begin{rem}
Since $q_k \times \ddot{q}_k = \dot{\omega}_k$ in $\TqSph$, the case $n = 2$
of~\eqnref{eq:app_nlink} is~\eqnref{eq:app_dsp1}--\eqnref{eq:app_dsp2},
and the case $n = 1$ is~\eqnref{eq:sp_result}.
\end{rem}

\compared{n_link_spherical_chain}
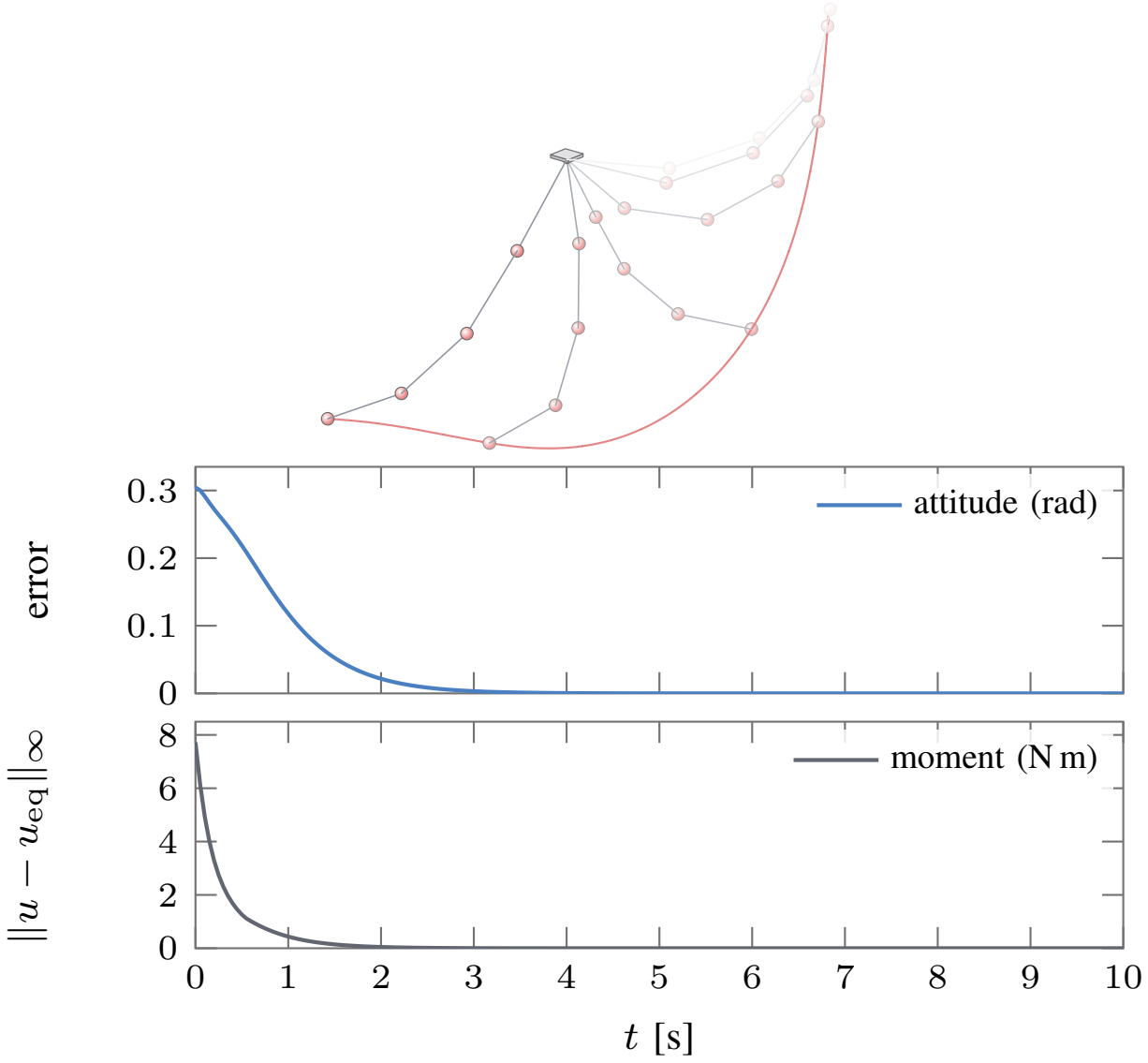
\begin{figure}[!htb]
\captionsetup{justification=raggedright, singlelinecheck=false}
\centering
\includegraphics[width=0.9\columnwidth,height=3.2cm,keepaspectratio]{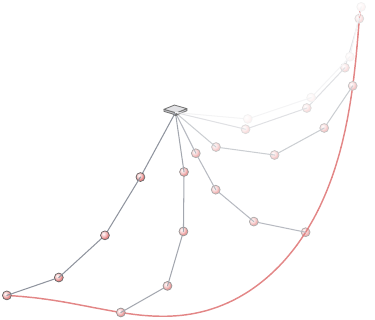}\\[2pt]
\pgfplotsset{lqrplot/.append style={width=0.74\columnwidth}}
\begin{tikzpicture}
\begin{groupplot}[group style={group size=1 by 2, vertical sep=0.2cm, xticklabels at=edge bottom, xlabels at=edge bottom}, lqrplot, xmax=10]
\nextgroupplot[ylabel={error}]
\addplot[no marks, kcblue, thick] table[x=t, y=att] {sim/control/hist_n_link_spherical_chain_inverted.dat}; \addlegendentry{attitude (rad)}
\nextgroupplot[ylabel={$\|u - u_\mathrm{eq}\|_\infty$}, xlabel={$t$ [s]}]
\addplot[no marks, kcgrey, thick] table[x=t, y=um] {sim/control/hist_n_link_spherical_chain_inverted.dat}; \addlegendentry{moment (N\,m)}
\end{groupplot}
\end{tikzpicture}
\caption{Spherical chain ($n = 3$), inverted. Bottom: the LQR example of Table~\ref{tab:control} (norms of the errors and of the input deviation $u - u_\mathrm{eq}$). Top (a different run): an unforced run, poses at $t = 0, 0.25, 0.5, 0.75, 1, 1.25$\,s, earlier ones paler.}
\label{fig:entry_n_link_spherical_chain}
\end{figure}

\lqr{n_link_spherical_chain_inverted}{$n = 3$, all links upright}

\subsubsection{Elastic spherical pendulum}
\builder{elastic_spherical_pendulum}
A point mass on a linear spring of stiffness $k$ and rest length $l_0$, with
length $l$ and direction $q$.
Configuration $(l, q) \in \RealR \times \Sph$ (3 DOF),
$L = \half m (\dot{l}^2 + l^2 \omega \cdot \omega) - mgl\, q \cdot e_3
- \half k (l - l_0)^2$, $\var W = \var l\, f_l + \xi \cdot \tau_q$,
\begin{align}
  m(\ddot{l} - l\|\omega\|^2) + mg\, q \cdot e_3 + k(l - l_0) &= f_l, \\
  ml^2\dot{\omega} + 2ml\dot{l}\,\omega + mgl\, q \times e_3 &= \tau_q.
\end{align}

\compared{elastic_spherical_pendulum}
\begin{figure}[!htb]
\captionsetup{justification=raggedright, singlelinecheck=false}
\begin{minipage}[c]{0.3\columnwidth}\centering
\includegraphics[width=\linewidth,height=4.6cm,keepaspectratio]{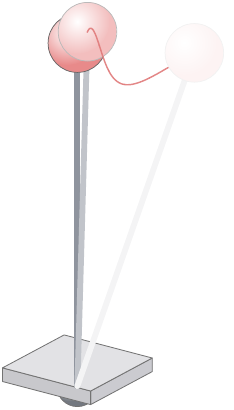}
\end{minipage}\hfill
\begin{minipage}[c]{0.68\columnwidth}\raggedleft
\pgfplotsset{lqrplot/.append style={width=0.74\linewidth}}
\begin{tikzpicture}
\begin{groupplot}[group style={group size=1 by 2, vertical sep=0.2cm, xticklabels at=edge bottom, xlabels at=edge bottom}, lqrplot, xmax=8]
\nextgroupplot[ylabel={error}]
\addplot[no marks, kcblue, thick] table[x=t, y=pos] {sim/control/hist_elastic_spherical_pendulum_inverted.dat}; \addlegendentry{position (m)}
\addplot[no marks, kcred, thick, dashed] table[x=t, y=att] {sim/control/hist_elastic_spherical_pendulum_inverted.dat}; \addlegendentry{attitude (rad)}
\nextgroupplot[ylabel={$\|u - u_\mathrm{eq}\|_\infty$}, xlabel={$t$ [s]}]
\addplot[no marks, kcgrey, thick] table[x=t, y=uf] {sim/control/hist_elastic_spherical_pendulum_inverted.dat}; \addlegendentry{force (N)}
\addplot[no marks, kcorange, thick, dashed] table[x=t, y=um] {sim/control/hist_elastic_spherical_pendulum_inverted.dat}; \addlegendentry{moment (N\,m)}
\end{groupplot}
\end{tikzpicture}
\end{minipage}
\caption{Elastic spherical pendulum, inverted: LQR example of Table~\ref{tab:control}. Left: the closed-loop run, poses at $t = 0, 1.11, 4.82$\,s, earlier ones paler. Right: norms of the errors and of the input deviation $u - u_\mathrm{eq}$.}
\label{fig:entry_elastic_spherical_pendulum}
\end{figure}

\lqr{elastic_spherical_pendulum_inverted}{upright at $l = l_0 - mg/k$}

\subsubsection{Cart with a spherical pendulum}
\builder{cart_spherical_pendulum}
\begin{figure}[!htb]\centering\scalebox{0.75}{\input{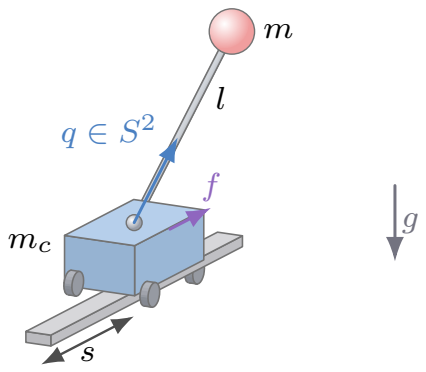}}
\caption{Cart with a spherical pendulum: the configuration space is
  $\RealR \times \Sph$, with 3 degrees of freedom and one input $f$.}
\label{fig:app_cartpole}\end{figure}
A cart of mass $m_c$ at $s e_c$ on a straight rail along the unit vector
$e_c$, which may be inclined, and a point mass $m$ at $x_b = s e_c + lq$.
Configuration $(s, q) \in \RealR \times \Sph$ (3 DOF),
$L = \half m_c \dot{s}^2 + \half m \|\dot{x}_b\|^2 - (m_c + m) g s\, e_c \cdot e_3
- mgl\, q \cdot e_3$, $\var W = \var s\, f$,
\begin{align}
  &(m_c + m)\ddot{s} + ml\, e_c \cdot \ddot{q}
    + (m_c + m) g\, e_c \cdot e_3 = f, \\
  &ml^2\dot{\omega} + ml\ddot{s}\, q \times e_c + mgl\, q \times e_3 = 0.
\end{align}

\compared{cart_spherical_pendulum}
\begin{figure}[!htb]
\captionsetup{justification=raggedright, singlelinecheck=false}
\begin{minipage}[c]{0.3\columnwidth}\centering
\includegraphics[width=\linewidth,height=4.6cm,keepaspectratio]{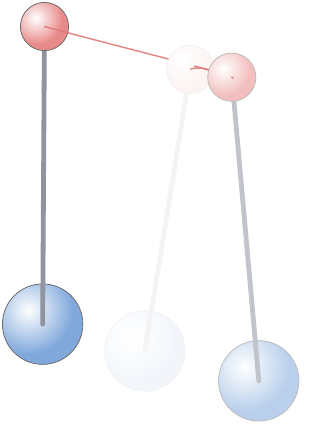}
\end{minipage}\hfill
\begin{minipage}[c]{0.68\columnwidth}\raggedleft
\pgfplotsset{lqrplot/.append style={width=0.74\linewidth}}
\begin{tikzpicture}
\begin{groupplot}[group style={group size=1 by 2, vertical sep=0.2cm, xticklabels at=edge bottom, xlabels at=edge bottom}, lqrplot, xmax=6]
\nextgroupplot[ylabel={error}]
\addplot[no marks, kcblue, thick] table[x=t, y=pos] {sim/control/hist_cart_spherical_pendulum_inverted_in_plane.dat}; \addlegendentry{position (m)}
\addplot[no marks, kcred, thick, dashed] table[x=t, y=att] {sim/control/hist_cart_spherical_pendulum_inverted_in_plane.dat}; \addlegendentry{attitude (rad)}
\nextgroupplot[ylabel={$\|u - u_\mathrm{eq}\|_\infty$}, xlabel={$t$ [s]}]
\addplot[no marks, kcgrey, thick] table[x=t, y=uf] {sim/control/hist_cart_spherical_pendulum_inverted_in_plane.dat}; \addlegendentry{force (N)}
\end{groupplot}
\end{tikzpicture}
\end{minipage}
\caption{Cart, sph.\ pendulum, in-plane start: LQR example of Table~\ref{tab:control}. Left: the closed-loop run, poses at $t = 0, 0.76, 3.31$\,s, earlier ones paler. Right: norms of the errors and of the input deviation $u - u_\mathrm{eq}$.}
\label{fig:entry_cart_spherical_pendulum}
\end{figure}

\lqr{cart_spherical_pendulum_inverted_in_plane}{upright, linearization not stabilizable (\secref{sec:control_limits}), in-plane start}


\subsubsection{Free rigid body}
\builder{free_rigid_body}
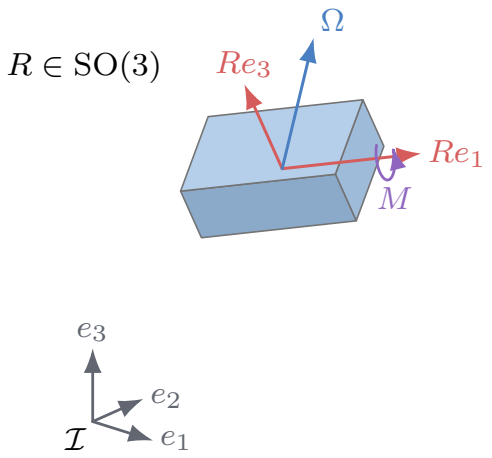
\begin{figure}[!htb]\centering\scalebox{0.75}{
\begin{tikzpicture}[line cap=round, every node/.style={font=\footnotesize}]
\filldraw[fill={rgb,1:red,0.625;green,0.735;blue,0.853}, draw=black!55, line width=0.4pt, line join=round] (2.324,1.770) -- (2.568,2.428) -- (2.383,2.838) -- (2.140,2.181) -- cycle;
\filldraw[fill={rgb,1:red,0.546;green,0.665;blue,0.793}, draw=black!55, line width=0.4pt, line join=round] (0.959,1.621) -- (2.324,1.770) -- (2.140,2.181) -- (0.775,2.032) -- cycle;
\filldraw[fill={rgb,1:red,0.711;green,0.812;blue,0.920}, draw=black!55, line width=0.4pt, line join=round] (0.775,2.032) -- (2.140,2.181) -- (2.383,2.838) -- (1.018,2.689) -- cycle;
\draw[-{Latex[length=2.2mm, width=1.6mm]}, draw={rgb,1:red,0.380;green,0.400;blue,0.440}, line width=0.7pt] (0.000,0.000) -- (0.536,-0.169);
\node[anchor=west, text={rgb,1:red,0.380;green,0.400;blue,0.440}, inner sep=1.5pt] at (0.536,-0.169) {$e_1$};
\draw[-{Latex[length=2.2mm, width=1.6mm]}, draw={rgb,1:red,0.380;green,0.400;blue,0.440}, line width=0.7pt] (0.000,0.000) -- (0.450,0.201);
\node[anchor=west, text={rgb,1:red,0.380;green,0.400;blue,0.440}, inner sep=1.5pt] at (0.450,0.201) {$e_2$};
\draw[-{Latex[length=2.2mm, width=1.6mm]}, draw={rgb,1:red,0.380;green,0.400;blue,0.440}, line width=0.7pt] (0.000,0.000) -- (0.000,0.649);
\node[anchor=south, text={rgb,1:red,0.380;green,0.400;blue,0.440}, inner sep=1.5pt] at (0.000,0.649) {$e_3$};
\node[anchor=north east, inner sep=1.5pt] at (0.000,0.000) {$\mathcal{I}$};
\draw[-{Latex[length=2.2mm, width=1.6mm]}, draw={rgb,1:red,0.840;green,0.360;blue,0.360}, line width=0.75pt] (1.671,2.230) -- (2.900,2.364);
\node[anchor=west, text={rgb,1:red,0.840;green,0.360;blue,0.360}, inner sep=1.5pt] at (2.900,2.364) {$Re_1$};
\draw[-{Latex[length=2.2mm, width=1.6mm]}, draw={rgb,1:red,0.840;green,0.360;blue,0.360}, line width=0.75pt] (1.671,2.230) -- (1.336,2.977);
\node[anchor=south, text={rgb,1:red,0.840;green,0.360;blue,0.360}, inner sep=1.5pt] at (1.336,2.977) {$Re_3$};
\draw[-{Latex[length=2.2mm, width=1.6mm]}, draw={rgb,1:red,0.290;green,0.500;blue,0.760}, line width=0.75pt] (1.671,2.230) -- (1.949,3.387);
\node[anchor=south west, text={rgb,1:red,0.290;green,0.500;blue,0.760}, inner sep=1.5pt] at (1.949,3.387) {$\Omega$};
\draw[-{Latex[length=2mm, width=1.5mm]}, draw={rgb,1:red,0.560;green,0.400;blue,0.750}, line width=0.7pt] (2.503,2.437) -- (2.501,2.418) -- (2.499,2.399) -- (2.499,2.378) -- (2.499,2.358) -- (2.500,2.336) -- (2.502,2.315) -- (2.505,2.294) -- (2.509,2.273) -- (2.514,2.253) -- (2.519,2.234) -- (2.526,2.215) -- (2.532,2.199) -- (2.540,2.183) -- (2.548,2.170) -- (2.556,2.158) -- (2.565,2.148) -- (2.574,2.140) -- (2.582,2.135) -- (2.591,2.131) -- (2.600,2.130) -- (2.609,2.132) -- (2.617,2.135) -- (2.625,2.141) -- (2.632,2.149) -- (2.639,2.159) -- (2.645,2.171) -- (2.650,2.185) -- (2.655,2.200) -- (2.658,2.217) -- (2.661,2.236) -- (2.663,2.255) -- (2.664,2.275) -- (2.664,2.296) -- (2.663,2.317) -- (2.661,2.339) -- (2.658,2.360) -- (2.655,2.381) -- (2.650,2.401) -- (2.645,2.421);
\node[anchor=north, text={rgb,1:red,0.560;green,0.400;blue,0.750}, inner sep=2pt] at (2.665,2.143) {$M$};
\node[anchor=east, inner sep=1.5pt] at (0.671,3.130) {$R \in \SOthree$};
\end{tikzpicture}}
\caption{Free rigid body: the configuration space is $\SOthree$, with 3
  degrees of freedom.}\label{fig:app_free_rigid}\end{figure}
Configuration $R \in \SOthree$ (3 DOF), $L = \half \Omega \cdot J\Omega$,
$\var W = \eta \cdot M$,
\begin{equation}
  J\dot{\Omega} + \Omega \times J\Omega = M.
\end{equation}

\compared{free_rigid_body}
\begin{figure}[!htb]
\captionsetup{justification=raggedright, singlelinecheck=false}
\centering
\includegraphics[width=0.9\columnwidth,height=3.2cm,keepaspectratio]{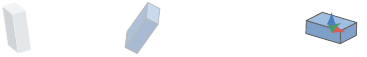}\\[2pt]
\pgfplotsset{lqrplot/.append style={width=0.74\columnwidth}}
\begin{tikzpicture}
\begin{groupplot}[group style={group size=1 by 2, vertical sep=0.2cm, xticklabels at=edge bottom, xlabels at=edge bottom}, lqrplot, xmax=10]
\nextgroupplot[ylabel={error}]
\addplot[no marks, kcblue, thick] table[x=t, y=att] {sim/control/hist_free_rigid_body_attitude.dat}; \addlegendentry{attitude (rad)}
\nextgroupplot[ylabel={$\|u - u_\mathrm{eq}\|_\infty$}, xlabel={$t$ [s]}]
\addplot[no marks, kcgrey, thick] table[x=t, y=um] {sim/control/hist_free_rigid_body_attitude.dat}; \addlegendentry{moment (N\,m)}
\end{groupplot}
\end{tikzpicture}
\caption{Free rigid body, attitude: LQR example of Table~\ref{tab:control}. Top: the closed-loop run, poses at $t = 0, 0.58, 2.5$\,s, earlier ones paler and spread apart for legibility. Bottom: norms of the errors and of the input deviation $u - u_\mathrm{eq}$.}
\label{fig:entry_free_rigid_body}
\end{figure}
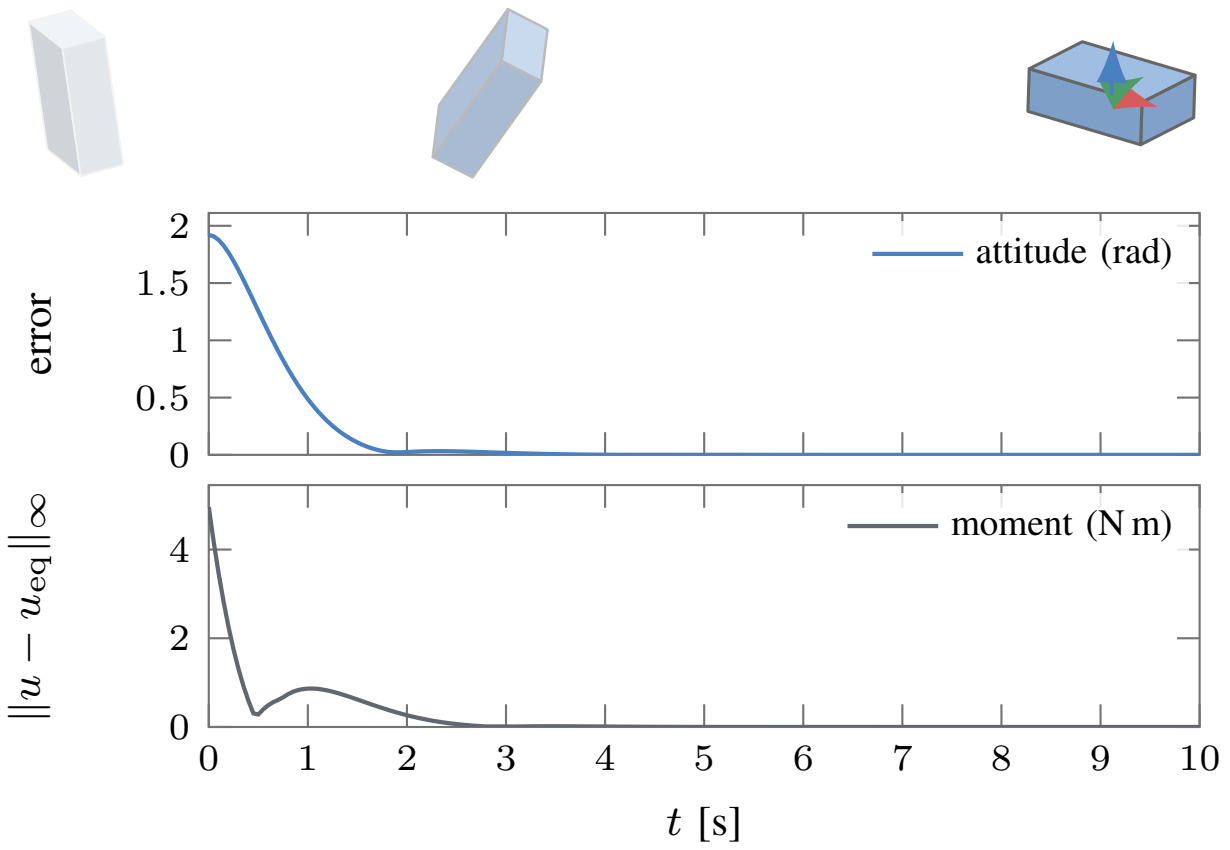

\lqr{free_rigid_body_attitude}{attitude $R = I$}

\subsubsection{Heavy top}
\builder{heavy_top}
Configuration $R \in \SOthree$ (3 DOF), inertia $J$ about the pivot,
$L = \half \Omega \cdot J\Omega - mgl\, (Re_3) \cdot e_3$,
$\var W = \eta \cdot M$,
\begin{equation}
  J\dot{\Omega} + \Omega \times J\Omega + mgl\, e_3 \times R^T e_3 = M.
\end{equation}

\compared{heavy_top}
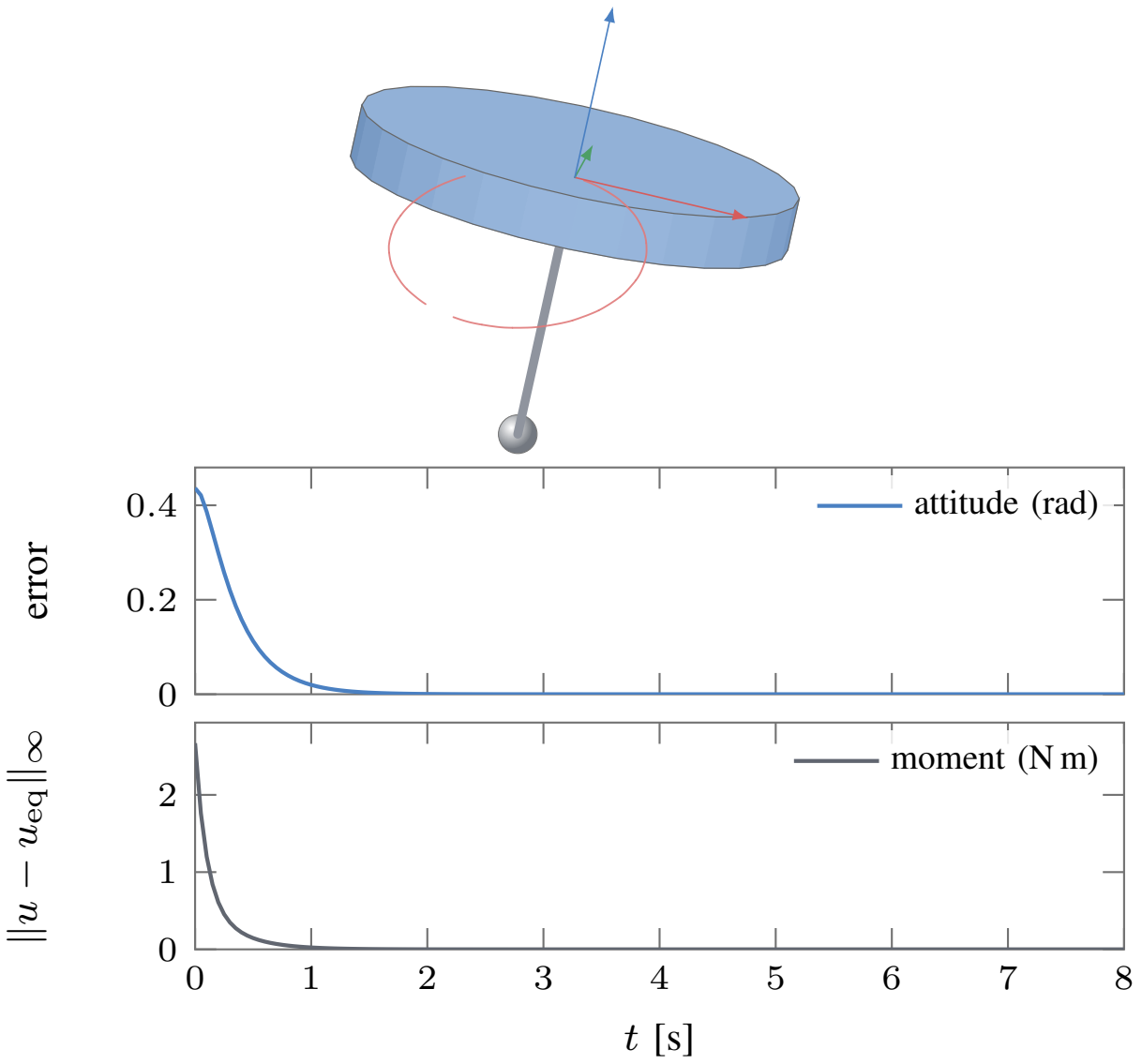
\begin{figure}[!htb]
\captionsetup{justification=raggedright, singlelinecheck=false}
\centering
\includegraphics[width=0.9\columnwidth,height=3.2cm,keepaspectratio]{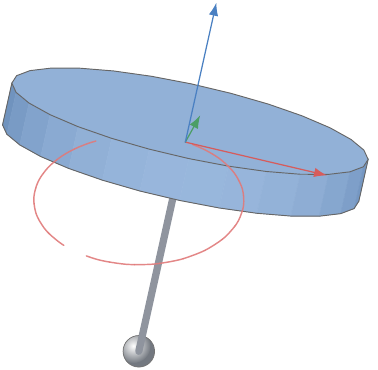}\\[2pt]
\pgfplotsset{lqrplot/.append style={width=0.74\columnwidth}}
\begin{tikzpicture}
\begin{groupplot}[group style={group size=1 by 2, vertical sep=0.2cm, xticklabels at=edge bottom, xlabels at=edge bottom}, lqrplot, xmax=8]
\nextgroupplot[ylabel={error}]
\addplot[no marks, kcblue, thick] table[x=t, y=att] {sim/control/hist_heavy_top_inverted.dat}; \addlegendentry{attitude (rad)}
\nextgroupplot[ylabel={$\|u - u_\mathrm{eq}\|_\infty$}, xlabel={$t$ [s]}]
\addplot[no marks, kcgrey, thick] table[x=t, y=um] {sim/control/hist_heavy_top_inverted.dat}; \addlegendentry{moment (N\,m)}
\end{groupplot}
\end{tikzpicture}
\caption{Heavy top, inverted. Bottom: the LQR example of Table~\ref{tab:control} (norms of the errors and of the input deviation $u - u_\mathrm{eq}$). Top (a different run): an unforced run, the pose at $t = 3.2$\,s.}
\label{fig:entry_heavy_top}
\end{figure}

\lqr{heavy_top_inverted}{upright, $R = I$}

\subsubsection{Rigid pendulum}
\builder{rigid_pendulum}
Configuration $R \in \SOthree$ (3 DOF),
$L = \half \Omega \cdot J\Omega - mg\, e_3 \cdot R\rho$,
$\var W = \eta \cdot M$.
The equation of motion, \eqnref{eq:rp_result} of \secref{sec:rigid_pendulum}, is
\begin{equation*}
  J\dot{\Omega} + \Omega \times J\Omega + mg\, \rho \times R^T e_3 = M.
\end{equation*}

\compared{rigid_pendulum}
\begin{figure}[!htb]
\captionsetup{justification=raggedright, singlelinecheck=false}
\begin{minipage}[c]{0.3\columnwidth}\centering
\includegraphics[width=\linewidth,height=4.6cm,keepaspectratio]{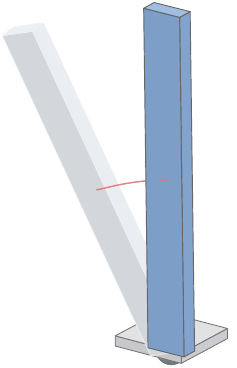}
\end{minipage}\hfill
\begin{minipage}[c]{0.68\columnwidth}\raggedleft
\pgfplotsset{lqrplot/.append style={width=0.74\linewidth}}
\begin{tikzpicture}
\begin{groupplot}[group style={group size=1 by 2, vertical sep=0.2cm, xticklabels at=edge bottom, xlabels at=edge bottom}, lqrplot, xmax=8]
\nextgroupplot[ylabel={error}]
\addplot[no marks, kcblue, thick] table[x=t, y=att] {sim/control/hist_rigid_pendulum_inverted.dat}; \addlegendentry{attitude (rad)}
\nextgroupplot[ylabel={$\|u - u_\mathrm{eq}\|_\infty$}, xlabel={$t$ [s]}]
\addplot[no marks, kcgrey, thick] table[x=t, y=um] {sim/control/hist_rigid_pendulum_inverted.dat}; \addlegendentry{moment (N\,m)}
\end{groupplot}
\end{tikzpicture}
\end{minipage}
\caption{Rigid pendulum, inverted: LQR example of Table~\ref{tab:control}. Left: the closed-loop run, poses at $t = 0, 1.35$\,s, earlier ones paler. Right: norms of the errors and of the input deviation $u - u_\mathrm{eq}$.}
\label{fig:entry_rigid_pendulum}
\end{figure}

\lqr{rigid_pendulum_inverted}{inverted}

\subsubsection{Double rigid pendulum}
\builder{double_rigid_pendulum}
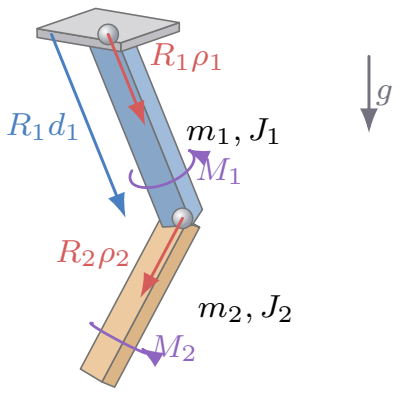
\begin{figure}[!htb]\centering\scalebox{0.75}{
\begin{tikzpicture}[line cap=round, every node/.style={font=\footnotesize}]
\filldraw[fill={rgb,1:red,0.862;green,0.711;blue,0.527}, draw=black!55, line width=0.4pt, line join=round] (-0.055,-3.065) -- (0.057,-3.111) -- (0.806,-1.702) -- (0.694,-1.656) -- cycle;
\filldraw[fill={rgb,1:red,0.930;green,0.792;blue,0.625}, draw=black!55, line width=0.4pt, line join=round] (-0.245,-2.951) -- (-0.055,-3.065) -- (0.694,-1.656) -- (0.504,-1.542) -- cycle;
\filldraw[fill={rgb,1:red,0.955;green,0.823;blue,0.661}, draw=black!55, line width=0.4pt, line join=round] (0.504,-1.542) -- (0.694,-1.656) -- (0.806,-1.702) -- (0.616,-1.588) -- cycle;
\filldraw[fill={rgb,1:red,0.628;green,0.738;blue,0.856}, draw=black!55, line width=0.4pt, line join=round] (0.739,-1.684) -- (0.831,-1.545) -- (0.176,0.077) -- (0.084,-0.063) -- cycle;
\filldraw[fill={rgb,1:red,0.533;green,0.654;blue,0.783}, draw=black!55, line width=0.4pt, line join=round] (0.480,-1.699) -- (0.739,-1.684) -- (0.084,-0.063) -- (-0.176,-0.077) -- cycle;
\filldraw[fill={rgb,1:red,0.710;green,0.811;blue,0.918}, draw=black!55, line width=0.4pt, line join=round] (-0.176,-0.077) -- (0.084,-0.063) -- (0.176,0.077) -- (-0.084,0.063) -- cycle;
\filldraw[fill={rgb,1:red,0.750;green,0.750;blue,0.766}, draw=black!55, line width=0.4pt, line join=round] (0.111,-0.152) -- (0.627,0.027) -- (0.627,0.104) -- (0.111,-0.074) -- cycle;
\filldraw[fill={rgb,1:red,0.734;green,0.734;blue,0.750}, draw=black!55, line width=0.4pt, line join=round] (-0.627,-0.027) -- (0.111,-0.152) -- (0.111,-0.074) -- (-0.627,0.051) -- cycle;
\filldraw[fill={rgb,1:red,0.842;green,0.842;blue,0.856}, draw=black!55, line width=0.4pt, line join=round] (-0.627,0.051) -- (0.111,-0.074) -- (0.627,0.104) -- (-0.111,0.229) -- cycle;
\begin{scope}\clip (0.655,-1.622) circle (0.090);\fill[fill={rgb,1:red,0.600;green,0.620;blue,0.660}] (0.655,-1.622) circle (0.090);\shade[inner color=white, outer color={rgb,1:red,0.600;green,0.620;blue,0.660}] (0.624,-1.590) circle (0.099);\end{scope}
\draw[black!55, line width=0.35pt] (0.655,-1.622) circle (0.090);
\begin{scope}\clip (0.000,0.000) circle (0.090);\fill[fill={rgb,1:red,0.600;green,0.620;blue,0.660}] (0.000,0.000) circle (0.090);\shade[inner color=white, outer color={rgb,1:red,0.600;green,0.620;blue,0.660}] (-0.032,0.032) circle (0.099);\end{scope}
\draw[black!55, line width=0.35pt] (0.000,0.000) circle (0.090);
\draw[-{Latex[length=2.2mm, width=1.6mm]}, draw={rgb,1:red,0.290;green,0.500;blue,0.760}, line width=0.75pt] (-0.500,0.000) -- (0.155,-1.622);
\node[anchor=east, text={rgb,1:red,0.290;green,0.500;blue,0.760}, inner sep=1.5pt] at (-0.172,-0.811) {$R_1 d_1$};
\draw[-{Latex[length=2.2mm, width=1.6mm]}, draw={rgb,1:red,0.840;green,0.360;blue,0.360}, line width=0.75pt] (0.000,0.000) -- (0.328,-0.811);
\node[anchor=west, text={rgb,1:red,0.840;green,0.360;blue,0.360}, inner sep=1.5pt] at (0.302,-0.203) {$R_1\rho_1$};
\draw[-{Latex[length=2.2mm, width=1.6mm]}, draw={rgb,1:red,0.840;green,0.360;blue,0.360}, line width=0.75pt] (0.655,-1.622) -- (0.281,-2.327);
\node[anchor=east, text={rgb,1:red,0.840;green,0.360;blue,0.360}, inner sep=1.5pt] at (0.267,-1.939) {$R_2\rho_2$};
\node[anchor=west, inner sep=1.5pt] at (0.628,-0.861) {$m_1, J_1$};
\node[anchor=west, inner sep=1.5pt] at (0.731,-2.427) {$m_2, J_2$};
\draw[-{Latex[length=2mm, width=1.5mm]}, draw={rgb,1:red,0.560;green,0.400;blue,0.750}, line width=0.7pt] (0.209,-1.202) -- (0.200,-1.221) -- (0.194,-1.239) -- (0.192,-1.256) -- (0.193,-1.272) -- (0.197,-1.287) -- (0.204,-1.301) -- (0.214,-1.314) -- (0.228,-1.325) -- (0.244,-1.334) -- (0.263,-1.341) -- (0.284,-1.346) -- (0.308,-1.350) -- (0.333,-1.351) -- (0.360,-1.351) -- (0.389,-1.348) -- (0.418,-1.344) -- (0.448,-1.337) -- (0.479,-1.329) -- (0.509,-1.319) -- (0.539,-1.307) -- (0.568,-1.293) -- (0.597,-1.279) -- (0.623,-1.263) -- (0.648,-1.246) -- (0.671,-1.228) -- (0.692,-1.210) -- (0.710,-1.192) -- (0.726,-1.173) -- (0.739,-1.154) -- (0.748,-1.135) -- (0.755,-1.117) -- (0.758,-1.100) -- (0.758,-1.083) -- (0.755,-1.068) -- (0.748,-1.054) -- (0.739,-1.041) -- (0.726,-1.030) -- (0.710,-1.020) -- (0.692,-1.012);
\node[anchor=north west, text={rgb,1:red,0.560;green,0.400;blue,0.750}, inner sep=2pt] at (0.692,-1.012) {$M_1$};
\draw[-{Latex[length=2mm, width=1.5mm]}, draw={rgb,1:red,0.560;green,0.400;blue,0.750}, line width=0.7pt] (-0.139,-2.548) -- (-0.147,-2.547) -- (-0.152,-2.546) -- (-0.154,-2.548) -- (-0.153,-2.550) -- (-0.150,-2.555) -- (-0.143,-2.560) -- (-0.134,-2.567) -- (-0.123,-2.576) -- (-0.108,-2.585) -- (-0.092,-2.596) -- (-0.073,-2.607) -- (-0.053,-2.620) -- (-0.030,-2.633) -- (-0.007,-2.646) -- (0.018,-2.660) -- (0.044,-2.674) -- (0.070,-2.689) -- (0.097,-2.703) -- (0.123,-2.717) -- (0.149,-2.730) -- (0.175,-2.743) -- (0.199,-2.755) -- (0.223,-2.766) -- (0.245,-2.776) -- (0.265,-2.785) -- (0.283,-2.793) -- (0.299,-2.800) -- (0.312,-2.805) -- (0.323,-2.809) -- (0.332,-2.811) -- (0.337,-2.811) -- (0.340,-2.811) -- (0.340,-2.808) -- (0.337,-2.804) -- (0.332,-2.799) -- (0.323,-2.792) -- (0.312,-2.784) -- (0.299,-2.775) -- (0.283,-2.765);
\node[anchor=west, text={rgb,1:red,0.560;green,0.400;blue,0.750}, inner sep=2pt] at (0.283,-2.765) {$M_2$};
\draw[-{Latex[length=2.2mm, width=1.6mm]}, draw={rgb,1:red,0.450;green,0.450;blue,0.500}, line width=0.75pt] (2.300,-0.194) -- (2.300,-0.873);
\node[anchor=west, text={rgb,1:red,0.450;green,0.450;blue,0.500}, inner sep=1.5pt] at (2.300,-0.534) {$g$};
\end{tikzpicture}}
\caption{Double rigid pendulum: the configuration space is
  $\SOthree \times \SOthree$, with 6 degrees of freedom.}
\label{fig:app_double_rigid}\end{figure}
Link 1 is hinged at the origin and link 2 at the point $R_1 d_1$ of link 1,
both by spherical joints ($d_1$, $\rho_1$, $\rho_2$ are body-frame vectors).
The centers of mass are at $x_1 = R_1\rho_1$ and $x_2 = R_1 d_1 + R_2\rho_2$,
and $J_1, J_2$ are the inertias about them.
Configuration $(R_1, R_2) \in \SOthree \times \SOthree$ (6 DOF),
\begin{align}
  L &= \textstyle\sum_{i=1}^{2} \big( \half \Omega_i \cdot J_i \Omega_i
       + \half m_i \|\dot{x}_i\|^2 - m_i g\, e_3 \cdot x_i \big), \nonumber \\
  \var W &= \eta_1 \cdot M_1 + \eta_2 \cdot M_2.
\end{align}
With $\ddot{x}_1$ and $\ddot{x}_2$ from~\eqnref{eq:body_acc},
\begin{align}
  &J_1\dot{\Omega}_1 + \Omega_1 \times J_1\Omega_1
    + m_1 \rho_1 \times R_1^T(\ddot{x}_1 + g e_3) \nonumber \\
  &\quad + m_2\, d_1 \times R_1^T(\ddot{x}_2 + g e_3) = M_1,
    \label{eq:app_drp1} \\
  &J_2\dot{\Omega}_2 + \Omega_2 \times J_2\Omega_2
    + m_2 \rho_2 \times R_2^T(\ddot{x}_2 + g e_3) = M_2.
    \label{eq:app_drp2}
\end{align}

\compared{double_rigid_pendulum}
\begin{figure}[!htb]
\captionsetup{justification=raggedright, singlelinecheck=false}
\centering
\includegraphics[width=0.9\columnwidth,height=3.2cm,keepaspectratio]{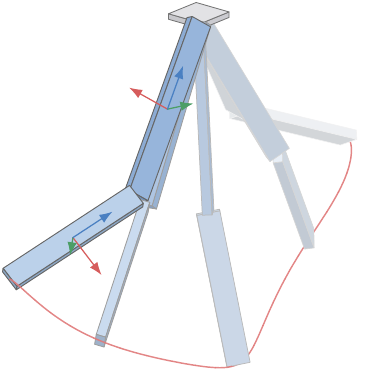}\\[2pt]
\pgfplotsset{lqrplot/.append style={width=0.74\columnwidth}}
\begin{tikzpicture}
\begin{groupplot}[group style={group size=1 by 2, vertical sep=0.2cm, xticklabels at=edge bottom, xlabels at=edge bottom}, lqrplot, xmax=8]
\nextgroupplot[ylabel={error}]
\addplot[no marks, kcblue, thick] table[x=t, y=att] {sim/control/hist_double_rigid_pendulum_inverted.dat}; \addlegendentry{attitude (rad)}
\nextgroupplot[ylabel={$\|u - u_\mathrm{eq}\|_\infty$}, xlabel={$t$ [s]}]
\addplot[no marks, kcgrey, thick] table[x=t, y=um] {sim/control/hist_double_rigid_pendulum_inverted.dat}; \addlegendentry{moment (N\,m)}
\end{groupplot}
\end{tikzpicture}
\caption{Double rigid pendulum, inverted. Bottom: the LQR example of Table~\ref{tab:control} (norms of the errors and of the input deviation $u - u_\mathrm{eq}$). Top (a different run): an unforced run, poses at $t = 0, 0.3, 0.6, 0.9, 1.2$\,s, earlier ones paler.}
\label{fig:entry_double_rigid_pendulum}
\end{figure}

\lqr{double_rigid_pendulum_inverted}{both links inverted}

\subsubsection{$n$-link rigid chain}\label{sec:app_rigid_chain}
\builder{n_link_rigid_chain}
\begin{figure}[!htb]\centering\scalebox{0.75}{
\begin{tikzpicture}[line cap=round, every node/.style={font=\footnotesize}]
\filldraw[fill={rgb,1:red,0.907;green,0.765;blue,0.592}, draw=black!55, line width=0.4pt, line join=round] (-0.530,-5.639) -- (-0.390,-5.567) -- (-0.618,-3.943) -- (-0.759,-4.015) -- cycle;
\filldraw[fill={rgb,1:red,0.873;green,0.725;blue,0.543}, draw=black!55, line width=0.4pt, line join=round] (-0.811,-5.631) -- (-0.530,-5.639) -- (-0.759,-4.015) -- (-1.039,-4.007) -- cycle;
\filldraw[fill={rgb,1:red,0.967;green,0.837;blue,0.679}, draw=black!55, line width=0.4pt, line join=round] (-1.039,-4.007) -- (-0.759,-4.015) -- (-0.618,-3.943) -- (-0.899,-3.936) -- cycle;
\filldraw[fill={rgb,1:red,0.523;green,0.720;blue,0.711}, draw=black!55, line width=0.4pt, line join=round] (-0.681,-3.340) -- (-0.554,-3.420) -- (0.563,-1.989) -- (0.437,-1.909) -- cycle;
\filldraw[fill={rgb,1:red,0.655;green,0.828;blue,0.820}, draw=black!55, line width=0.4pt, line join=round] (-0.891,-3.159) -- (-0.681,-3.340) -- (0.437,-1.909) -- (0.227,-1.728) -- cycle;
\filldraw[fill={rgb,1:red,0.665;green,0.836;blue,0.829}, draw=black!55, line width=0.4pt, line join=round] (0.227,-1.728) -- (0.437,-1.909) -- (0.563,-1.989) -- (0.353,-1.808) -- cycle;
\filldraw[fill={rgb,1:red,0.614;green,0.726;blue,0.845}, draw=black!55, line width=0.4pt, line join=round] (0.475,-1.926) -- (0.603,-1.811) -- (0.208,0.048) -- (0.080,-0.068) -- cycle;
\filldraw[fill={rgb,1:red,0.546;green,0.665;blue,0.792}, draw=black!55, line width=0.4pt, line join=round] (0.188,-1.907) -- (0.475,-1.926) -- (0.080,-0.068) -- (-0.208,-0.048) -- cycle;
\filldraw[fill={rgb,1:red,0.717;green,0.816;blue,0.924}, draw=black!55, line width=0.4pt, line join=round] (-0.208,-0.048) -- (0.080,-0.068) -- (0.208,0.048) -- (-0.080,0.068) -- cycle;
\filldraw[fill={rgb,1:red,0.750;green,0.750;blue,0.766}, draw=black!55, line width=0.4pt, line join=round] (0.144,-0.197) -- (0.815,0.035) -- (0.815,0.136) -- (0.144,-0.096) -- cycle;
\filldraw[fill={rgb,1:red,0.734;green,0.734;blue,0.750}, draw=black!55, line width=0.4pt, line join=round] (-0.815,-0.035) -- (0.144,-0.197) -- (0.144,-0.096) -- (-0.815,0.066) -- cycle;
\filldraw[fill={rgb,1:red,0.842;green,0.842;blue,0.856}, draw=black!55, line width=0.4pt, line join=round] (-0.815,0.066) -- (0.144,-0.096) -- (0.815,0.136) -- (-0.144,0.298) -- cycle;
\begin{scope}\clip (-0.829,-3.975) circle (0.091);\fill[fill={rgb,1:red,0.600;green,0.620;blue,0.660}] (-0.829,-3.975) circle (0.091);\shade[inner color=white, outer color={rgb,1:red,0.600;green,0.620;blue,0.660}] (-0.861,-3.944) circle (0.100);\end{scope}
\draw[black!55, line width=0.35pt] (-0.829,-3.975) circle (0.091);
\begin{scope}\clip (-0.723,-3.289) circle (0.091);\fill[fill={rgb,1:red,0.600;green,0.620;blue,0.660}] (-0.723,-3.289) circle (0.091);\shade[inner color=white, outer color={rgb,1:red,0.600;green,0.620;blue,0.660}] (-0.755,-3.257) circle (0.100);\end{scope}
\draw[black!55, line width=0.35pt] (-0.723,-3.289) circle (0.091);
\begin{scope}\clip (0.395,-1.859) circle (0.091);\fill[fill={rgb,1:red,0.600;green,0.620;blue,0.660}] (0.395,-1.859) circle (0.091);\shade[inner color=white, outer color={rgb,1:red,0.600;green,0.620;blue,0.660}] (0.363,-1.827) circle (0.100);\end{scope}
\draw[black!55, line width=0.35pt] (0.395,-1.859) circle (0.091);
\begin{scope}\clip (0.000,0.000) circle (0.091);\fill[fill={rgb,1:red,0.600;green,0.620;blue,0.660}] (0.000,0.000) circle (0.091);\shade[inner color=white, outer color={rgb,1:red,0.600;green,0.620;blue,0.660}] (-0.032,0.032) circle (0.100);\end{scope}
\draw[black!55, line width=0.35pt] (0.000,0.000) circle (0.091);
\draw[black!60, line width=1.2pt, dash pattern=on 0.1pt off 3pt] (-0.723,-3.289) -- (-0.829,-3.975);
\draw[-{Latex[length=2.2mm, width=1.6mm]}, draw={rgb,1:red,0.290;green,0.500;blue,0.760}, line width=0.75pt] (-0.585,0.000) -- (-0.190,-1.859);
\node[anchor=east, text={rgb,1:red,0.290;green,0.500;blue,0.760}, inner sep=1.5pt] at (-0.387,-0.929) {$R_1 d_1$};
\draw[-{Latex[length=2.2mm, width=1.6mm]}, draw={rgb,1:red,0.840;green,0.360;blue,0.360}, line width=0.75pt] (0.000,0.000) -- (0.148,-0.697);
\node[anchor=west, text={rgb,1:red,0.840;green,0.360;blue,0.360}, inner sep=1.5pt] at (0.404,-0.488) {$R_1\rho_1$};
\draw[-{Latex[length=2.2mm, width=1.6mm]}, draw={rgb,1:red,0.840;green,0.360;blue,0.360}, line width=0.75pt] (0.395,-1.859) -- (-0.044,-2.421);
\node[anchor=west, text={rgb,1:red,0.840;green,0.360;blue,0.360}, inner sep=1.5pt] at (0.476,-2.090) {$R_2\rho_2$};
\draw[-{Latex[length=2.2mm, width=1.6mm]}, draw={rgb,1:red,0.840;green,0.360;blue,0.360}, line width=0.75pt] (-0.829,-3.975) -- (-0.715,-4.787);
\node[anchor=west, text={rgb,1:red,0.840;green,0.360;blue,0.360}, inner sep=1.5pt] at (-0.560,-4.463) {$R_n\rho_n$};
\node[anchor=east, inner sep=1.5pt] at (0.245,-1.759) {$p_2$};
\draw[-{Latex[length=2mm, width=1.5mm]}, draw={rgb,1:red,0.560;green,0.400;blue,0.750}, line width=0.7pt] (-0.041,-1.226) -- (-0.051,-1.242) -- (-0.057,-1.257) -- (-0.060,-1.272) -- (-0.059,-1.287) -- (-0.054,-1.300) -- (-0.046,-1.313) -- (-0.034,-1.324) -- (-0.019,-1.335) -- (-0.001,-1.344) -- (0.020,-1.351) -- (0.044,-1.357) -- (0.071,-1.362) -- (0.100,-1.364) -- (0.130,-1.366) -- (0.162,-1.365) -- (0.195,-1.363) -- (0.229,-1.359) -- (0.264,-1.354) -- (0.298,-1.347) -- (0.331,-1.338) -- (0.364,-1.328) -- (0.396,-1.317) -- (0.426,-1.305) -- (0.454,-1.292) -- (0.480,-1.278) -- (0.504,-1.263) -- (0.524,-1.248) -- (0.542,-1.233) -- (0.556,-1.217) -- (0.567,-1.201) -- (0.574,-1.186) -- (0.578,-1.171) -- (0.578,-1.156) -- (0.574,-1.143) -- (0.567,-1.130) -- (0.556,-1.118) -- (0.542,-1.107) -- (0.524,-1.098) -- (0.504,-1.090);
\node[anchor=west, text={rgb,1:red,0.560;green,0.400;blue,0.750}, inner sep=2pt] at (0.504,-1.090) {$\tau_1$};
\draw[-{Latex[length=2mm, width=1.5mm]}, draw={rgb,1:red,0.560;green,0.400;blue,0.750}, line width=0.7pt] (-0.604,-2.633) -- (-0.612,-2.630) -- (-0.618,-2.629) -- (-0.620,-2.630) -- (-0.619,-2.634) -- (-0.615,-2.640) -- (-0.609,-2.648) -- (-0.599,-2.658) -- (-0.587,-2.670) -- (-0.573,-2.684) -- (-0.555,-2.700) -- (-0.536,-2.717) -- (-0.515,-2.735) -- (-0.492,-2.755) -- (-0.467,-2.775) -- (-0.441,-2.796) -- (-0.415,-2.818) -- (-0.387,-2.839) -- (-0.360,-2.861) -- (-0.333,-2.882) -- (-0.305,-2.902) -- (-0.279,-2.922) -- (-0.253,-2.941) -- (-0.229,-2.958) -- (-0.207,-2.974) -- (-0.186,-2.988) -- (-0.167,-3.000) -- (-0.150,-3.011) -- (-0.136,-3.019) -- (-0.125,-3.025) -- (-0.116,-3.029) -- (-0.110,-3.030) -- (-0.107,-3.030) -- (-0.107,-3.026) -- (-0.110,-3.021) -- (-0.116,-3.014) -- (-0.125,-3.004) -- (-0.136,-2.992) -- (-0.150,-2.979) -- (-0.167,-2.963);
\node[anchor=west, text={rgb,1:red,0.560;green,0.400;blue,0.750}, inner sep=2pt] at (-0.167,-2.963) {$\tau_2$};
\draw[-{Latex[length=2.2mm, width=1.6mm]}, draw={rgb,1:red,0.450;green,0.450;blue,0.500}, line width=0.75pt] (2.340,-0.378) -- (2.340,-1.261);
\node[anchor=west, text={rgb,1:red,0.450;green,0.450;blue,0.500}, inner sep=1.5pt] at (2.340,-0.820) {$g$};
\end{tikzpicture}}
\caption{Chain of $n$ rigid links on spherical joints, with joint
  torques $\tau_k$. The configuration space is $(\SOthree)^n$, with $3n$
  degrees of freedom. Fig.~\ref{fig:gallery}(h) shows a simulation with
  $n = 4$.}
\label{fig:app_rigid_chain}\end{figure}
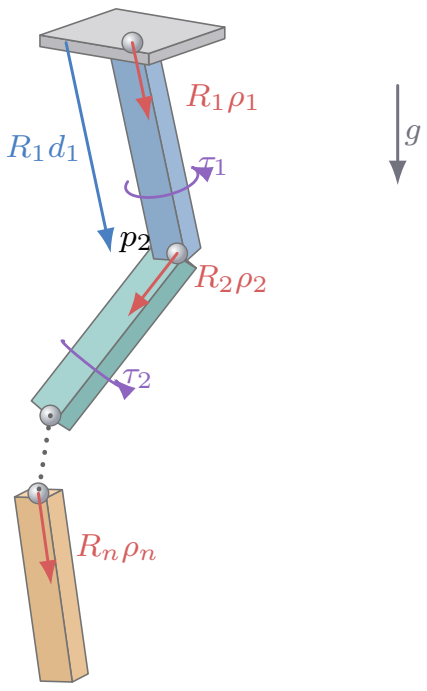
A chain of $n$ rigid links on spherical joints: link 1 is hinged at the
origin and link $k + 1$ at the end of link $k$.
Link $k$ has attitude $R_k$, mass $m_k$, inertia $J_k$ about its center of
mass, its center of mass at $\rho_k$ and its lower joint at $d_k$ from its
upper joint (constant body-frame vectors).
The joints are at $p_1 = 0$, $p_{k+1} = p_k + R_k d_k$, and the centers of
mass at $x_k = p_k + R_k\rho_k$.
Configuration $(R_1, \ldots, R_n) \in (\SOthree)^n$ ($3n$ DOF),
\begin{align}
  L &= \textstyle\sum_{k=1}^{n} \big( \half \Omega_k \cdot J_k \Omega_k
       + \half m_k \|\dot{x}_k\|^2 - m_k g\, e_3 \cdot x_k \big), \nonumber \\
  \var W &= \textstyle\sum_{k=1}^{n} \eta_k \cdot R_k^T(\tau_k - \tau_{k+1}),
\end{align}
where $\tau_k$ is the inertial-frame torque of joint $k$, acting on link $k$
and $-\tau_k$ on link $k - 1$, and $\tau_{n+1} = 0$.
With $\ddot{x}_k = \sum_{i<k} \frac{d^2}{dt^2}(R_i d_i)
+ \frac{d^2}{dt^2}(R_k\rho_k)$ from~\eqnref{eq:body_acc}, for
$k = 1, \ldots, n$,
\begin{align}
  &J_k\dot{\Omega}_k + \Omega_k \times J_k\Omega_k
    + m_k \rho_k \times R_k^T(\ddot{x}_k + g e_3) \nonumber \\
  &\quad + d_k \times R_k^T \textstyle\sum_{j>k} m_j(\ddot{x}_j + g e_3)
    = R_k^T(\tau_k - \tau_{k+1}),
  \label{eq:app_rigid_chain}
\end{align}
where the sum over $j > k$ is empty for $k = n$.
We checked~\eqnref{eq:app_rigid_chain} for $n = 1, \ldots, 5$.

\begin{rem}
For $n = 2$ the Lagrangian is that of the double rigid pendulum term for
term, and with $M_1 = R_1^T(\tau_1 - \tau_2)$ and $M_2 = R_2^T\tau_2$,
\eqnref{eq:app_rigid_chain} is~\eqnref{eq:app_drp1}--\eqnref{eq:app_drp2}.
\end{rem}

\compared{n_link_rigid_chain}
\begin{figure}[!htb]
\captionsetup{justification=raggedright, singlelinecheck=false}
\begin{minipage}[c]{0.3\columnwidth}\centering
\includegraphics[width=\linewidth,height=4.6cm,keepaspectratio]{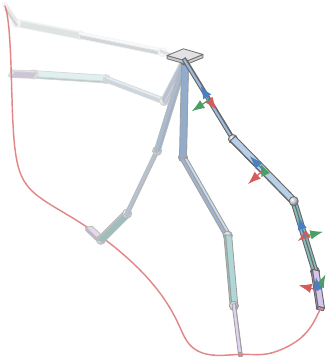}
\end{minipage}\hfill
\begin{minipage}[c]{0.68\columnwidth}\raggedleft
\pgfplotsset{lqrplot/.append style={width=0.74\linewidth}}
\begin{tikzpicture}
\begin{groupplot}[group style={group size=1 by 2, vertical sep=0.2cm, xticklabels at=edge bottom, xlabels at=edge bottom}, lqrplot, xmax=10]
\nextgroupplot[ylabel={error}]
\addplot[no marks, kcblue, thick] table[x=t, y=att] {sim/control/hist_n_link_rigid_chain_inverted.dat}; \addlegendentry{attitude (rad)}
\nextgroupplot[ylabel={$\|u - u_\mathrm{eq}\|_\infty$}, xlabel={$t$ [s]}]
\addplot[no marks, kcgrey, thick] table[x=t, y=um] {sim/control/hist_n_link_rigid_chain_inverted.dat}; \addlegendentry{moment (N\,m)}
\end{groupplot}
\end{tikzpicture}
\end{minipage}
\caption{Rigid chain ($n = 3$), inverted. Right: the LQR example of Table~\ref{tab:control} (norms of the errors and of the input deviation $u - u_\mathrm{eq}$). Left (a different run): an unforced run, poses at $t = 0, 0.3, 0.6, 0.9, 1.2$\,s, earlier ones paler.}
\label{fig:entry_n_link_rigid_chain}
\end{figure}
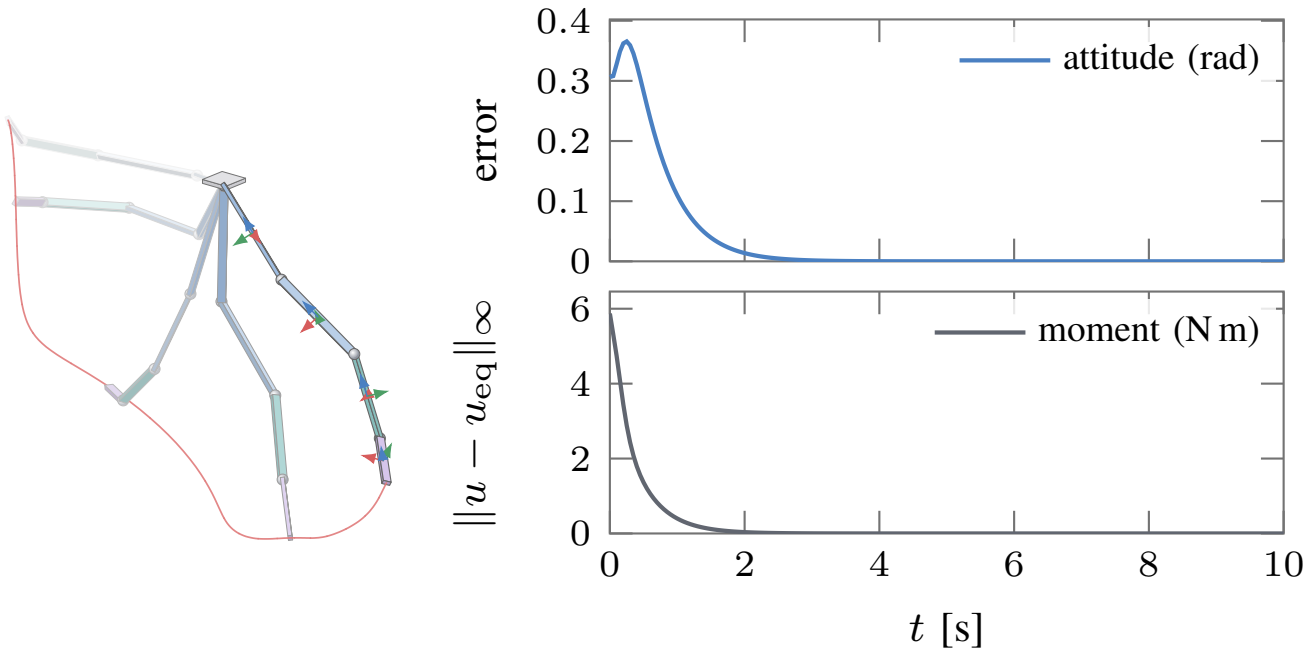

\lqr{n_link_rigid_chain_inverted}{$n = 3$, all links inverted}

\subsubsection{Two rigid bodies joined by a ball joint}
\builder{two_rigid_bodies_spherical_joint}
Two free bodies: body 1 has its center of mass at $x$, the joint is at
$x + R_1\rho_1$, and body 2 has its center of mass at
$x_2 = x + R_1\rho_1 + R_2\rho_2$.
Configuration $(x, R_1, R_2) \in \RealR^3 \times \SOthree \times \SOthree$ (9 DOF),
\begin{align}
  L &= \half m_1 \|\dot{x}\|^2 + \half m_2 \|\dot{x}_2\|^2
       + \textstyle\sum_{i} \half \Omega_i \cdot J_i \Omega_i \nonumber \\
    &\quad - m_1 g\, e_3 \cdot x - m_2 g\, e_3 \cdot x_2, \nonumber \\
  \var W &= \var x \cdot F + \eta_1 \cdot M_1 + \eta_2 \cdot M_2.
\end{align}
With $\ddot{x}_2$ from~\eqnref{eq:body_acc},
\begin{align}
  m_1(\ddot{x} + g e_3) + m_2(\ddot{x}_2 + g e_3) &= F, \\
  J_1\dot{\Omega}_1 + \Omega_1 \times J_1\Omega_1
    + m_2 \rho_1 \times R_1^T(\ddot{x}_2 + g e_3) &= M_1, \\
  J_2\dot{\Omega}_2 + \Omega_2 \times J_2\Omega_2
    + m_2 \rho_2 \times R_2^T(\ddot{x}_2 + g e_3) &= M_2.
\end{align}

\compared{two_rigid_bodies_spherical_joint}
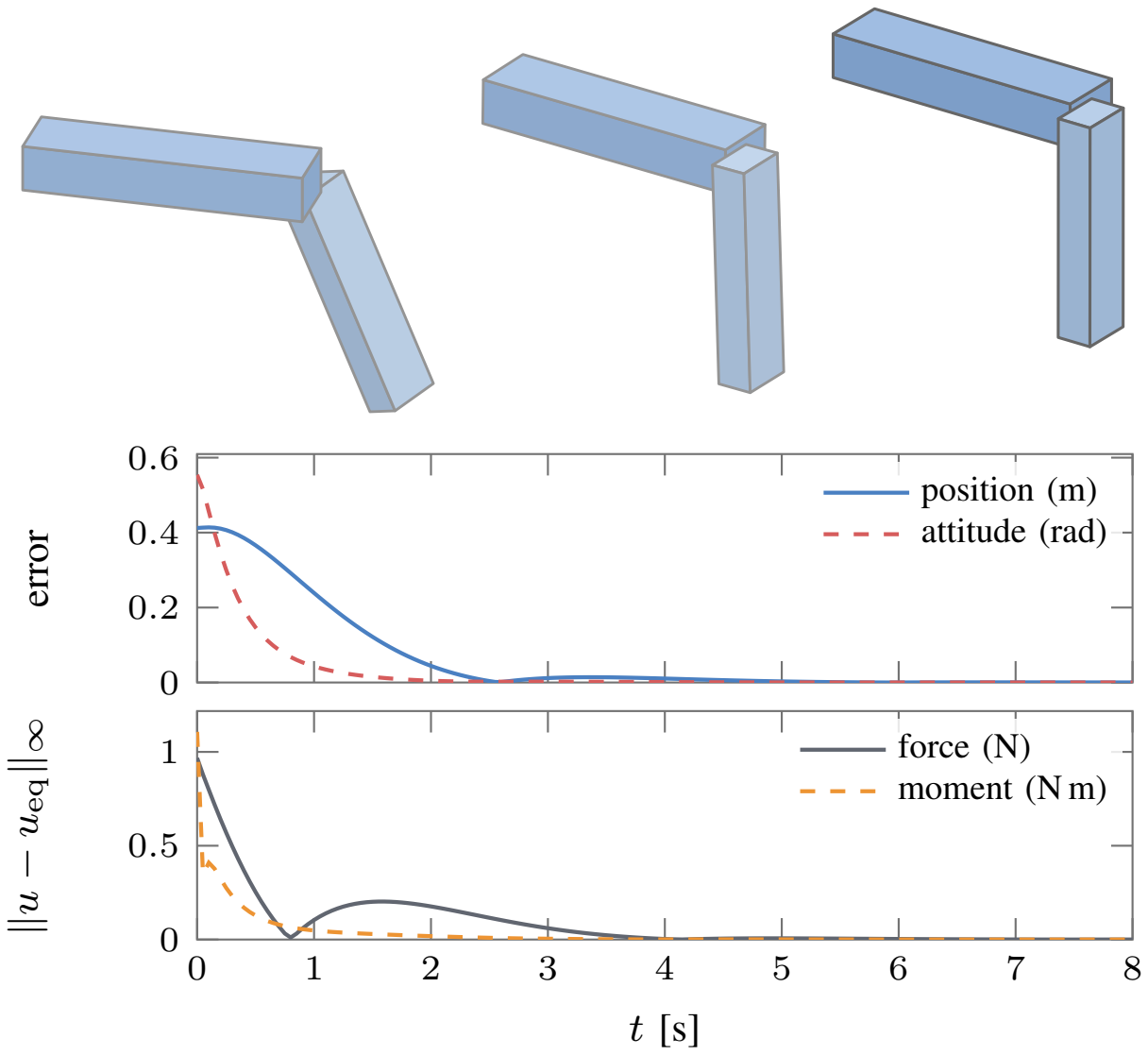
\begin{figure}[!htb]
\captionsetup{justification=raggedright, singlelinecheck=false}
\centering
\includegraphics[width=0.9\columnwidth,height=3.2cm,keepaspectratio]{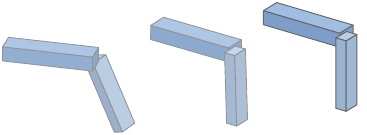}\\[2pt]
\pgfplotsset{lqrplot/.append style={width=0.74\columnwidth}}
\begin{tikzpicture}
\begin{groupplot}[group style={group size=1 by 2, vertical sep=0.2cm, xticklabels at=edge bottom, xlabels at=edge bottom}, lqrplot, xmax=8]
\nextgroupplot[ylabel={error}]
\addplot[no marks, kcblue, thick] table[x=t, y=pos] {sim/control/hist_two_rigid_bodies_spherical_joint_hold.dat}; \addlegendentry{position (m)}
\addplot[no marks, kcred, thick, dashed] table[x=t, y=att] {sim/control/hist_two_rigid_bodies_spherical_joint_hold.dat}; \addlegendentry{attitude (rad)}
\nextgroupplot[ylabel={$\|u - u_\mathrm{eq}\|_\infty$}, xlabel={$t$ [s]}]
\addplot[no marks, kcgrey, thick] table[x=t, y=uf] {sim/control/hist_two_rigid_bodies_spherical_joint_hold.dat}; \addlegendentry{force (N)}
\addplot[no marks, kcorange, thick, dashed] table[x=t, y=um] {sim/control/hist_two_rigid_bodies_spherical_joint_hold.dat}; \addlegendentry{moment (N\,m)}
\end{groupplot}
\end{tikzpicture}
\caption{Two bodies, ball joint, hold: LQR example of Table~\ref{tab:control}. Top: the closed-loop run, poses at $t = 0, 1, 4$\,s, drawn apart left to right for legibility (the displacement between them is not part of the motion). Bottom: norms of the errors and of the input deviation $u - u_\mathrm{eq}$.}
\label{fig:entry_two_rigid_bodies_spherical_joint}
\end{figure}

\lqr{two_rigid_bodies_spherical_joint_hold}{body 1 level, body 2 hanging}

\subsubsection{Rigid body}
\builder{rigid_body}
Configuration $(x, R) \in \RealR^3 \times \SOthree$ (6 DOF),
$L = \half m \|\dot{x}\|^2 + \half \Omega \cdot J\Omega - mg\, e_3 \cdot x$,
$\var W = \var x \cdot F + \eta \cdot M$,
\begin{equation}
  m(\ddot{x} + g e_3) = F, \qquad J\dot{\Omega} + \Omega \times J\Omega = M.
\end{equation}

\compared{rigid_body}
\begin{figure}[!htb]
\captionsetup{justification=raggedright, singlelinecheck=false}
\centering
\includegraphics[width=0.9\columnwidth,height=3.2cm,keepaspectratio]{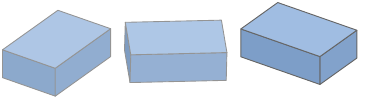}\\[2pt]
\pgfplotsset{lqrplot/.append style={width=0.74\columnwidth}}
\begin{tikzpicture}
\begin{groupplot}[group style={group size=1 by 2, vertical sep=0.2cm, xticklabels at=edge bottom, xlabels at=edge bottom}, lqrplot, xmax=10]
\nextgroupplot[ylabel={error}]
\addplot[no marks, kcblue, thick] table[x=t, y=pos] {sim/control/hist_rigid_body_pose.dat}; \addlegendentry{position (m)}
\addplot[no marks, kcred, thick, dashed] table[x=t, y=att] {sim/control/hist_rigid_body_pose.dat}; \addlegendentry{attitude (rad)}
\nextgroupplot[ylabel={$\|u - u_\mathrm{eq}\|_\infty$}, xlabel={$t$ [s]}]
\addplot[no marks, kcgrey, thick] table[x=t, y=uf] {sim/control/hist_rigid_body_pose.dat}; \addlegendentry{force (N)}
\addplot[no marks, kcorange, thick, dashed] table[x=t, y=um] {sim/control/hist_rigid_body_pose.dat}; \addlegendentry{moment (N\,m)}
\end{groupplot}
\end{tikzpicture}
\caption{Rigid body, pose: LQR example of Table~\ref{tab:control}. Top: the closed-loop run, poses at $t = 0, 0.6, 4.3$\,s, drawn apart left to right for legibility (the displacement between them is not part of the motion). Bottom: norms of the errors and of the input deviation $u - u_\mathrm{eq}$.}
\label{fig:entry_rigid_body}
\end{figure}
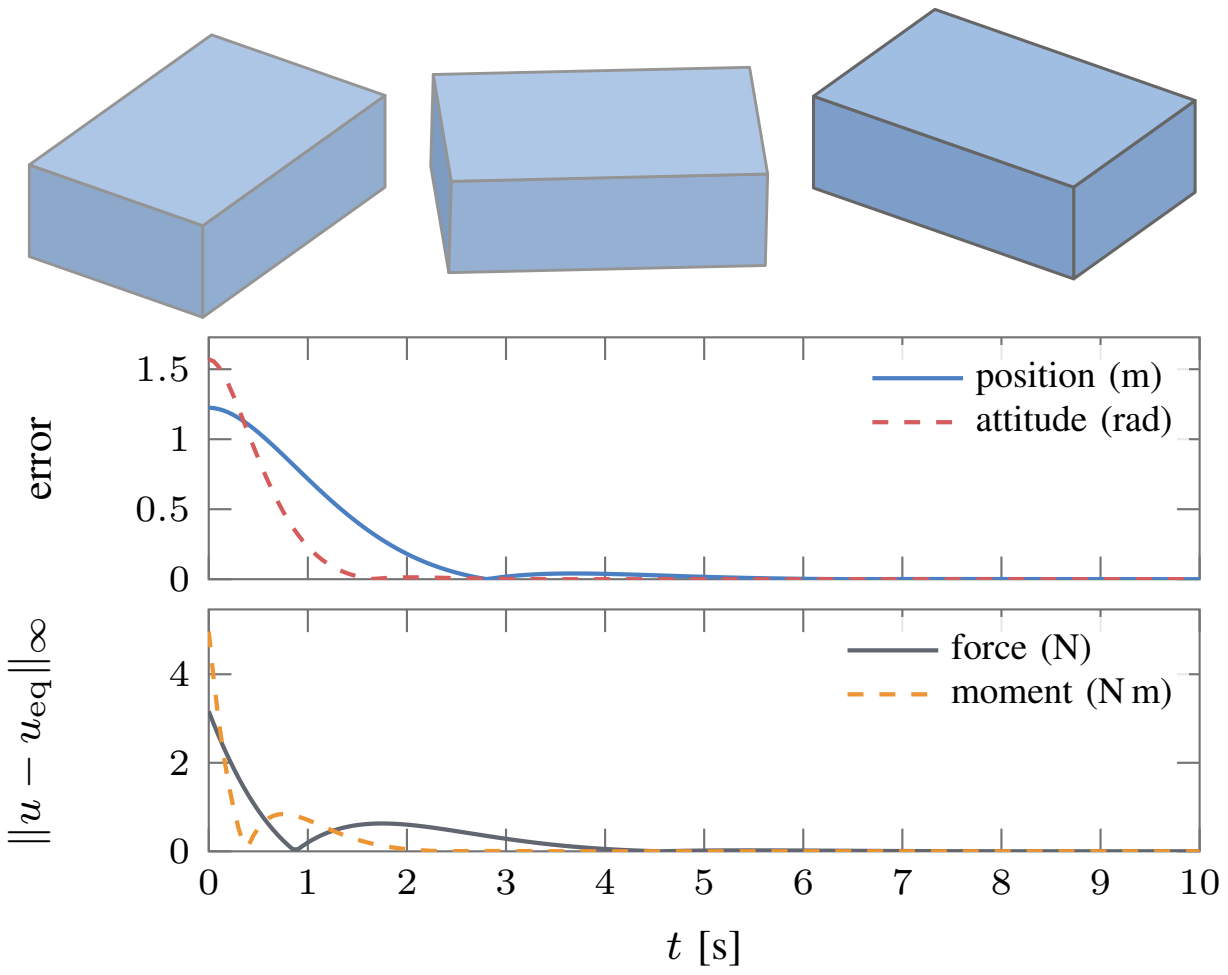

\lqr{rigid_body_pose}{pose $(0, I)$}

\subsubsection{Spacecraft with reaction wheels}
\builder{spacecraft_reaction_wheels}
\begin{figure}[!htb]\centering\scalebox{0.75}{\input{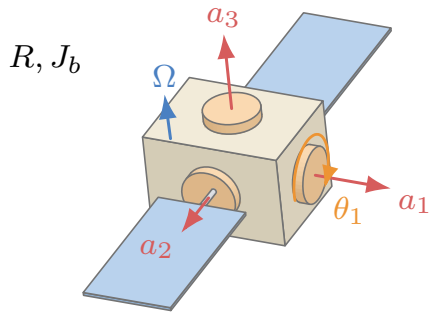}}
\caption{Spacecraft with three reaction wheels on the body axes $a_i$. The configuration space is $\SOthree$ and
  three scalar wheel angles $\theta_i$, with 6 degrees of freedom.
  Fig.~\ref{fig:gallery}(g) shows a slew.}
\label{fig:app_spacecraft}\end{figure}
A rigid spacecraft with attitude $R$ and three axisymmetric reaction wheels
that spin about the body-fixed unit axes $a_i$, with axial inertia $I_i$ and
angle $\theta_i$ relative to the bus, $i = 1, 2, 3$.
$J_b$ is the inertia of the spacecraft about its center of mass with the
wheels locked, minus the axial inertias of the wheels.
The wheel angles are cyclic, so they can be declared in $\RealR$, as
here, or on $\Sone$, as in the next entry.
Configuration $(R, \theta_1, \theta_2, \theta_3) \in \SOthree \times \RealR
\times \RealR \times \RealR$ (6 DOF),
\begin{align}
  L &= \half \Omega \cdot J_b\Omega
    + \textstyle\sum_{i} \half I_i (\dot{\theta}_i + a_i \cdot \Omega)^2,
    \nonumber \\
  \var W &= \textstyle\sum_{i} \tau_i\, \var\theta_i,
\end{align}
where the motor torque $\tau_i$ acts on wheel $i$ and its reaction on the
bus.
With $J' = J_b + \sum_i I_i a_i a_i^T$,
\begin{align}
  &J'\dot{\Omega} + \textstyle\sum_i I_i \ddot{\theta}_i a_i \nonumber \\
  &\quad + \Omega \times \big(J'\Omega
    + \textstyle\sum_i I_i \dot{\theta}_i a_i\big) = 0,
    \label{eq:app_sc_R} \\
  &I_i (a_i \cdot \dot{\Omega} + \ddot{\theta}_i) = \tau_i.
    \label{eq:app_sc_wheel}
\end{align}
Without input, the energy and the inertial angular momentum
$R(J'\Omega + \sum_i I_i \dot{\theta}_i a_i)$ are conserved.

\begin{rem}[Note on~{\cite[Sec.~9.10, p.~453]{lee2018global}}]
For symmetric wheels whose axes pass through their centers of mass, without
translation and without external moment,
\eqnref{eq:app_sc_R}--\eqnref{eq:app_sc_wheel} are the
equations~\cite[(9.61)--(9.62)]{lee2018global}, with the book's
$\alpha_i = I_i$, spin axes $s_i = a_i$ and wheel rates
$\omega_i = \dot{\theta}_i$, and the tests compare them.
The book writes $J'$ as the inertia of the bus plus
$\sum_i (m_i \hatmap{\rho}_i^T \hatmap{\rho}_i + J_i)$, with $m_i$ and
$\rho_i$ the mass and position of wheel $i$, using $Q_i J_i Q_i^T = J_i$,
where $Q_i \in \SOthree$ maps the frame of wheel $i$ to the body frame.
This holds for $J_i = \mathrm{diag}(\alpha_i, \beta_i, \beta_i)$ only when
$s_i = e_1$.
For a general axis,
$Q_i J_i Q_i^T = \alpha_i s_i s_i^T + \beta_i (I_3 - s_i s_i^T)$, with $I_3$ the identity.
We use this form, with the transverse part and the mass term in $J_b$, which
gives $J'$ above.
\end{rem}

\compared{spacecraft_reaction_wheels}
\begin{figure}[!htb]
\captionsetup{justification=raggedright, singlelinecheck=false}
\centering
\includegraphics[width=0.9\columnwidth,height=3.2cm,keepaspectratio]{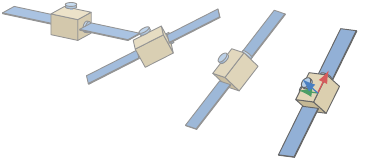}\\[2pt]
\pgfplotsset{lqrplot/.append style={width=0.74\columnwidth}}
\begin{tikzpicture}
\begin{groupplot}[group style={group size=1 by 2, vertical sep=0.2cm, xticklabels at=edge bottom, xlabels at=edge bottom}, lqrplot, xmax=25]
\nextgroupplot[ylabel={error}]
\addplot[no marks, kcblue, thick] table[x=t, y=att] {sim/control/hist_spacecraft_reaction_wheels_slew.dat}; \addlegendentry{attitude (rad)}
\nextgroupplot[ylabel={$\|u - u_\mathrm{eq}\|_\infty$}, xlabel={$t$ [s]}]
\addplot[no marks, kcgrey, thick] table[x=t, y=um] {sim/control/hist_spacecraft_reaction_wheels_slew.dat}; \addlegendentry{moment (N\,m)}
\end{groupplot}
\end{tikzpicture}
\caption{Spacecraft, wheels in $\RealR$, slew. Bottom: the LQR example of Table~\ref{tab:control} (norms of the errors and of the input deviation $u - u_\mathrm{eq}$). Top (a different run): a rest-to-rest slew under a PD law, poses at $t = 0, 1.5, 3, 6$\,s, earlier ones paler and spread apart for legibility.}
\label{fig:entry_spacecraft_reaction_wheels}
\end{figure}

\lqr{spacecraft_reaction_wheels_slew}{rest-to-rest slew to $R = I$}

\subsubsection{Spacecraft with wheel angles on $\Sone$}
\builder{spacecraft_reaction_wheels_s1}
The spacecraft above with each wheel direction $q_i \in \Sone$, in the plane
normal to the body axis $a_i$, instead of the angle $\theta_i$, and the wheel
rate is the scalar $\omega_i$ of~\eqnref{eq:s1_kin}.
Configuration $(R, q_1, q_2, q_3) \in \SOthree \times (\Sone)^3$ (6 DOF),
$L$ as above with $\dot{\theta}_i$ replaced by $\omega_i$, and
$\var W = \sum_i \gamma_i \tau_i$.
With the total angular momentum in the body frame
$H = J_b\Omega + \sum_i I_i (\omega_i + a_i \cdot \Omega) a_i$,
\begin{align}
  \dot{H} + \Omega \times H &= 0, \label{eq:app_sc1_R} \\
  I_i (\dot{\omega}_i + a_i \cdot \dot{\Omega}) &= \tau_i,
\end{align}
where $\dot{H}$ is the derivative in the body frame.
These are~\eqnref{eq:app_sc_R}--\eqnref{eq:app_sc_wheel} with
$\dot{\theta}_i = \omega_i$, and the library derives the same equations from
both models.

\compared{spacecraft_reaction_wheels_s1}
\begin{figure}[!htb]
\captionsetup{justification=raggedright, singlelinecheck=false}
\centering
\includegraphics[width=0.9\columnwidth,height=3.2cm,keepaspectratio]{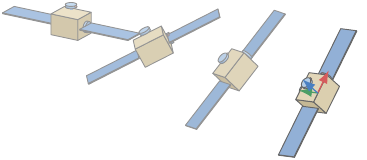}\\[2pt]
\pgfplotsset{lqrplot/.append style={width=0.74\columnwidth}}
\begin{tikzpicture}
\begin{groupplot}[group style={group size=1 by 2, vertical sep=0.2cm, xticklabels at=edge bottom, xlabels at=edge bottom}, lqrplot, xmax=25]
\nextgroupplot[ylabel={error}]
\addplot[no marks, kcblue, thick] table[x=t, y=att] {sim/control/hist_spacecraft_reaction_wheels_s1_slew.dat}; \addlegendentry{attitude (rad)}
\nextgroupplot[ylabel={$\|u - u_\mathrm{eq}\|_\infty$}, xlabel={$t$ [s]}]
\addplot[no marks, kcgrey, thick] table[x=t, y=um] {sim/control/hist_spacecraft_reaction_wheels_s1_slew.dat}; \addlegendentry{moment (N\,m)}
\end{groupplot}
\end{tikzpicture}
\caption{Spacecraft, wheels on $S^1$, slew. Bottom: the LQR example of Table~\ref{tab:control} (norms of the errors and of the input deviation $u - u_\mathrm{eq}$). Top (a different run): a rest-to-rest slew under a PD law, poses at $t = 0, 1.5, 3, 6$\,s, earlier ones paler and spread apart for legibility.}
\label{fig:entry_spacecraft_reaction_wheels_s1}
\end{figure}
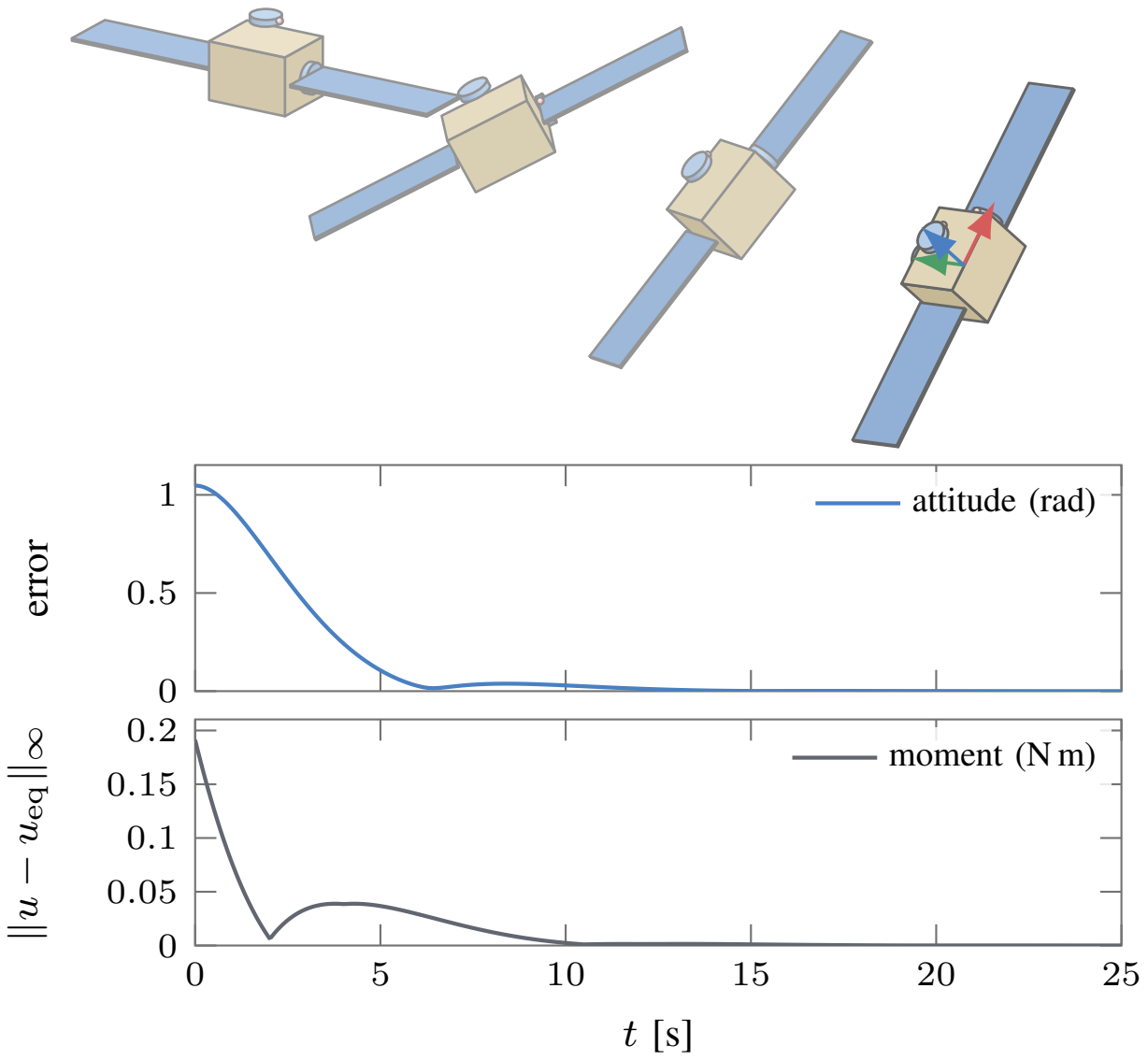

\lqr{spacecraft_reaction_wheels_s1_slew}{rest-to-rest slew to $R = I$}

\subsubsection{Spacecraft with solar arrays}
\builder{spacecraft_solar_arrays}
The spacecraft with wheels on $\Sone$ and two solar-array panels.
Panel $k = 1, 2$ turns about the body-fixed unit axis $p_k$.
Its normal
$n_k \in \Sone$ lies in the plane normal to $p_k$, and $w_k = p_k \times n_k$
completes its frame.
The panel has mass $m_k$ at the distance $d_k$ along $p_k$, inertias
$I_{p,k}, I_{n,k}, I_{w,k}$ about $p_k, n_k, w_k$, and a drive torque $\tau_{p,k}$
about $p_k$.
Configuration $(R, q_1, q_2, q_3, n_1, n_2) \in \SOthree \times (\Sone)^3
\times (\Sone)^2$ (8 DOF), $\var W = \sum_i \gamma_i \tau_i + \sum_k
\gamma_{n_k} \tau_{p,k}$, and $L$ is the kinetic energy of the bus, the wheels and
the panels, with the panel angular velocity $\Omega + \omega_{n_k} p_k$.
The momentum of panel $k$ is,
\begin{align}
  H_k &= m_k d_k^2\, p_k \times (\Omega \times p_k)
    + I_{p,k} (\omega_{n_k} + p_k \cdot \Omega)\, p_k \nonumber \\
  &\quad + I_{n,k} (n_k \cdot \Omega)\, n_k + I_{w,k} (w_k \cdot \Omega)\, w_k,
\end{align}
and with $H$ the sum of the bus and wheel momentum above and $H_1 + H_2$,
\begin{align}
  \dot{H} + \Omega \times H &= 0, \\
  I_i (\dot{\omega}_i + a_i \cdot \dot{\Omega}) &= \tau_i, \\
  I_{p,k} (\dot{\omega}_{n_k} + p_k \cdot \dot{\Omega})
    - (I_{n,k} - I_{w,k}) (n_k \cdot \Omega)(w_k \cdot \Omega) &= \tau_{p,k},
\end{align}
where $\dot{H}$ is the derivative in the body frame, with
$\dot{n}_k = \omega_{n_k} w_k$ and $\dot{w}_k = -\omega_{n_k} n_k$.
The last term of the panel equation is the gyroscopic moment of the spinning
bus on a panel whose inertias about $n_k$ and $w_k$ differ.

\compared{spacecraft_solar_arrays}
\begin{figure}[!htb]
\captionsetup{justification=raggedright, singlelinecheck=false}
\begin{minipage}[c]{0.3\columnwidth}\centering
\includegraphics[width=\linewidth,height=4.6cm,keepaspectratio]{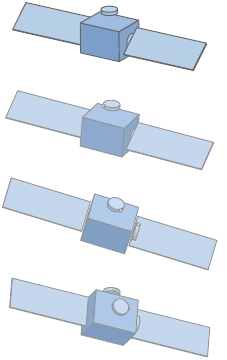}
\end{minipage}\hfill
\begin{minipage}[c]{0.68\columnwidth}\raggedleft
\pgfplotsset{lqrplot/.append style={width=0.74\linewidth}}
\begin{tikzpicture}
\begin{groupplot}[group style={group size=1 by 2, vertical sep=0.2cm, xticklabels at=edge bottom, xlabels at=edge bottom}, lqrplot, xmax=30]
\nextgroupplot[ylabel={error}]
\addplot[no marks, kcblue, thick] table[x=t, y=att] {sim/control/hist_spacecraft_solar_arrays_slew.dat}; \addlegendentry{attitude (rad)}
\nextgroupplot[ylabel={$\|u - u_\mathrm{eq}\|_\infty$}, xlabel={$t$ [s]}]
\addplot[no marks, kcgrey, thick] table[x=t, y=um] {sim/control/hist_spacecraft_solar_arrays_slew.dat}; \addlegendentry{moment (N\,m)}
\end{groupplot}
\end{tikzpicture}
\end{minipage}
\caption{Spacecraft, solar arrays, slew: LQR example of Table~\ref{tab:control}. Left: the closed-loop run, poses at $t = 0, 3, 6, 14$\,s, earlier ones paler and spread apart for legibility. Right: norms of the errors and of the input deviation $u - u_\mathrm{eq}$.}
\label{fig:entry_spacecraft_solar_arrays}
\end{figure}
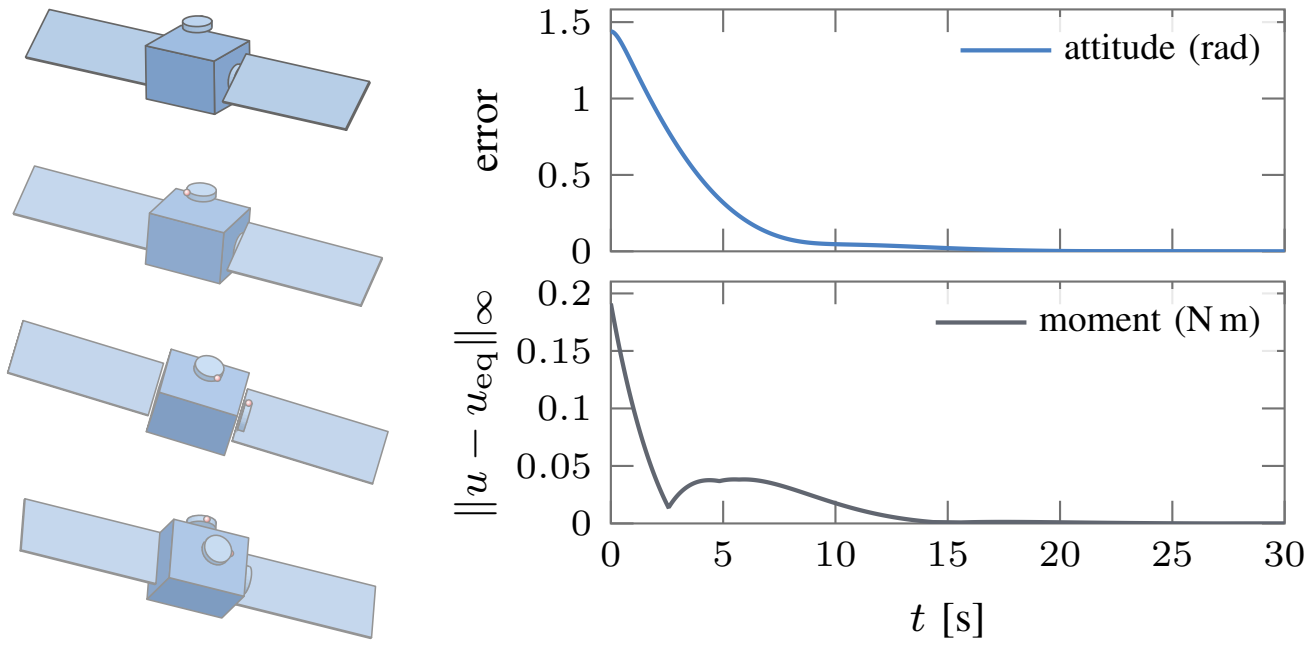

\lqr{spacecraft_solar_arrays_slew}{slew to $R = I$, panels at $40^\circ$}

\subsubsection{Biped in single support}
\builder{biped_3d}
\begin{figure}[!htb]\centering\scalebox{0.75}{\input{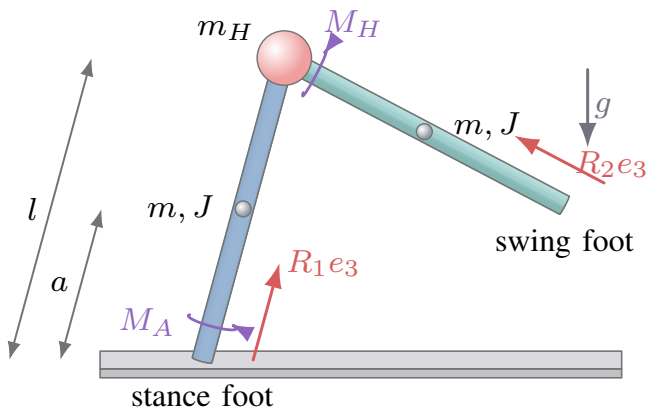}}
\caption{Biped in single support, with hip torque $M_H$ and ankle torque
  $M_A$. No ground contact is modeled. The configuration space is
  $\SOthree \times \SOthree$, with 6 degrees of freedom.}
\label{fig:app_biped}\end{figure}
The single-support phase of a compass-gait biped.
The stance leg (attitude $R_1$) is pinned at the stance foot, at the origin,
by a spherical joint, and the swing leg (attitude $R_2$) hangs from the hip
by a spherical joint.
Each leg has mass $m$, length $l$ along its body axis $e_3$ from the foot to
the hip, its center of mass at a distance $a$ from the foot, and inertia $J$
about its center of mass, and a point mass $m_H$ sits at the hip.
The hip and the centers of mass are at $x_H = l R_1 e_3$,
$x_1 = a R_1 e_3$ and $x_2 = x_H - (l - a) R_2 e_3$.
Configuration $(R_1, R_2) \in \SOthree \times \SOthree$ (6 DOF),
\begin{align}
  L &= \half m_H \|\dot{x}_H\|^2
       + \half m \big(\|\dot{x}_1\|^2 + \|\dot{x}_2\|^2\big) \nonumber \\
    &\quad + \textstyle\sum_{i} \half \Omega_i \cdot J \Omega_i
       - g\, e_3 \cdot (m_H x_H + m x_1 + m x_2), \nonumber \\
  \var W &= \eta_2 \cdot R_2^T M_H \nonumber \\
    &\quad + \eta_1 \cdot R_1^T(M_A - M_H),
\end{align}
with the inertial-frame hip torque $M_H$, acting on the swing leg and
$-M_H$ on the stance leg, and the ankle torque $M_A$ on the stance leg.
With the accelerations from~\eqnref{eq:body_acc} and
$\Lambda_1 = l m_H(\ddot{x}_H + g e_3) + a m(\ddot{x}_1 + g e_3)
+ l m(\ddot{x}_2 + g e_3)$, the stance and swing legs obey,
\begin{align}
  &J\dot{\Omega}_1 + \Omega_1 \times J\Omega_1 + e_3 \times R_1^T \Lambda_1
    = R_1^T(M_A - M_H), \\
  &J\dot{\Omega}_2 + \Omega_2 \times J\Omega_2 \nonumber \\
  &\quad - (l - a) m\, e_3 \times R_2^T(\ddot{x}_2 + g e_3) = R_2^T M_H.
\end{align}
Only the continuous single-support phase is modeled: foot impacts, the
switch of the stance foot, ground contact forces and the ground constraint
are not, so this is not a model of walking.

\compared{biped_3d}
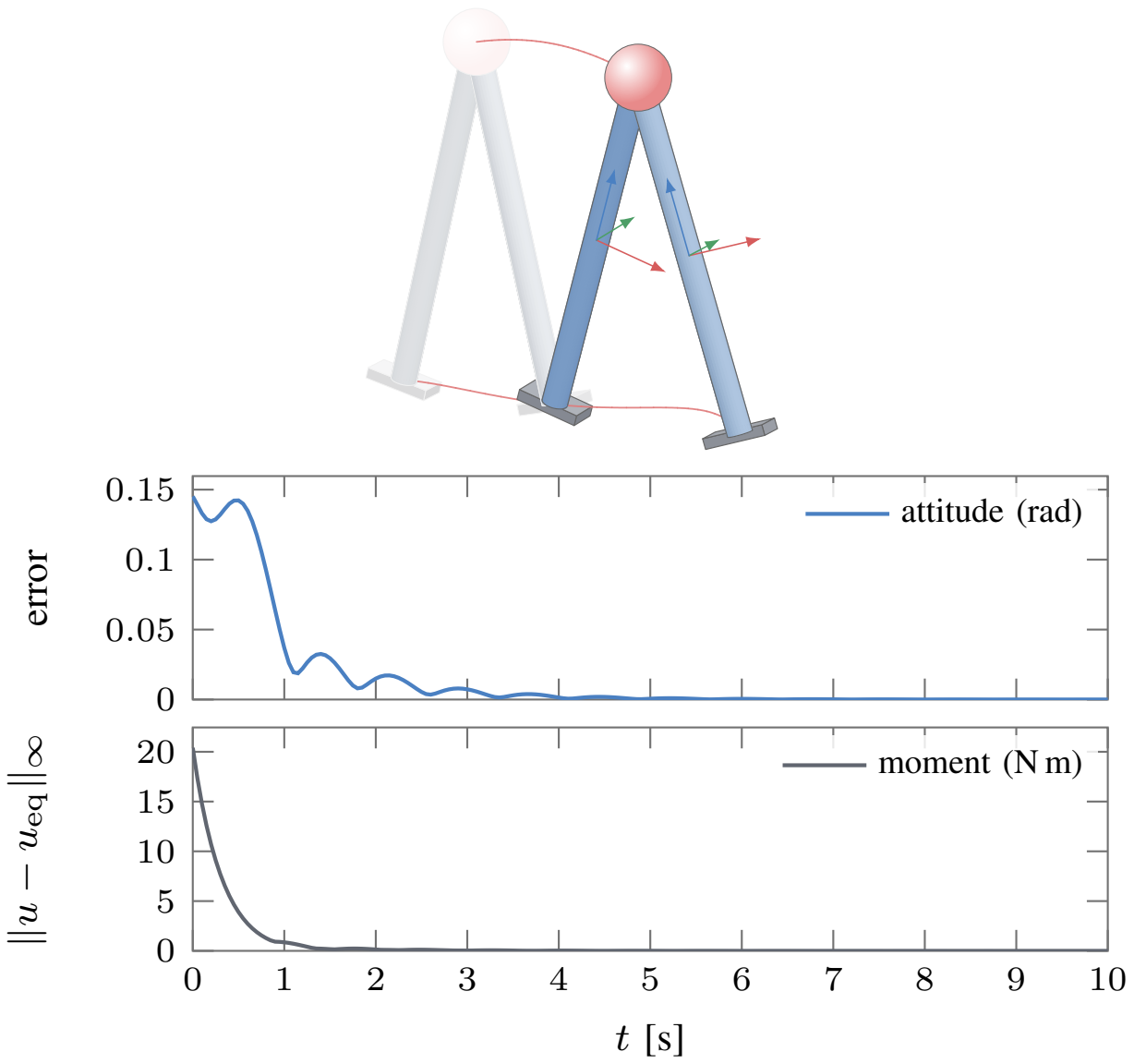
\begin{figure}[!htb]
\captionsetup{justification=raggedright, singlelinecheck=false}
\centering
\includegraphics[width=0.9\columnwidth,height=3.2cm,keepaspectratio]{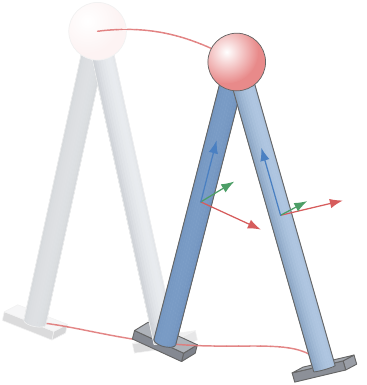}\\[2pt]
\pgfplotsset{lqrplot/.append style={width=0.74\columnwidth}}
\begin{tikzpicture}
\begin{groupplot}[group style={group size=1 by 2, vertical sep=0.2cm, xticklabels at=edge bottom, xlabels at=edge bottom}, lqrplot, xmax=10]
\nextgroupplot[ylabel={error}]
\addplot[no marks, kcblue, thick] table[x=t, y=att] {sim/control/hist_biped_3d_balance.dat}; \addlegendentry{attitude (rad)}
\nextgroupplot[ylabel={$\|u - u_\mathrm{eq}\|_\infty$}, xlabel={$t$ [s]}]
\addplot[no marks, kcgrey, thick] table[x=t, y=um] {sim/control/hist_biped_3d_balance.dat}; \addlegendentry{moment (N\,m)}
\end{groupplot}
\end{tikzpicture}
\caption{Biped, balance of a posture. Bottom: the LQR example of Table~\ref{tab:control} (norms of the errors and of the input deviation $u - u_\mathrm{eq}$). Top (a different run): an unforced run, poses at $t = 0, 0.66$\,s, earlier ones paler.}
\label{fig:entry_biped_3d}
\end{figure}

\lqr{biped_3d_balance}{a posture, swing leg $20^\circ$ forward}

\subsubsection{Three-link walker}
\builder{three_link_walker}
The walker of~\cite{bittner2020symbolic} in stance: two legs of length $l$
and mass $m$ at the midpoint, a hip mass $m_H$ and a torso mass $m_T$ at a
distance $L_T$ from the hip, joined by spherical joints.
With unit vectors $q_1$ from the stance foot (at the origin) to the hip,
$q_2$ from the hip to the swing foot and $q_3$ from the hip to the torso, the
masses are at $x_H = l q_1$, $x_1 = \half l q_1$, $x_2 = x_H + \half l q_2$
and $x_T = x_H + L_T q_3$.
Configuration $(q_1, q_2, q_3) \in (\Sph)^3$ (6 DOF),
$L = \sum_{i} ( \half m_i \|\dot{x}_i\|^2 - m_i g\, e_3 \cdot x_i )$ and
$\var W = \xi_2 \cdot (q_2 \times \tau_2) + \xi_3 \cdot (q_3 \times \tau_3)$,
where $\tau_2$ and $\tau_3$ are the inputs of~\cite{bittner2020symbolic} on
the swing leg and the torso.
As in~\cite{bittner2020symbolic}, they enter as the moments $q_2 \times \tau_2$
and $q_3 \times \tau_3$ and act with no reaction on the stance leg, so they
are not hip torques between the bodies; the balance example below uses this
input model.
\begin{align}
  &q_1 \times \big( (\tfrac{5}{4} m + m_H + m_T) l^2 \ddot{q}_1
    + \tfrac{1}{2} m l^2 \ddot{q}_2 + m_T l L_T \ddot{q}_3 \nonumber \\
  &\quad + (\tfrac{3}{2} m + m_H + m_T) g l\, e_3 \big) = 0, \\
  &q_2 \times \big( \tfrac{1}{2} m l^2 \ddot{q}_1 + \tfrac{1}{4} m l^2 \ddot{q}_2
    + \tfrac{1}{2} m g l\, e_3 \big) = q_2 \times \tau_2, \\
  &q_3 \times \big( m_T l L_T \ddot{q}_1 + m_T L_T^2 \ddot{q}_3
    + m_T g L_T\, e_3 \big) = q_3 \times \tau_3,
\end{align}
as printed in~\cite[Table~3]{bittner2020symbolic}.
The parameters are those of~\cite[\S IV-D]{grizzle2001asymptotically}.

\compared{three_link_walker}
\begin{figure}[!htb]
\captionsetup{justification=raggedright, singlelinecheck=false}
\begin{minipage}[c]{0.3\columnwidth}\centering
\includegraphics[width=\linewidth,height=4.6cm,keepaspectratio]{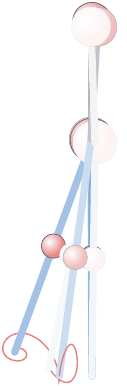}
\end{minipage}\hfill
\begin{minipage}[c]{0.68\columnwidth}\raggedleft
\pgfplotsset{lqrplot/.append style={width=0.74\linewidth}}
\begin{tikzpicture}
\begin{groupplot}[group style={group size=1 by 2, vertical sep=0.2cm, xticklabels at=edge bottom, xlabels at=edge bottom}, lqrplot, xmax=10]
\nextgroupplot[ylabel={error}]
\addplot[no marks, kcblue, thick] table[x=t, y=att] {sim/control/hist_three_link_walker_balance.dat}; \addlegendentry{attitude (rad)}
\nextgroupplot[ylabel={$\|u - u_\mathrm{eq}\|_\infty$}, xlabel={$t$ [s]}]
\addplot[no marks, kcgrey, thick] table[x=t, y=um] {sim/control/hist_three_link_walker_balance.dat}; \addlegendentry{moment (N\,m)}
\end{groupplot}
\end{tikzpicture}
\end{minipage}
\caption{Three-link walker, balance: LQR example of Table~\ref{tab:control}. Left: the closed-loop run, poses at $t = 0, 0.68, 2.93$\,s, earlier ones paler. Right: norms of the errors and of the input deviation $u - u_\mathrm{eq}$.}
\label{fig:entry_three_link_walker}
\end{figure}
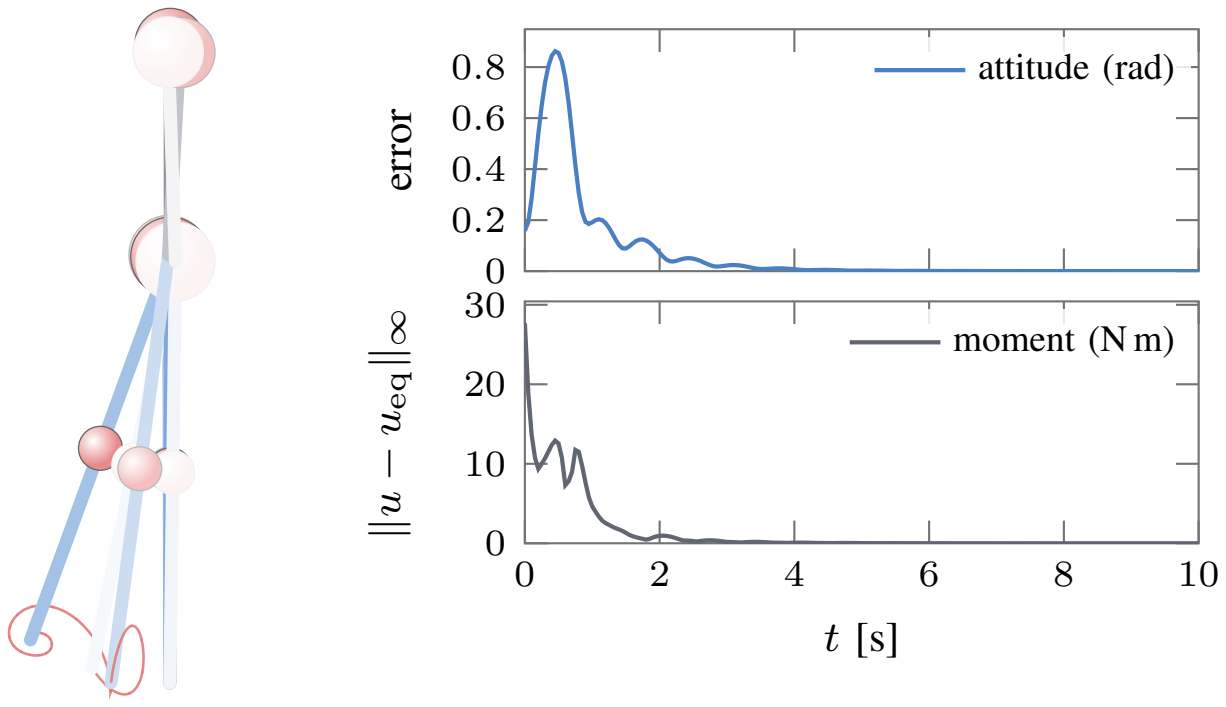

\lqr{three_link_walker_balance}{stance leg and torso upright, swing leg $20^\circ$ forward}

\subsubsection{Three-link walker in flight}
\builder{three_link_walker_flight}
The same walker with the foot free at $x$: configuration
$(x, q_1, q_2, q_3) \in \RealR^3 \times (\Sph)^3$ (9 DOF), the masses shifted
by $x$, and the same $L$ and $\var W$.
With $\alpha = \ddot{x} + g e_3$, the link equations are those above with
$g e_3$ replaced by $\alpha$, and $x$ obeys
\begin{align}
  &(\tfrac{3}{2} m + m_H + m_T) l \ddot{q}_1 + \tfrac{1}{2} m l \ddot{q}_2
    + m_T L_T \ddot{q}_3 \nonumber \\
  &\quad + (2m + m_H + m_T)\, \alpha = 0.
\end{align}
The flight equations of~\cite[Table~3]{bittner2020symbolic} differ from these
in the $\ddot{x}$ terms.
The walker falls freely, so there is no LQR example.

\compared{three_link_walker_flight}


A quadrotor is a rigid body with mass $m_Q$ (or $m$), inertia $J$ and
attitude $R$, with a thrust $f$ along $Re_3$ and a moment $M$.
The thrust does the virtual work $fRe_3 \cdot \var x_Q$, where $x_Q$ is the
point at which it acts.

\subsubsection{Quadrotor}
\builder{quadrotor}
\begin{figure}[!htb]\centering\scalebox{0.75}{\input{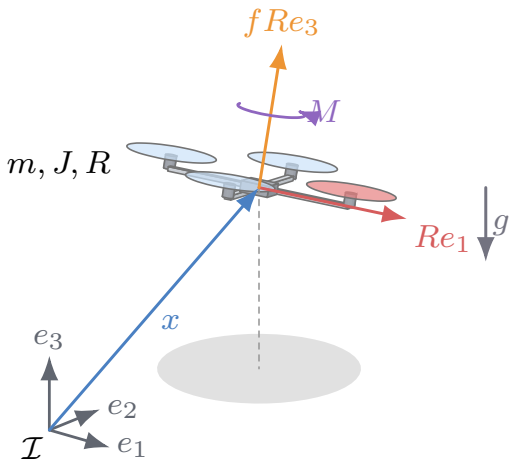}}
\caption{Quadrotor with thrust $fRe_3$ and body moment $M$: the
  configuration space is $\RealR^3 \times \SOthree$, with 6 degrees of
  freedom and 4 inputs, resulting in 2 degrees of underactuation.}\label{fig:app_quadrotor}\end{figure}
Configuration $(x, R) \in \RealR^3 \times \SOthree$ (6 DOF),
$L = \half m \|\dot{x}\|^2 + \half \Omega \cdot J\Omega - mg\, e_3 \cdot x$,
$\var W = fRe_3 \cdot \var x + \eta \cdot M$,
\begin{equation}
  m(\ddot{x} + g e_3) = fRe_3, \qquad J\dot{\Omega} + \Omega \times J\Omega = M.
\end{equation}
This is the model of~\cite{lee2010geometric}, whose $e_3$ points down.
We checked the agreement after reversing $e_3$ (\secref{sec:library_table}).

\compared{quadrotor}
\begin{figure}[!htb]
\captionsetup{justification=raggedright, singlelinecheck=false}
\centering
\includegraphics[width=0.9\columnwidth,height=3.2cm,keepaspectratio]{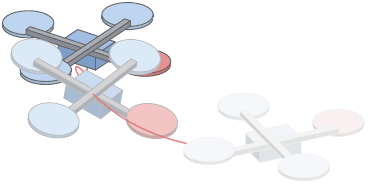}\\[2pt]
\pgfplotsset{lqrplot/.append style={width=0.74\columnwidth}}
\begin{tikzpicture}
\begin{groupplot}[group style={group size=1 by 2, vertical sep=0.2cm, xticklabels at=edge bottom, xlabels at=edge bottom}, lqrplot, xmax=10]
\nextgroupplot[ylabel={error}]
\addplot[no marks, kcblue, thick] table[x=t, y=pos] {sim/control/hist_quadrotor_hover.dat}; \addlegendentry{position (m)}
\addplot[no marks, kcred, thick, dashed] table[x=t, y=att] {sim/control/hist_quadrotor_hover.dat}; \addlegendentry{attitude (rad)}
\nextgroupplot[ylabel={$\|u - u_\mathrm{eq}\|_\infty$}, xlabel={$t$ [s]}]
\addplot[no marks, kcgrey, thick] table[x=t, y=uf] {sim/control/hist_quadrotor_hover.dat}; \addlegendentry{force (N)}
\addplot[no marks, kcorange, thick, dashed] table[x=t, y=um] {sim/control/hist_quadrotor_hover.dat}; \addlegendentry{moment (N\,m)}
\end{groupplot}
\end{tikzpicture}
\caption{Quadrotor, hover: LQR example of Table~\ref{tab:control}. Top: the closed-loop run, poses at $t = 0, 0.96, 4.16$\,s, earlier ones paler. Bottom: norms of the errors and of the input deviation $u - u_\mathrm{eq}$.}
\label{fig:entry_quadrotor}
\end{figure}
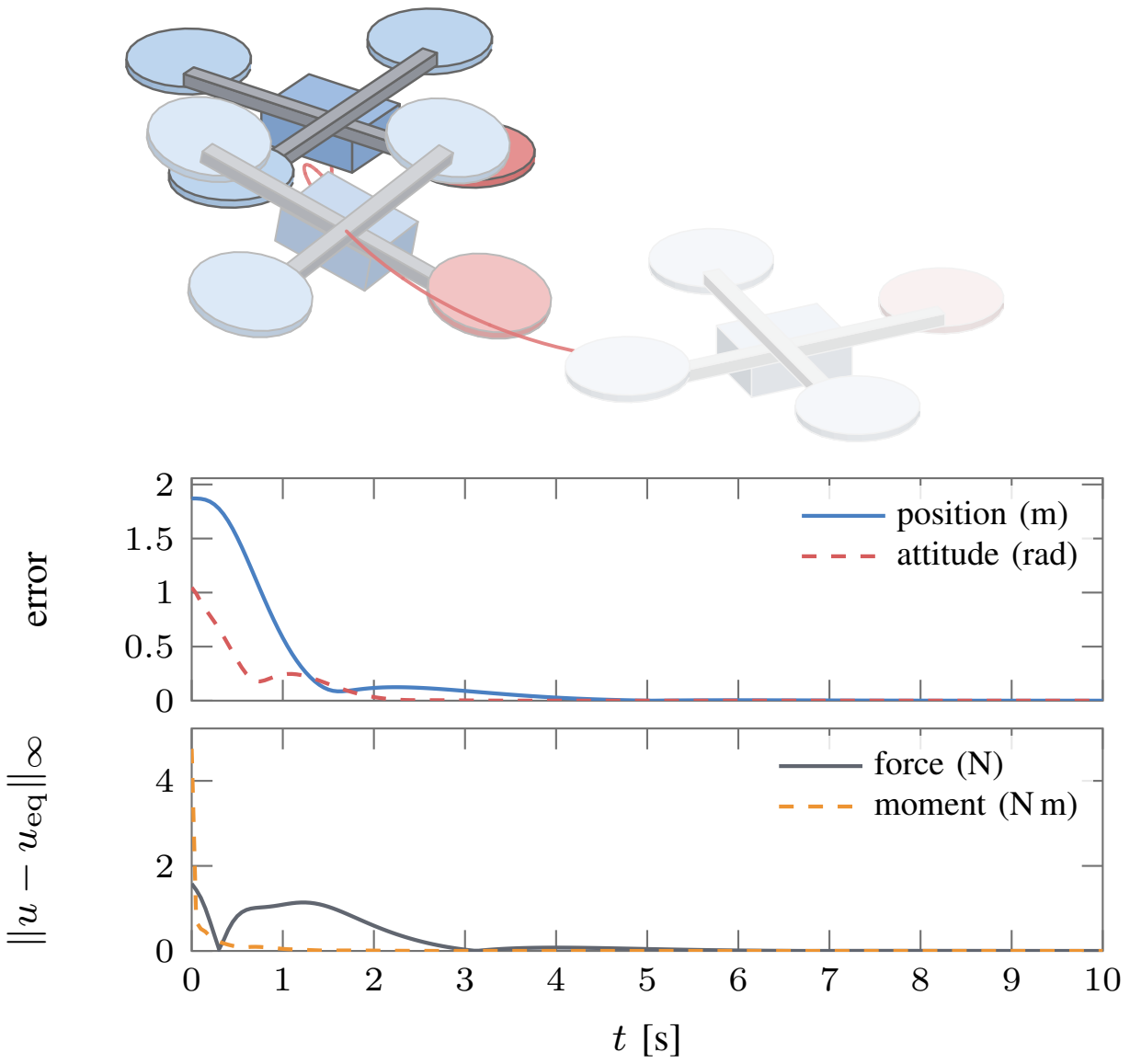

\lqr{quadrotor_hover}{hover}

\subsubsection{Quadrotor with an offset center of mass}
\builder{quadrotor_offset_com}
\begin{figure}[!htb]\centering\scalebox{0.75}{\input{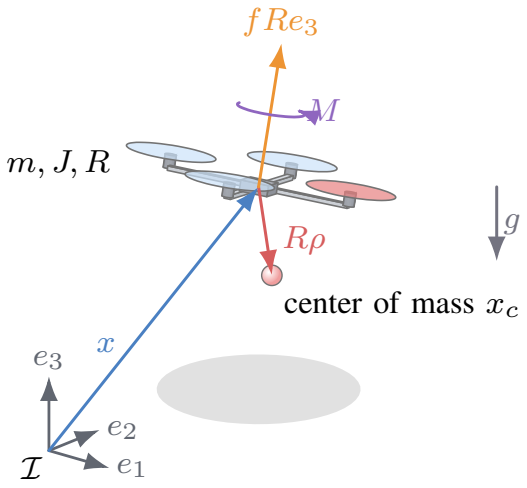}}
\caption{Quadrotor with the thrust acting at $x$ and its center of mass at
  $x_c = x + R\rho$. The configuration space is $\RealR^3 \times \SOthree$,
  with 6 degrees of freedom.}\label{fig:app_quad_offset}\end{figure}
The thrust acts at $x$ and the center of mass is at $x_c = x + R\rho$, with
$J$ about the center of mass.
Configuration $(x, R) \in \RealR^3 \times \SOthree$ (6 DOF),
$L = \half m \|\dot{x}_c\|^2 + \half \Omega \cdot J\Omega - mg\, e_3 \cdot x_c$,
$\var W = fRe_3 \cdot \var x + \eta \cdot M$.
With $\ddot{x}_c = \ddot{x} + \frac{d^2}{dt^2}(R\rho)$
from~\eqnref{eq:body_acc},
\begin{align}
  m(\ddot{x}_c + g e_3) &= fRe_3, \label{eq:app_offset_x} \\
  J\dot{\Omega} + \Omega \times J\Omega + m\rho \times R^T(\ddot{x}_c + g e_3)
    &= M. \label{eq:app_offset_R}
\end{align}

\begin{rem}
Substituting~\eqnref{eq:app_offset_x} into~\eqnref{eq:app_offset_R} gives
$J\dot{\Omega} + \Omega \times J\Omega = M - \rho \times f e_3$, i.e., the
moment of the thrust about the center of mass.
\end{rem}

\compared{quadrotor_offset_com}
\begin{figure}[!htb]
\captionsetup{justification=raggedright, singlelinecheck=false}
\centering
\includegraphics[width=0.9\columnwidth,height=3.2cm,keepaspectratio]{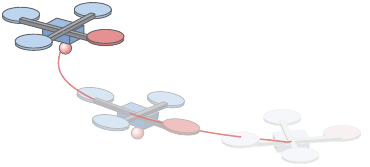}\\[2pt]
\pgfplotsset{lqrplot/.append style={width=0.74\columnwidth}}
\begin{tikzpicture}
\begin{groupplot}[group style={group size=1 by 2, vertical sep=0.2cm, xticklabels at=edge bottom, xlabels at=edge bottom}, lqrplot, xmax=10]
\nextgroupplot[ylabel={error}]
\addplot[no marks, kcblue, thick] table[x=t, y=pos] {sim/control/hist_quadrotor_offset_com_hover.dat}; \addlegendentry{position (m)}
\addplot[no marks, kcred, thick, dashed] table[x=t, y=att] {sim/control/hist_quadrotor_offset_com_hover.dat}; \addlegendentry{attitude (rad)}
\nextgroupplot[ylabel={$\|u - u_\mathrm{eq}\|_\infty$}, xlabel={$t$ [s]}]
\addplot[no marks, kcgrey, thick] table[x=t, y=uf] {sim/control/hist_quadrotor_offset_com_hover.dat}; \addlegendentry{force (N)}
\addplot[no marks, kcorange, thick, dashed] table[x=t, y=um] {sim/control/hist_quadrotor_offset_com_hover.dat}; \addlegendentry{moment (N\,m)}
\end{groupplot}
\end{tikzpicture}
\caption{Quadrotor, offset c.o.m., hover: LQR example of Table~\ref{tab:control}. Top: the closed-loop run, poses at $t = 0, 0.92, 4$\,s, earlier ones paler. Bottom: norms of the errors and of the input deviation $u - u_\mathrm{eq}$.}
\label{fig:entry_quadrotor_offset_com}
\end{figure}
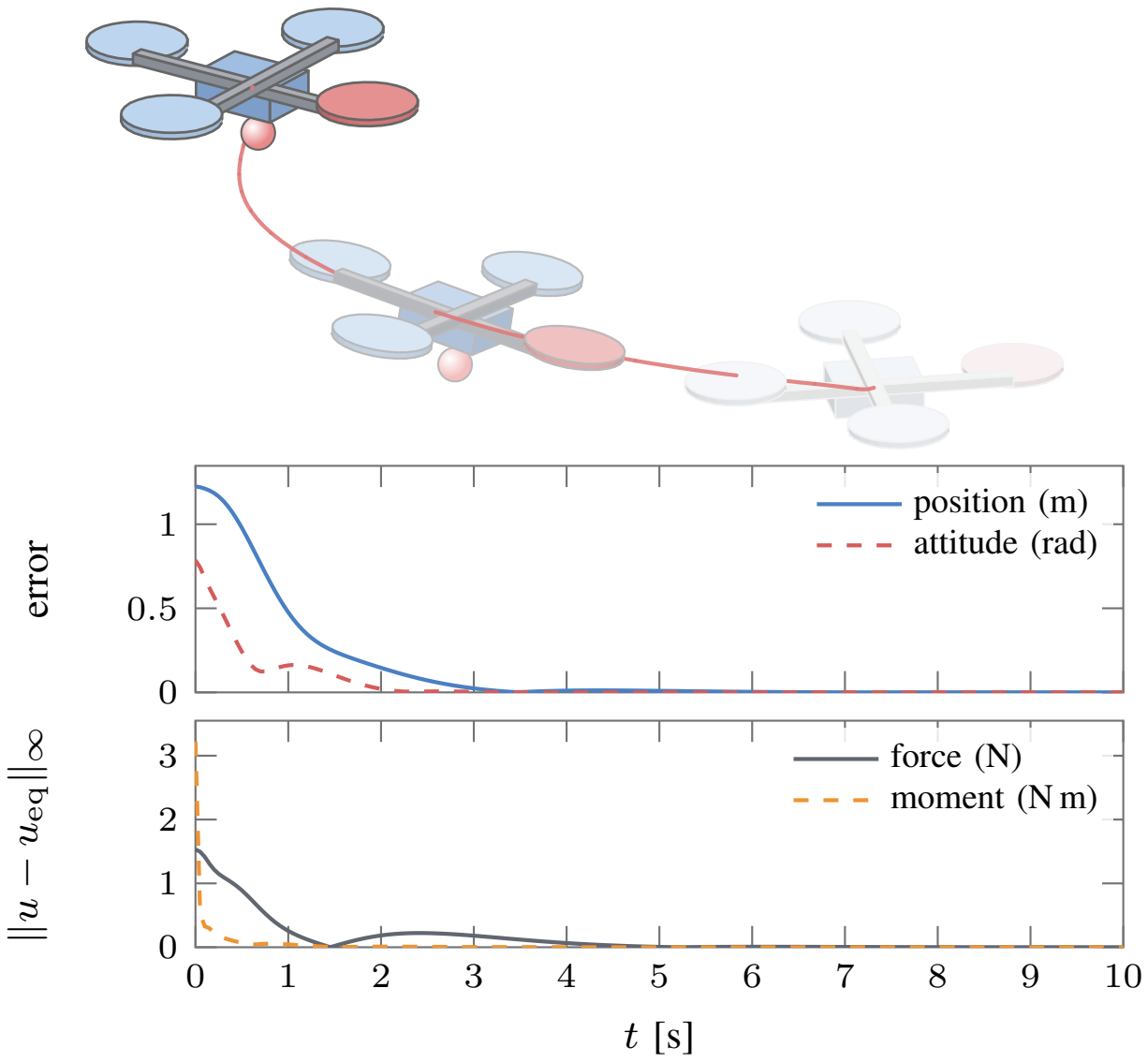

\lqr{quadrotor_offset_com_hover}{level hover}

\subsubsection{Quadrotor with a suspended load}
\builder{quadrotor_suspended_load}
Configuration $(x_L, R, q) \in \RealR^3 \times \SOthree \times \Sph$ (8 DOF),
with $L$ and $\var W$ of~\eqnref{eq:ql_L}.
The equations of motion, \eqnref{eq:ql_xL}--\eqnref{eq:ql_R} of
\secref{sec:quad_load}, are
\begin{align*}
  (m_Q + m_L)(\ddot{x}_L + g e_3)
    - m_Q l\, (\dot{\omega} \times q - \|\omega\|^2 q) &= f Re_3, \\
  m_Q l\, \dot{\omega} - q \times \big(m_Q(\ddot{x}_L + g e_3) - f Re_3\big)
    &= 0, \\
  J\dot{\Omega} + \Omega \times J\Omega &= M.
\end{align*}

\begin{rem}\label{rem:quad_load_FQ}
With $x_Q = x_L - lq$, $\ddot{x}_Q = \ddot{x}_L - l\ddot{q}$, and the
net force on the quadrotor
$F_Q := m_Q(\ddot{x}_Q + g e_3) - fRe_3$, \eqnref{eq:ql_xL}--\eqnref{eq:ql_q}
read $m_L(\ddot{x}_L + g e_3) + F_Q = 0$ and $q \times F_Q = 0$: the cable
transmits a force along $q$ only.
\end{rem}

\compared{quadrotor_suspended_load}
\begin{figure}[!htb]
\captionsetup{justification=raggedright, singlelinecheck=false}
\centering
\includegraphics[width=0.9\columnwidth,height=3.2cm,keepaspectratio]{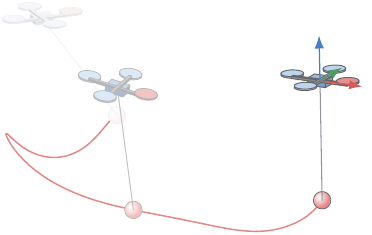}\\[2pt]
\pgfplotsset{lqrplot/.append style={width=0.74\columnwidth}}
\begin{tikzpicture}
\begin{groupplot}[group style={group size=1 by 2, vertical sep=0.2cm, xticklabels at=edge bottom, xlabels at=edge bottom}, lqrplot, xmax=10]
\nextgroupplot[ylabel={error}]
\addplot[no marks, kcblue, thick] table[x=t, y=pos] {sim/control/hist_quadrotor_suspended_load_hover.dat}; \addlegendentry{position (m)}
\addplot[no marks, kcred, thick, dashed] table[x=t, y=att] {sim/control/hist_quadrotor_suspended_load_hover.dat}; \addlegendentry{attitude (rad)}
\nextgroupplot[ylabel={$\|u - u_\mathrm{eq}\|_\infty$}, xlabel={$t$ [s]}]
\addplot[no marks, kcgrey, thick] table[x=t, y=uf] {sim/control/hist_quadrotor_suspended_load_hover.dat}; \addlegendentry{force (N)}
\addplot[no marks, kcorange, thick, dashed] table[x=t, y=um] {sim/control/hist_quadrotor_suspended_load_hover.dat}; \addlegendentry{moment (N\,m)}
\end{groupplot}
\end{tikzpicture}
\caption{Quadrotor, suspended load, hover. Bottom: the LQR example of Table~\ref{tab:control} (norms of the errors and of the input deviation $u - u_\mathrm{eq}$). Top (a different run): another LQR transfer, poses at $t = 0, 1.6, 3.6$\,s, earlier ones paler.}
\label{fig:entry_quadrotor_suspended_load}
\end{figure}
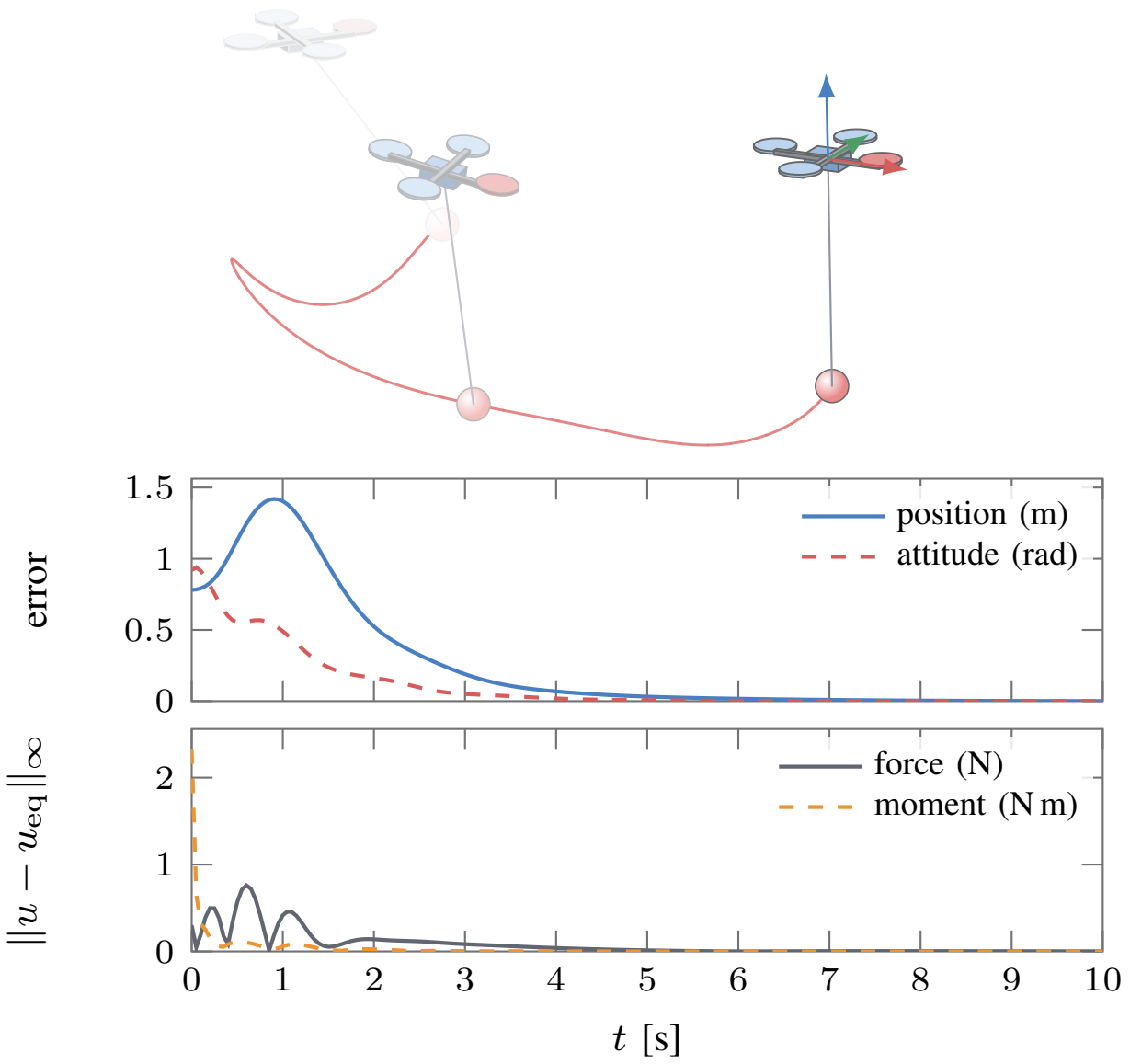

\lqr{quadrotor_suspended_load_hover}{hover, cable hanging}

\subsubsection{Quadrotor with a load on an elastic cable}
\builder{quadrotor_elastic_load}
As above, with the cable length $l$ a configuration variable and a linear
spring of stiffness $k$ and rest length $l_0$.
Configuration $(x_L, R, l, q) \in \RealR^3 \times \SOthree \times \RealR \times
\Sph$ (9 DOF), $L$ as in~\eqnref{eq:ql_L} minus $\half k (l - l_0)^2$,
and $\var W = fRe_3 \cdot \var x_Q + \eta \cdot M$ with
$\var x_Q = \var x_L - \var l\, q - l\, \xi \times q$.
With $\ddot{x}_Q = \ddot{x}_L - \ddot{l} q - 2\dot{l}\dot{q} - l\ddot{q}$ and
$F_Q = m_Q(\ddot{x}_Q + g e_3) - fRe_3$,
\begin{align}
  m_L(\ddot{x}_L + g e_3) + F_Q &= 0, \\
  q \cdot F_Q &= k(l - l_0), \\
  q \times F_Q &= 0, \\
  J\dot{\Omega} + \Omega \times J\Omega &= M.
\end{align}
The model does not enforce that the cable stays taut, which requires
$l > l_0$.
The library also carries a cable damper $c$ (default 0), the damper
of~\cite{kotaru2017dynamics}, which adds $-c\,\dot{l}\,\var l$ to $\var W$
and $-c\,\dot{l}$ to the equation of $l$, so that it reads
$q \cdot F_Q = k(l - l_0) + c\,\dot{l}$; the equations above are those at
$c = 0$.

\compared{quadrotor_elastic_load}
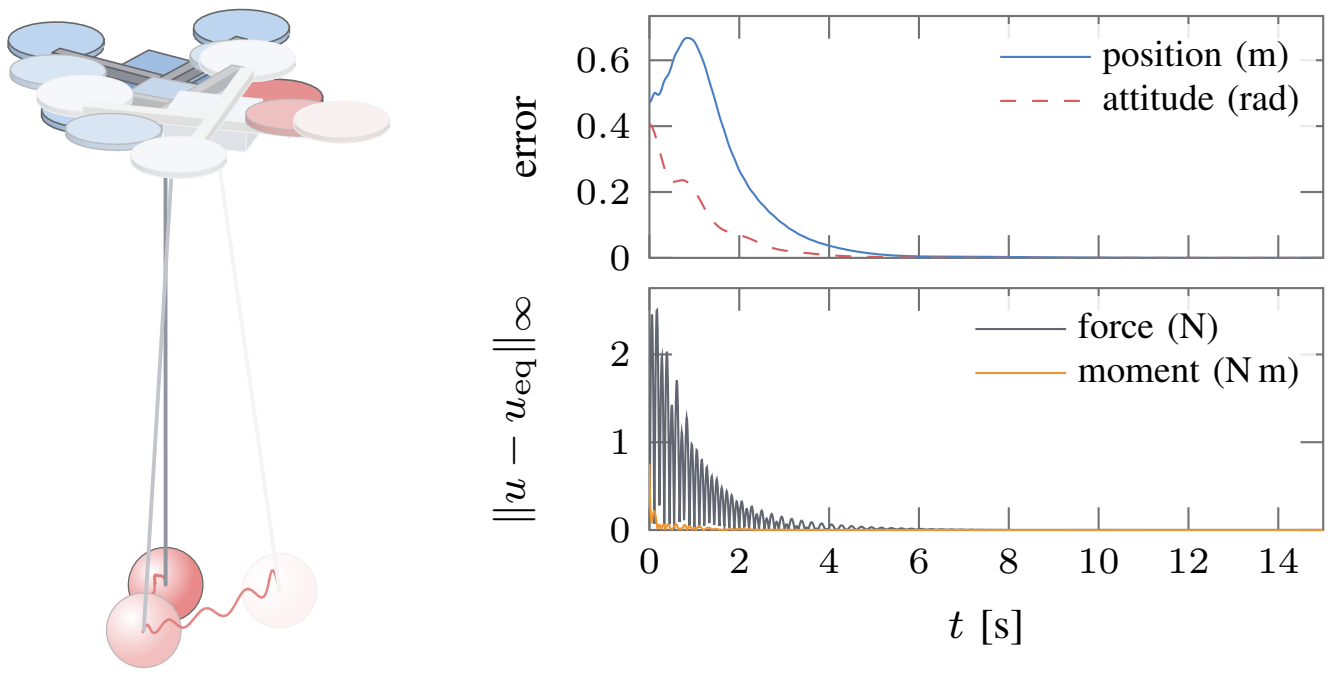
\begin{figure}[!htb]
\captionsetup{justification=raggedright, singlelinecheck=false}
\begin{minipage}[c]{0.3\columnwidth}\centering
\includegraphics[width=\linewidth,height=4.6cm,keepaspectratio]{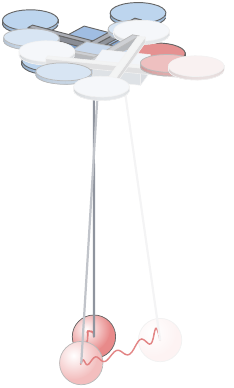}
\end{minipage}\hfill
\begin{minipage}[c]{0.68\columnwidth}\raggedleft
\pgfplotsset{lqrplot/.append style={width=0.74\linewidth}}
\begin{tikzpicture}
\begin{groupplot}[group style={group size=1 by 2, vertical sep=0.2cm, xticklabels at=edge bottom, xlabels at=edge bottom}, lqrplot, xmax=15]
\nextgroupplot[ylabel={error}]
\addplot[no marks, kcblue, thick, line width=0.4pt] table[x=t, y=pos] {sim/control/hist_quadrotor_elastic_load_hover.dat}; \addlegendentry{position (m)}
\addplot[no marks, kcred, thick, line width=0.4pt, dashed] table[x=t, y=att] {sim/control/hist_quadrotor_elastic_load_hover.dat}; \addlegendentry{attitude (rad)}
\nextgroupplot[ylabel={$\|u - u_\mathrm{eq}\|_\infty$}, xlabel={$t$ [s]}]
\addplot[no marks, kcgrey, thin] table[x=t, y=uf] {sim/control/hist_quadrotor_elastic_load_hover.dat}; \addlegendentry{force (N)}
\addplot[no marks, kcorange, thin] table[x=t, y=um] {sim/control/hist_quadrotor_elastic_load_hover.dat}; \addlegendentry{moment (N\,m)}
\end{groupplot}
\end{tikzpicture}
\end{minipage}
\caption{Quadrotor, elastic cable, hover: LQR example of Table~\ref{tab:control}. Left: the closed-loop run, poses at $t = 0, 1.07, 4.65$\,s, earlier ones paler. Right: norms of the errors and of the input deviation $u - u_\mathrm{eq}$.}
\label{fig:entry_quadrotor_elastic_load}
\end{figure}

\lqr{quadrotor_elastic_load_hover}{hover, cable stretched by the load}

\subsubsection{Quadrotor with a load hung from an offset}
\builder{quadrotor_offset_load}
The cable of the suspended load hangs from a point at the body-frame offset
$r$ from the center of mass of the quadrotor~\cite{zeng2019geometric}, so
$x_Q = x_L - lq - Rr$.
Configuration $(x_L, R, q) \in \RealR^3 \times \SOthree \times \Sph$
(8 DOF), $L$ as in~\eqnref{eq:ql_L} with this $x_Q$, and
$\var W = fRe_3 \cdot \var x_Q + \eta \cdot M$ with
$\var x_Q = \var x_L - l\, \xi \times q - R(\eta \times r)$.
With $\ddot{x}_Q = \ddot{x}_L - l\ddot{q} - \frac{d^2}{dt^2}(Rr)$ and
$F_Q = m_Q(\ddot{x}_Q + g e_3) - fRe_3$,
\begin{align}
  m_L(\ddot{x}_L + g e_3) + F_Q &= 0, \label{eq:app_offl_x} \\
  q \times F_Q &= 0, \\
  J\dot{\Omega} + \Omega \times J\Omega &= M + r \times R^T F_Q.
    \label{eq:app_offl_R}
\end{align}
The cable force $F_Q$ acts on the quadrotor at the suspension point, hence
its moment $r \times R^T F_Q$ in~\eqnref{eq:app_offl_R}; with $r = 0$ the
system is the suspended load.

\compared{quadrotor_offset_load}
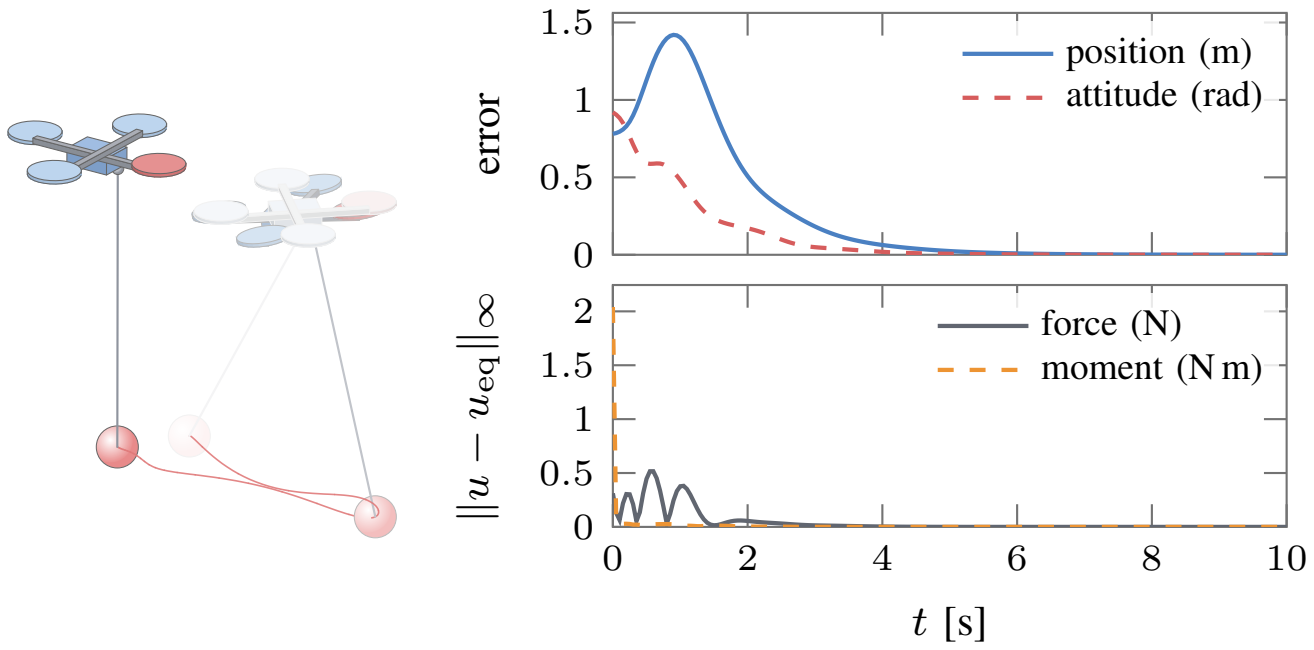
\begin{figure}[!htb]
\captionsetup{justification=raggedright, singlelinecheck=false}
\begin{minipage}[c]{0.3\columnwidth}\centering
\includegraphics[width=\linewidth,height=4.6cm,keepaspectratio]{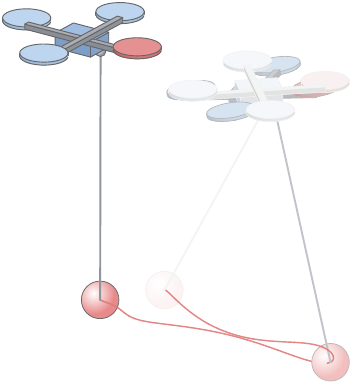}
\end{minipage}\hfill
\begin{minipage}[c]{0.68\columnwidth}\raggedleft
\pgfplotsset{lqrplot/.append style={width=0.74\linewidth}}
\begin{tikzpicture}
\begin{groupplot}[group style={group size=1 by 2, vertical sep=0.2cm, xticklabels at=edge bottom, xlabels at=edge bottom}, lqrplot, xmax=10]
\nextgroupplot[ylabel={error}]
\addplot[no marks, kcblue, thick] table[x=t, y=pos] {sim/control/hist_quadrotor_offset_load_hover.dat}; \addlegendentry{position (m)}
\addplot[no marks, kcred, thick, dashed] table[x=t, y=att] {sim/control/hist_quadrotor_offset_load_hover.dat}; \addlegendentry{attitude (rad)}
\nextgroupplot[ylabel={$\|u - u_\mathrm{eq}\|_\infty$}, xlabel={$t$ [s]}]
\addplot[no marks, kcgrey, thick] table[x=t, y=uf] {sim/control/hist_quadrotor_offset_load_hover.dat}; \addlegendentry{force (N)}
\addplot[no marks, kcorange, thick, dashed] table[x=t, y=um] {sim/control/hist_quadrotor_offset_load_hover.dat}; \addlegendentry{moment (N\,m)}
\end{groupplot}
\end{tikzpicture}
\end{minipage}
\caption{Quadrotor, offset load, hover: LQR example of Table~\ref{tab:control}. Left: the closed-loop run, poses at $t = 0, 1.08, 4.66$\,s, earlier ones paler. Right: norms of the errors and of the input deviation $u - u_\mathrm{eq}$.}
\label{fig:entry_quadrotor_offset_load}
\end{figure}

\lqr{quadrotor_offset_load_hover}{hover, load below the suspension point}

\subsubsection{Quadrotor with a load on a pulley}
\builder{quadrotor_pulley_load}
The cable winds on a pulley at the center of mass of the
quadrotor~\cite{zeng2019pulley}, of moment of inertia $I_p$ and radius $r_p$
about its shaft, the body axis $e_p$.
A torque $\tau$ drives the pulley, and its reaction $-\tau e_p$ acts on the
quadrotor.
The cable length $l$ is a configuration variable, and with $r_p \ll l$ the
quadrotor is at $x_Q = x_L - lq$.
Configuration $(x_L, R, l, q) \in \RealR^3 \times \SOthree \times \RealR
\times \Sph$ (9 DOF), $L$ as in~\eqnref{eq:ql_L} plus
$\half I_p \dot{l}^2 / r_p^2$, and
$\var W = fRe_3 \cdot \var x_Q + \eta \cdot (M - \tau e_p) + \tau\, \var l / r_p$,
with $\var x_Q$, $\ddot{x}_Q$ and $F_Q$ as for the elastic cable,
\begin{align}
  m_L(\ddot{x}_L + g e_3) + F_Q &= 0, \\
  \frac{I_p}{r_p^2}\, \ddot{l} - q \cdot F_Q &= \frac{\tau}{r_p}, \\
  q \times F_Q &= 0, \\
  J\dot{\Omega} + \Omega \times J\Omega &= M - \tau e_p.
\end{align}

\compared{quadrotor_pulley_load}
\begin{figure}[!htb]
\captionsetup{justification=raggedright, singlelinecheck=false}
\centering
\includegraphics[width=0.9\columnwidth,height=3.2cm,keepaspectratio]{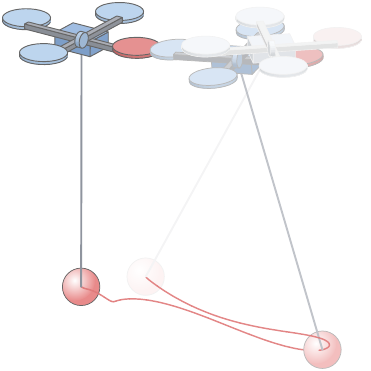}\\[2pt]
\pgfplotsset{lqrplot/.append style={width=0.74\columnwidth}}
\begin{tikzpicture}
\begin{groupplot}[group style={group size=1 by 2, vertical sep=0.2cm, xticklabels at=edge bottom, xlabels at=edge bottom}, lqrplot, xmax=10]
\nextgroupplot[ylabel={error}]
\addplot[no marks, kcblue, thick] table[x=t, y=pos] {sim/control/hist_quadrotor_pulley_load_hover.dat}; \addlegendentry{position (m)}
\addplot[no marks, kcred, thick, dashed] table[x=t, y=att] {sim/control/hist_quadrotor_pulley_load_hover.dat}; \addlegendentry{attitude (rad)}
\nextgroupplot[ylabel={$\|u - u_\mathrm{eq}\|_\infty$}, xlabel={$t$ [s]}]
\addplot[no marks, kcgrey, thick] table[x=t, y=uf] {sim/control/hist_quadrotor_pulley_load_hover.dat}; \addlegendentry{force (N)}
\addplot[no marks, kcorange, thick, dashed] table[x=t, y=um] {sim/control/hist_quadrotor_pulley_load_hover.dat}; \addlegendentry{moment (N\,m)}
\end{groupplot}
\end{tikzpicture}
\caption{Quadrotor, pulley load, hover: LQR example of Table~\ref{tab:control}. Top: the closed-loop run, poses at $t = 0, 1.09, 4.73$\,s, earlier ones paler. Bottom: norms of the errors and of the input deviation $u - u_\mathrm{eq}$.}
\label{fig:entry_quadrotor_pulley_load}
\end{figure}
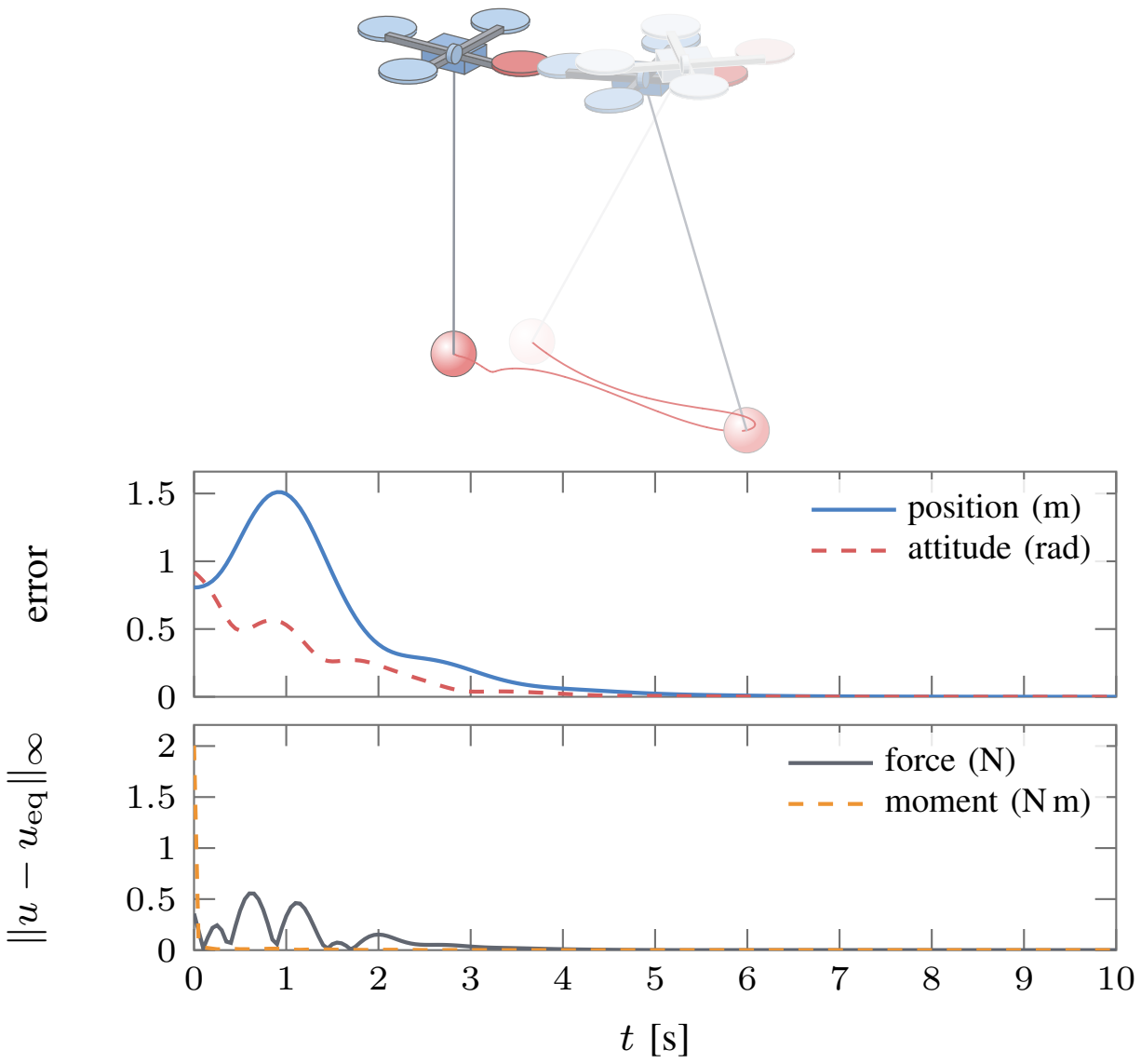

\lqr{quadrotor_pulley_load_hover}{hover at $l = 1$\,m}

\subsubsection{Quadrotor with a flexible cable}\label{sec:app_flex}
\builder{quadrotor_flexible_cable}
\begin{figure}[!htb]\centering\scalebox{0.75}{\input{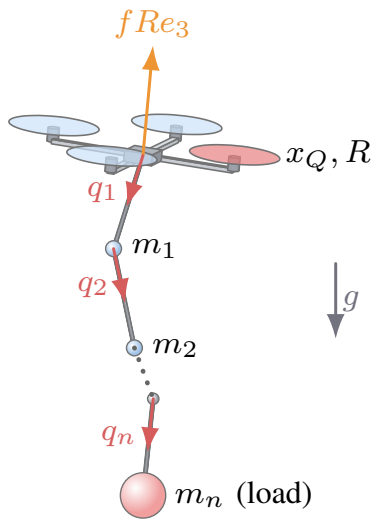}}
\caption{Quadrotor with a load on a cable of $n$ rigid links: the
  configuration space is $\RealR^3 \times \SOthree \times (\Sph)^n$, with
  $6 + 2n$ degrees of freedom.}\label{fig:app_quad_flex}\end{figure}
The cable is modeled as $n$ massless links of lengths $l_i$ with point masses
$m_i$ at their ends, $m_n$ being the load.
This is a lumped-mass model of the kind used
in~\cite{kotaru2018differential}, and the equations below reproduce the
Newton--Euler equations with cable
tensions~\cite[(2)--(5)]{kotaru2018differential} after the tensions are
eliminated (\secref{sec:library_table}).
The masses are at $x_i = x_Q + \sum_{j \le i} l_j q_j$.
Configuration $(x_Q, R, q_1, \ldots, q_n)$ ($6 + 2n$ DOF),
\begin{align}
  L &= \half m_Q \|\dot{x}_Q\|^2 + \half \Omega \cdot J\Omega
       - m_Q g\, e_3 \cdot x_Q \nonumber \\
    &\quad + \textstyle\sum_{i=1}^{n} \big( \half m_i \|\dot{x}_i\|^2
       - m_i g\, e_3 \cdot x_i \big), \nonumber \\
  \var W &= fRe_3 \cdot \var x_Q + \eta \cdot M.
\end{align}
With $\ddot{x}_i = \ddot{x}_Q + \sum_{j \le i} l_j \ddot{q}_j$,
\begin{align}
  m_Q(\ddot{x}_Q + g e_3) + \textstyle\sum_{i=1}^{n} m_i(\ddot{x}_i + g e_3)
    &= fRe_3, \\
  q_k \times \textstyle\sum_{i \ge k} m_i(\ddot{x}_i + g e_3) &= 0,
    \quad k = 1, \ldots, n, \\
  J\dot{\Omega} + \Omega \times J\Omega &= M.
\end{align}
We checked these equations for $n = 1, \ldots, 5$.

\compared{quadrotor_flexible_cable}
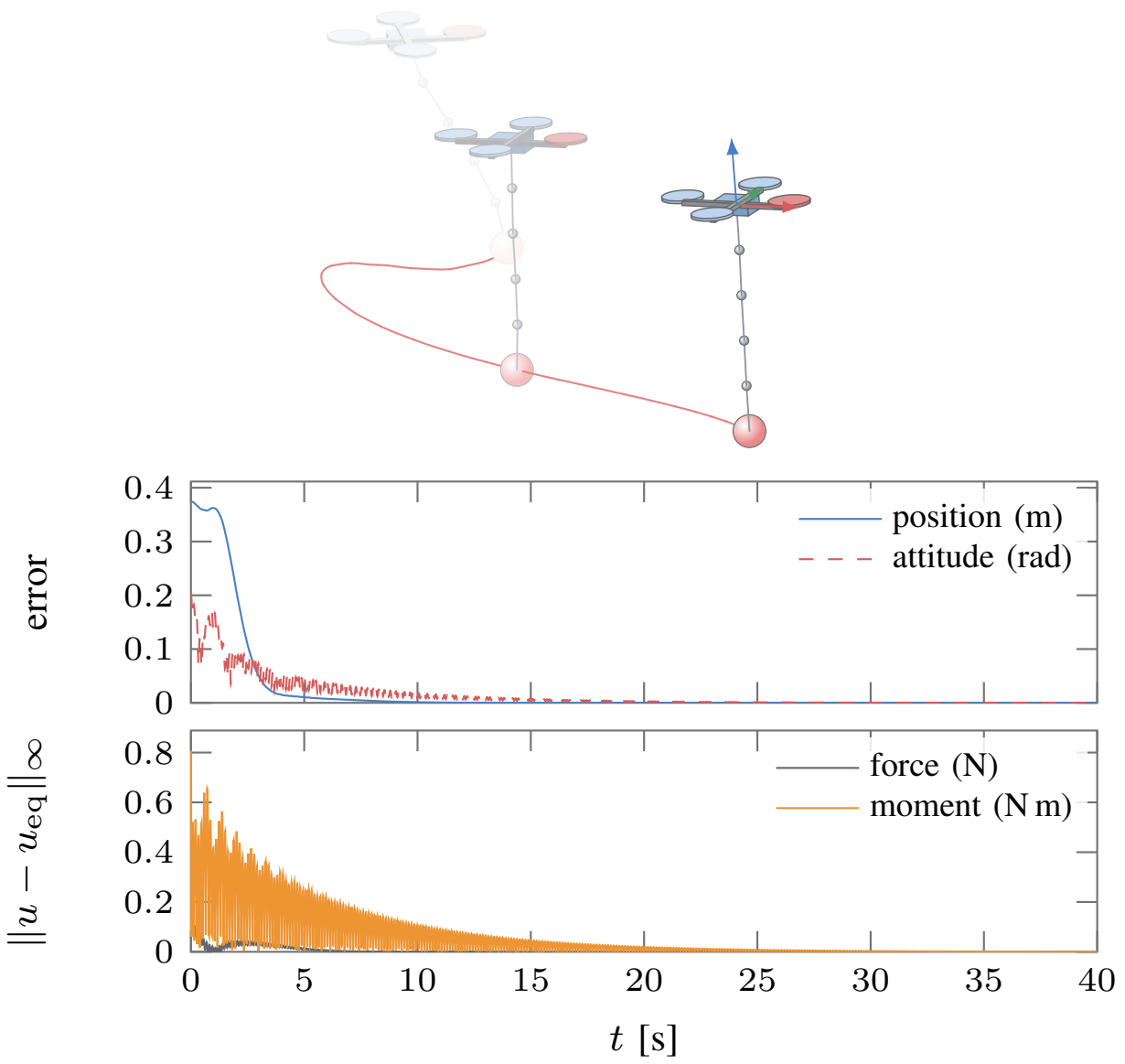
\begin{figure}[!htb]
\captionsetup{justification=raggedright, singlelinecheck=false}
\centering
\includegraphics[width=0.9\columnwidth,height=3.2cm,keepaspectratio]{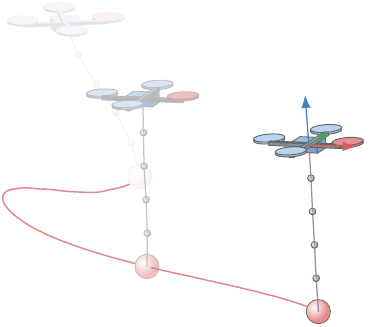}\\[2pt]
\pgfplotsset{lqrplot/.append style={width=0.74\columnwidth}}
\begin{tikzpicture}
\begin{groupplot}[group style={group size=1 by 2, vertical sep=0.2cm, xticklabels at=edge bottom, xlabels at=edge bottom}, lqrplot, xmax=40]
\nextgroupplot[ylabel={error}]
\addplot[no marks, kcblue, thick, line width=0.4pt] table[x=t, y=pos] {sim/control/hist_quadrotor_flexible_cable_hover.dat}; \addlegendentry{position (m)}
\addplot[no marks, kcred, thick, line width=0.4pt, dashed] table[x=t, y=att] {sim/control/hist_quadrotor_flexible_cable_hover.dat}; \addlegendentry{attitude (rad)}
\nextgroupplot[ylabel={$\|u - u_\mathrm{eq}\|_\infty$}, xlabel={$t$ [s]}]
\addplot[no marks, kcgrey, thin] table[x=t, y=uf] {sim/control/hist_quadrotor_flexible_cable_hover.dat}; \addlegendentry{force (N)}
\addplot[no marks, kcorange, thin] table[x=t, y=um] {sim/control/hist_quadrotor_flexible_cable_hover.dat}; \addlegendentry{moment (N\,m)}
\end{groupplot}
\end{tikzpicture}
\caption{Quadrotor, flexible cable ($n = 3$), hover. Bottom: the LQR example of Table~\ref{tab:control} (norms of the errors and of the input deviation $u - u_\mathrm{eq}$). Top (a different run): another LQR transfer, poses at $t = 0, 1.9, 3.2$\,s, earlier ones paler.}
\label{fig:entry_quadrotor_flexible_cable}
\end{figure}

\lqr{quadrotor_flexible_cable_hover}{$n = 3$, hover, cable hanging}
The fast oscillation of the moment in Fig.~\ref{fig:entry_quadrotor_flexible_cable}
is real: the two cable modes near 25\,rad/s (about 4\,Hz) are left lightly
damped by LQR for these weights, with damping ratio
\ctrl{quadrotor_flexible_cable_hover}{zeta}.
Weighting the cable rates more damps them faster, at the cost of a larger
peak moment.

\subsubsection{$n$ quadrotors carrying a point mass}\label{sec:app_team_pm}
\builder{multi_quadrotor_point_mass}
\begin{figure}[!htb]\centering\scalebox{0.75}{\input{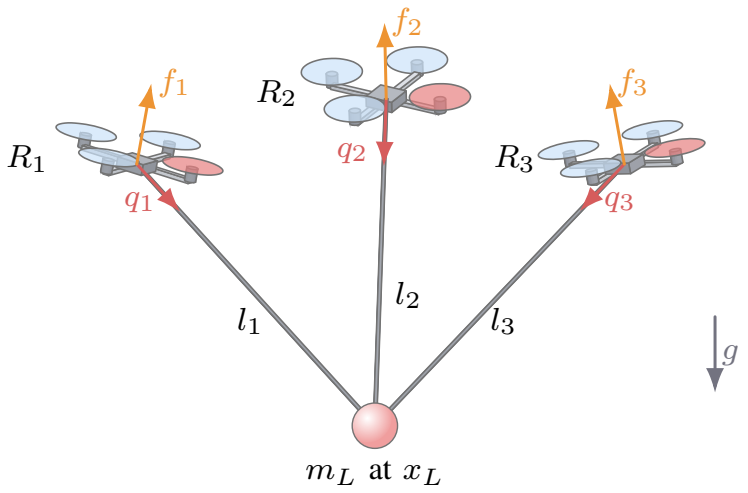}}
\caption{$n$ quadrotors carrying a point mass, drawn for $n = 3$. $q_i$
  points from quadrotor $i$ to the load. The configuration space is
  $\RealR^3 \times (\SOthree \times \Sph)^n$, with $3 + 5n$
  degrees of freedom and $4n$ inputs.}\label{fig:app_multi_pm}\end{figure}
Quadrotor $i = 1, \ldots, n$ is at $x_{Qi} = x_L - l_i q_i$.
Configuration $(x_L, R_1, q_1, \ldots, R_n, q_n)$ ($3 + 5n$ DOF),
\begin{align}
  L &= \half m_L \|\dot{x}_L\|^2 - m_L g\, e_3 \cdot x_L \nonumber \\
    &\quad + \textstyle\sum_{i} \big( \half m_i \|\dot{x}_{Qi}\|^2
       + \half \Omega_i \cdot J_i \Omega_i - m_i g\, e_3 \cdot x_{Qi} \big),
       \nonumber \\
  \var W &= \textstyle\sum_{i} \big( f_i R_i e_3 \cdot \var x_{Qi}
       + \eta_i \cdot M_i \big).
\end{align}
With $\ddot{x}_{Qi} = \ddot{x}_L - l_i \ddot{q}_i$ and
$F_i = m_i(\ddot{x}_{Qi} + g e_3) - f_i R_i e_3$,
\begin{align}
  m_L(\ddot{x}_L + g e_3) + \textstyle\sum_{i} F_i &= 0, \\
  q_i \times F_i &= 0, \\
  J_i\dot{\Omega}_i + \Omega_i \times J_i\Omega_i &= M_i.
\end{align}
We checked these equations for $n = 1, 2, 3$, and the case $n = 1$ is the system
of \secref{sec:quad_load}.

\compared{multi_quadrotor_point_mass}
\begin{figure}[!htb]
\captionsetup{justification=raggedright, singlelinecheck=false}
\centering
\includegraphics[width=0.9\columnwidth,height=3.2cm,keepaspectratio]{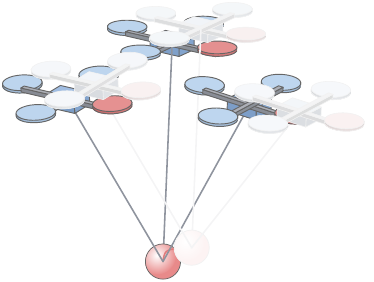}\\[2pt]
\pgfplotsset{lqrplot/.append style={width=0.74\columnwidth}}
\begin{tikzpicture}
\begin{groupplot}[group style={group size=1 by 2, vertical sep=0.2cm, xticklabels at=edge bottom, xlabels at=edge bottom}, lqrplot, xmax=12]
\nextgroupplot[ylabel={error}]
\addplot[no marks, kcblue, thick] table[x=t, y=pos] {sim/control/hist_multi_quadrotor_point_mass_hover.dat}; \addlegendentry{position (m)}
\addplot[no marks, kcred, thick, dashed] table[x=t, y=att] {sim/control/hist_multi_quadrotor_point_mass_hover.dat}; \addlegendentry{attitude (rad)}
\nextgroupplot[ylabel={$\|u - u_\mathrm{eq}\|_\infty$}, xlabel={$t$ [s]}]
\addplot[no marks, kcgrey, thick] table[x=t, y=uf] {sim/control/hist_multi_quadrotor_point_mass_hover.dat}; \addlegendentry{force (N)}
\addplot[no marks, kcorange, thick, dashed] table[x=t, y=um] {sim/control/hist_multi_quadrotor_point_mass_hover.dat}; \addlegendentry{moment (N\,m)}
\end{groupplot}
\end{tikzpicture}
\caption{3 quadrotors, point mass, hover: LQR example of Table~\ref{tab:control}. Top: the closed-loop run, poses at $t = 0, 7.47$\,s, earlier ones paler. Bottom: norms of the errors and of the input deviation $u - u_\mathrm{eq}$.}
\label{fig:entry_multi_quadrotor_point_mass}
\end{figure}

\lqr{multi_quadrotor_point_mass_hover}{$n = 3$, symmetric hover}

\subsubsection{$n$ quadrotors carrying a rigid body}\label{sec:app_team_rb}
\builder{multi_quadrotor_rigid_load}
\begin{figure}[!htb]\centering\scalebox{0.75}{\input{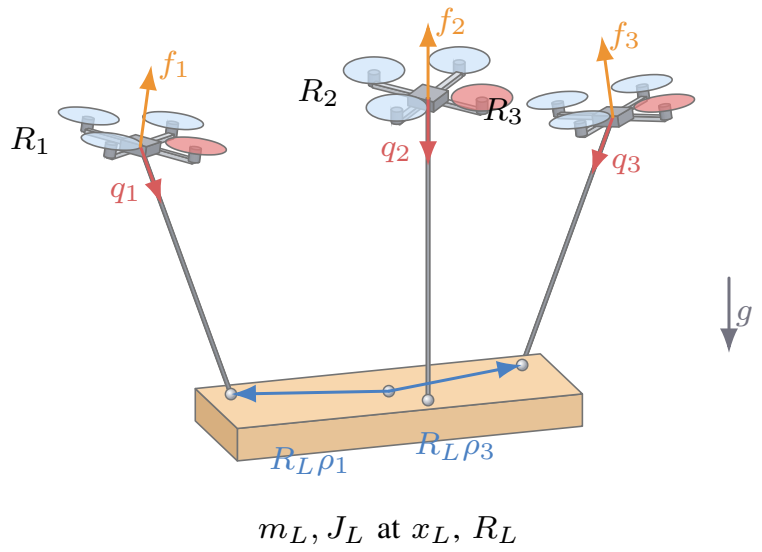}}
\caption{$n$ quadrotors carrying a rigid body, drawn for $n = 3$. Cable $i$
  is attached at $x_L + R_L\rho_i$. The configuration space is
  $\RealR^3 \times \SOthree \times (\SOthree \times \Sph)^n$, with $6 + 5n$
  degrees of freedom and $4n$ inputs.}\label{fig:app_multi_rb}\end{figure}
The load has mass $m_L$, inertia $J_L$ and attitude $R_L$, and cable $i$ is
attached at $x_L + R_L\rho_i$, so quadrotor $i$ is at
$x_{Qi} = x_L + R_L\rho_i - l_i q_i$.
Configuration $(x_L, R_L, R_1, q_1, \ldots, R_n, q_n)$ ($6 + 5n$
DOF), $L$ as for the point mass plus $\half \Omega_L \cdot J_L\Omega_L$, and
$\var W = \sum_{i} ( f_i R_i e_3 \cdot \var x_{Qi} + \eta_i \cdot M_i )$.
With $\ddot{x}_{Qi} = \ddot{x}_L + \frac{d^2}{dt^2}(R_L\rho_i) - l_i\ddot{q}_i$
and $F_i$ as above,
\begin{align}
  m_L(\ddot{x}_L + g e_3) + \textstyle\sum_{i} F_i &= 0, \\
  J_L\dot{\Omega}_L + \Omega_L \times J_L\Omega_L
    + \textstyle\sum_{i} \rho_i \times R_L^T F_i &= 0, \\
  q_i \times F_i &= 0, \\
  J_i\dot{\Omega}_i + \Omega_i \times J_i\Omega_i &= M_i.
\end{align}
We checked these equations for $n = 1, 2, 3$.

\begin{rem}
The case $n = 1$ is a single quadrotor carrying a rigid body on a cable, with
configuration space $\RealR^3 \times \SOthree \times \SOthree \times \Sph$
and 11 degrees of freedom.
\end{rem}

\compared{multi_quadrotor_rigid_load}
\begin{figure}[!htb]
\captionsetup{justification=raggedright, singlelinecheck=false}
\centering
\includegraphics[width=0.9\columnwidth,height=3.2cm,keepaspectratio]{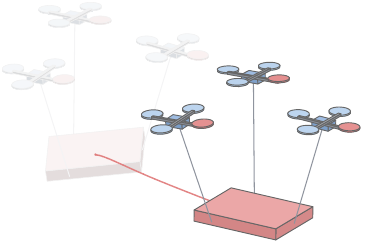}\\[2pt]
\pgfplotsset{lqrplot/.append style={width=0.74\columnwidth}}
\begin{tikzpicture}
\begin{groupplot}[group style={group size=1 by 2, vertical sep=0.2cm, xticklabels at=edge bottom, xlabels at=edge bottom}, lqrplot, xmax=12]
\nextgroupplot[ylabel={error}]
\addplot[no marks, kcblue, thick] table[x=t, y=pos] {sim/control/hist_multi_quadrotor_rigid_load_hover.dat}; \addlegendentry{position (m)}
\addplot[no marks, kcred, thick, dashed] table[x=t, y=att] {sim/control/hist_multi_quadrotor_rigid_load_hover.dat}; \addlegendentry{attitude (rad)}
\nextgroupplot[ylabel={$\|u - u_\mathrm{eq}\|_\infty$}, xlabel={$t$ [s]}]
\addplot[no marks, kcgrey, thick] table[x=t, y=uf] {sim/control/hist_multi_quadrotor_rigid_load_hover.dat}; \addlegendentry{force (N)}
\addplot[no marks, kcorange, thick, dashed] table[x=t, y=um] {sim/control/hist_multi_quadrotor_rigid_load_hover.dat}; \addlegendentry{moment (N\,m)}
\end{groupplot}
\end{tikzpicture}
\caption{3 quadrotors, rigid body, hover. Bottom: the LQR example of Table~\ref{tab:control} (norms of the errors and of the input deviation $u - u_\mathrm{eq}$). Top (a different run): another LQR transfer, poses at $t = 0, 3.4$\,s, earlier ones paler.}
\label{fig:entry_multi_quadrotor_rigid_load}
\end{figure}
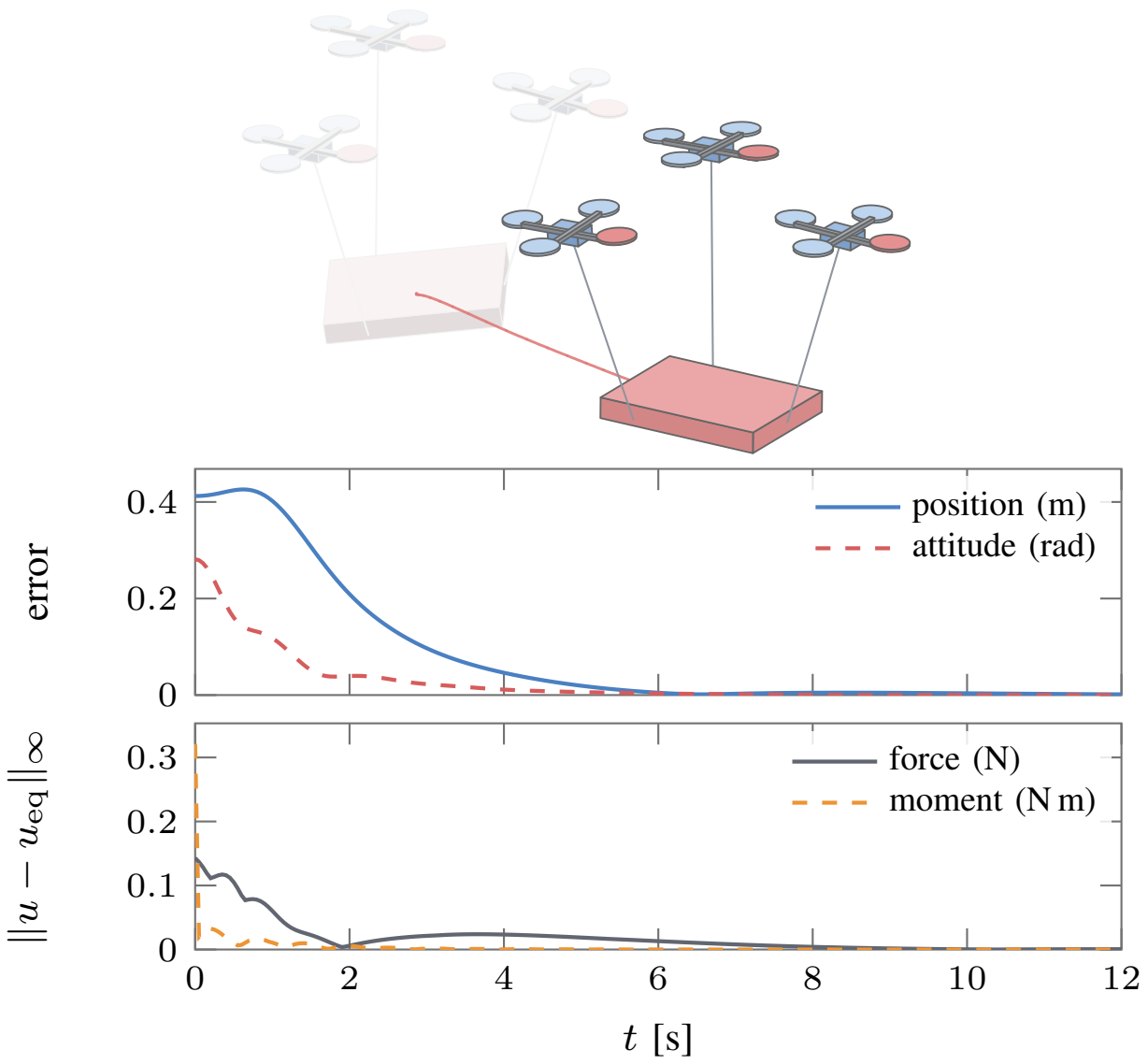

\lqr{multi_quadrotor_rigid_load_hover}{$n = 3$, load level}

\subsubsection{Two quadrotors carrying a hose}
\builder{multi_quadrotor_hose}
Two quadrotors carry a hose of $n$ massless links of lengths $l_j$ and
directions $q_j$, joined by spherical joints, with point masses $m_k$ at the
joints $x_k = x_0 + \sum_{j \le k} l_j q_j$, $k = 0, \ldots, n$.
This is the lumped-mass hose of~\cite{kotaru2020multiple}.
Quadrotor $k \in \{0, n\}$, of mass $m_{Qk}$, inertia $J_k$ and attitude
$R_k$, is attached at joint $k$.
Configuration $(x_0, q_1, \ldots, q_n, R_0, R_n) \in \RealR^3 \times
(\Sph)^n \times (\SOthree)^2$ ($9 + 2n$ DOF),
$L = \sum_k (\half \bar{m}_k \|\dot{x}_k\|^2 - \bar{m}_k g\, e_3 \cdot x_k)
  + \sum_{k \in \{0, n\}} \half \Omega_k \cdot J_k\Omega_k$, with
$\bar{m}_k = m_k$ and $\bar{m}_0 = m_0 + m_{Q0}$, $\bar{m}_n = m_n + m_{Qn}$, and
$\var W = \sum_{k \in \{0, n\}} (f_k R_k e_3 \cdot \var x_k
  + \eta_k \cdot M_k)$, with $M_k$ the moment of quadrotor $k$.
With $F_k = \bar{m}_k(\ddot{x}_k + g e_3)$ and
$\ddot{x}_k = \ddot{x}_0 + \sum_{j \le k} l_j \ddot{q}_j$,
\begin{align}
  \textstyle\sum_{k=0}^{n} F_k &= f_0 R_0 e_3 + f_n R_n e_3, \\
  q_j \times \textstyle\sum_{k \ge j} F_k &= q_j \times f_n R_n e_3,
    \quad j = 1, \ldots, n, \\
  J_k\dot{\Omega}_k + \Omega_k \times J_k\Omega_k &= M_k,
    \quad k \in \{0, n\}.
\end{align}
We checked these equations for $n = 1, \ldots, 4$.

\compared{multi_quadrotor_hose}
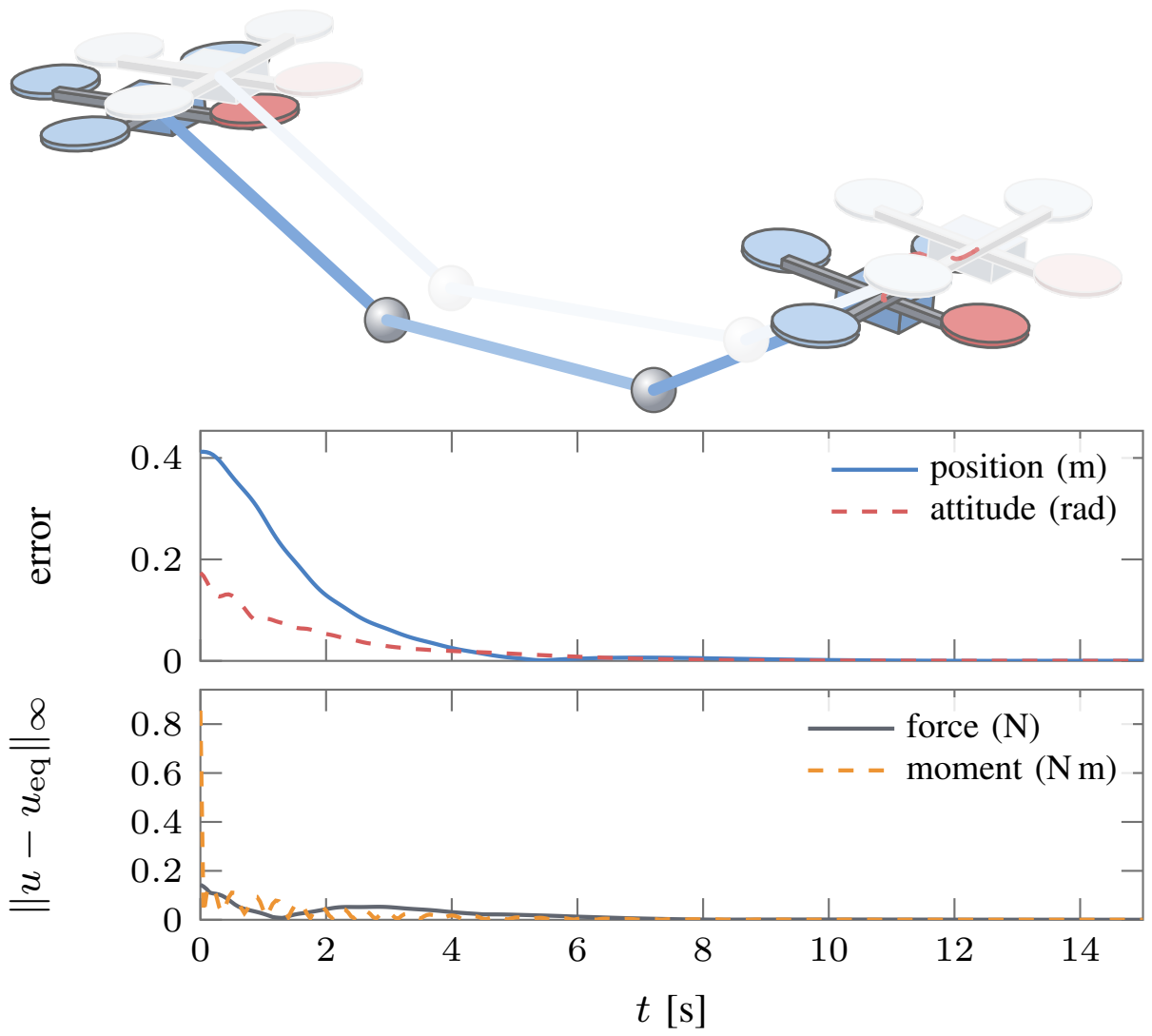
\begin{figure}[!htb]
\captionsetup{justification=raggedright, singlelinecheck=false}
\centering
\includegraphics[width=0.9\columnwidth,height=3.2cm,keepaspectratio]{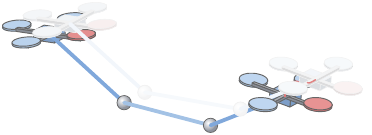}\\[2pt]
\pgfplotsset{lqrplot/.append style={width=0.74\columnwidth}}
\begin{tikzpicture}
\begin{groupplot}[group style={group size=1 by 2, vertical sep=0.2cm, xticklabels at=edge bottom, xlabels at=edge bottom}, lqrplot, xmax=15]
\nextgroupplot[ylabel={error}]
\addplot[no marks, kcblue, thick] table[x=t, y=pos] {sim/control/hist_multi_quadrotor_hose_hover.dat}; \addlegendentry{position (m)}
\addplot[no marks, kcred, thick, dashed] table[x=t, y=att] {sim/control/hist_multi_quadrotor_hose_hover.dat}; \addlegendentry{attitude (rad)}
\nextgroupplot[ylabel={$\|u - u_\mathrm{eq}\|_\infty$}, xlabel={$t$ [s]}]
\addplot[no marks, kcgrey, thick] table[x=t, y=uf] {sim/control/hist_multi_quadrotor_hose_hover.dat}; \addlegendentry{force (N)}
\addplot[no marks, kcorange, thick, dashed] table[x=t, y=um] {sim/control/hist_multi_quadrotor_hose_hover.dat}; \addlegendentry{moment (N\,m)}
\end{groupplot}
\end{tikzpicture}
\caption{2 quadrotors, hose ($n = 3$), hover: LQR example of Table~\ref{tab:control}. Top: the closed-loop run, poses at $t = 0, 7.89$\,s, earlier ones paler. Bottom: norms of the errors and of the input deviation $u - u_\mathrm{eq}$.}
\label{fig:entry_multi_quadrotor_hose}
\end{figure}

\lqr{multi_quadrotor_hose_hover}{$n = 3$, hose in a symmetric V}

\subsubsection{Three quadrotors carrying a hose}
\builder{three_quadrotor_hose}
The hose of the previous entry with $n = 4$ links and a third quadrotor in
the middle: quadrotors at the joints $k \in \mathcal{K} = \{0, 2, 4\}$, the
attachment set of~\cite{kotaru2020multiple}.
Configuration $(x_0, q_1, \ldots, q_4, R_0, R_2, R_4) \in \RealR^3 \times
(\Sph)^4 \times (\SOthree)^3$ (20 DOF), with $L$ and $\var W$ as for two
quadrotors, the sums over $k \in \{0, n\}$ taken over $\mathcal{K}$ and
$\bar{m}_k = m_k + m_{Qk}$ for $k \in \mathcal{K}$.
With $F_k$ and $\ddot{x}_k$ as above,
\begin{align}
  \textstyle\sum_{k=0}^{4} F_k &= \textstyle\sum_{k \in \mathcal{K}} f_k R_k e_3, \\
  q_j \times \textstyle\sum_{k \ge j} F_k
    &= q_j \times \textstyle\sum_{k \in \mathcal{K},\, k \ge j} f_k R_k e_3, \\
  J_k\dot{\Omega}_k + \Omega_k \times J_k\Omega_k &= M_k,
    \quad k \in \mathcal{K},
\end{align}
for $j = 1, \ldots, 4$.

\compared{three_quadrotor_hose}
\begin{figure}[!htb]
\captionsetup{justification=raggedright, singlelinecheck=false}
\centering
\includegraphics[width=0.9\columnwidth,height=3.2cm,keepaspectratio]{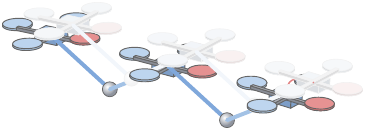}\\[2pt]
\pgfplotsset{lqrplot/.append style={width=0.74\columnwidth}}
\begin{tikzpicture}
\begin{groupplot}[group style={group size=1 by 2, vertical sep=0.2cm, xticklabels at=edge bottom, xlabels at=edge bottom}, lqrplot, xmax=15]
\nextgroupplot[ylabel={error}]
\addplot[no marks, kcblue, thick] table[x=t, y=pos] {sim/control/hist_three_quadrotor_hose_hover.dat}; \addlegendentry{position (m)}
\addplot[no marks, kcred, thick, dashed] table[x=t, y=att] {sim/control/hist_three_quadrotor_hose_hover.dat}; \addlegendentry{attitude (rad)}
\nextgroupplot[ylabel={$\|u - u_\mathrm{eq}\|_\infty$}, xlabel={$t$ [s]}]
\addplot[no marks, kcgrey, thick] table[x=t, y=uf] {sim/control/hist_three_quadrotor_hose_hover.dat}; \addlegendentry{force (N)}
\addplot[no marks, kcorange, thick, dashed] table[x=t, y=um] {sim/control/hist_three_quadrotor_hose_hover.dat}; \addlegendentry{moment (N\,m)}
\end{groupplot}
\end{tikzpicture}
\caption{3 quadrotors, hose ($n = 4$), hover: LQR example of Table~\ref{tab:control}. Top: the closed-loop run, poses at $t = 0, 7.78$\,s, earlier ones paler. Bottom: norms of the errors and of the input deviation $u - u_\mathrm{eq}$.}
\label{fig:entry_three_quadrotor_hose}
\end{figure}
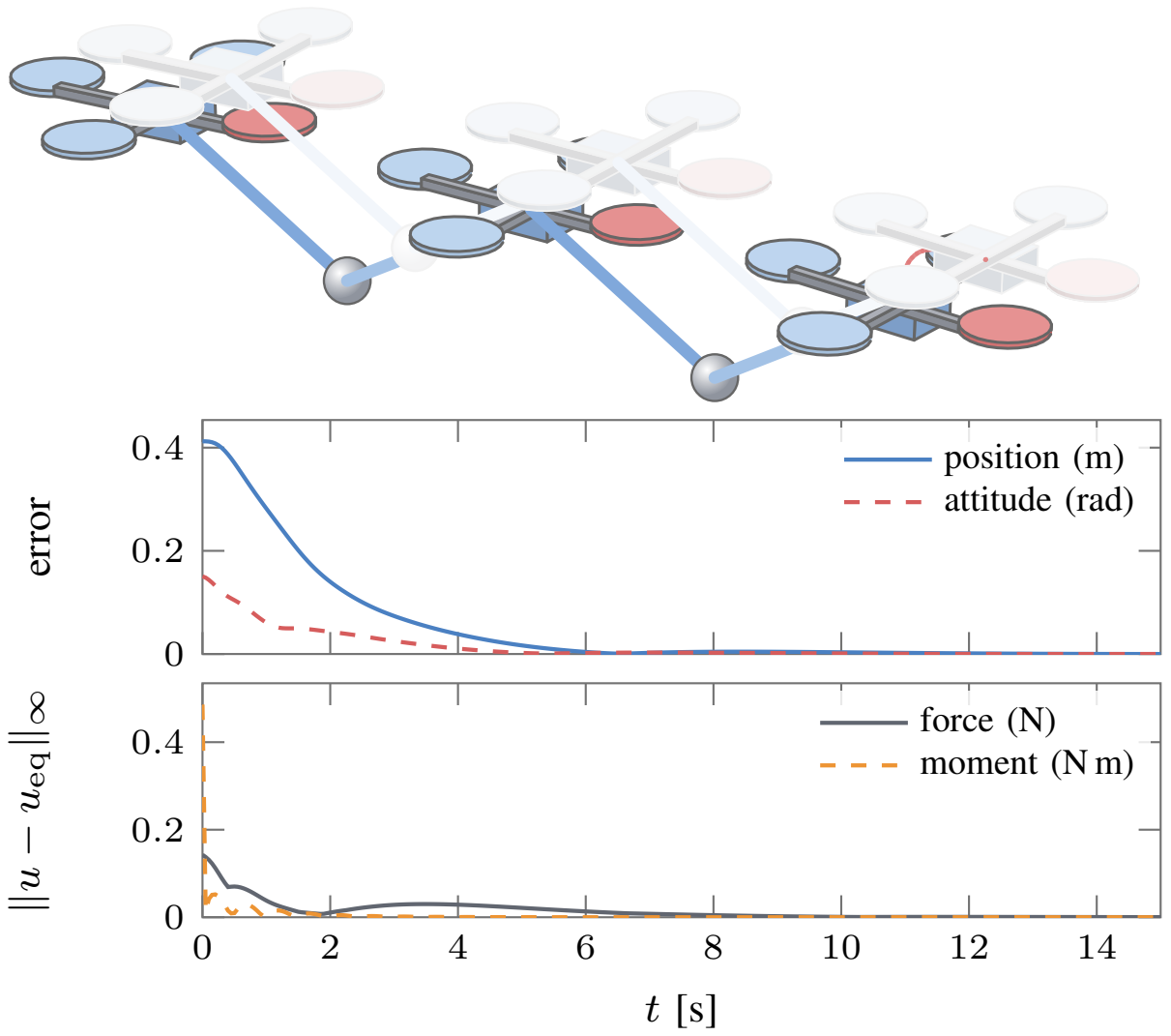

\lqr{three_quadrotor_hose_hover}{hose sagging in a W, middle quadrotor at its center}

The three robots (the floating humanoid, the hand and the six-joint arm)
are written as unconstrained Lagrangians of their bodies, as the
derivation takes them.
A joint that the configuration manifolds cannot express directly, such as a
hinge between two bodies on $\SOthree$ or a gear between a motor and a link,
is a constraint that the user adds outside \geomech{}.
Since the robots have no published equations to compare with, we also check
that their unforced motion conserves energy and momentum, which tests the
derivation and the integrator; the model itself is checked against its
independent model (\secref{sec:verification}).
Each is simulated for 2\,s without inputs, from its initial state with
small random velocities, with RKMK4 and $\Delta t = 10^{-3}$\,s.
The total energy of the humanoid and the hand and their linear momentum,
less the effect of gravity, change by at most \rbHandCoarseEnergy{}
relative, and the angular momentum of the humanoid about its center of mass
by \rbHumanoidCoarseAngMom{}.
The arm falls from its upright initial state and its light outer links
whip, so its energy changes by \rbArmCoarseEnergy{}; at a four times smaller
step the change falls a thousandfold, to \rbArmFineEnergy{}, so it is the
error of the integrator on the fast outer links, not of the model.
(The energy test of \secref{sec:systems}, at most $10^{-8}$, runs from the
stored initial state, at rest.)

\subsubsection{Floating humanoid}
\builder{humanoid_floating}
\begin{figure}[!htb]\centering
\includegraphics[width=0.95\columnwidth,height=3.4cm,keepaspectratio]{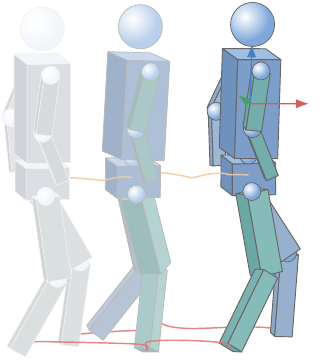}
\caption{Floating humanoid: the configuration space is
  $\RealR^3 \times (\SOthree)^{10}$, with 33 degrees of freedom. The walk of
  Fig.~\ref{fig:gallery}(a), with the stance-foot contact and the impacts
  added outside \geomech{}.}
\label{fig:entry_humanoid_floating}\end{figure}
Ten rigid bodies on ball joints: the pelvis, with center of mass $x$ and
attitude $R_p$, is the floating base; the torso hangs on a waist joint, each
arm on a shoulder and an elbow, and each leg on a hip and a knee.
Body $b$ has attitude $R_b$, mass $m_b$, inertia $J_b$ and center of mass
$x_b$, a fixed point of its parent's chain (for a limb, the middle of its
segment, $x_b = p_b + \half R_b l_b$ from its joint $p_b$).
Configuration $(x, R_p, R_T, R_{uL}, \dots, R_{sR})$ (33 DOF),
\begin{align}
  L &= \textstyle\sum_b \big(\half m_b \|\dot x_b\|^2
    + \half \Omega_b \cdot J_b \Omega_b - m_b g\, e_3 \cdot x_b\big), \nonumber\\
  \var W &= F \cdot \var x + \textstyle\sum_c
    \big(\eta_c \cdot R_c^T M_c - \eta_{\pi(c)} \cdot R_{\pi(c)}^T M_c\big),
\end{align}
where $M_c$ is the inertial-frame moment of the joint of child $c$, acting on
$c$ and, opposite, on its parent $\pi(c)$, and $F$ is a force on the pelvis.
With $F = 0$ the joint moments are internal: the total momentum changes only
by the weight, and the angular momentum about the center of mass is conserved,
which the library tests check by simulation.

\subsubsection{Hand with five digits}
\builder{hand}
\begin{figure}[!htb]\centering
\includegraphics[width=0.8\columnwidth,height=3.4cm,keepaspectratio]{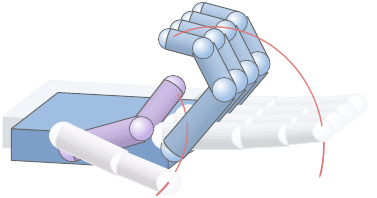}
\caption{Hand: the configuration space is $\RealR^3 \times (\Sone)^{14}$, with
  17 degrees of freedom. The simulation of Fig.~\ref{fig:gallery}(c), open
  (pale) and closed.}
\label{fig:entry_hand}\end{figure}
A palm of mass $m_p$ that translates ($x \in \RealR^3$, no rotation), and four
three-link fingers and a two-link thumb.
Link $k$ of digit $d$ has direction $q_{d,k} \in \Sone$ about the axis $a_d$
of its digit, length $l_k$, mass $m_k$ and inertia $I_k$; its joints are at
$p_{d,1} = x + b_d$ and $p_{d,k+1} = p_{d,k} + l_k q_{d,k}$, and its center
at $x_{d,k} = p_{d,k} + \half l_k q_{d,k}$.
Configuration $(x, q_{1,1}, \dots, q_{T,2})$ (17 DOF),
\begin{align}
  L &= \half m_p \|\dot x\|^2 - m_p g\, e_3 \cdot x \nonumber\\
  &\quad + \textstyle\sum_{d,k} \big(\half m_k \|\dot x_{d,k}\|^2
    + \half I_k \omega_{d,k}^2 - m_k g\, e_3 \cdot x_{d,k}\big), \nonumber\\
  \var W &= F \cdot \var x + \textstyle\sum_{d,k}
    \tau_{d,k} (\gamma_{d,k} - \gamma_{d,k-1}),
\end{align}
with $\gamma_{d,0} = 0$. Every joint is a hinge, expressed exactly by the
$\Sone$ points, so nothing is left to constrain.

\subsubsection{Six-joint arm}
\builder{six_joint_arm}
\begin{figure}[!htb]\centering
\includegraphics[width=0.8\columnwidth,height=3.6cm,keepaspectratio]{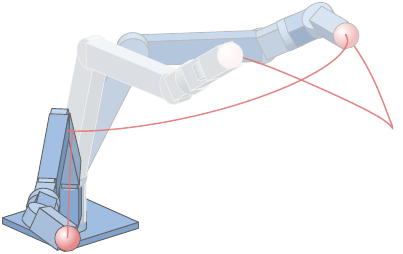}
\caption{Six-joint arm: the configuration space is
  $(\SOthree)^6 \times \RealR^6$, 24 coordinates, with 6 degrees of freedom
  once the 18 hinge and gear constraints are added. The simulation of
  Fig.~\ref{fig:gallery}(b).}
\label{fig:entry_six_joint_arm}\end{figure}
Six links on $\SOthree$ chained by spherical joints, $p_{k+1} = p_k + R_k
l_k$ with $p_1 = 0$ and centers $x_k = p_k + \half R_k l_k$, and six motor
rotors with spin angles $\psi_k$, mounted on the parent of joint $k$ and
spinning about its axis $a_k$.
Configuration $(R_1, \dots, R_6, \psi_1, \dots, \psi_6)$,
\begin{align}
  L &= \textstyle\sum_k \big(\half m_k \|\dot x_k\|^2
    + \half \Omega_k \cdot J_k \Omega_k - m_k g\, e_3 \cdot x_k \nonumber\\
  &\quad + \half (\Omega_{k-1} + a_k \dot\psi_k) \cdot J_{rk}
    (\Omega_{k-1} + a_k \dot\psi_k)\big) \nonumber\\
  &\quad + \textstyle\sum_{k \ge 2} \big(\half m_r \|\dot p_k\|^2
    - m_r g\, e_3 \cdot p_k\big), \nonumber\\
  \var W &= \textstyle\sum_k \tau_k\, \var\psi_k,
\end{align}
with $\Omega_{k-1} = 0$ for $k = 1$ (the fixed base). The user adds, per
joint, a hinge
$(R_{k-1} b) \cdot (R_k a_k) = 0$ for the two unit directions $b \perp a_k$
and a gear $\dot\psi_k = N_k\, a_k \cdot (\Omega_k - \Omega_{k-1})$ with gear
ratio $N_k$, 18 rows
that leave 6 degrees of freedom (Fig.~\ref{fig:gallery}(b)).

\section{Models with a Symbolic Number of Bodies}
\label{sec:app_indexed}

The module \code{geomech.indexed.systems} holds five models whose number of
bodies $n$ stays a symbol.
They are the parametric entries above, written once with sums over families
of variables such as $q = (q_1, \ldots, q_n)$ (\secref{sec:indexed}).
For each one, the indexed derivation returns one equation per family,
for a generic member $i$, with the bounds of its sums produced by the
rule~\eqnref{eq:kronecker}, and one equation for each variable outside a
family.
The derivation runs once for every $n$ (Table~\ref{tab:verification}).
Below, each entry gives the Lagrangian and the equation of member $i$ (the
call has the form of the listing of \secref{sec:indexed}).
The inputs are written as body moments $M_i$, and the joint offsets of the
rigid chain as $l_k$, in place of the $\tau_i$ and $d_k$ of
Appendix~\ref{sec:appendix}.
The velocity terms of the output that cancel by the Jacobi identity, or are
parallel to $q_i$ and so vanish after $\Proj{q_i}$, are dropped by hand.
A script compares each displayed equation
with the output instantiated for $n = 1, \ldots, 6$, at five random states,
at default and at random parameters; the worst relative difference over the
five models is $3.5 \times 10^{-15}$.
Table~\ref{tab:verification} gives the numerical-check error of the same
instantiated equations against the Lagrangian unrolled for each $n$.
A sum whose lower bound exceeds its upper bound is empty.

\subsubsection{Spherical chain with $n$ symbolic}
\ixbuilder{spherical_chain}
The chain of Appendix~\ref{sec:app_nlink}, with $x_i = \sum_{j=1}^{i} l_j q_j$,
\begin{align}
  L &= \textstyle\sum_{i=1}^{n} \half m_i \|\dot{x}_i\|^2
       - \sum_{i=1}^{n} m_i g\, e_3 \cdot x_i, \nonumber \\
  \var W &= \textstyle\sum_{i=1}^{n} \xi_i \cdot M_i .
\end{align}
The equation of link $i$ is~\eqnref{eq:chain_i} of
\secref{sec:indexed_example}, with $\tau_i$ in place of $M_i$, printed there as
the indexed derivation returns it.
Its two kinds of sums are the gravity of the links below link $i$,
$j \ge i$, and the coupling of links $i$ and $j$ through every mass below
both, $k \ge \max(i, j)$.

\subsubsection{Rigid chain with $n$ symbolic}
\ixbuilder{rigid_chain}
The chain of Appendix~\ref{sec:app_rigid_chain}:
link $i$ has its center of mass at
$x_i = \sum_{j=1}^{i-1} R_j l_j + R_i \rho_i$ and
\begin{align}
  L &= \textstyle\sum_{i=1}^{n} \big( \half \Omega_i \cdot J_i \Omega_i
       + \half m_i \|\dot{x}_i\|^2 - m_i g\, e_3 \cdot x_i \big),
       \nonumber \\
  \var W &= \textstyle\sum_{i=1}^{n} \eta_i \cdot M_i .
\end{align}
With $a_j(r) = \frac{d^2}{dt^2}(R_j r)$ from~\eqnref{eq:body_acc}, the
equation of link $i$ is
\begin{align}
  M_i &= J_i \dot{\Omega}_i + \Omega_i \times J_i \Omega_i
    \nonumber \\
  &\quad + m_i \rho_i \times R_i^T \big( a_i(\rho_i) + g e_3
    + \textstyle\sum_{j=1}^{i-1} a_j(l_j) \big) \nonumber \\
  &\quad + \textstyle\sum_{k=i+1}^{n} m_k\, l_i \times R_i^T
    \big( a_k(\rho_k) + g e_3 + \sum_{j=1}^{k-1} a_j(l_j) \big).
  \label{eq:ix_rigid_chain}
\end{align}
The output has four groups of terms, one per bound pattern: no sum, a sum
over $j < i$, a sum over $k > i$, and a double sum over $k > i$, $j < k$.
In each group the velocity cross terms, such as
$(\Omega_i \times l_i) \times v + l_i \times (\Omega_i \times v)
- \Omega_i \times (l_i \times v)$, cancel by the Jacobi identity.
With $M_i = R_i^T(\tau_i - \tau_{i+1})$,~\eqnref{eq:ix_rigid_chain}
is~\eqnref{eq:app_rigid_chain}.

\subsubsection{Quadrotor with a flexible cable, $n$ symbolic}
\ixbuilder{quadrotor_flexible_cable}
The model of Appendix~\ref{sec:app_flex}, with $x_i = x_Q + \sum_{j=1}^{i} l_j q_j$
and the same $L$ and $\var W$.
The equation of $x_Q$, of link $i$ after $\Proj{q_i}$, and of $R$ are
\begin{align}
  &\textstyle (m_Q + \sum_{j=1}^{n} m_j)(\ddot{x}_Q + g e_3) \nonumber \\
  &\qquad \textstyle + \sum_{j=1}^{n} \sum_{k=j}^{n} m_k l_j \ddot{q}_j = f R e_3,
    \label{eq:ix_flex_xQ} \\
  &\textstyle \big(\sum_{k=i}^{n} m_k\big) l_i\, q_i \times (\ddot{x}_Q + g e_3)
    \nonumber \\
  &\qquad \textstyle + \sum_{j=1}^{n} \big(\sum_{k=\max(i,j)}^{n} m_k\big)
    l_i l_j\, q_i \times \ddot{q}_j = 0,
    \label{eq:ix_flex_q} \\
  &J\dot{\Omega} + \Omega \times J\Omega = M,
\end{align}
with $\ddot{q}_j$ from~\eqnref{eq:qddot}.
The cable part of~\eqnref{eq:ix_flex_q} is the spherical chain
of~\eqnref{eq:chain_i}, and the moving pivot adds the term in
$\ddot{x}_Q$.
Divided by $l_i$, these are the equations of Appendix~\ref{sec:app_flex}.

\subsubsection{$n$ quadrotors carrying a point mass, $n$ symbolic}
\ixbuilder{multi_quadrotor_point_mass}
The team of Appendix~\ref{sec:app_team_pm}, with $x_{Qi} = x_L - l_i q_i$ and the
same $L$ and $\var W$, written as sums over $i$.
With $F_i = m_i(\ddot{x}_L - l_i \ddot{q}_i + g e_3) - f_i R_i e_3$,
the equations of $x_L$, and of $q_i$ and $R_i$ for member $i$, are
\begin{align}
  m_L(\ddot{x}_L + g e_3) + \textstyle\sum_{i=1}^{n} F_i &= 0,
    \label{eq:ix_team} \\
  l_i\, q_i \times F_i &= 0, \nonumber \\
  J_i\dot{\Omega}_i + \Omega_i \times J_i\Omega_i &= M_i. \nonumber
\end{align}
The equation of member $i$ involves only its own variables and the load:
its terms carry no sum.
The load gathers the sum over all members.

\subsubsection{$n$ quadrotors carrying a rigid body, $n$ symbolic}
\ixbuilder{multi_quadrotor_rigid_load}
The team of Appendix~\ref{sec:app_team_rb}, with
$x_{Qi} = x_L + R_L \rho_i - l_i q_i$.
With $F_i = m_i(\ddot{x}_L + a_L(\rho_i) - l_i \ddot{q}_i + g e_3)
- f_i R_i e_3$ and $a_L(\rho_i) = \frac{d^2}{dt^2}(R_L \rho_i)$, the
equations are~\eqnref{eq:ix_team}, its two member equations, and
\begin{equation}
  J_L\dot{\Omega}_L + \Omega_L \times J_L\Omega_L
    + \textstyle\sum_{i=1}^{n} \rho_i \times R_L^T F_i = 0
  \label{eq:ix_team_RL}
\end{equation}
for the attitude of the load.

\section{Simulations of Fig.~\ref{fig:gallery}}
\label{sec:app_gallery}

All panels use the default parameters unless stated and the generated model
integrated by RKMK4, at 1\,ms unless stated.
(a)~Walking on level ground under gravity with $F = 0$. The model has no
feet, so each leg ends in a point foot at the tip of the shank, with no ankle
torque. Everything that makes it walk is added outside \geomech{}: the stance
foot is held by three bilateral constraint rows (unilateral contact and
friction are not enforced), solved with the generated equations
(KKT, with Baumgarte terms) inside RKMK4 and projected every 10\,ms; a strike
on the ground switches the stance leg through a plastic impact, a velocity
projection in the metric of the generated mass matrix; and a controller
computes the nine joint moments by least squares, tracking an upright pelvis
and torso, a planned swing-foot path and an arm swing, and balances by
placing the swing foot at the capture point of the linear inverted pendulum.
From mid-gait, the humanoid takes four steps, so the generated model
supports a closed-loop walk with contact and impacts added outside it.
(b)~The 24 coordinates of the library model are integrated with 18
constraint rows added outside \geomech{}: per joint, a hinge
$(R_{k-1} b) \cdot (R_k a_k) = 0$ for the two unit directions $b \perp a_k$,
and a gear $\dot\psi_k = N_k\, a_k \cdot (\Omega_k - \Omega_{k-1})$ with
$N_k = 100$ for the first three joints and 50 for the last three. The
constraint forces are solved with the generated equations (KKT, with
Baumgarte terms) inside RKMK4, and the state is projected back onto the
constraints every 10\,ms. Motor torques with gravity compensation and joint
PD feedback track quintic moves of 1.2\,s through five waypoints (home, pick,
lift, across, place).
(c)~Gravity on, the palm held up by a force $F$ equal to the weight of the
hand, at 0.2\,ms. PD torques on the joint angles close the digits from nearly
straight into a cupped grasp, with the target ramped in over 1.2\,s.
(d)--(f)~LQR with $W_x = I$, $W_u = I$ about hover (d, f) or about the
symmetric equilibrium with the cables tilted 0.3\,rad outwards (e);
initial load positions $(-2.4, 0.6, -0.4)$\,m (d) and $(-2.2, 0.8, -0.3)$\,m
(e), cable swung by 0.6\,rad and yaw 0.9\,rad (d), load yawed by 0.5\,rad with
$\Omega_L = (0, 0, 0.4)$\,rad/s (e), and for (f) five links of 0.2\,m with
0.05\,kg masses, a 0.3\,kg load, the quadrotor at $(-2, 0.5, 0.3)$\,m and
the links bent by $0.7 \sin(\pi i / 6)$\,rad.
(g)~A 1.6\,rad rest-to-rest slew about $(0.35, -0.55, 1)$ (normalized) with
$\tau_i = a_i \cdot (1.2\, \veemap{\log(R_d^T R)} + 2.2\, \Omega)$, from wheel
rates $(30, -20, 10)$\,rad/s.
(h)~Unforced, twisted links with $\Omega_k = (0.3, -0.2k, 3(-1)^k)$\,rad/s.
The poses are drawn at 0, 0.79 and 1.98\,s (a); 0, 2.4 and 4.8\,s (b);
0 and 1.6\,s (c); 0, 0.9, 1.6, 2.2, 2.8 and 3.6\,s (d); 0, 1.6 and 3.4\,s (e);
0, 1.2, 1.9, 2.5 and 3.2\,s (f); 0, 1.5, 3 and 6\,s, spaced horizontally for
legibility since the bus only rotates (g); and every 0.3\,s up to 1.2\,s (h).
The red curves trace the feet (a), the tool (b), the tips of the index finger and the thumb
(c), the load (d--f) and the tip of the chain (h).

\section*{Use of AI}
This paper made use of AI assistance, and so did the code of the \geomech{}
library.

\bibliographystyle{IEEEtran}
\bibliography{references}

\end{document}